\documentclass[prd,showpacs,letterpaper,10pt,aps,notitlepage,nofootinbib,superscriptaddress,longbibliography]{revtex4-2}
\usepackage[utf8]{inputenc}
\usepackage{xcolor}
\usepackage{CJKutf8}
\usepackage[hypertexnames=false]{hyperref} 
\usepackage{physics}
\usepackage{slashed}
\usepackage{amsmath}
\usepackage{mathtools}
\usepackage{placeins}
\usepackage{amsfonts}
\usepackage{amssymb}
\usepackage{dsfont}
\usepackage{amsthm}
\usepackage{bm}
\usepackage{bold-extra}
\usepackage{multirow}
\usepackage{booktabs}
\usepackage[compatibility=false]{caption}
\usepackage{subcaption}
\DeclareCaptionJustification{flushing}{\flushing}
\usepackage{array}

\usepackage{tikz}
\usetikzlibrary{quantikz2} 

\usepackage[capitalise]{cleveref}
\crefname{section}{Sec.}{Secs.}
\Crefname{section}{Section}{Sections}
\crefname{figure}{Fig.}{Figs.}
\Crefname{figure}{Figure}{Figures}
\crefname{appendix}{App.}{Apps.}
\Crefname{appendix}{Appendix}{Appendices}
\crefname{equation}{Eq.}{Eqs.}
\Crefname{equation}{Equation}{Equations}
\crefname{definition}{Definition}{Definitions}
\Crefname{definition}{Definition}{Definitions}
\crefname{theorem}{Theorem}{Theorems}
\Crefname{theorem}{Theorem}{Theorems}
\crefname{corollary}{Corollary}{Corollaries}
\crefname{remark}{Remark}{Remarks}
\crefname{proposition}{Proposition}{Propositions}

\usepackage{xspace}
\newcommand{\PREPARE}{{\mathrm{P}\textsc{rep}\xspace}}
\newcommand{\SUBPREPARE}{{\mathrm{S}\textsc{ub}{\rm P}{\textsc{rep}\xspace}}}
\newcommand{\SELECT}{{\mathrm{S}\textsc{el}\xspace}}
\newcommand{\ind}{{\rm ind}}
\newcommand{\CO}{\mathcal{O}}
\newcommand{\CQ}{\mathcal{S}}
\newcommand{\CS}{\mathcal{I}}

\newcommand{\uniform}{{\rm uni}}
\newcommand{\unary}{{\rm UI}}
\newcommand{\cmp}{{\rm cmp}}
\newcommand{\mufilt}{{\mu_{\rm fil}}}

\usepackage{thmtools}
\newtheorem{theorem}{Theorem}
\newtheorem{lemma}[theorem]{Lemma}
\newtheorem{corollary}[theorem]{Corollary}

\theoremstyle{definition}
\newtheorem{definition}[theorem]{Definition}
\newtheorem{remark}[theorem]{Remark}

\theoremstyle{definition}

\crefname{construction}{Construction.}{Constructions.}

\newcommand {\unit} {\mathds{1}}
\newcommand {\pislash} {\slashed{\pi}}

\newcommand{\sket}[1]{|#1 \rangle}
\newcommand{\sbra}[1]{\langle #1 |}

\newcommand{\nocontentsline}[3]{}
\newcommand{\tocless}[2]{\bgroup\let\addcontentsline=\nocontentsline#1{#2}\egroup}

\usepackage{enumitem}
\crefname{enumi}{Rule}{Rules}
\Crefname{enumi}{Rule}{Rules}

\hypersetup{colorlinks, linkcolor = [rgb]{0,0.0,0.75}, citecolor = [rgb]{0,0.0,0.75}, urlcolor = [rgb]{0,0.0,0.75}}

\begin{document}

\title{Quantum simulation of atomic nuclei with near-optimal algorithms}

\author{Christopher~F.~Kane}
\email{chris.kane@ionq.co}
\altaffiliation[Current affiliation: ]{IonQ Inc., College Park, MD 20740, USA}
\affiliation{Department of Physics  and Maryland Center for Fundamental Physics, University of Maryland, College Park, MD 20742, USA}
\affiliation{Joint Center for Quantum Information and Computer Science, College Park, MD 20742, USA}

\author{Zhi-Yuan~Wei~(\begin{CJK*}{UTF8}{gbsn}魏志远\end{CJK*})}
\affiliation{Joint Center for Quantum Information and Computer Science, College Park, MD 20742, USA}
\affiliation{Joint Quantum Institute, NIST/University of Maryland, College Park, Maryland 20742, USA}

\author{Andrew~M.~Childs}
\affiliation{Joint Center for Quantum Information and Computer Science, College Park, MD 20742, USA}
\affiliation{Department of Computer Science and Institute for Advanced Computer Studies, University of Maryland, College Park, Maryland 20742, USA}

\author{Alexey~V.~Gorshkov}
\affiliation{Joint Center for Quantum Information and Computer Science, College Park, MD 20742, USA}
\affiliation{Joint Quantum Institute, NIST/University of Maryland, College Park, Maryland 20742, USA}

\author{Zohreh~Davoudi}
\email{davoudi@umd.edu}
\affiliation{Department of Physics and Maryland Center for Fundamental Physics, University of Maryland, College Park, MD 20742, USA}
\affiliation{Joint Center for Quantum Information and Computer Science, College Park, MD 20742, USA}
\affiliation{National Quantum Laboratory (QLab), University of Maryland, College Park, MD 20740, USA}

\begin{abstract}
    We develop and cost end-to-end quantum-simulation algorithms for nuclear lattice effective field theories (EFTs) in second quantization using qubitization-based algorithms. By extending techniques from quantum chemistry and lattice field theory, we construct optimized circuits for block encoding EFT Hamiltonians within pionless and chiral EFTs with static and dynamical pions. The circuits developed are used as building blocks for time evolution, phase estimation, and eigenstate filtering, hence enabling an end-to-end simulation-cost analysis, i.e., from state preparation to dynamics to spectroscopy. Our results generally yield great resource reductions compared with product-formula methods. For the static-pion chiral EFT, our methods reduce the T-gate cost of time evolution on an $8\times 8\times 8$ lattice with $10\%$ error by thirteen orders of magnitude relative to previous product-formula estimates. For the dynamical-pion chiral EFT, the improvements come along two axes. First, our improved boson-truncation error bounds reduce the cost of existing product-formula methods and our qubitization-based methods on the same lattice by five and three orders of magnitude, respectively. Second, at fixed (improved) truncation error, our qubitization-based approach reduces the T-gate cost by a further fifteen orders of magnitude relative to product-formula estimates. Our results demonstrate that time evolution for system sizes needed for phenomenologically relevant nuclear systems---such as medium-mass nuclei with the static-pion chiral EFT Hamiltonian---can be implemented using $\sim 10^3$--$10^4$ logical qubits and $\sim10^{10}$--$10^{12}$ T gates.
\end{abstract}

\maketitle

\tableofcontents

\section{Introduction}

Predicting spectral, structural, and reaction properties of atomic nuclei from first principles is a central challenge in nuclear physics. Such predictions would guide our understanding of energy-production mechanisms in stars and in terrestrial reactors; the nature of the densest forms of matter in the universe; stellar evolution and supernovae explosions; nuclear response to probes of unknown particles and interactions in experimental searches; and more. While quantum chromodynamics (QCD) provides the fundamental description of nuclei in terms of quark and gluon degrees of freedom, current first-principle calculations based on lattice-field-theory methods~\cite{Wilson:1974sk,gattringer2009quantum} are limited to single nucleons~\cite{FlavourLatticeAveragingGroupFLAG:2021npn, Davoudi:2022bnl}, or light nuclei with larger-than-physical quark masses~\cite{Drischler:2019xuo, Davoudi:2020ngi}. Extending such first-principles computations to multi-nucleon systems is hindered by exponentially growing statistical noise, a superpolynomial growth in the complexity of computed observables, and an increasingly dense nuclear spectra~\cite{Davoudi:2020ngi,Davoudi:2026ghz}.

A complementary approach uses nuclear effective field theories (EFTs), which instead treat protons and neutrons as fundamental degrees of freedom, interacting via both short-range (contact) and long-range (meson-exchange) interactions. Nuclear EFTs are organized as a systematic expansion in powers of momenta over a breakdown scale; each successive order incorporates more detailed physics at the cost of additional interaction terms, generally increasing the Hamiltonian complexity. After integrating out the (static) pion fields, the EFT describes a nonrelativistic fermionic quantum many-body system, which is in principle amenable to classical simulation via a range of many-body methods.

A myriad of numerical many-body approaches exist to solve the Schr\"odinger equation involving nuclear Hamiltonians, including in-medium similarity renormalization group (IMSRG), coupled cluster (CC) methods, self-consistent Green's functions, configuration-interaction approaches including no-core shell model (NCSM), quantum Monte Carlo, lattice EFT, and neural quantum states; see e.g., Refs.~\cite{Johnson:2019sps, Hergert:2020bxy, Gandolfi:2020pbj, Lee:2020meg, Soma:2020xhv,Lee:2025req, Wen:2025mlq,Lovato:2026erx}. Using these methods, a wide range of nuclear systems and observables have been studied, including ground-state energies and charge radii; see, e.g., Refs.~\cite{Ekstrom:2015rta, Hagen:2016xjv, Miyagi:2021pdc}, with calculations extending even to the lead isotope $^{208}$Pb~\cite{Hu:2021trw, Bonaiti:2025bsb} and the neutron-rich $^{266}$Pb~\cite{Bonaiti:2025bsb}. 
Recently, real-time nuclear response functions have been calculated using time-dependent CC methods~\cite{Bonaiti:2025txe, Bonaiti:2026ofu}. Calculations of real-time scattering observables and unbound systems, though more expensive computationally, have been carried out for light nuclei using, e.g., the NCSM with continuum~\cite{Baroni:2012su, Kravvaris:2020cvn, Kravvaris:2022eyf, Hebborn:2022iiz, Herko:2025sjy}. Neural quantum states have been applied to pionless EFT~\cite{Fore:2022ljl, Fore:2024exa} in the context of neutron-star environments and to chiral EFTs~\cite{Wen:2025mlq}. Moreover, lattice EFTs have been used to compute masses and radii for nuclei with $\lesssim 50$ nucleons~\cite{Elhatisari:2022zrb} and magnetic dipole moments of $A \leq 12$ systems~\cite{Wang:2026huz}.

Despite this significant progress, these methods face several limitations. Polynomially scaling methods that expand around a reference state, such as IMSRG and CC, can access even heavy, simply structured nuclei like lead with small truncation errors~\cite{Hu:2021trw}, but capturing collective phenomena such as deformation remains challenging~\cite{Hergert:2020bxy, Hu:2024pee}. Configuration-interaction methods such as the NCSM, whose basis dimension grows exponentially with the number of nucleons, are instead largely restricted to light nuclei~\cite{Launey:2025qdd}. Neural quantum states, being a variational ansatz, face the largely unexplored challenge of quantifying the systematic uncertainty associated with the expressiveness of the wavefunction. Lattice EFT calculations using Monte-Carlo methods, meanwhile, are hindered by the fermionic sign problem, which, while mitigated using wavefunction matching~\cite{Elhatisari:2022zrb}, worsens for isospin-asymmetric nuclei~\cite{Lahde:2015ona}. Beyond these method-specific difficulties, incorporating dynamical pions in many-body methods is generally challenging but is essential in describing energetic, highly inelastic nuclear processes. More broadly, quantifying the resulting many-body systematic uncertainties is difficult for all methods, and disentangling these uncertainties from those of the underlying EFT assumptions is generally hard~\cite{Tews:2022yfb}.

Quantum computers, which naturally encode exponentially large Hilbert spaces and admit algorithms that do not suffer from the sign problem, offer a path beyond these limitations. In the context of nuclear physics, the quantum-computing approach was first explored in Ref.~\cite{Ovrum:2007nri}, later used to compute the deuteron binding energy~\cite{Dumitrescu:2018njn}, and ultimately extended to electron- and neutrino-nucleus scattering~\cite{Roggero:2018hrn, Roggero:2019myu}, with continued progress across a variety of applications~\cite{Holland:2019zju, Shehab:2019gfn, Du:2020glq, Roggero:2020sgd, Du:2021ctr, Siwach:2021tym, Qian:2021jxp, Turro:2021vbk, Baroni:2021xtl, Stetcu:2022nhy, Turro:2023dhg,Perez-Obiol:2023vod, Robin:2023pgi, Sarma:2023aim, Sharma:2023bqu, Bhoy:2024uuh, Rethinasamy:2024ure, Weiss:2024mie, Wang:2024scd, Mumma:2024fkh,Singh:2025dwe, Singh:2025ubp, Chinnarasu:2025ihg, Yoshida:2025bln, Gu:2025yww,benstead2026fault,yoshida2026nuclear}. To obtain a realistic estimate of the required quantum resources, desired accuracy in observables of interest needs to be identified, concrete algorithms need to be developed, and various sources of algorithmic error must be accounted for. Such comprehensive studies are starting to become more commonplace~\cite{Roggero:2019myu, Watson:2023oov, Spagnoli:2025xvk,benstead2026fault} but are still not fully developed. 

Exploiting the capability of quantum computers requires specifying both the EFT Hamiltonian and its representation on the hardware. As in quantum chemistry~\cite{McClean:2014keg, Babbush:2017oum, Babbush:2018zma, Babbush:2019yrx, Berry:2019tlg, Lee:2020egw, Su:2021lut, Georges:2024tzm}, each EFT admits several Hamiltonian representations, including the harmonic-oscillator basis, discretized-space methods such as lattice EFT, and first versus second quantization. Each of these choices merits its own detailed cost analysis so that the most efficient approaches can be identified. To date, end-to-end resource estimates for quantum simulation have been performed for three lattice EFT Hamiltonians: leading-order (LO) pionless EFT, as well as LO chiral EFTs within the Weinberg power counting with static pions as well as with dynamical pions~\cite{Roggero:2019myu, Watson:2023oov, Spagnoli:2025xvk}. Pionless EFT integrates out the pions entirely, and so it has a breakdown scale set by the pion mass $m_\pi = 135$~MeV. Chiral EFT instead retains the pions, raising the breakdown scale to $\sim 500-600$~MeV. The static- and dynamical-pion Hamiltonians treat the pion interactions in different ways. Whereas the static-pion Hamiltonian accounts for pions via long-range Yukawa interactions between nucleons, the dynamical-pion Hamiltonian retains pions as dynamical fields mediating interactions between the nucleons via local couplings. 

Initial resource estimates for quantum simulation of the pionless EFT using product formula (i.e., Trotter) methods in second quantization were performed in Ref.~\cite{Roggero:2019myu}. Subsequently, Ref.~\cite{Watson:2023oov} provided improved error bounds for the pionless EFT, and also extended the product-formula resource analysis to both the static-and dynamical-pion EFTs at leading order. However, the rigorous error bounds employed led to substantially large T-gate estimates. For example, time evolution under the static- and dynamical-pion Hamiltonians to $10\%$ error on an $8\times 8 \times 8$ lattice required, respectively, $\sim 10^{23}$ and $\sim10^{42}$ T gates. More recently, Ref.~\cite{Weiss:2024mie} proposed simulation in first quantization applied to pionless EFT, and showed that relative to second quantization, qubit and gate counts scale polynomially worse in particle number but exponentially better in system size. Since then, Ref.~\cite{Spagnoli:2025xvk} performed a thorough resource analysis for simulating the pionless EFT in first quantization using Trotter as well as generalized quantum signal processing (GQSP), and showed both methods achieve logarithmic scaling in lattice size and polynomial scaling in particle number.

First-quantized methods, however, have not yet been applied beyond the pionless EFT, and do not naturally extend to dynamical, relativistic bosonic fields where boson number is not conserved. Moreover, second quantization aligns more closely with how correlated many-body states are represented and prepared in both classical and quantum algorithms. Most classical many-body methods are formulated in second quantization, and their classical wavefunctions provide natural starting points for quantum simulation. Similarly, tensor-network states~\cite{schollwock2011density,cirac2021matrix}, which are expected to be closely related to the ground states of atomic nuclei~\cite{Legeza:2015fja}, are formulated over local sites or modes, and map most directly onto second-quantized encodings, giving access to a range of scalable quantum state-preparation protocols~\cite{Schon2005,Schwarz2012a,zypp,zyadi,Ge2016,malz2023preparation,wei2025state,tang2026weighted,baruah2026dissipative,smith2024constant}. Second-quantized formulations may, therefore, provide practical advantage for initializing physically relevant nuclear states. It is, hence, important to keep improving the second-quantized algorithms for nuclear physics. 

In particular, initial resource estimates via product formulas presently appear pessimistic for the static- and dynamical-pion EFTs in second quantization~\cite{Watson:2023oov}. On the other hand, block-encoding and qubitization methods have yielded significant cost reductions for quantum chemistry~\cite{Babbush:2018ywg} and in lattice field theories~\cite{Rhodes:2024zbr,draper2026block}, and its application to nuclear lattice-EFT Hamiltonians may yield significant cost savings as well. Part of this advantage stems from the relative tightness of the error bounds: product-formula bounds rely on repeated applications of the triangle inequality across nested commutator expansions; they can, therefore, substantially overestimate the true Trotter error. In contrast, quantum-signal-processing-(QSP-)based methods inherit the super-exponentially convergent Jacobi--Anger expansion~\cite{Low:2016sck, Low:2016znh}, whose tail bounds are nearly tight.

In this work, we perform the first end-to-end logical resource estimates for qubitization-based quantum simulation of the LO pionless and static- and dynamical-pion nuclear lattice EFTs in second quantization. Our central contribution is the construction of optimized circuits for block encoding each Hamiltonian, including concrete T-gate and logical-qubit counts. These circuits are used as building blocks for three simulation tasks: time evolution via generalized QSP~\cite{Motlagh:2023oqc}, energy measurement via phase estimation~\cite{Babbush:2018ywg}, and ground-state preparation via eigenstate filtering~\cite{Lin:2020zni}. For each application, we bound the error in the final result. The asymptotic gate complexity of the time-evolution task as a function of system size, simulation time, error, fermion number, and (in the case of dynamical-pion EFT) boson-truncation cutoff is summarized in \cref{tab:asymptotics} for both product-formula-based and the QSP-based method of this work.
\begin{table*}[t!]
    \centering
    \footnotesize
    \setlength{\extrarowheight}{4pt}
    \begin{tabular}{ccc}
        \toprule
        EFT & Method & Asymptotic scaling \\[2ex]
        \midrule
        \multirow{2}{*}{Pionless EFT}
            & Trotter~\cite{Watson:2023oov}  & $\displaystyle \mathcal{O}\left( \frac{t^{1+1/p}}{\epsilon^{1/p}} \times \eta^{1/p}L^3 \log\left(\frac{t^{1+1/p}}{\epsilon^{1+1/p}}\times\eta^{1/p} L^3 \right) \right)$ \\[2ex]
            & QSP~[this work] & $\displaystyle \mathcal{O}\left(\left(L^3+\log \frac{tL^3}{\epsilon}\right)\times\left(L^3t+\log\tfrac{1}{\epsilon}\right)\right)$ \\[2ex]
        \midrule
        \multirow{2}{*}{Chiral EFT (static pions)
        \hspace{0.1in}}
            & Trotter~\cite{Watson:2023oov}  & $\displaystyle \mathcal{O}\left( \frac{t^{1+1/p}}{\epsilon^{1/p}} \times \eta^{1/p}L^3 \log^3\frac{t \eta}{\epsilon}\log\left(\frac{t^{1+1/p}}{\epsilon^{1+1/p}}\times\eta^{1/p} L^3 \log^3\frac{t \eta}{\epsilon}\right) \right)$ \\[2ex]
            & QSP~[this work] & $\displaystyle \mathcal{O}\left(\left(L^3+\log \frac{t\eta L^3}{\epsilon}\right)\times\left(tL^3+\log\tfrac{1}{\epsilon}\right)\right)$ \\[2ex]
        \midrule
        \multirow{2}{*}{Chiral EFT (dynamical pions) 
        }
            & Trotter~\cite{Watson:2023oov} & $\displaystyle \mathcal{O}\left( \frac{t^{1+1/p}}{\epsilon^{1/p}} \times \pi_{\rm max}^{1+1/p} \Pi_{\rm max}^{1+1/p} L^{3(1+1/p)} n_b^2\log\left(\frac{t^{1+1/p}}{\epsilon^{1+1/p}} \times \pi_{\rm max}^{1+1/p} \Pi_{\rm max}^{1+1/p} L^{3(1+1/p)} n_b^2\right) \right)$
             \\[2ex]
            & QSP~[this work] & $\displaystyle \mathcal{O}\left(\left(L^3 n_b \log\frac{n_b}{\epsilon} + \log \frac{tL^3}{\epsilon}\right) \times \left(L^3t(\pi_{\rm max}^2+\Pi_{\rm max}^2+\pi_{\rm max}\Pi_{\rm max})+\log\tfrac{1}{\epsilon}\right)\right)$ \\[2ex]
        \bottomrule
    \end{tabular}
    \caption{Asymptotic gate complexity of simulating time evolution under the three LO nuclear lattice-EFT Hamiltonians of this work for time $t$ to error $\epsilon$ for a state with $\eta$ nucleons using $p$th-order (with even $p$) Trotter methods in Ref.~\cite{Watson:2023oov} and QSP-based methods in this work. All Trotter-based methods scale polynomially with $t$ and $1/\epsilon$, while the QSP-based methods scale linearly with $t$ and logarithmically with $1/\epsilon$. Furthermore, the Trotter cost is multiplicative in $t$ and $1/\epsilon$ while the QSP cost is additive. QSP-based methods, therefore, exhibit asymptotically optimal scaling with time and precision~\cite{Low:2016sck}. In all cases, the Trotter-based methods in Ref.~\cite{Watson:2023oov} scale polynomially better with system size $L$ and worse with particle number $\eta$. The number of qubits per bosonic mode $n_b$ scales as $\mathcal{O}\big(\log (\pi_{\rm max}\Pi_{\rm max})\big)$, where $\pi_{\rm max}$ and $\Pi_{\rm max}$ are the pion-field and conjugate pion-field cutoffs, respectively. Applying the improved bounds in App.~\ref{app:boson_truncation_bounds} using results of Ref.~\cite{Yang:2026zpa} to determine the boson-field truncation, we show $\pi_{\rm max}, \Pi_{\rm max}=\mathcal{O}(\sqrt{E/\epsilon} + \sqrt{\eta/\epsilon})$ [with exact forms given in \cref{eq:pimax-bound,eq:Pimax-bound}]. This scaling is to be compared with that in Ref.~\cite{Watson:2023oov}, that is, $\pi_{\rm max}, \Pi_{\rm max}=\mathcal{O}(\sqrt{L^3E/\epsilon} + \sqrt{L^3\eta/\epsilon})$. When quantities with different units are added inside big-$O$ notation, the omitted constants carry the units needed to match them (e.g., powers of $a_L$); the exact scaling formulas throughout contain these constants.
    }
    \label{tab:asymptotics}
\end{table*}

While for the pionless EFT, the cost reduction compared to product formulas turns out to be modest, for the LO static-pion chiral EFT, T-gate cost of time evolution is reduced by $\sim 13$ orders of magnitude relative to prior product-formula estimates~\cite{Watson:2023oov}, for the setting of~\cref{tab:concrete_Tgates}. For the dynamical-pion EFT, we derive tighter boson-truncation bounds using methods in Ref.~\cite{Yang:2026zpa}, improving on the bounds used in Ref.~\cite{Watson:2023oov}, which are based on the techniques in Ref.~\cite{Jordan:2012xnu}. These improved bounds reduce the cost of both existing Trotter approaches and our qubitization-based methods by 5 and 3 orders of magnitude, respectively, for the setting of \cref{tab:concrete_Tgates}. The bounds also set the number of qubits $n_b$ required to represent each bosonic mode, which grows only logarithmically with the boson occupation cutoff; $n_b \lesssim 26$ suffices for all simulations in this work, compared to $n_b \lesssim 37$ in Ref.~\cite{Watson:2023oov}. In addition, we improve on the bosonic block-encoding methods of Ref.~\cite{Hardy:2024ric}, reducing the asymptotic gate cost for general bosonic operators. Up to the cost of the quantum Fourier transform (QFT), our methods improve upon existing approaches by constructing arbitrary degree-$q$ products of field operators exactly, using only $\mathcal{O}(q n_b)$ T gates; because the construction is exact at fixed $n_b$, the gate count carries no precision-dependent synthesis overhead. These improvements yield T-gate reductions of $\sim 15$ orders of magnitude relative to the product-formula estimates in Ref.~\cite{Watson:2023oov} evaluated with the same improved truncation bounds (\cref{tab:concrete_Tgates}).

The rest of this paper is organized as follows. In \cref{sec:results_summary}, we provide a high-level overview of the main results and qualitative comparisons to prior work. In \cref{sec:prelim}, we describe the physical systems, qubit encodings, the algorithms used for phase estimation, time evolution, and eigenstate filtering, and our block-encoding toolkit, along with details presented in App.~\ref{app:circuit_primitives}. In \cref{sec:be_high_level}, we describe the circuits used to block encode each of the three Hamiltonians and their leading costs, leaving the details to App.~\ref{app:BE-details}. In \cref{sec:error_analysis}, we discuss the error analysis for all three algorithms, including the propagation of block-encoding errors into the final observable, and present further details in App.~\ref{app:error-details}. In \cref{sec:resource_estimates}, we present concrete resource estimates and comparisons to prior work, and identify target physical systems accessible at several hardware scales. We conclude in \cref{sec:conclusion} and offer an outlook.
\begin{table}[t!]
    \centering
    \begin{tabular}{lcccc}
    \toprule
         & \multirow{2}{*}{Pionless EFT} & \multirow{2}{*}{Static-pion EFT\hspace{0.1in}} & \multicolumn{2}{c}{Dynamical-pion EFT} 
         \\
         \cmidrule{4-5}
         & & & $\epsilon_{\rm trunc}$ via Ref.~\cite{Jordan:2012xnu} & $\epsilon_{\rm trunc}$ via Ref.~\cite{Yang:2026zpa} 
         \\
         \midrule
         First quantized,\ GQSP~\cite{Spagnoli:2025xvk}
            & $2.1\times 10^8$ &---&---&---\\
         Second quantized,\ Trotter~\cite{Watson:2023oov}
            & $4.7\times 10^{12}$ & $5.9\times 10^{23}$
            & $1.3\times 10^{42}$
            & $3.4\times 10^{37}$ \\
         Second quantized,\ GQSP [this work]
            & $1.8\times 10^9$ & $1.0\times 10^{11}$
            & $1.9\times 10^{25}$
            & $1.0\times 10^{22}$ \\
        \bottomrule
    \end{tabular}
    \caption{Summary of T-gate counts for simulating time evolution of an atomic nucleus with $\eta = 40$ nucleons under the three LO nuclear lattice-EFT Hamiltonians of this work on an $8\times8\times8$ lattice with total error $\epsilon_{\rm sim} = 0.1$. The evolution time is taken to be $T_{\rm cross} = a_L L\sqrt{M_N/(2E_{\rm kin})}$, the characteristic time for a nucleon to cross the lattice, where $a_L$ is the lattice spacing, $L=8$ the number of sites per dimension, $M_N$ the nucleon mass, and $E_{\rm kin}=10$~MeV the kinetic energy per nucleon. The pionless EFT results use $a_L = 1.4$~fm, corresponding to a box length of $a_L L \approx 11$~fm, while the static-pion and dynamical-pion results use $a_L = 1.97$~fm, corresponding to $a_L L \approx 16$~fm. Values of other system parameters are given in~\cref{tab:param_vals,tab:param_vals_pionless,tab:param_vals_ope}. Note that the T-gate count for the first-quantized methods in Ref.~\cite{Spagnoli:2025xvk} scales as $\mathcal{O}(\log(L))$. Compared to Ref.~\cite{Watson:2023oov}, our methods reduce the gate cost for the static-pion chiral EFT by 13 orders of magnitude. For the dynamical-pion EFT, the two columns correspond to different methods for bounding the bosonic truncation error $\epsilon_{\rm trunc}$. The left column shows counts using the bound in Ref.~\cite{Watson:2023oov} derived using the original energy-based bound in Ref.~\cite{Jordan:2012xnu}. The right column shows counts using the improved bounds derived in App.~\ref{app:boson_truncation_bounds}. Using the bound in Ref.~\cite{Watson:2023oov} and this work, our methods reduce the gate cost by $\sim 17$ and $\sim 15$ orders of magnitude, respectively, over the product-formula methods in Ref.~\cite{Watson:2023oov}.
    The product-formula entries for the pionless, static-pion, and original-bound dynamical-pion EFTs from Ref.~\cite{Watson:2023oov} use first-order formulas. The improved-bound entry, and the product-formula results shown in \cref{sec:resource_estimates}, are our re-evaluation of those estimates (and use a second-order formula for the pionless EFT), hence they differ from the quoted values.
    }
    \label{tab:concrete_Tgates}
\end{table}
%

\section{Summary of results}
\label{sec:results_summary}
In this section, we summarize the main results and compare to prior work. \Cref{tab:asymptotics} compares the asymptotic gate-count scaling of our methods to the product formula approach in Ref.~\cite{Watson:2023oov} for each lattice nuclear-EFT Hamiltonian, and \cref{tab:concrete_Tgates} provides concrete T-gate counts for time evolution on an $8 \times 8 \times 8$ lattice with $\eta=40$ nucleons. With a lattice spacing of $a_L = 1.4$~fm for the pionless EFT and $a_L = 1.97$~fm for the static- and dynamical-pion chiral EFTs, this box size is large enough to contain both a medium-mass target, e.g., $^{40}$Ar, and possible reaction final states~\cite{Roggero:2019myu}. Our results reduce the T-gate count by 13 and 15 orders of magnitude for the static- and dynamical-pion EFTs (using the same improved boson-truncation bound), respectively. Moreover, relative to the original boson-truncation bounds, we achieve 20 orders of magnitude reduction for the dynamical-pion EFT. The tightness of the underlying error bounds, and the prospects for improved product-formula estimates, are discussed in \cref{sec:conclusion}. In the following, we discuss the results for each Hamiltonian in more detail and identify the main sources of improvement.

\vspace{0.2 cm}
\noindent
\textit{Pionless EFT:} 
For the LO pionless EFT, we perform the first end-to-end resource analysis for simulation via qubitization, improving upon the upper bounds developed in Ref.~\cite{Roggero:2019myu}. A recent work~\cite{Spagnoli:2025xvk} performed a detailed cost analysis of the pionless EFT lattice Hamiltonian in first quantization. Both product-formula and QSP-based time evolution methods were considered, and the qubit and gate counts were both found to scale logarithmically with the number of lattice sites. We find that our methods are comparable to the second-order product-formula-based methods in Ref.~\cite{Watson:2023oov}, and are generally outperformed by the first-quantization methods in Ref.~\cite{Spagnoli:2025xvk}---except at high particle density. Second quantization approaches can, therefore, offer advantages when studying systems with many nucleons, such as nuclear matter near saturation~\cite{Drischler:2021kxf,Hebeler:2015hla,Alarcon:2025qmz}.

\vspace{0.2 cm}
\noindent
\textit{Static-pion chiral EFT:} By factorizing the one-pion-exchange interaction into products of sums over $\mathcal{O}(L^3)$ single-site operators and exploiting that only $\mathcal{O}(L^3)$ unique coefficients appear in the Hamiltonian (with many related by symmetry), we block encode the full Hamiltonian using only $\mathcal{O}(L^3)$ gates. Loading the coefficients is subdominant to the cost of implementing the two-body operators, so truncating the interaction to a shorter range offers negligible cost savings. Product formulas, on the other hand, require such truncation to keep the single-step cost manageable. For time evolution on an $8\times 8\times 8$ lattice (with other specifications noted in the caption of \cref{tab:concrete_Tgates}), our methods yield a 13-order-of-magnitude reduction relative to the product-formula result of Ref.~\cite{Watson:2023oov}. Moreover, simulating the LO static-pion chiral EFT costs only $\sim 60$ times more gates than simulating the much simpler LO pionless EFT. No resource analysis for the static-pion chiral Hamiltonian in first quantization exists; such an analysis is an interesting direction for future work.

\vspace{0.2 cm}
\noindent
\textit{Dynamical-pion EFT:} There are two main sources of significant improvements relative to Ref.~\cite{Watson:2023oov}. First, we improve on the state-of-the-art methods of Ref.~\cite{Hardy:2024ric} for block encoding bosonic field operators, reducing the asymptotic cost of block encoding degree-$q$ powers of field operators from $\mathcal{O}(n_b^2)$ to $\mathcal{O}(q n_b)$ (for $q=4$). Our construction is exact and applies to arbitrary products of field operators. In contrast, the method of Ref.~\cite{Kane:2024odt} requires $\mathcal{O}(d n_b \log n_b)$ gates for degree-$d$ functions,
and that of Ref.~\cite{Godwood:2026yvj} applies only to quadratic operators, implementing them approximately with $\mathcal{O}(n_b + \log\big(1/\epsilon)\big)$ T gates. We find that the cost of the block encoding is dominated by the cost of the QFT circuit. Second, we derive improved boson-truncation error bounds relative to those in Ref.~\cite{Watson:2023oov}. Our bounds, using methods from Ref.~\cite{Yang:2026zpa}, achieve better asymptotic scaling of the truncation error with system size, which propagate into reduced qubit and gate counts for both Trotter- and QSP-based methods. For the simulation specified in the caption of \cref{tab:concrete_Tgates}, the improved truncation reduces the cost of Trotter and QSP-based methods by five and three orders of magnitude, respectively. Because the pions are included as explicit dynamical scalar fields whose boson number is not conserved, first-quantized formulations do not naturally apply as they do for the pionless and static-pion EFTs.

\vspace{0.2 cm}
\noindent
\textit{Fermionic encoding:} Previous product-formula estimates in Ref.~\cite{Watson:2023oov} used the Verstraete-Cirac fermionic encoding to maintain locality, at the cost of $50\%$ more qubits to encode the fictitious modes and the need for initializing the state in a particular local-symmetry sector. Our approach, on the contrary, employs the more standard, but in principle nonlocal, Jordan-Wigner transformation. Many of the circuits in this work are built upon the accumulator circuits of Ref.~\cite{Babbush:2018ywg}. These circuits block encode ranged operators of the form $\ket{\ell}\ket{\psi} \mapsto \ket{\ell} Y_\ell \cdot Z_{\ell-1} \cdots Z_0 \ket{\psi}$ using only singly-controlled $Y$ and $Z$ gates, avoiding the cost of explicitly implementing the long Jordan--Wigner strings. In this way, we reduce the qubit count compared to local encodings, remove the need to start in a particular sector of the fictitious local-encoded Hamiltonian, and transition from open to periodic boundary conditions in a straightforward way, which can facilitate preparation of momentum eigenstates. 

\vspace{0.2 cm}
\noindent
\textit{Initial-state preparation:}
We provide concrete gate-count estimates for preparing physically relevant initial states in nuclear lattice EFTs on fault-tolerant quantum computers, adding to the algorithmic primitives analyzed in the nuclear-EFT literature. Our ground-state preparation approach relies on eigenstate filtering~\cite{Lin:2020zni}. This filtering is implemented with a quantum singular-value transformation (QSVT) that uses the same block-encoding circuits constructed for time evolution. As is often the case with filtering-based methods, the algorithm assumes a trial state with nonzero overlap with the target ground state and a lower bound on the spectral gap. The cost of a single application of the filter is set by the block-encoding cost, the inverse spectral gap, which plays the role of the evolution time, and the target precision, while the number of repetitions required grows as the overlap of the trial state with the ground state decreases. For the systems considered in \cref{sec:resource_estimates}, we find that a single application of the filter costs roughly $50$ times the corresponding time-evolution circuit.

\section{Preliminaries}
\label{sec:prelim}
In this section, we define the spatial lattice and the nucleon and pion degrees of freedom that live on it, and discuss the fermionic and bosonic qubit encodings. We then introduce the concept of a block encoding and explain how to construct one using the linear-combination-of-unitaries algorithm. After discussing how to modify the block encoding to allow access to the Hamiltonian spectrum, we introduce the algorithms---for time evolution, eigenstate filtering, and quantum phase estimation---and their query complexity in terms of calls to the block-encoding circuits. Lastly, we present a set of rules that enable constructing circuit primitives that form the foundation of block encoding for the pionless, static- and dynamical-pion EFT Hamiltonians. More details on general block-encoding strategies are provided in \cref{sec:be_high_level} and later in App.~\ref{app:BE-details}.

\subsection{Physical setup}
Consider a three-dimensional spatial lattice with $L$ sites in each direction and lattice spacing $a_L$. A site is labeled by a vector of integers $\bm{x} = (x_1,x_2,x_3)$ with $x_d \in \{0,1,\dots,L-1\}$ (and $d \in \{ 1,2,3\}$), and its physical position is $a_L\bm{x}$; throughout, position registers are labeled by the site index, $\ket{\bm{x}}$, rather than by the physical coordinate. We employ periodic boundary conditions so that site labels are identified modulo $L$. 
Since on a periodic lattice distances are always less than $L/2$, we map $\bm{x}-\bm{y}$ to $(-L/2, L/2]$ (assuming $L$ is even).

For all Hamiltonians considered in this work, at each site $\bm{x}$, there are four nonrelativistic fermionic degrees of freedom: the spin-up proton, the spin-down proton, the spin-up neutron, and the spin-down neutron.
The proton and neutron correspond to the $\frac{1}{2}$ and $-\frac{1}{2}$ $z$-axis isospin quantum numbers, respectively. Each site $\bm{x}$ hosts fermionic lowering, $a_{\sigma}(\bm{x})$, and raising operators, $a_{\sigma}^\dagger(\bm{x})$, where $\sigma$ denotes the spin and isospin indices, $\sigma \in \{(\uparrow, p), (\downarrow, p), (\uparrow, n) , (\downarrow, n)\}$; these operators satisfy $\{a_\sigma(\bm{x}),a^\dagger_{\sigma'}(\bm{y})\} =  \delta_{\sigma,\sigma'}\delta_{\bm{x},\bm{y}}$.

In the dynamical-pion Hamiltonian, each lattice site also carries three real scalar fields $\pi_I(\bm{x})$, $I \in \{1,2,3\}$, which are the Cartesian components of the isovector pion field.
The pion field $\pi$ and the conjugate pion field $\Pi$ satisfy
\begin{equation}
    [\pi_I(\bm{x}), \Pi_{I'}(\bm{y})] = \frac{i}{a_L^3} \delta_{I,I'} \delta_{\bm{x},\bm{y}}^{(3)}\,.
\end{equation}
Because $\pi$ and $\Pi$ are conjugate operators, the bases in which each operator is diagonal are related by a Fourier transform.

Throughout this work, we set $\hbar = c = 1$ and convert between energies (MeV) and distances (fm) via $\hbar c = 197.3$~MeV$\cdot$fm.

\subsection{Fermion and boson encodings}
\label{ssec:fermion_boson_encodings}

To map fermionic operators to qubits, we employ the standard Jordan-Wigner transformation. The Jordan-Wigner path loops over all four fermionic DOFs at each site before moving to the next site. Given a lattice site $\bm{x}=(x_1,x_2,x_3)$, a spin index $\alpha \in \{0,1\}$ (associated with $\{\uparrow,\downarrow\}$) and an isospin index $\beta \in \{0,1\}$ (associated with $\{ p,n \}$), the index along the Jordan-Wigner path is chosen to be
\begin{equation}
\label{eq:jw_path}
    \text{\ind}(\bm{x}, \alpha, \beta) = \delta_{\alpha,\downarrow} + 2\delta_{\beta,n} + 4(x_3 + x_2L + x_1L^2)\,.
\end{equation}
We define the following shorthand notation to specify products of Pauli-$Z$ matrices along the Jordan-Wigner path:
\begin{equation}
    \mathcal{Z}_{\bm{x},\sigma} = \prod_{j<\text{\ind}(\bm{x}, \sigma)}Z_j\,, \qquad \mathcal{Z}_{\bm{x},\sigma; \bm{y},\sigma'} = \prod_{\text{\ind}(\bm{x}, \sigma)<j<\text{\ind}(\bm{y}, \sigma')}Z_j\,,
    \label{eq:curly-Z}
\end{equation}
where $Z_j$ is the Pauli-$Z$ on the qubit at path position $j$; and $Z_{\bm{x},\sigma;\bm{x},\sigma} = \unit$. In this way, the lowering and raising operators are given by
\begin{equation}
    a_{\sigma}(\bm{x}) = \frac{1}{2}\big(X_{\sigma}(\bm{x}) + i Y_{\sigma}(\bm{x})\big) \mathcal{Z}_{\bm{x},\sigma}\,, \qquad a^\dagger_{\sigma}(\bm{x}) = \frac{1}{2}\big(X_{\sigma}(\bm{x}) - i Y_{\sigma}(\bm{x})\big) \mathcal{Z}_{\bm{x},\sigma}\,,
\end{equation}
with number operator $N_{\sigma}(\bm{x})=a^\dagger_\sigma(\bm{x}) a_\sigma(\bm{x})$.

We will frequently use the Majorana-operator representation $a_\sigma(\bm{x}) = \frac{1}{2}\big(\gamma_\sigma(\bm{x})+i \widetilde{\gamma}_\sigma(\bm{x})\big)$, where the Majorana operators are Hermitian operators and satisfy $\{\gamma_\sigma(\bm{x}), \widetilde \gamma_{\sigma'}(\bm{y}) \} = 0$ and $\{\gamma_\sigma(\bm{x}), \gamma_{\sigma'}(\bm{y}) \} = \{\widetilde \gamma_\sigma(\bm{x}), \widetilde \gamma_{\sigma'}(\bm{y}) \} = 2\delta_{\sigma,\sigma'}\delta_{\bm{x},\bm{y}}$. In the Jordan-Wigner mapping, the Majorana operators are given by
\begin{equation}
\label{eq:Jordan-Wigner_majorana}
    \gamma_\sigma(\bm{x}) = X_\sigma(\bm{x})\mathcal{Z}_{\bm{x},\sigma}\,, \qquad \widetilde{\gamma}_\sigma(\bm{x}) = Y_\sigma(\bm{x})\mathcal{Z}_{\bm{x},\sigma}\,.
\end{equation}

Because the nuclear-EFT Hamiltonians conserve nucleon number, one can bound approximation errors using the fermionic seminorm~\cite{Su:2020gzf}, defined as the largest magnitude the operator produces when applied to any state with definite particle number. Let $N_{\rm tot} = \sum_{\bm{x},\sigma} N_\sigma(\bm{x})$ be the total-nucleon-number operator and let $A$ be a nucleon-number-conserving Hermitian operator, i.e., $[A, N_{\rm tot}]=0$. If $\ket{\psi_\eta}$ is a normalized state satisfying $N_{\rm tot}\sket{\psi_\eta} = \eta \sket{\psi_\eta}$, then the fermionic seminorm is defined as
\begin{equation}
    \|A\|_\eta = \max_{\sket{\psi_\eta}} |A \sket{\psi_\eta}|\,.
\end{equation}
The fermionic seminorm was used extensively in Ref.~\cite{Watson:2023oov} to evaluate the Trotter error bound in the product-formula approximations to the time-evolution operator under lattice nuclear Hamiltonians. 
While not directly applicable to time evolution, phase estimation, or eigenstate filtering errors, the fermionic seminorm will be useful for bounding errors in the constructed block encoding.

For the bosonic terms, we work in the field basis where $\pi_I$ is diagonal, i.e., computational basis states at a site $\bm{x}$ and isospin $I$ are eigenstates of $\pi_I$.
Because $\pi_I$ and $\Pi_I$ are conjugate operators, the basis diagonalizing $\Pi_I$ is related to the basis diagonalizing $\pi_I$ by the Fourier transform $F$. The diagonal conjugate operator $\Pi^{(p)}_I$ is obtained by $\Pi^{(p)}_I = F \Pi_I F^\dagger$.

The field and conjugate-field operators are truncated such that their eigenvalues are bounded as $-\pi_{\rm max} < \pi_I \leq \pi_{\rm max}$ and $-\Pi_{\rm max} < \Pi_I \leq \Pi_{\rm max}$. They are further digitized according to:
\begin{equation}
\label{eq:boson_op_digitized}
    \pi_I(\bm{x}) \sket{j} = \left[-\pi_{\rm max} + (j+1) \, \delta \pi\right] \sket{j}, \qquad \Pi^{(p)}_I(\bm{x}) \ket{j} = \left[-\Pi_{\rm max} + (j+1) \, \delta \Pi\right] \sket{j}\,,
\end{equation}
with $j \in \{ 0, 1, \dots, 2^{n_b}-1\}$ and the grid spacings $\delta \pi = 2\pi_{\rm max}/2^{n_b}$ and $\delta \Pi = 2\Pi_{\rm max}/2^{n_b}$.
The values $\pi_{\rm max}$ and $\Pi_{\rm max}$ are chosen to minimize the truncation errors. Bounds on such errors were derived in Ref.~\cite{Watson:2023oov} using energy-based methods~\cite{Jordan:2012xnu}, which bounds the truncation error for any state in terms of its energy expectation value $\langle H \rangle$. Since $\langle H \rangle$ is conserved under time evolution, the resulting bosonic cutoffs hold for all evolution times. In this work, we use the improved energy-based methods from Ref.~\cite{Yang:2026zpa} to derive tighter bounds, which yield smaller $\pi_{\rm max}$ and $\Pi_{\rm max}$ values. To achieve truncation error $\epsilon$ for a state containing $\eta$ nucleons with energy expectation $\langle H \rangle \leq E$, we find $\pi_{\rm max} = \mathcal{O}(\sqrt{E/\epsilon}+\sqrt{\eta/\epsilon})$ and $\Pi_{\rm max} = \mathcal{O}(\sqrt{E/\epsilon}+\sqrt{\eta/\epsilon})$; the detailed bounds are derived in App.~\ref{app:boson_truncation_bounds}.

The $\pi_{\rm max}$ and $\Pi_{\rm max}$ values from the energy-based bounds need to be modified slightly to ensure the field and conjugate-field eigenbases are related by the usual Fourier transformation. We use the approximate QFT of Ref.~\cite{Coppersmith:2002skh}, with controlled rotations implemented as in Ref.~\cite{Nam:2019sox} (see \cref{eq:aqft-rus}), which implements the Fourier transform on an $n$-qubit register to error $\epsilon_{\rm QFT}$ using $\mathcal{O}\big(n\log^2(n/\epsilon_{\rm QFT})\big)$ T gates and two ancillary qubits. Using the appropriately modified values, the number of qubits per mode is
\begin{equation}
\label{eq:nb}
    n_b = \log_2 \left (\frac{2 \pi_{\rm max} \Pi_{\rm max}a_L^3}{\pi} \right) \,,
\end{equation}
which is an integer and scales as $n_b = \mathcal{O}\big(\log(E/\epsilon) + \log(\eta/\epsilon)\big)$. 
For all methods in this work, we fix $\pi_{\rm max}$ to the value from the energy-based bound and increase $\Pi_{\rm max}$ until it satisfies its energy-based bound and $n_b$ is an integer. As discussed in more detail in \cref{sec:error_analysis}, increasing $\Pi_{\rm max}$ rather than $\pi_{\rm max}$ minimizes the simulation cost for all parameter regimes studied in this work.

\subsection{Block encodings and walk operators}
\label{ssec:be_WH_intro}

The fundamental ingredient used in this paper to query information about the Hamiltonian is a block encoding. Because the Hamiltonian is not unitary, it cannot be implemented directly in a quantum computer. One approach, used throughout this work, is to embed the Hamiltonian as a sub-block of a larger unitary. Let the Hamiltonian act on the system register $s$ composed of $n$ qubits. The block encoding is a larger $(m+n)$-qubit unitary operator that acts on both the system register and the $m$-qubit ancillary register $a$. To ensure the Hamiltonian fits in a unitary matrix, it must be scaled down by a scale factor $\lambda$ such that $\|H\|/\lambda \leq 1$. In this way, $U_H$ is called a $(\lambda,m)$ block encoding of $H$ if
\begin{equation}
\label{eq:be_def}
    \frac{H}{\lambda} = \left(\sbra{0}_a \otimes \unit_s\right) U_H \left( \sket{0}_a \otimes \unit_s \right)\,,
\end{equation}
where $\unit_s$ is the identity operator on the system qubits.
In the following, when we quote the cost of block-encoding circuits, we differentiate the block-encoding ancilla count $m$ from the clean ancilla count $Q$ that are typically needed to assist with arithmetic. Clean refers to ancilla qubits that start in the computational state $\ket{0}$ and are returned to $\ket{0}$ at the end of the circuit, so that they can be reused.

A general method for constructing block encodings is to use the LCU algorithm~\cite{Childs:2012gwh}. First, one decomposes $H$ into a linear combination of $M$ unitary operators
\begin{equation}
\label{eq:H-decom}
    H = \sum_{j=0}^{M-1} c_j U_j\,,
\end{equation}
where the $c_j$ are assumed to be real and positive, which can always be done by absorbing the complex phases into the definition of $U_j$. LCU uses an ancillary register of $\lceil \log_2 M \rceil$ qubits to index the $M$ unitaries, a $\PREPARE$ oracle which encodes the coefficients $c_j$, and a $\SELECT$ oracle that encodes information about the unitaries $U_j$. The $\PREPARE$ and $\SELECT$ oracles are defined as
\begin{equation}
\label{eq:prep_sel_def}
    \PREPARE \sket{0}_a = \frac{1}{\sqrt{\lambda}} \sum_{j=0}^{M-1} \sqrt{c_j} \sket{j}_a\,, \qquad \SELECT \ket{j}_a \ket{\psi}_s = \begin{dcases}
        \sket{j}_a  U_j \sket{\psi}_s \text{ if } j < M,
        \\
        \text{unspecified otherwise},
    \end{dcases}
\end{equation}
where $\lambda = \sum_{j=0}^{M-1} |c_j|$. Throughout, we omit register subscripts whenever the register is clear from context. It follows from these definitions that $U_H = (\PREPARE^\dagger \otimes \unit_s) \SELECT (\PREPARE \otimes \unit_s)$ is a $(\lambda,\lceil \log_2 M \rceil)$ block encoding of $H$. Here, the construction of $\PREPARE$ ensures the unspecified action of $\SELECT$ for $j \geq M$ receives zero amplitude in the final block encoding. The cost of a block encoding is determined by the cost of implementing the $\SELECT$ and $\PREPARE$ oracles. Circuit primitives for these are presented in \cref{ssec:be_rules} while further details are provided in App.~\ref{app:circuit_primitives}.

While LCU provides a block encoding $U_H$ of the Hamiltonian, $(U_H)^k$ is not in general a block encoding of $(H/\lambda)^k$. A block encoding fixes only the $\ket{0}_a$ block of $U_H$, leaving the rest constrained only by unitarity. Amplitude that leaks out of this block on one application can return on the next in a construction-dependent way, so repeated applications of $U_H$ do not in general implement a simple function of $H$. This limitation can be overcome by promoting $U_H$ to a walk operator $W_H$ via qubitization~\cite{Low:2016znh}.

In the special case where $\SELECT^2$ acts as the identity on all configurations of the ancillary register populated by $\PREPARE$, or equivalently when $(\bra{0}_a \otimes \unit_s) U_H^2 (\ket{0}_a \otimes \unit_s) = \unit_s$ (as in all cases in this work),\footnote{When $(\bra{0}_a \otimes \unit_s) U_H^2 (\ket{0}_a \otimes \unit_s) \neq \unit_s$, it is still possible to construct $W_H$ from $U_H$ using the general procedure in Ref.~\cite{Low:2016znh} at a constant-factor overhead.} a walk operator $W_H$ can be constructed as~\cite{Babbush:2018ywg}
\begin{equation}
    W_H = \left(R_0\otimes \unit_s \right) U_H~~~\text{with}~~~R_0 = 2 \sket{0}_a \sbra{0}_a - \unit_a\,.
\end{equation}
The condition on $U_H^2$ implies that $U_H^2$ acts as the identity on every state of the form $\ket{0}_a \otimes \ket{\psi}_s$. Hence, for any system state $\ket{\psi}_s$, the space $\mathcal{V}_\psi = \text{span}\{\ket{0}_a \otimes \ket{\psi}_s, U_H(\ket{0}_a \otimes \ket{\psi}_s)\}$ is invariant under $U_H$. If, moreover, $\ket{\psi}_s = \ket{E_j}_s$ is an eigenstate of $H$, then the ancilla-$\ket{0}_a$ component of $U_H(\ket{0}_a \otimes \ket{E_j}_s)$ is $(E_j/\lambda)\,\ket{0}_a \otimes \ket{E_j}_s$. This makes $\mathcal{V}_{E_j}$ invariant under $R_0 \otimes \unit_s$, and therefore under $W_H$, as well. Choosing $\{\ket{E_j}_s\}$ orthonormal makes the $\mathcal{V}_{E_j}$ mutually orthogonal, so that the dynamics of any initial state $\ket{0}_a \otimes \ket{\psi}_s = \sum_j \braket{E_j}{\psi}\, \ket{0}_a \otimes \ket{E_j}_s$ under $W_H$ are confined to $\bigoplus_j \mathcal{V}_{E_j}$. Within each subspace, $U_H$ acts as a reflection, and the additional reflection $R_0 \otimes \unit_s$ makes $W_H$ a rotation by angle $\arccos(E_j/\lambda)$, with eigenvalues $e^{\pm i \arccos(E_j/\lambda)}$. $W_H^n$ is, therefore, a block encoding of $T_n(H/\lambda)$, where $T_n$ is the $n$th Chebyshev polynomial of the first kind. The additional structure of $W_H$ allows one to perform useful functions of $H$, including those needed in time evolution and state preparation via filtering, and to determine energies via phase estimation on $W_H$, which we now discuss.

\subsection{Quantum-simulation algorithms}
\label{ssec:alg_review}
In this section, we provide a high-level description of the algorithms used in this work, and refer to the original references for more details. The costs provided in this section include only the number of queries to the walk operator $W_H$ as this is the dominant cost. We will determine the cost of the walk operator for each nuclear lattice Hamiltonian via the associated block encoding later in \cref{sec:be_high_level}.

To implement time evolution, one can use the generalized quantum-signal-processing (GQSP) algorithm~\cite{Motlagh:2023oqc, Berry:2024ghc}. GQSP consists of alternating calls to $W_H$, controlled on a single ancilla qubit, with SU(2) rotations of that qubit. The SU(2) rotation angles determine the polynomial in $W_H$ that is implemented. Since $W_H^k$ block encodes $T_k(H/\lambda)$, this procedure yields polynomials in $H/\lambda$, including those needed for Hamiltonian simulation. Compared to the standard QSP~\cite{Low:2016sck}, GQSP removes the parity constraints on the achievable polynomials and, for Hamiltonian simulation, can halve the number of queries to $W_H$~\cite{Berry:2024ghc}. To find the phases for a target polynomial $P$, one first constructs a complementary polynomial $Q$ satisfying $|P|^2 + |Q|^2 = 1$ on the unit circle, after which the phases follow from a simple recursion. The original approach to this step~\cite{Motlagh:2023oqc} relies on numerical optimization without explicit error guarantees, but several robust methods now exist~\cite{Yamamoto:2024ehg,Ni:2025kgh,Berntson:2025jho,Laneve:2025nvj}. To approximate $e^{-i tH}$, one uses the truncated Jacobi-Anger expansion. With truncation degree $d$, the approximate time-evolution operator is:
\begin{equation}
    U_{\rm QSP}(t,d) = J_0(\lambda t) + 2\sum_{k > 0 \,\, {\rm even}}^d (-1)^{k/2} J_{k}(\lambda t) T_k\big(\frac{H}{\lambda}\big) - 2i \sum_{k >0\,\, {\rm odd}}^d (-1)^{(k-1)/2} J_{k}(\lambda t) T_k\big(\frac{H}{\lambda}\big)\,,
\end{equation}
where $J_k(\tau)$ is the Bessel function of the first kind of order $k$. The error is bounded by repeated application of the triangle inequality combined with $\|T_k(H/\lambda)\| \leq 1$ for $\|H\|/\lambda \leq 1$ (where $\|A\|$ denotes the spectral norm) as~\cite{Low:2016sck, Low:2016znh}
\begin{equation}
    \left \| e^{-i tH} - U_{\rm QSP}(t, d)\right\| \leq 2 \sum_{k=d+1}^\infty |J_{k}(\lambda t)|\,.
\end{equation}
For a given error $\epsilon$, it is sufficient to choose the degree as
\begin{equation}
\label{eq:dqsp_jacobi_anger}
    d_{\rm QSP}(\lambda t,\epsilon) = \min\!\left\{d \in \mathbb{N}\;:\;2\sum_{k=d+1}^{\infty} \left| J_k(\lambda t) \right|\leq \epsilon\right\}.
\end{equation}
GQSP can only implement polynomials bounded by one in magnitude on the unit circle, while an upper bound $\epsilon_d$ on the truncation error, such as $\epsilon_d = 2 \sum_{k=d+1}^\infty |J_{k}(\lambda t)|$, only guarantees $\|U_{\rm QSP}(t,d)\| \leq 1+\epsilon_d$. One therefore implements the rescaled polynomial $U_{\rm QSP}(t,d)/(1+\epsilon_d)$ instead. 
This rescaling at most doubles the error (see \cref{lemma:sim_error}), so choosing the degree $d_{\rm QSP}(\lambda t,\epsilon/2)$, for which $\epsilon_d \leq \epsilon/2$, guarantees a total error of at most $\epsilon$.
Due to the superexponential decay of $J_k(\tau)$ when $k > \tau$, the degree required scales as~\cite{Gilyen:2018khw}
\begin{align}
d_{\rm QSP}(\lambda t,\epsilon) = \Theta\left(\lambda t + \frac{\ln(1/\epsilon)} { \ln(e + \ln(1/\epsilon)/(\lambda t))}\right).
\end{align}
Hence, the algorithm is optimal in the number of queries to $W_H$ with respect to simulation time and error~\cite{Low:2016sck, Low:2016znh}. 
The query complexity is summarized in the following lemma.
\begin{lemma}[Cost of Hamiltonian simulation using GQSP adapted from~\cite{Berry:2024ghc}]
\label{lemma:cost_of_sim_gqsp}
    Let $W_H = R_0 U_H$ be a walk operator, $U_H = \PREPARE^\dagger \cdot \SELECT \cdot \PREPARE$ be a block encoding of $H$ with scale factor $\lambda$ and $\SELECT^2=\unit$. Then, one can approximate $e^{-i tH}$ with error $\epsilon$ using $d_{\rm QSP}(\lambda t, \epsilon/2)$ queries to $U_H$, $2d_{\rm QSP}(\lambda t,\epsilon/2)$ controlled queries to the reflector $R_0$, and 2 controlled queries to $W_H$.
\end{lemma}

The second application we consider is eigenstate filtering for initial-state preparation. Let $E_j$ denote the energy of the $j$th eigenstate $\sket{E_j}$. The goal is to prepare the ground state $\sket{E_0}$ to a target fidelity $1-\epsilon$. For this process, access to several resources is assumed: i) a circuit $U_I$ that prepares an initial state $\sket{\psi_{\rm ini}}$ with overlap $|\langle {\psi_{\rm ini}} \sket{E_{0}}| \geq \gamma > 0$, and ii) parameters $\mufilt$ and $\Delta$ such that $E_0 \leq \mufilt - \Delta/2 < \mufilt+\Delta/2 \leq E_1$, where $\mufilt - \Delta/2$ is an upper bound on $E_0$ and $\Delta$ is a lower bound on the spectral gap. An ideal filter is $\unit- \Theta(H-\mufilt)$, which is not a polynomial, but it can be approximated to error $\gamma \epsilon$ by a polynomial approximation $\widetilde{P}_{< \mufilt}$ of degree ${\mathcal{O}}\left(\frac{\lambda}{\Delta}\log(\frac{1}{\gamma\epsilon})\right)$. This filter suppresses the amplitudes of excited states sufficiently that, after successful projection and normalization, the resulting state has at least a fidelity $1-\epsilon$ with the ground state~\cite{Lin:2020zni}. Implemented via the quantum singular value transformation (QSVT, discussed below), a degree-$d$ polynomial uses $d$ queries to the block encoding $U_H$, so the polynomial degree directly sets the query cost. Note that, because our Hamiltonians conserve nucleon number, it is straightforward to use eigenstate filtering to prepare ground states in a given nucleon-number sector.

The overhead to apply the filter with constant probability using classical repetition is $\gamma^{-2}$, which implies the total number of queries to the block encoding scales as $\mathcal{O}\left(\frac{1}{\gamma^2}\frac{\lambda}{\Delta}\log\big(\frac{1}{\gamma\epsilon}\big)\right)$. If $\gamma$ is known sufficiently accurately, this overhead can be reduced to $\mathcal{O}(\gamma^{-1})$ using amplitude amplification, giving a total query count that is nearly optimal in its dependence on $\Delta$ and $\gamma$~\cite{Lin:2020zni}; if one only knows a lower bound on $\gamma$, one can use fixed-point amplitude amplification~\cite{Yoder:2014sls} to avoid overshooting while retaining the $\mathcal O(\gamma^{-1})$ scaling for constant target success probability, with an additional logarithmic dependence on the desired amplification failure probability. In this work, we report the cost of a single application of the filter circuit, excluding the repetition or amplitude-amplification overhead; equivalently, our estimates correspond to the per-shot block-encoding query count without the multiplicative factor of $1/\gamma^2$ (or $1/\gamma$). The overlap $\gamma$ enters the remaining cost only logarithmically, through the degree of $\widetilde{P}_{<\mufilt}$; for the purpose of isolating the filter-circuit cost, our numerical estimates set $\gamma = 1$ only in this logarithmic factor. We note that \cref{thm:cost_filt_qsvt} holds for any $\gamma > 0$. However, for filtering-based algorithms (and generally projection-based algorithms that project a fixed initial state directly to the ground state), overall efficiency requires an initial state whose overlap with the ground state satisfies $\gamma = \Omega(1/\mathrm{poly})$ in all system parameters, so that the repetition or amplitude-amplification overhead remains polynomial~\cite{Lin:2020zni}. Constructing a circuit $U_I$ with this property, and a detailed study of realistic values of $\gamma$ for the Hamiltonians considered here, are left for future work.

To implement the filter $\widetilde{P}_{< \mufilt}$, we use the QSVT. The QSVT has a similar structure to the GQSP circuit. However, one main difference is that in the QSVT, one performs repeated calls to the block encoding $U_H$ instead of $W_H$. The SU(2) phases on the ancilla qubit can be calculated efficiently using, e.g., the method of Ref.~\cite{Dong:2020exv}. We summarize the cost of eigenstate filtering in the following theorem, and provide more details in App.~\ref{app:filtering_error_bound}.
\begin{restatable}[Cost of eigenstate filtering using QSVT]{theorem}{costFilterQSVT}
\label{thm:cost_filt_qsvt}
    Let $U_H$ be an exact block encoding of $H$ with scale factor $\lambda$, and let $\mufilt$ and $\Delta$ be such that $E_0 \leq \mufilt - \frac{\Delta}{2} < \mufilt + \frac{\Delta}{2} \leq E_1$. Furthermore, let $\ket{\psi_{\rm ini}}$ be a state prepared by $U_{I}$ satisfying $|\bra{\psi_{\rm ini}}\ket{E_0}| \geq \gamma > 0$. Then, for $\gamma\epsilon\leq0.1$, there exists a QSVT circuit that can prepare a state $\sket{\widetilde E_0}$ with fidelity $|\langle E_0|\widetilde E_0\rangle| \geq 1-\epsilon$ using $d$ queries to $U_H$ and $U_H^\dagger$ (where each such query is controlled on at most two qubits), with success probability of at least $\gamma^2(1-\frac{3\gamma\epsilon}{4})^2$ and three additional ancillary qubits. $d$ is the smallest odd positive integer satisfying
    \begin{equation}
    \label{eq:d-qsvt}
        d \geq 1+2\left \lceil \sqrt{ 2 \left\lceil \frac{(\lambda+|\mufilt|)^2 e^2}{\Delta^2} \log \left(\frac{8}{\pi \gamma^2 \epsilon^2}\right) \right \rceil \cdot \log\left(\frac{32k}{\sqrt{\pi}d \gamma \epsilon}\right)} \, \right \rceil \,,
    \end{equation}
    with $k = \sqrt{2} (\lambda+|\mufilt|) \Delta^{-1} \log^{1/2}\big(8/(\pi\gamma^2\epsilon^2)\big)$ (\cref{lemma:poly_approx_sign}). Equation~\eqref{eq:d-qsvt} can be solved iteratively for the smallest such $d$.
\end{restatable}

The final application we consider is phase estimation. Assuming access to a unitary $U$ and state $\ket{\psi}$ such that $U\ket{\psi} = e^{i \phi} \ket{\psi}$, phase estimation uses an $m$-qubit readout register to approximately determine the phase $\phi$, with the precision set by $m$. To measure energies, one choice is to set $U = e^{-i tH}$ and implement time evolution using, e.g., product formulas or GQSP. Here, $t$ is chosen such that $t (E_{\rm max}-E_{\rm min}) < 2\pi$ where the range $[E_{\rm min}, E_{\rm max}]$ holds the energies of the eigenstates with substantial overlap to the input state. An alternative approach~\cite{Babbush:2018ywg} accesses the spectrum of $H$ through the qubitized walk operator $W_H$. For each eigenvalue $E_j$ of $H$, the corresponding invariant subspace of $W_H$ contains eigenstates with eigenphases $\theta_j^{\pm}=\pm\arccos(E_j/\lambda)$. Therefore, by estimating either phase, one can determine the energy $E_j$. Since $E_j=\lambda\cos\theta_j^\pm$, a phase precision $\epsilon/\lambda$ suffices to determine $E_j$ to precision $\epsilon$. We summarize the cost in the following lemma, adopted from Refs.~\cite{Babbush:2018ywg,Lee:2020egw}:
\begin{lemma}[Cost of phase estimation of the walk operator $W_H$]
\label{lemma:cost_qpe}
    Let $W_H$ be a qubitized walk operator with scale factor $\lambda$ and $\ket{E_j}$ be an eigenstate of $H$. The corresponding invariant subspace of $W_H$ contains eigenstates $\ket{E_j^{\pm}}$ satisfying $W_H \ket{E_j^\pm} = e^{\pm i \arccos(E_j/\lambda)}\ket{E_j^\pm}$. Then, using a Heisenberg-limited phase-estimation, one can measure $E_j$ to with root-mean-square error $\lambda \epsilon_{\rm PEA}$ using $\lceil \pi/ (2\epsilon_{\rm PEA})\rceil$ controlled calls to $W_H$.
\end{lemma}
As with eigenstate filtering, we report single-shot cost estimates for phase estimation, and do not include the overhead from repetitions needed to boost the success probability.

The detailed error analysis, including how errors from the approximate block-encoding implementation propagate into the final result, is presented in \cref{sec:error_analysis} and later in App.~\ref{app:error-details}.

\subsection{Circuit cost model}

In this work, we assume that T gates are the dominant cost and only quote the number of T gates used, as well as the total logical qubit count. For algorithms of this work, each query  to $W_H$ (at fixed boson-register size $n_b$ for the dynamical-pion EFT) costs $\Theta(L^3)$ T gates (\cref{tab:pionless_cost,tab:ope_cost,tab:dynamical_cost}), as will become clear later. 
By contrast, the GQSP/QSVT circuits add only $\mathcal{O}(1)$ rotations per query, and the inverse quantum Fourier transform in phase estimation is applied only once, so we neglect both and report only the cost of the queries to $W_H$.

We decompose the rotation gates using repeat-until-success methods~\cite{Bocharov:2014awg}, which employ one ancilla qubit and a mid-circuit measurement; the number of T gates is therefore a random variable. Numerically, the expected number of T gates, $T_{\rm rot}(\epsilon_{\rm synth})$, needed to implement an approximate rotation $\widetilde R_z$ to a synthesis error $\epsilon_{\rm synth} = \|R_z - \widetilde R_z\|$ is well described by~\cite{Bocharov:2014awg}
\begin{equation}
\label{eq:rotation-synth}
    T_{\rm rot}(\epsilon_{\rm synth}) = 1.15\log_2\left(\sqrt{2}\,\epsilon_{\rm synth}^{-1}\right) + 9.2\,,
\end{equation}
where the factor of $\sqrt{2}$ accounts for the fact that Ref.~\cite{Bocharov:2014awg} measures error with $d(R_z,\widetilde{R}_z)=\sqrt{1-|{\rm tr}(R_z^\dagger \widetilde{R}_z)|/2}$, which in the small synthesis-error regime considered here equals $\|R_z-\widetilde{R}_z\|/\sqrt{2}$. More recent synthesis methods roughly halve this cost although they rely on a different probabilistic synthesis strategy and error measure~\cite{Kliuchnikov:2022rqw}. 

We implement the QFT and its inverse using the same rotation synthesis. Concretely, we use the approximate QFT~\cite{Coppersmith:2002skh}, which omits all controlled phase rotations by angles below $\pi/2^{b}$, which incurs error at most $\pi n/2^{b}$ on $n$ qubits. The smallest rotation angle in an $n$-qubit QFT is $\pi/2^{n-1}$, so for $b \geq n-1$, no rotation is omitted and the circuit is the exact QFT. We therefore take 
\begin{equation}
\label{eq:aqft-b}
    b = \min\!\left(n-1\,,\; \left\lceil \log_2\!\left(\frac{2\pi n}{\epsilon_{\rm QFT}}\right)\right\rceil\right)\,,
\end{equation}
where the second argument bounds the omission error by $\epsilon_{\rm QFT}/2$. Each remaining controlled rotation is implemented as in Ref.~\cite{Nam:2019sox} using 8 T gates plus one single-qubit $R_z$ rotation, except the controlled rotations by $\pi/2$ (controlled-$S$), which are implemented directly with 3 T gates. The rotations by $\pi/2$ and $\pi/4$ are exact in Clifford$+T$, while the remaining $\mathcal{N} = (b-2)\,n - (b-2)(b+3)/2$ rotations are each synthesized via Eq.~\eqref{eq:rotation-synth}. For all dynamical-pion parameters considered in \cref{sec:resource_estimates}, $\epsilon_{\rm QFT} \ll 2\pi n_b/2^{n_b-1}$, so that $b = n_b-1$ in \cref{eq:aqft-b}: no rotations are omitted, each QFT is exact up to rotation synthesis, and $\mathcal{N} = (n_b-2)(n_b-3)/2$. Then, an $n$-qubit (inverse) QFT can be implemented to within spectral-norm error $\epsilon_{\rm QFT}$ using $n+2$ qubits and an expected number of T gates
\begin{equation}
\label{eq:aqft-rus}
    T_{\rm QFT}(n,\epsilon_{\rm QFT}) = 3(n-1) + 9(n-2)
    + \mathcal{N}\left[\, 1.15 \log_2\!\left( \frac{2\sqrt{2}\, \mathcal{N}}{\epsilon_{\rm QFT}} \right) + 17.2 \right] \,.
\end{equation}

\subsection{Block-encoding primitives and their costs}
\label{ssec:be_rules}
The block encoding $U_H = (\PREPARE^\dagger \otimes \unit_s)\SELECT(\PREPARE \otimes \unit_s)$ uses one query to $\SELECT$ and two to $\PREPARE$, so its cost is the cost of $\SELECT$ plus twice the cost of $\PREPARE$.
The cost of each follows from a set of simple rules, which are given here and used throughout \cref{sec:be_high_level}.
Throughout, we quote exact coefficients for the dominant terms proportional to $L^3$ and retain only the asymptotic form of subleading $\mathcal{O}(\log L)$ and $\mathcal{O}(\mu)$ contributions, 
where $\mu$ is the number of additional qubits used to load the coefficients~(see \cref{rule:qrom}).
$\mathcal{O}(1)$ contributions are shown only in the summary tables and appendix theorems, and are dropped from the discussion in the main text. Detailed circuits, together with a more introductory description of each primitive, are given in App.~\ref{app:circuit_primitives}.

\bigskip
\noindent
Rules for $\SELECT$ include:
\begin{enumerate}[label=\textbf{(S\arabic*)}, ref=S\arabic*, leftmargin=*]

    \item\label{rule:unary} Unary iteration is a circuit optimization~\cite{Babbush:2018ywg} that implements $\SELECT$ circuits of the form $\SELECT \sket{\ell}\sket{\psi} \to \sket{\ell}U_\ell \sket{\psi}$ using $4M+\mathcal{O}(1)$ T gates plus the cost of implementations of $U_\ell$ controlled on a single qubit. Here, $M$ is the number of unitaries $U_\ell$ constituting the Hamiltonian, as defined in \cref{eq:H-decom}. If $U_\ell$ are Pauli matrices with phases $\pm1, \pm i$, their controlled implementations use only Clifford gates. This rule generalizes to iteration over multiple registers with $M$ replaced by the product of the indices iterated over in each register, e.g., $\SELECT \sket{x_1}\sket{x_2}\sket{x_3} \sket{\psi} \to \sket{x_1}\sket{x_2}\sket{x_3}U(\bm{x})\sket{\psi}$ uses $4L^3+\mathcal{O}(1)$ T gates. Controlled implementations of these $\SELECT$ circuits are implemented using only four additional T gates and one clean ancilla per control. 

    \item\label{rule:accum} Accumulator circuits~\cite{Babbush:2018ywg} implement $\SELECT\sket{\bm{x},\sigma}\sket{\psi} \to \sket{\bm{x},\sigma}\gamma_\sigma(\bm{x})\sket{\psi}$ for the fermionic Majorana operator $\gamma_\sigma(\bm{x})$, and analogously for $\widetilde{\gamma}_\sigma(\bm{x})$, at the same cost as \cref{rule:unary}: four T gates per index iterated over, i.e., $16L^3 + \mathcal{O}(1)$ T gates when iterating over all $4L^3$ fermionic modes. A single additional ancillary qubit accumulates the fermionic parity over the course of the iteration. Therefore, the circuit applies only singly-controlled single-qubit Pauli gates, and never implements the long Jordan-Wigner strings explicitly; the CNOT count and circuit depth are hence also $\mathcal{O}(L^3)$.

    \item\label{rule:product} $\SELECT$ circuits for sums of products of the form $\sum_{\ell, \ell'=0}^{M-1} c_{\ell \ell'} U_\ell U_{\ell'}$ can be implemented using $\mathcal{O}(M)$ gates via product of block encodings~\cite{Gilyen:2018khw}, avoiding the naive $\mathcal{O}(M^2)$ cost from counting terms in the sum. This is done by implementing $\SELECT$ circuits for $U_\ell$ and $U_{\ell'}$ terms sequentially, each acting on its own ancillary register, i.e., $\SELECT \sket{\ell}\sket{\ell'}\sket{\psi} \to \sket{\ell} \sket{\ell'}U_{\ell}U_{\ell'}\sket{\psi}$; all $M^2$ terms are encoded at the cost of only the sum of the two $\SELECT$ circuits. This rule generalizes to any number of factors, as well as to products of Majorana operators implemented with \cref{rule:accum}. The coefficients $c_{\ell \ell'}$ do not need to factorize to apply this rule; the $\PREPARE$ cost is set by the number of distinct coefficients via \cref{rule:qrom,rule:transinv} below.

    \item\label{rule:generate} It is often cheaper, and conceptually simpler, to generate all possible products of operators in $\SELECT$, including those not appearing in $H$. The unwanted terms are given zero amplitude in $\PREPARE$, so they do not contribute to the final block encoding; these are the unspecified branches in \cref{eq:prep_sel_def}. This rule implies onsite, nearest neighbor, and long-range terms can be generated by the same $\SELECT$ circuit at no extra cost, with $\PREPARE$ specifying which terms are physical.

    \item\label{rule:selsq} Constructing the walk operator $W_H$ as in \cref{ssec:be_WH_intro} requires $\SELECT^2=\unit$, which holds when each $U_\ell$ is a Hermitian Pauli string. This property is preserved under \cref{rule:product} when the individual $\SELECT$ oracles commute, which is the case when they act on disjoint sets of qubits or apply only diagonal phases. When a product of operators is not Hermitian, we group each term with its Hermitian conjugate; the resulting signs and phases are applied in $\SELECT$ using the flag qubits of \cref{rule:flags}.
\end{enumerate}

\noindent
Rules for $\PREPARE$ include:
\begin{enumerate}[label=\textbf{(P\arabic*)}, ref=P\arabic*, leftmargin=*]

    \item\label{rule:uniform} States with constant coefficients $\frac{1}{\sqrt{M}}\sum_{j=0}^{M-1} \ket{j}$ can be implemented using only Hadamard ($\mathsf{H}$) gates when $M$ is a power of 2. When $M$ is not a power of two, this state can be prepared using $\mathcal{O}(\log M)$ T gates, two rotation gates, and one clean ancilla~\cite{Babbush:2018ywg}.
    
    \item\label{rule:qrom} States with $M$ specified coefficients $\sqrt{\rho_\ell}$ can be prepared using quantum-read-only-memory (QROM) together with coherent alias sampling~\cite{Babbush:2018ywg}. Instead of applying $\mathcal{O}(M)$ rotations with specified angles, QROM loads $\mu$ bits of data per coefficient, yielding a state with probabilities $\tilde\rho_\ell$ satisfying $|\rho_\ell - \tilde\rho_\ell| \leq 1/(2^\mu M)$, using $4(M+\mu) + \mathcal{O}(1)$ T gates and two rotation gates.
    This procedure uses $\mathcal{O}(\mu+\log M)$ ancillary qubits, which, at the end of the computation, contain a garbage state. This state does not affect the block encoding but the associated qubits cannot be reused for other steps in the circuit. If the coefficients factorize, the cost of loading their products can be implemented for additive cost of each factor, analogous to \cref{rule:product}.
    
    \item\label{rule:flags} Additional ancillas are used to flag the sign and phases of each unitary. These flags are set by the same QROM circuit that loads the amplitudes and contribute negligible cost. Then, $\SELECT$ extracts the signs and phases by applying $Z$ and $S$ gates to the flag qubits. This allows the amplitudes loaded by $\PREPARE$ to stay real and non-negative, as assumed in \cref{eq:prep_sel_def}.
    
    \item\label{rule:transinv} Coefficients that depend only on $\bm{r} = \bm{x}-\bm{y} \bmod{L}$ but are accompanied by products of operators at both $\bm{x}$ and $\bm{y}$ positions take $\mathcal{O}(L^3)$ distinct values (despite the presence of $\mathcal{O}(L^6)$ distinct terms), with a constant number of values for each $\bm{r}$. To exploit this feature, one can prepare in an $O(L^3)$-sized register a superposition over $\bm{r}$ with amplitudes set by these coefficients using coherent alias sampling, which loads the $O(L^3)$ distinct values only once with \cref{rule:qrom}. One can then prepare in another $O(L^3)$-sized register a uniform superposition over $\bm{y}$ with \cref{rule:uniform}, and compute $\ket{\bm{r}}\ket{\bm{y}} \to \ket{\bm{r}+\bm{y} \bmod{L}}\ket{\bm{y}}=\ket{\bm{x}}\ket{\bm{y}}$ with component-wise modular addition. This latter step effectively spreads the coefficients over all $L^6$ site pairs, and uses only $\mathcal{O}(\log L)$ additional T gates and clean ancillas beyond the $O(L^3)$ cost of loading.
\end{enumerate}

\noindent
The rule to keep in mind when combining block encodings is:
\begin{enumerate}[label=\textbf{(C\arabic*)}, ref=C\arabic*, leftmargin=*]
    \item\label{rule:recursive} Rather than block encoding $H$ using a single LCU circuit, it can be more natural to block encode groups of terms $H_\ell$ that have similar structure and then combine them. Block encodings $U_{H_\ell}$ of terms $H_{\ell}$ with scale factors $\lambda_\ell$ can be combined into a block encoding of $\sum_{\ell=0}^{K-1} \alpha_\ell H_\ell$ with a scale factor $\lambda_{\rm tot} = \sum_{\ell=0}^{K-1} \alpha_\ell \lambda_\ell$ (with $\alpha,\lambda \geq 0$). This is the standard linear combination of block encodings~\cite{Gilyen:2018khw}, referred to as recursive LCU in Ref.~\cite{Mukhopadhyay:2023jmj}.
    The outer $\SELECT$ iterates over each $U_{H_\ell} = \PREPARE_\ell^\dagger \cdot \SELECT_\ell \cdot \PREPARE_\ell$. Because the $\PREPARE_\ell$ and $\PREPARE_\ell^\dagger$ circuits cancel when the control is off, only the $\SELECT_\ell$ circuits need to be controlled. We assign each $U_{H_\ell}$ its own ancilla register, so the $\PREPARE_\ell$ for different $\ell$ commute with one another and with $\SELECT_{\ell'}$ for $\ell'\neq\ell$. They can therefore be collected into a single outer $\PREPARE = \PREPARE_F\otimes\bigotimes_\ell\PREPARE_\ell$ and $\SELECT=\sum_\ell\ketbra{\ell}{\ell}\otimes\SELECT_\ell$, with $\SELECT^2=\unit$ whenever each $\SELECT_\ell^2=\unit$. The downside is that the inner ancilla registers are not shared. The outer $\SELECT$ is a unary iteration over the $K$ inner $\SELECT_{\ell}$ circuits, which costs $4K+\mathcal{O}(1)$ T gates and $\mathcal{O}(\log K)$ ancillas, plus one additional AND (4 T gates) to control each $\SELECT_\ell$. $\PREPARE_F$ prepares $\lceil \log_2 K \rceil$ ancillas in the state $\lambda_{\rm tot}^{-1/2}\sum_{\ell=0}^{K-1}\sqrt{\alpha_\ell \lambda_\ell}\, \sket{\ell}$ using $\mathcal{O}(K)$ rotations. Because $K\leq 8$ throughout this work, these overheads are negligible.
    We adopt recursive LCU for its modularity and the ability to retain structure in each $\PREPARE_\ell$ that a single global state preparation would not exploit.
\end{enumerate}

Lastly, we give a rule to determine the cost of block encoding bosonic field operators $\pi_I$ and $\Pi_I$.
Individual operators and products of operators at different sites are block encoded with the comparator-based construction of Ref.~\cite{Hardy:2024ric}.
We develop circuits that reduce the cost of block encoding powers of operators at the same site; we summarize their cost here and present them in App.~\ref{app:be_bosonic}.
Both $\pi_I$ and $\Pi^{(p)}_I = F\Pi_I F^\dagger$ are diagonal in the computational basis of the $n_b$-qubit field register, and when normalized can be written as averages of $2^{n_b}$ diagonal unitaries $U^{(j)} = \sum_k (-1)^{[k<j]} \ketbra{k}{k}$,
\begin{equation}
\label{eq:pi_in_terms_of_Uj}
    \frac{\pi_I}{\pi_{\rm max}} = \frac{1}{2^{n_b}} \sum_{j=0}^{2^{n_b}-1} U^{(j)}\,,
\end{equation}
where each $U^{(j)}$ applies a sign depending on whether the field index $k$ is less than $j$. A similar decomposition can be considered for $\Pi_I^{(p)}/\Pi_{\rm max}$.
\begin{enumerate}[label=\textbf{(B\arabic*)}, ref=B\arabic*, leftmargin=*]
    \item\label{rule:comparator}
    \Cref{eq:pi_in_terms_of_Uj} is an LCU with equal coefficients, so a block encoding of $\pi_I(\bm{x})$ or $\Pi^{(p)}_I(\bm{x})$ has scale factor $\pi_{\rm max}$ or $\Pi_{\rm max}$, uses $n_b$ index qubits and a $\PREPARE$ of $n_b$ Hadamard gates~(\cref{rule:uniform}), and a $\SELECT$ consisting of a comparator that computes $[k<j]$ into an ancilla, extracts the phase with a single $Z$ gate, and uncomputes with measurement and Clifford feedforward~\cite{Hardy:2024ric,Gidney:2018haa}; $\SELECT$ uses $4n_b$ T gates and $n_b+1$ clean ancillas, whether controlled or not. 
    The physical field $\Pi_I(\bm{x})$ is obtained by conjugating the $\Pi^{(p)}_I(\bm{x})$ circuit with a QFT on the field register.
    More generally, a product $\prod_m X_m^{q_m}$ with each $X_m \in \{\pi_I(\bm{x}), \Pi^{(p)}_I(\bm{x})\}$ acting on a distinct field register is block encoded with $\sum_m q_m$ sequential comparators via \cref{rule:product}, using $4n_b\sum_m q_m$ T gates, $n_b\sum_m q_m$ index qubits, and $n_b+1$ clean ancillas reused by each comparator; the scale factor is the product of the individual ones, $\SELECT^2 = \unit$, and controlled calls use no additional T gates~(App.~\ref{app:be_bosonic}).
    Unary iteration over different terms therefore only adds $4$ T gates per term~(\cref{rule:unary}).
    Each register with a factor of $\Pi_I$ adds one pair of QFTs, independent of its power, each costing $T_{\rm QFT}(n_b, \epsilon_{\rm QFT}) = \mathcal{O}(n_b \log^2(n_b/\epsilon_{\rm QFT}))$ T gates according to \cref{eq:aqft-rus}.
    In an LCU over lattice sites and isospin, a single set of index registers is shared by all terms in the superposition; separate registers are needed only for distinct factors within a product.
\end{enumerate}

\section{Block encoding lattice nuclear-EFT Hamiltonians}
\label{sec:be_high_level}
In this section, we describe the circuits that block encode the pionless, and static- and dynamical-pion chiral EFT Hamiltonians. Here, we provide high-level descriptions and quote the leading cost of each circuit; detailed circuit constructions and full costs are presented in Apps.~\ref{app:detailed_circuits_pionless}, \ref{app:detailed_circuits_OPE}, and \ref{app:detailed_circuits_dynamical_pion}, respectively.

\subsection{Pionless EFT}
\label{ssec:pionless_be}

The first Hamiltonian we consider is the LO pionless EFT lattice Hamiltonian, in which protons and neutrons experience only local, onsite interactions: 
\begin{equation}
    H_{\slashed{\pi}} = H_{\rm free} + H_{C_{\slashed{\pi}}} + H_{D_{\slashed{\pi}}}\,,
\end{equation}
where 
\begin{align}
    \label{eq:Hfree}
    &H_{\rm free} = H_{\rm hop} + 6h \sum_{\bm{x}} \sum_\sigma N_\sigma(\bm{x}) \,,
    \\
    &H_{\rm hop} = -h \sum_{\langle \bm{x}, \bm{y}\rangle} \sum_\sigma \left(a^\dagger_\sigma(\bm{x}) a_\sigma(\bm{y}) + a^\dagger_\sigma(\bm{y}) a_\sigma(\bm{x}) \right) \,,
    \\
    &H_{C_{\slashed{\pi}}} = C_{\slashed{\pi}}\sum_{\bm{x}} \sum_{\sigma < \sigma'} N_\sigma(\bm{x}) N_{\sigma'}(\bm{x})\,,
    \\
    &H_{D_{\slashed{\pi}}} = D_{\slashed{\pi}}\sum_{\bm{x}} \sum_{\sigma < \sigma' < \sigma''} N_\sigma(\bm{x}) N_{\sigma'}(\bm{x}) N_{\sigma''}(\bm{x})\,.
\end{align}
Here, $h = \frac{1}{2 M_N a_L^2}$ and $\langle \bm{x}, \bm{y}\rangle$ denotes a sum over nearest-neighbor sites $\bm{x}$ and $\bm{y}$. The values of $h, C_{\pislash}$, and $D_{\pislash}$ used in this work are provided in \cref{tab:param_vals_pionless}; they correspond to a lattice spacing $a_L = 1.4$ fm. As with all Hamiltonians in this work, total nucleon number is conserved, and terms proportional to $N_{\rm tot}=\sum_{\bm{x}}\sum_{\sigma} N_{\sigma}(\bm{x})$ can be dropped from circuit constructions and accounted for with post-processing. After performing the Jordan-Wigner transformation and dropping terms proportional to $N_{\rm tot}$, the Hamiltonian becomes 
\begin{equation}
\label{eq:Hpionless_pauli_form}
    H_{\slashed{\pi}} = i\frac{h}{2} \widetilde{H}_{\rm hop} + \frac{C_{\slashed{\pi}}+D_{\slashed{\pi}}}{4} \widetilde{H}_{ZZ} + \frac{D_{\slashed{\pi}}}{8} \widetilde{H}_{ZZZ}\,.
\end{equation}
The normalized Hamiltonians are defined as
\begin{align}
    &\widetilde{H}_{\rm hop} = \sum_{\langle \bm{x},\bm{y}\rangle} \sum_\sigma \left( \widetilde{\gamma}_{\sigma}(\bm{x}) \gamma_\sigma(\bm{y}) + \widetilde{\gamma}_\sigma(\bm{y})\gamma_\sigma(\bm{x}) \right)
    \,,
    \label{eq:Hhop}
    \\
    &\widetilde{H}_{ZZ} = \sum_{\bm{x}} \sum_{\sigma<\sigma'} Z_\sigma(\bm{x}) Z_{\sigma'}(\bm{x}) \label{eq:Hzz}\,,
    \\
    &\widetilde{H}_{ZZZ} = -\sum_{\bm{x}}\sum_{\sigma<\sigma'<\sigma''}Z_{\sigma}(\bm{x}) Z_{\sigma'}(\bm{x}) Z_{\sigma''}(\bm{x}) \label{eq:Hzzz} \,.
\end{align}
Note that if $C_\pislash+D_\pislash$ or $D_\pislash$ is negative ($h$ is positive by definition), the sign is understood to be absorbed into the Pauli strings of the normalized Hamiltonians when implementing the $\SELECT$ oracles. We block encode each normalized term individually and combine them using a recursive block encoding via \cref{rule:recursive}. Here, we give high-level descriptions of the circuits used and the dominant T gate cost of each. Resource costs for each piece are summarized in \cref{tab:pionless_cost}, and the circuits and a detailed cost analysis are given in App.~\ref{app:detailed_circuits_pionless}.
\begin{table}[t]
    \centering
    \begin{tabular}{lcc}
         \toprule
         Quantity & Symbol & Value
         \\
         \midrule
         Nucleon mass & $M_N$ & $938$~MeV
         \\
         Pion mass & $m_\pi$ & $135$~MeV
         \\
         Nucleon axial charge & $g_A$ & $1.26$
         \\
         Pion decay constant & $f_\pi$ & $93$~MeV
         \\
         \bottomrule
    \end{tabular}
    \caption{(Approximate) numerical values of the physical constants used in the LO pionless and chiral EFT Hamiltonians of this work. At this EFT order, the proton and neutron have identical masses $M_N$. Similarly, the three pion species have identical masses $m_\pi$.}
    \label{tab:param_vals}
\end{table}

\begin{table}
\setlength{\tabcolsep}{8pt}
    \centering
    \begin{tabular}{ccc}
         \toprule
         $h$ [MeV] & $C_{\pislash}$ [MeV] & $D_{\pislash}$ [MeV]
         \\
         \midrule
         $10.59$ & $-98.23$ & $127.84$
         \\
         \bottomrule
    \end{tabular}
    \caption{Parameter values for the pionless EFT Hamiltonian in \cref{eq:Hpionless_pauli_form} corresponding to $a_L=1.4$ fm, taken from Ref.~\cite{Roggero:2019myu}.
    The values of these parameters vary with $a_L$.}
    \label{tab:param_vals_pionless}
\end{table}

The terms $\widetilde{H}_{ZZ}$ and $\widetilde{H}_{ZZZ}$ are sums of $6L^3$ and $4L^3$ local Pauli strings, respectively, with identical coefficients. They can be block encoded directly, using uniform state preparation~(\cref{rule:uniform}) for $\PREPARE$, and unary iteration~(\cref{rule:unary}) for $\SELECT$. The dominant cost comes from $\SELECT$, which uses $24L^3$ and $16L^3$ T gates respectively, whereas $\PREPARE$ uses only $\mathcal{O}(\log L)$ T gates. See \cref{lemma:BE_Hzz_Hzzz} for detailed circuit costs.

Consider next the hopping term $\widetilde{H}_{\rm hop}$. Since the Hamiltonian is defined in three spatial dimensions with periodic boundary conditions, the Jordan-Wigner transformation introduces Pauli strings whose length can grow with the system size as $\mathcal O(L^{d-1})$. 
While block-encoding the resulting Pauli strings with unary iteration uses $\mathcal{O}(1)$ T gates per Pauli string regardless of their weight, the number of CNOT gates, however, grows as $\mathcal{O}(L^{d-1})$.
Both the T- and CNOT-gate counts per Pauli string can instead be kept at $\mathcal{O}(1)$ using accumulator circuits~\cite{Babbush:2018ywg}. The circuits presented here are similar to those of Ref.~\cite{Babbush:2018ywg}, with slight modifications to account for hopping in three spatial dimensions rather than two. The $\SELECT_{\rm hop}$ oracle is a product of two accumulators~(\cref{rule:accum,rule:product}), where the first iterates over $(\bm{x},\sigma)$ and applies $\gamma_\sigma(\bm{x})$ and the second iterates over $(\bm{y},\sigma')$ and applies $\widetilde{\gamma}_{\sigma'}(\bm{y})$. Each accumulator iterates over all $4L^3$ fermionic modes, so $\SELECT_{\rm hop}$ uses $32L^3$ T gates. Iterating directly over the $24L^3$ terms in $\widetilde H_{\rm hop}$, the $\SELECT$ would instead cost $96L^3$ T gates. The product of accumulators generates $\gamma_\sigma(\bm{x})\widetilde{\gamma}_{\sigma'}(\bm{y})$ for all combinations of $(\bm{x},\sigma,\bm{y},\sigma')$, including unphysical ones with non-neighboring sites or $\sigma' \neq \sigma$; these are given zero amplitude by $\PREPARE_{\rm hop}$~(\cref{rule:generate}). To do so, $\PREPARE_{\rm hop}$ prepares a uniform superposition over $\bm{x}$ and $\sigma$, copies the value of $\sigma$ into a register allocated to the index $\sigma'$, and computes $\bm{y} = \bm{x}\pm \hat e_d$ by modular addition for forward and backward hopping in each spatial direction $d \in \{1,2,3\}$. Although this method is more involved than the $\PREPARE$ oracles for $\widetilde H_{ZZ}$ and $\widetilde H_{ZZZ}$, it still uses only $\mathcal{O}(\log L)$ T gates, so $\SELECT$ dominates the cost. Detailed circuits and costs for $\SELECT_{\rm hop}$ and $\PREPARE_{\rm hop}$ are given in \cref{thm:sel_Hhop,thm:prep_Hhop}, respectively.

The individual block encodings of $\widetilde H_{ZZ}, \widetilde H_{ZZZ}$, and $\widetilde H_{\rm hop}$ are combined using the recursive block-encoding algorithm~(\cref{rule:recursive}). The phase $i$ is applied to $\widetilde H_{\rm hop}$ in the recursive $\SELECT$, which ensures $\SELECT^2=\unit$~(\cref{rule:selsq}). We summarize the leading cost of block encoding $H_{\pislash}$ here, and provide the detailed cost in \cref{thm:BE_of_Hpionless_detailed}.

\begin{theorem}[Block encoding of the pionless EFT Hamiltonian (informal)]
\label{thm:BE_of_Hpionless_main_text}
Using recursive block encoding, there exists a circuit that constructs a $(\lambda_{\pislash},n^{\rm anc}_{\pislash})$ block encoding of $H_{\slashed{\pi}}$ with the scale factor
\begin{equation}
    \lambda_{\pislash} = \left(\frac{3}{2} |C_{\pislash} + D_{\pislash}| + \frac{1}{2}|D_{\pislash}| +12 h\right)L^3
\end{equation}
using 
\begin{equation}
    T_{H_{\pislash}} = 72L^3+ \mathcal{O}(\log L)
\end{equation}
T gates, $R_{H_{\slashed{\pi}}} = \mathcal{O}(1)$ rotation gates, and $n_{\pislash}^{\rm anc} = \mathcal{O}(\log L)$ qubits used in the block encoding. This circuit uses $\mathcal{O}(\log L)$ clean ancillas.
Furthermore, $\SELECT_{\slashed{\pi}}^2 = \unit$.
\end{theorem}
The detailed proof is given in \cref{thm:BE_of_Hpionless_detailed}. The leading term in the T-gate cost is the sum of the individual costs in \cref{tab:pionless_cost}. 
\begin{table}[t!]
\centering
\renewcommand{\arraystretch}{1.4}
\begin{tabular}{lllcl}
    \toprule
    \textbf{Component} & \textbf{Indices iterated over} & \textbf{Rule} & \textbf{T gates} & \textbf{Detailed cost}
    \\
    \midrule
    $\SELECT_{ZZ}$ & $L^3$ sites $\times$ 6 pairs & \labelcref{rule:unary} & $24L^3 + \mathcal{O}(1)$ & \cref{lemma:BE_Hzz_Hzzz}
    \\
    $\SELECT_{ZZZ}$ & $L^3$ sites $\times$ 4 triples & \labelcref{rule:unary} & $16L^3 + \mathcal{O}(1)$ & \cref{lemma:BE_Hzz_Hzzz}
    \\
    $\SELECT_{\rm hop}$ & 2 accumulators $\times$ $4L^3$ modes & \labelcref{rule:accum}, \labelcref{rule:product} & $32L^3 + \mathcal{O}(1)$ & \cref{thm:sel_Hhop}
    \\
    Recursive $\SELECT$ & 3 terms & \labelcref{rule:recursive} & $\mathcal{O}(1)$ & \cref{thm:BE_of_Hpionless_detailed}
    \\
    \midrule
    & \textbf{Coefficients loaded} & & &
    \\
    \cmidrule(lr){2-2}
    $\PREPARE_{ZZ}$ & uniform over $6L^3$ indices & \labelcref{rule:uniform} & $\mathcal{O}(\log L)$ & \cref{lemma:BE_Hzz_Hzzz}
    \\
    $\PREPARE_{ZZZ}$ & uniform over $4L^3$ indices & \labelcref{rule:uniform} & $\mathcal{O}(\log L)$ & \cref{lemma:BE_Hzz_Hzzz}
    \\
    $\PREPARE_{\rm hop}$ & uniform + neighbor arithmetic & \labelcref{rule:uniform},\labelcref{rule:generate} & $\mathcal{O}(\log L)$ & \cref{thm:prep_Hhop}
    \\
    $\PREPARE_F$ & 3 amplitudes & \labelcref{rule:recursive} & $\mathcal{O}(1)$ rot. & \cref{thm:BE_of_Hpionless_detailed}
    \\
    \midrule
    \textbf{Total:} $\SELECT + 2 \times \PREPARE$ & & & $72L^3 + \mathcal{O}(\log L)$ & \cref{thm:BE_of_Hpionless_detailed}
    \\
    \bottomrule
\end{tabular}
\caption{Leading T-gate cost of the block encoding of $H_{\pislash}$~(\cref{thm:BE_of_Hpionless_main_text}), dominated by the $\SELECT$ oracles. The second column denotes the quantity that sets the cost, and the third the rule of \cref{ssec:be_rules} that fixes it; each $\SELECT$ entry costs 4 T gates per index iterated over. The final column points to the detailed circuits and exact costs in App.~\ref{app:detailed_circuits_pionless}. All $\PREPARE$ oracles except $\PREPARE_F$ load uniform coefficients, and all use $\mathcal{O}(1)$ rotation gates. All rotation gates are synthesized using a number of T gates given in \cref{eq:rotation-synth}.}
\label{tab:pionless_cost}
\end{table}

\subsection{Chiral EFT with static pions}
\label{ssec:ope_block_encoding_main_text}
The next Hamiltonian we consider is the LO chiral EFT Hamiltonian with static pions.
Relative to the pionless EFT, this EFT includes long-range interactions between nucleons. These interactions are described by a Yukawa potential associated with exchange of static pions between the nucleons. Due to the more complex nature of the Hamiltonian, the block-encoding circuits are more involved than those for the pionless-EFT Hamiltonian, as will be described in this section.

The Hamiltonian is given by
\begin{equation}
\label{eq:H-Spi}
    H_{S\pi} = H_{\rm free} + H_{C} + H_{C_{I^2}} + H_{\rm LR}\,,
\end{equation}
where $H_{\rm free}$ is the hopping term [shared with the pionless-EFT Hamiltonian; see \cref{eq:Hfree}], $H_{C}$ and $H_{C_{I^2}}$ are local onsite interactions between different nucleon species, 
\begin{align}
    & H_C = \frac{C}{2} \sum_{\bm{x}} : \Big(\sum_{\alpha,\beta} a^\dagger_{\alpha \beta}(\bm{x}) a_{\alpha \beta}(\bm{x})\Big)^2 :
    \\
    & H_{C_{I^2}} = \frac{C_{I^2}}{2} \sum_{\bm{x}} \sum_I: \Big(\sum_{\alpha} \sum_{\beta, \delta} a^\dagger_{\alpha \beta}(\bm{x})[\tau_I]_{\beta \delta} a_{\alpha \delta}(\bm{x})\Big)^2 :\,,
\end{align}
where $H_{\rm LR}$ is the long-range Yukawa interaction,
\begin{align}
    H_{\rm LR} = \sum_{\alpha,\beta,\gamma,\delta} \sum_{\alpha',\beta',\gamma',\delta'} \sum_{\bm{x},\bm{y}} G_{\alpha'\beta'\gamma'\delta'\alpha \beta \gamma \delta}(\bm{x}-\bm{y}) : a^\dagger_{\alpha' \beta'}(\bm{x}) a_{\gamma' \delta'}(\bm{x}) a^\dagger_{\alpha \beta}(\bm{y}) a_{\gamma \delta}(\bm{y}) : \,,
\end{align}
where the potential is
\begin{align}
    G_{\alpha'\beta'\gamma'\delta'\alpha \beta \gamma \delta}(\bm{x}-\bm{y}) &= \frac{1}{12\pi}\left(\frac{g_A}{2 f_\pi}\right)^2 \sum_{I} [\tau_I]_{\beta'\delta'} [\tau_I]_{\beta \delta} 
    \nonumber\\
    &\quad \times \begin{dcases} m_\pi^2 \frac{e^{-m_\pi r}}{r} \Big[[S_{12}]_{\alpha'\gamma' \alpha \gamma} \left(1 + \frac{3}{m_\pi r} + \frac{3}{m_\pi^2 r^2} \right)  + \sum_{S} [\sigma_S]_{\alpha' \gamma'} [\sigma_S]_{\alpha \gamma}\Big]\ & \bm{x} \neq \bm{y} \,,
    \\
    - \frac{4\pi}{3} \frac{1}{a_L^3} \sum_{S} [\sigma_S]_{\alpha' \gamma'} [\sigma_S]_{\alpha \gamma}& \bm{x} = \bm{y}  \,,
    \end{dcases}
    \label{eq:G-def}
\end{align}
with a tensor interaction
\begin{equation}
    [S_{12}]_{\alpha'\gamma' \alpha \gamma} = 3[\hat{\bm{r}} \cdot \boldsymbol{\sigma}]_{\alpha' \gamma'} [\hat{\bm{r}} \cdot \boldsymbol{\sigma}]_{\alpha \gamma} - \sum_S [\sigma_S]_{\alpha' \gamma'} [\sigma_S]_{\alpha \gamma}\,.
\end{equation}
Here, $:A:$ indicates normal ordering,  $\bm{r}=\bm{x}-\bm{y}\bmod L$ denotes the integer displacement vector and $r= a_L\lvert\bm{r}\rvert$ is the corresponding physical distance; $\hat{\bm{r}}=\bm{r}/\lvert\bm{r}\rvert$, and $\sigma_S$ and $\tau_I$ are Pauli matrices associated with spin and isospin, respectively.
The values of the low-energy constants $C$ and $C_{I^2}$ are provided in \cref{tab:param_vals_ope}, and the values for $m_\pi, g_A$, and $f_\pi$ in \cref{tab:param_vals}.

\begin{table}[t]
\setlength{\tabcolsep}{10pt}
    \centering
    \begin{tabular}{cccc}
         \toprule
         $C$ [MeV] & $C_{I^2}$ [MeV]
         \\
         \midrule
         $-52.18$ & $1.74$
         \\
         \bottomrule
    \end{tabular}
    \caption{Values of the low-energy constants for the static- and dynamical-pion chiral EFTs, corresponding to $a_L = 1.97$ fm, taken from Ref.~\cite{Borasoy:2007vi}.
    The values of these low-energy constants vary with $a_L$.}
    \label{tab:param_vals_ope}
\end{table}

To reduce the cost of the block encoding---specifically the $\SELECT$ oracle---we exploit the common structure among $H_{C}, H_{C_{I^2}}, H_{\rm LR}$ and the hopping term $H_{\rm hop}$.
First, we collect all terms in $H_{C}, H_{C_{I^2}}$ and $H_{\rm LR}$ into a general two-body interaction Hamiltonian $H_{\rm int}$, and further organize onsite and long-range interactions into $H_{\rm int}^{r=0}$ and $H_{\rm int}^{r>0}$, respectively.
The terms are given by 
\begin{equation}
\label{eq:Hint_main_text}
\begin{split}
    H_{\rm int} &= H_{C} + H_{C_{I^2}} + H_{\rm LR} = H_{\rm int}^{r=0} + H_{\rm int}^{r>0}\,,
\end{split}
\end{equation}
where
\begin{align}
\label{eq:H_int-r0}
    & H_{\rm int}^{r=0} = -\sum_{\sigma_1',\sigma_2',\sigma_1,\sigma_2} \sum_{\bm{x}} \widetilde G_{\sigma_1'\sigma_2'\sigma_1 \sigma_2} (\bm{0})\,a^\dagger_{\sigma_1'}(\bm{x})a^\dagger_{\sigma_1}(\bm{x})a_{\sigma_2'}(\bm{x}) a_{\sigma_2}(\bm{x})\,,
    \\
    & H_{\rm int}^{r>0} = -\sum_{\sigma_1',\sigma_2',\sigma_1,\sigma_2} \sum_{\bm{x} \neq \bm{y}} G_{\sigma_1'\sigma_2'\sigma_1 \sigma_2}(\bm{x}-\bm{y}) \,a^\dagger_{\sigma_1'}(\bm{x})a^\dagger_{\sigma_1}(\bm{y})a_{\sigma_2'}(\bm{x}) a_{\sigma_2}(\bm{y})\,.
    \label{eq:H_int-rnq0}
\end{align}
Here, $\widetilde G_{\sigma_1'\sigma_2'\sigma_1 \sigma_2}(\bm{0})$ is the modified potential obtained by grouping all local terms from $H_{C}, H_{C_{I^2}}$, and $H_{\rm LR}$ into a single potential; it is given in \cref{eq:Hint_contact_potential_Hope} of App.~\ref{app:detailed_circuits_OPE}. Each of $\sigma_1'$, $\sigma_2'$, $\sigma_1$, and $\sigma_2$ is a shorthand notation for a spin-isospin index pair.

For ease of notation, we define the Majorana operators $\Gamma^{(0)}_j \coloneq \gamma_j$ and $\Gamma^{(1)}_j \coloneq \widetilde{\gamma}_j$.
As shown in detail in App.~\ref{app:detailed_circuits_OPE}, after expanding the ladder operators in terms of Majorana operators and combining each term with its Hermitian conjugate, $H_{\rm int}$ takes the form
\begin{align}
\label{eq:Hint_majorana_form}
    H_{\rm int} &= -\frac{1}{16}\sum_{\sigma_1',\sigma_2',\sigma_1,\sigma_2} \sum_{\bm{x}, \bm{y}} \sum_{a',b',a,b=0}^1 (-1)^{\theta_\pm} (i)^{\theta_i}(-1)^{\phi^{(\theta_c)}_\pm} \left|\widetilde{G}^{(\theta_c)}_{\sigma_1'\sigma_2'\sigma_1 \sigma_2}(\bm{x}-\bm{y})\right| \,\Gamma^{(a')}_{\sigma_1'}(\bm{x})\Gamma^{(a)}_{\sigma_1}(\bm{y}) \Gamma^{(b')}_{\sigma_2'}(\bm{x})  \Gamma^{(b)}_{\sigma_2}(\bm{y})\,.
\end{align}
Here, the values of $\theta_\pm$, $\theta_i$, $\theta_c$, and $\phi_\pm^{(\theta_c)}$
are either zero or one depending on the Majorana indices $a',b',a,b$ (suppressed for brevity in the equation) and whether any Majorana operators in the product coincide; this occurs when spin-isospin indices match at the same location. $\theta_\pm$ and $\theta_i$ specify the sign and phase acquired when each product of Majorana operators is collected with its Hermitian conjugate after the necessary anticommutations; $\theta_c$ flags the real $(\theta_c=0)$ and imaginary $(\theta_c=1)$ part of $\widetilde G$; and $\phi_\pm^{(\theta_c)}$ specifies the sign of $\widetilde G^{(\theta_c)}$. The various cases, along with associated values are provided in \cref{sec:majorana-forms}. For fixed Majorana indices $a',b',a,b$, the parameter $\theta_c$ can differ between the $r=0$ and $r>0$ cases, so we treat these two cases separately in the $\PREPARE$ oracle. The hopping term $H_{\rm hop}$ is also treated separately in $\PREPARE$, but all three terms use the same $\SELECT$.

To block encode $H_{S\pi}$, we treat three separate terms, $H_{\rm int}^{r>0}$, $H_{\rm int}^{r=0}$, and $H_{\rm hop}$, indexed by the two-qubit register $\sket{\cdot}^{\otimes 2}_{\overline a}$, associating $\sket{00},\sket{01},\sket{10}$ with $H_{\rm int}^{r>0}$, $H_{\rm int}^{r=0}$, and $H_{\rm hop}$, respectively. As done in recursive block encoding~(\cref{rule:recursive}), the register is initialized as
\begin{equation}
        \label{eq:PREP-F-static}
        \PREPARE_F \sket{0}_{\overline a} = \frac{1}{\sqrt{\lambda_{S\pi}}} \left(\sqrt{\lambda_{\rm int}^{r>0}} \sket{00}_{\overline a} + \sqrt{\lambda_{\rm int}^{r=0}} \sket{01}_{\overline a} + \sqrt{\lambda_{\rm hop}} \sket{10}_{\overline a} \right)\,, \quad \lambda_{S\pi} = \lambda_{\rm int}^{r>0}+\lambda_{\rm int}^{r=0}+\lambda_{\rm hop}\,,
\end{equation}
where $\lambda_{\rm int}^{r>0}$, $\lambda_{\rm int}^{r=0}$, and $\lambda_{\rm hop}$ are the scale factors of the block encodings of $H_{\rm int}^{r>0}$, $H_{\rm int}^{r=0}$, and $H_{\rm hop}$, respectively. Initializing the $\sket{\overline a}$ register in this way ensures that the three terms enter with the correct relative weights (the state $\sket{11}_{\overline a}$ has zero amplitude). Controlled on $\sket{\overline a}$, each $\PREPARE$ loads the coefficients of the associated term and $\SELECT$ applies the corresponding operators. Unlike recursive block encoding where each term uses separate block-encoding ancillary registers to index operators in its LCU, all three terms $H_{\rm int}^{r>0}$, $H_{\rm int}^{r=0}$, and $H_{\rm hop}$ share one register in this construction. 
In $H_{\rm int}$ in \cref{eq:Hint_majorana_form}, each term in the sum is indexed by its own spin-isospin register, a single type qubit that indexes $\Gamma^{(0)}=\gamma$ and $\Gamma^{(1)}=\widetilde \gamma$, and two position registers since the Majorana operators in each term act only on $\bm{x}$ and $\bm{y}$. These registers can also be used by $H_{\rm hop}$, and doing so is what allows us to reuse the $\SELECT$ circuit for $H_{\rm int}$ for $H_{\rm hop}$, which is described below. We first discuss $\SELECT$, which dominates the block-encoding cost, then turn to $\PREPARE$, whose cost is determined by the number of distinct coefficients.

To implement $\SELECT$, for every value of the index registers, $\SELECT_{\rm int}$ applies the product $\Gamma^{(a')}_{\sigma_1'}(\bm{x})\Gamma^{(a)}_{\sigma_1}(\bm{y}) \Gamma^{(b')}_{\sigma_2'}(\bm{x}) \Gamma^{(b)}_{\sigma_2}(\bm{y})$ appearing in \cref{eq:Hint_majorana_form}. Because the sum in \cref{eq:Hint_majorana_form} runs over both Majorana types, each factor is implemented by two accumulators~(\cref{rule:accum}), one for $\Gamma^{(0)} = \gamma$ and one for $\Gamma^{(1)} = \widetilde\gamma$, with the type qubit as an additional control. Four factors therefore require eight accumulators, each iterating over all $4L^3$ fermionic modes, so $\SELECT_{\rm int}$ uses $8 \times 16L^3 = 128L^3$ T gates. Applying the four factors in sequence generates every position pair and spin-isospin combination~(\cref{rule:product}), including those with vanishing coefficient, to which $\PREPARE$ has already assigned zero amplitude~(\cref{rule:generate}).

Recall from \cref{ssec:pionless_be} that $\SELECT_{\rm hop}$ is a product of two accumulators, generating all products of two Majorana operators. Instead of applying two additional accumulator circuits for $32L^3$ T gates, two of the eight accumulators in $\SELECT_{\rm int}$ can be reused. Using control logic on $\sket{\overline a}$, only four of the accumulators fire when $\sket{\overline a} = \sket{10}$, and $\PREPARE_{\rm hop'}$ is used to give nonzero amplitude only to terms needed by $H_{\rm hop}$, i.e., $a'=1$, $a=0$, and $\sigma_1'=\sigma_1$. In this way the remaining two factors are exactly the Majorana pairs $\widetilde\gamma_\sigma(\bm{x})\gamma_\sigma(\bm{y})$ of the pionless hopping term, up to a phase of $i$ applied by an $S$ gate on the first qubit of the $\overline a$ register. This saves $32L^3$ T gates that would be needed for a separate $\SELECT_{\rm hop}$ circuit.

To load $\PREPARE$, one needs to find the number of unique coefficients in the Hamiltonian. The Yukawa tensor factorizes into spin and isospin components, 
\begin{equation}
    G_{\alpha'\beta'\gamma'\delta'\alpha \beta \gamma \delta}(\bm{r}) = \mathcal{I}_{\beta'\delta'\beta \delta} \mathcal{S}_{\alpha'\gamma' \alpha \gamma}(\bm{r})\,,
\end{equation}
The isospin tensor $\mathcal{I}_{\beta'\delta'\beta \delta}$, defined in \cref{eq:isospin-tensor-def}, is position-independent, with six nonzero real-valued entries and three unique magnitudes, given in \cref{eq:isospin-tensor-values}. The spin tensor $\mathcal{S}_{\alpha'\gamma' \alpha \gamma}(\bm{r})$, defined in \cref{eq:spin-tensor-def}, is position dependent and can take complex values because of the Pauli-$Y$ matrices in the tensor piece $[S_{12}]_{\alpha' \gamma' \alpha \gamma}$. The real and imaginary pieces have different symmetries under exchange of spin indices; the real part has only four sets of nonzero position-dependent magnitudes, given in \cref{eq:Qcoeffs_re}, while the imaginary part has only two, given in \cref{eq:Qcoeffs_im}.

Because the potential factorizes, the isospin tensor $\mathcal{I}$ is loaded into the isospin registers independently of $\mathcal{S}$, at an additive cost of $\mathcal{O}(1)$ rotation gates. Of the remaining spin tensor coefficients $\mathcal{S}_{\alpha'\gamma'\alpha\gamma}(\bm{r})$, only six sets of indices have unique values and, because the tensor is translationally invariant, there are $6L^3$ distinct coefficients to load.

$\PREPARE_{\rm int}^{r>0}$ proceeds in four steps. First, it loads the isospin amplitudes by exact state preparation, together with the sign of $\mathcal{I}$ and the parity $\beta\oplus\delta$ that conditions the next step, using $\mathcal{O}(1)$ rotation and T gates. Second, it prepares the spin and Majorana indices together with the flags $\theta_c,\theta_\pm,\theta_i$, distributing each unique magnitude across all spin index sets related by symmetry. Third, controlled on which unique set the spin indices belong to, it loads the $6L^3$ magnitudes, using QROM and alias sampling with precision parameter $\mu$, together with their signs $\phi_\pm^{(\theta_c)}$, using $24L^3 + \mathcal{O}(\mu + \log L)$ T gates~(\cref{rule:qrom,rule:flags}). The precision $\mu$ scales as $\mu = \mathcal{O}(\log \eta + \log(1/\epsilon))$ (see \cref{sec:error_analysis}). Fourth, it spreads the loaded coefficients over all $L^6$ position pairs by preparing a uniform superposition over $\bm{y}$ and computing $\bm{x} = \bm{r} + \bm{y} \bmod L$ by modular addition~(\cref{rule:transinv}). Third, it distributes each magnitude across all spin index sets related by symmetry using control logic. Because the state preparation is conditioned on the register values, the different branches acquire relative weights, which are canceled by preprocessing the loaded magnitudes. Although $\widetilde G(\bm{r}) = \widetilde{G}(-\bm{r})$ could be exploited to reduce this cost by roughly a factor of 2, $\PREPARE$ is already subdominant, so we do not do so. Detailed circuits and costs are given in \cref{thm:prep_Hint_r_neq_zero}.

$\PREPARE_{\rm int}^{r=0}$ is simpler. At zero separation, the coefficients $\widetilde G_{\sigma_1'\sigma_2'\sigma_1\sigma_2}(\bm{0})$ are real, position independent, and nonzero for only 32 index combinations. We load these values and set their sign and phase flags~(\cref{rule:qrom,rule:flags}), then spread them over all $L^3$ positions $\bm{x} = \bm{y}$ with a uniform superposition~(\cref{rule:uniform}), using only $\mathcal{O}(\mu + \log L)$ T gates; see \cref{thm:prep_Hint_r_zero}.

Finally, $\PREPARE_{\rm hop'}$ is the pionless oracle of \cref{ssec:pionless_be}, modified only to write into the shared index registers: it prepares a uniform superposition over the $24L^3$ physical hopping terms~(\cref{rule:uniform}) and sets $a' = 1$, $a = 0$, and $\sigma_1' = \sigma_1$, using $\mathcal{O}(\log L)$ T gates~(\cref{lemma:modified_lcu_hop_proof}).

The signs and phases $\theta_\pm, \theta_i, \phi_\pm^{(\theta_c)}$, loaded as flag qubits by $\PREPARE$, are extracted by applying $Z$ and $S$ gates to the flags~(\cref{rule:flags}). Because each Majorana product has been grouped with its Hermitian conjugate, every operator applied by $\SELECT$ on the configurations populated by $\PREPARE_{S\pi}$ is a Hermitian Pauli string, and $\SELECT_{S\pi}^2 = \unit$ on these configurations~(\cref{rule:selsq}). 

\begin{table*}[t]
\centering
\footnotesize
\renewcommand{\arraystretch}{1.35}
\setlength{\tabcolsep}{4pt}
\begin{tabular}{l l l c l}
    \toprule
    \textbf{Component} & \textbf{Indices iterated over} & \textbf{Rule} & \textbf{T gates} & \textbf{Detailed cost}
    \\
    \midrule
    $\SELECT$ (shared with $H_{\rm hop}$) & 4 factors $\times$ 2 types $= 8$ accumulators $\times$ $4L^3$ modes & \labelcref{rule:accum}, \labelcref{rule:product} & $128L^3 + \mathcal{O}(1)$ & \cref{thm:sel_HOPE}
    \\
    Sign and phase extraction & 3 flag qubits & \labelcref{rule:flags} & $\mathcal{O}(1)$ & \cref{thm:sel_HOPE}
    \\
    \midrule
    & \textbf{Coefficients loaded} & & &
    \\
    \cmidrule(lr){2-2}
    $\PREPARE_{\rm int}^{r>0}$ & 6 sets $\times$ $L^3$ distinct coefficients & \labelcref{rule:qrom}, \labelcref{rule:transinv} & $24L^3 + \mathcal{O}(\mu + \log L)$ & \cref{thm:prep_Hint_r_neq_zero}
    \\
    $\PREPARE_{\rm int}^{r=0}$ & 32 position-independent coefficients & \labelcref{rule:qrom}, \labelcref{rule:uniform} & $\mathcal{O}(\mu + \log L)$ & \cref{thm:prep_Hint_r_zero}
    \\
    $\PREPARE_{\rm hop'}$ & uniform over $24L^3$ physical terms & \labelcref{rule:uniform}, \labelcref{rule:generate} & $\mathcal{O}(\log L)$ & \cref{lemma:modified_lcu_hop_proof}
    \\
    $\PREPARE_F$ & 3 amplitudes & \labelcref{rule:recursive} & $\mathcal{O}(1)$ rot. & \cref{thm:be_of_Hope_detailed}
    \\
    \midrule
    \textbf{Total:} $\SELECT + 2 \times \PREPARE$ & & & $176L^3 + \mathcal{O}(\mu + \log L)$ & \cref{thm:be_of_Hope_detailed}
    \\
    \bottomrule
\end{tabular}
\caption{Leading T-gate cost of the block encoding of $H_{S\pi}$~(\cref{thm:BE_of_HOPE}), dominated by the $\SELECT$ oracle. The second column denotes the quantity that sets the cost, and the third the rule of \cref{ssec:be_rules} that fixes it; each $\SELECT$ entry costs 4 T gates per index iterated over. Here, $\mu$ determines the precision of the loaded coefficients, scaling as $\mu = \mathcal{O}(\log\eta + \log(1/\epsilon))$.
The final column points to the detailed circuits and exact costs in App.~\ref{app:detailed_circuits_OPE}. The full block encoding uses $\mathcal{O}(1)$ rotation gates, and each gate is synthesized using a number of T gates given in \cref{eq:rotation-synth}.}
\label{tab:ope_cost}
\end{table*}

Detailed circuits and costs are given in \cref{thm:sel_HOPE}. With $\SELECT$ applied once and $\PREPARE$ twice, the block encoding uses $128L^3 + 2 \times 24L^3 = 176L^3$ T gates at leading order. The leading cost of each circuit is given in \cref{tab:ope_cost}, and the total is summarized in the following theorem.
\begin{theorem}[Block encoding of one-pion exchange Hamiltonian $H_{S\pi}$ (informal)]
\label{thm:BE_of_HOPE}
Let $\mu$ denote the number of bits used to encode coefficients with the $\SUBPREPARE$ primitives. Then, there exists a circuit that constructs a $(\lambda_{S\pi},n_{S\pi}^{\rm anc})$ block encoding of $H_{S\pi}$ with $\SELECT_{S\pi}^2 = \unit$ on all configurations populated by $\PREPARE_{S\pi}$, and scale factor 
\begin{equation}
    \lambda_{S\pi} = \lambda_{\rm int}^{r>0} + \lambda_{\rm int}^{r=0} + \lambda_{\rm hop}\,,
\end{equation}
where
\begin{equation}
\begin{split}
    \lambda_{\rm hop} &= 12 h L^3 \,,
    \\
    \lambda_{\rm int}^{r>0} &= \frac{L^3}{2}  \sum_{\sigma_1'\sigma_2'\sigma_1\sigma_2} \sum_{\bm{r}\neq\bm{0}} \left( (1 + \delta_{\sigma_1',\sigma_2'}\delta_{\sigma_1\sigma_2})\big|{\rm Re}[G_{\sigma_1'\sigma_2'\sigma_1\sigma_2}(\bm{r})]\big| + \big|{\rm Im}[G_{\sigma_1'\sigma_2'\sigma_1\sigma_2}(\bm{r})]\big|\right)\,,
    \\
    \lambda_{\rm int}^{r=0} &= L^3 \sum_{\sigma_1'\sigma_2'\sigma_1\sigma_2} \left|\widetilde{G}_{\sigma_1'\sigma_2'\sigma_1 \sigma_2}(\bm{0})\right|\,, \quad 
\end{split}
\end{equation}
using
\begin{equation}
    T_{H_{S\pi}} = 176L^3 + \mathcal{O}(\mu+\log L)
\end{equation}
T gates, $\mathcal{O}(1)$ rotation gates, $n_{S\pi}^{\rm anc} = \mathcal{O}(\log L + \mu)$ qubits in the block encoding and $\mathcal{O}(\log L+ \mu)$ clean ancillas.
\end{theorem}
The detailed costs along with a proof are provided in \cref{thm:be_of_Hope_detailed}.

Because the magnitude of $G_{\sigma_1'\sigma_2'\sigma_1\sigma_2}(\bm{r})$ decays exponentially with $r$, the sum over $\bm{r}$ converges as $r \to \infty$. This implies that despite the $L^3 \times \sum_{\bm{r}}$ structure, the scale factor $\lambda_{\rm int}^{r>0}$, and hence $\lambda_{S\pi}$, are $\mathcal{O}(L^3)$.

\subsection{Chiral EFT with dynamical pions}
\label{ssec:be_dynamical}
The final Hamiltonian we consider is the dynamical-pion lattice-EFT Hamiltonian at leading order. Rather than integrating out the pion fields as in the static-pion chiral EFT, this Hamiltonian retains the pions as dynamical scalar fields. Retaining pions keeps the interactions local but comes at the cost of simulating bosonic degrees of freedom.

The dynamical-pion lattice-EFT Hamiltonian is a sum of five terms
\begin{equation}
\label{eq:dynamical_ham}
    H_{D\pi} = H_{\rm free} + H_C + H_{C_{I^2}} + H_\pi + H_{N\pi}\,,
\end{equation}
where $H_{\rm free}$ and the nucleon contact terms $H_C$ and $H_{C_{I^2}}$ are identical to those in the static-pion Hamiltonian. With a first-order approximation to the lattice derivative, the free pion Hamiltonian is given by
\begin{align}
    H_{\pi} = \frac{a_L^3}{2} \sum_{\bm{x}, I} \left[\Pi_I^2(\bm{x}) + \frac{1}{a_L^2}\sum_{d}\left( \pi_I(\bm{x}) - \pi_I(\bm{x}-\hat e_d)\right)^2 + m_\pi^2 \pi^2_I(\bm{x}) \right].
\end{align}
The nucleon-pion interaction Hamiltonian contains two terms,
\begin{align}
    H_{N\pi} &= H_{\rm AV}+H_{\rm WT}\,,
\end{align}
where
\begin{align}
    &H_{\rm AV} = \frac{g_A}{2 f_\pi a_L} \sum_{\bm{x}} \sum_{\alpha,\beta,\gamma,\delta} \sum_{I,S} a^\dagger_{\alpha\beta}(\bm{x}) [\tau_I]_{\beta \delta} [\sigma_S]_{\alpha \gamma} \big(\pi_I(\bm{x}) - \pi_I(\bm{x}-\hat e_S)\big) a_{\gamma\delta}(\bm{x}) \label{eq:H_AV}\,,
    \\
    &H_{\rm WT} = \frac{1}{4f_\pi^2} \sum_{\bm{x}} \sum_{I_1, I_2, I_3} \sum_{\alpha,\beta,\delta} \epsilon_{I_1,I_2,I_3} \pi_{I_2}(\bm{x}) \Pi_{I_3}(\bm{x}) a_{\alpha \beta}^\dagger(\bm{x}) [\tau_{I_1}]_{\beta \delta} a_{\alpha \delta}(\bm{x}) \label{eq:H_WT}\,.
\end{align}
$H_{\rm AV}$ and $H_{\rm WT}$ are called the axial-vector (AV) and Weinberg-Tomozawa (WT) terms, respectively. The values of the constants used in $H_{D\pi}$ are given in \cref{tab:param_vals,tab:param_vals_pionless,tab:param_vals_ope}. To make the pions' Hilbert space finite dimensional, we work in the truncated field basis. The error caused by this truncations will be analyzed using the energy-based bounds in Ref.~\cite{Yang:2026zpa}; see App.~\ref{app:boson_truncation_bounds}.

We block encode the dynamical-pion Hamiltonian in several pieces and combine them using recursive block encoding~(\cref{rule:recursive}). The phase $i$ of $\widetilde H_{\rm hop}$ and the signs of the remaining coefficients are applied on the iterator qubit as Clifford phases in the recursive $\SELECT$. The hopping term $H_{\rm hop}$ is block encoded with the methods from the pionless case. The fermionic contact terms $H_C$ and $H_{C_{I^2}}$ have common terms, so one can block encode them simultaneously. To minimize the number of calls to the QFT circuit, one can also block encode all terms that contain the conjugate fields $\Pi_I(\bm{x})$ using a single LCU circuit. Finally, the axial-vector term $H_{\rm AV}$ and the parts of the free pion Hamiltonian $H_{\pi}$ that do not contain conjugate $\Pi_I$ operators are block encoded with their own circuits. For every term except $H_{\rm hop}$, fermionic operators act on a single site, so their Jordan-Wigner strings are limited to the four modes at that site. These terms are, therefore, local Pauli strings and are implemented using standard unary iteration~(\cref{rule:unary}) instead of accumulator circuits~(\cref{rule:accum}). The bosonic factors in $H_\pi$ and $H_{N\pi}$ are block encoded with the comparator-based construction of \cref{rule:comparator}, including our exact construction for powers of a field operator on a single register; the circuits and proofs are given in App.~\ref{app:be_bosonic}.

Concretely, starting with the fermionic contact terms $H_C$ and $H_{C_{I^2}}$, we partition their sum into four terms:
\begin{equation}
\label{eq:fermion_contact_term_split}
    H_C + H_{C_{I^2}} = H_C^{\rm I} + H_C^{\rm II} + H_C^{\rm III} + H_{C}^{\rm off}\,,
\end{equation}
with
\begin{align}
    &H_C^{\rm I} = \frac{C-C_{I^2}}{4} \sum_{\bm{x}} (Z_{p \uparrow}(\bm{x})Z_{p \downarrow}(\bm{x}) + Z_{n \uparrow}(\bm{x})Z_{n \downarrow}(\bm{x}))\,,
    \\
    &H_C^{\rm II} = \frac{C+3C_{I^2}}{4} \sum_{\bm{x}}( Z_{p \uparrow} (\bm{x}) Z_{n \uparrow}(\bm{x}) + Z_{p \downarrow}(\bm{x}) Z_{n \downarrow}(\bm{x}))\,,
    \\
    &H_{C}^{\rm III} = \frac{C+C_{I^2}}{4} \sum_{\bm{x}}(Z_{p \downarrow}(\bm{x}) Z_{n \uparrow}(\bm{x}) + Z_{p \uparrow}(\bm{x}) Z_{n \downarrow}(\bm{x}) )\,, 
    \\
    &H_{C}^{\rm off} = \frac{C_{I^2}}{4} \sum_{\bm{x}}\Big(Y_{p \uparrow}(\bm{x}) X_{p \downarrow}(\bm{x}) Y_{n \uparrow}(\bm{x}) Y_{n \downarrow}(\bm{x})  + \text{7 other terms}\Big)\,,
\end{align}
where the seven other terms in $H_{C}^{\rm off}$ have a form similar to the first term in the parentheses but act on different spin-isospin indices. We have dropped constant shifts and terms proportional to $N_{\rm tot}$; doing so shifts both $E$ and $\langle H \rangle$ by the same amount, leaving the energy-based boson-truncation bounds of App.~\ref{app:boson_truncation_bounds} unchanged. Each piece in \cref{eq:fermion_contact_term_split} is then a sum of Pauli strings with identical coefficients: two Pauli strings per site for each of $H_C^{\rm I}$, $H_C^{\rm II}$, and $H_C^{\rm III}$, and eight Pauli strings per site for $H_C^{\rm off}$. Their $\SELECT$ oracles, therefore, use $8L^3$, $8L^3$, $8L^3$, and $32L^3$ T gates~(\cref{rule:unary}), respectively, and their $\PREPARE$ oracles are uniform superpositions consisting of $\mathcal{O}(\log L)$ T gates~(\cref{rule:uniform}); see \cref{lemma:BE_fermion_contact_dynamical} for detailed costs.

For the bosonic Hamiltonians, we group all terms containing the conjugate fields $\Pi_I$ together. 
The axial-vector term $H_{\rm AV}$ does not contain $\Pi_I$ operators and is treated separately.
The free-pion and Weinberg-Tomozawa terms are reorganized as
\begin{equation}
\label{eq:Hpi-HPi}
    H_\pi + H_{\rm WT} = H_\pi^{(\pi)} + H_{\Pi}\,,
\end{equation}
with
\begin{align}
    \label{eq:H-pi}
    &H_\pi^{(\pi)} = \Big(3a_L + \frac{a_L^3 m_\pi^2}{2}\Big)\sum_{\bm{x}, I}\left[ \pi_I^2(\bm{x}) - \frac{2}{6+a_L^2 m_\pi^2}  \pi_I(\bm{x}) \sum_{d}\pi_I(\bm{x}- \hat e_d)\right]\,,
    \\
    &H_\Pi =\frac{1}{8 f_\pi^2} \sum_{\bm{x}, I} \Pi_I(\bm{x})\left[4f_\pi^2 a_L^3  \Pi_I(\bm{x}) + \sum_{\alpha=1,2} \pi_{f_\alpha(I)}(\bm{x}) \sum_{\Gamma=0}^{3} (-1)^{\theta^{(\Gamma)}_{f_\alpha(I), I}} A^{(\Gamma)}_{f_\alpha(I), I}(\bm{x}) \right]\,.
    \label{eq:H_Pi}
\end{align}
Here, $A_{f_\alpha(I), I}^{(\Gamma)}$ are four onsite Pauli strings, for each $\alpha$ and $I$, arising from the Jordan-Wigner transformation of the fermionic operators appearing in \cref{eq:H_WT}. Moreover, $f_1(I)$ and $f_2(I)$ are the two isospin indices different from $I$, ordered such that $(I, f_1(I), f_2(I))$ is a cyclic permutation of $(1,2,3)$, i.e., $f_\alpha(I) = \big((I+\alpha-1) \bmod 3\big)+1$. 
The Pauli strings are specified in App.~\ref{app:detailed_circuits_dynamical_pion}. The parameter $\theta_{f_\alpha(I), I}^{(\Gamma)}$ specifies the sign of each term. 

We begin with $H_\pi^{(\pi)}$, which is a sum of products of $\pi_I$ fields either at the same site, $\pi_I^2(\bm{x})$, or neighboring sites, $\pi_I(\bm{x})\pi_I(\bm{x}-\hat e_d)$. To avoid separate circuits for $\pi_I(\bm{x})^2$ and $\pi_I(\bm{x})\pi_I(\bm{x}-\hat e_d)$, one can use a trick similar to the one used for the hopping term $H_{\rm hop}$: we generate with $\SELECT$ the products $\pi_I(\bm{x})\pi_I(\bm{y})$ for all $\bm{x}$ and $\bm{y}$ where the two factors share the isospin register $I$. $\PREPARE$ then restricts to $\bm{y}\in \{\bm{x}, \bm{x}-\hat e_d\}$ using the same nearest-neighbor arithmetic as $\PREPARE_{\rm hop}$~(\cref{rule:generate}). $\SELECT$ consists of two unary iterations, one for each factor of $\pi_I(\bm{x})\pi_I(\bm{y})$: the first iterates over the joint index $(\bm{x}, I)$ and applies the comparator implementing $\pi_I(\bm{x})$; the second does the same over $(\bm{y},I)$ for $\pi_I(\bm{y})$. Each iteration has $3L^3$ indices at $4(n_b+1)$ T gates per index~(\cref{rule:comparator}), so $\SELECT$ uses $24(n_b+1)L^3$ T gates, while $\PREPARE$ uses $\mathcal{O}(\log L)$. When $\bm{y} = \bm{x}$, the two comparators act on the same mode, and \cref{thm:be_of_Xsq} guarantees that $\SELECT^2 = \unit$ still holds. The relative sign of the neighbor term is applied with a flag qubit set by $\PREPARE$~(\cref{rule:flags}). Detailed circuits and costs are given in \cref{lemma:circuits_Hpi_pi}.

Consider now $H_\Pi$. At each site, $H_\Pi$ is a product of $\Pi_I(\bm{x})$ and a sum of three subterms, selected by a two-qubit register $\sket{\alpha}$ as in \cref{ssec:ope_block_encoding_main_text}: a diagonal piece proportional to $\Pi_I(\bm{x})$ ($\alpha = 0$) itself, and two off-diagonal pieces $\pi_{f_\alpha(I)}(\bm{x})\, A^{(\Gamma)}_{f_\alpha(I),I}(\bm{x})$ ($\alpha = 1,2$). Each factor of $\Pi_I$ is block encoded by conjugating the comparator for the diagonal $\Pi_I^{(p)}$ with a QFT on its mode~(\cref{lemma:be_of_X}). Because the QFTs act only on the system register, they cancel between successive $\Pi$ factors, so $\SELECT_\Pi$ applies all $\Pi$ factors between a single pair of QFT layers, minimizing the number of transforms, which dominate the cost. The circuit proceeds in the following steps: i) apply QFT to all $3L^3$ modes; ii) iterate over $(\bm{x}, I)$, applying the comparator for the outer $\Pi_I^{(p)}$ (for all $\alpha$), iii) if $\alpha = 0$, iterate again applying the comparator for the inner $\Pi_I^{(p)}$; iv) apply $\text{QFT}^\dagger$ to all modes; and v) if $\alpha \in \{ 1,2 \}$, iterate over $(\bm{x}, I)$ applying the comparator for $\pi_{f_\alpha(I)}(\bm{x})$, then over $(\bm{x}, I, \Gamma)$ applying $A^{(\Gamma)}_{f_\alpha(I), I}(\bm{x})$ (these act on modes other than $I$ and on the fermions, so they commute with $\Pi_I(\bm x)$ and are applied outside the QFT layers). 
The QFTs in steps (i) and (iv) do not need to be controlled, since they cancel when no comparator is applied, totaling $6L^3$ QFTs. The remaining cost is four comparator iterations over $3L^3$ modes using $48(n_b+1)L^3$ T gates~(\cref{rule:comparator}), and two fermionic iterations each over $12L^3$ indices using a total of $96L^3$ T gates~(\cref{rule:unary}), for a total of $48(n_b+3)L^3 + 6L^3 T_{\rm QFT}$. Every operator applied by $\SELECT_\Pi$ is either a Hermitian Pauli string or a diagonal $\pm1$ matrix $U^{(j)}$, the latter conjugated by the QFT layers, which cancel between successive factors. These act either on disjoint registers or are diagonal in a common basis, so they commute and each squares to the identity, giving $\SELECT_\Pi^2 = \unit$~(\cref{rule:selsq,thm:be_of_Xsq}). $\PREPARE_\Pi$ sets the relative weights of the three subterms in the $\sket{\alpha}$ register using $\mathcal{O}(1)$ rotations, and prepares uniform superpositions over the remaining indices, using $\mathcal{O}(\log L)$ T gates and $\mathcal{O}(1)$ rotations~(\cref{rule:uniform}); the signs $\theta^{(\Gamma)}_{f_\alpha(I),I}$ are applied with a flag qubit~(\cref{rule:flags}). For the parameters of \cref{sec:resource_estimates}, the $6L^3 T_{\rm QFT}$ contribution dominates the cost of $\SELECT_\Pi$ and of the full block encoding. Moreover, the approximate-QFT error $\epsilon_{\rm QFT}$ is included in the error analysis of \cref{sec:error_analysis}. Detailed circuits and costs are given in \cref{lemma:circuits_HPi}.

Finally, to block encode $H_{\rm AV}$, one can rewrite this Hamiltonian as
\begin{equation}
    H_{\rm AV} = \frac{g_A}{4f_\pi a_L}\sum_{\bm{x}} \sum_{I,S} \sum_{\Gamma=0}^3 (-1)^{\theta_\Gamma^{(S,I)}} P_\Gamma^{(S,I)}(\bm{x})\big(\pi_I(\bm{x}) - \pi_I(\bm{x}-\hat e_S)\big)\,,
    \label{eq:H-AV}
\end{equation}
where $P_\Gamma^{(S,I)}(\bm{x})$ are onsite fermionic Pauli strings indexed by $\Gamma\in\{0,1,2,3\}$ and $\theta_\Gamma^{(S,I)}$ specifies their sign; $\Gamma$ takes four values because, for all $\{I, S\}$, the sum $\sum_{\alpha,\beta,\gamma,\delta} a^\dagger_{\alpha\beta}(\bm{x}) [\tau_I]_{\beta \delta} [\sigma_S]_{\alpha \gamma} a_{\gamma\delta}(\bm{x})$ in \cref{eq:H_AV} contains four Pauli strings. Details are provided in App.~\ref{app:detailed_circuits_dynamical_pion}.
As with $H_\pi^{(\pi)}$ and $H_{\rm hop}$, the $\SELECT$ oracle generates $P_\Gamma^{(S,I)}(\bm{x}) \pi_I(\bm{y})$ for all $\bm{x}$ and $\bm{y}$ and $\PREPARE$ sets the amplitude of unwanted terms to zero~(\cref{rule:generate}). The fermionic part of $\SELECT$ uses unary iteration over three isospin values, three spin values, and four Pauli strings per site, contributing $144L^3$ T gates~(\cref{rule:unary}); the bosonic part adds a second unary iteration over the $(I,\bm{y})$ indices and $3L^3$ comparator circuits, contributing $12(n_b+1)L^3$ T gates~(\cref{rule:comparator}). The $\PREPARE$ oracle uses $\mathcal{O}(\log L)$ T gates. The signs $\theta_\Gamma^{(S,I)}$ and the relative signs of the $\pi_I$ terms are applied with flag qubits~(\cref{rule:flags}). Detailed circuit costs are given in \cref{lemma:circuits_HAV}.

The final cost is summarized in the following theorem and the leading costs of each term are given in \cref{tab:dynamical_cost}.
\begin{theorem}[Block encoding of dynamical-pion Hamiltonian $H_{D\pi}$ (informal)]
\label{thm:BE_of_Hdynamical_main_text} Using recursive block encoding, there exists a circuit that constructs a $(\lambda_{D\pi},n^{\rm anc}_{D\pi})$ block encoding of $H_{D\pi}$ using 
\begin{equation}
    T_{D\pi} = 4L^3(21n_b+103)+6L^3 T_{\rm QFT}(n_b,\epsilon_{\rm QFT}) + \mathcal{O}(\log L)
\end{equation}
T gates, with each QFT circuit implemented with error $\epsilon_{\rm QFT}$, and $\mathcal{O}(1)$ rotation gates, with the scale factor
\begin{equation}
    \lambda_{D\pi} = \lambda_{\rm hop} + \lambda_C^{\rm I} +\lambda_C^{\rm  II} +\lambda_C^{\rm  III} + \lambda_C^{\rm off} + \lambda_\pi^{(\pi)} + \lambda_\Pi+ \lambda_{\rm AV}\,,
\end{equation}
where 
\begin{equation}
\begin{split}
    &\lambda_{\rm hop} = 12hL^3, \quad 
    \lambda_C^{\rm I} = \frac{1}{2}|C-C_{I^2}|L^3\,, \quad \lambda_C^{\rm II} = \frac{1}{2}|C+3C_{I^2}|L^3\,, \quad \lambda_C^{\rm III} = \frac{1}{2}|C+C_{I^2}|L^3, \quad 
    \lambda_C^{\rm off} = 2|C_{I^2}|L^3\,,
    \\
    &\lambda_\pi^{(\pi)} = 3 \pi_{\rm max}^2 L^3 \left(6a_L+\frac{1}{2}a_L^3 m_\pi^2 \right)\,, \quad 
    \lambda_\Pi = \left(3 \frac{\pi_{\rm max} \Pi_{\rm max}}{f_\pi^2} + \frac{3}{2}a_L^3 \Pi_{\rm max}^2\right)L^3\,,
    \quad \lambda_{\rm AV} = \frac{18g_A}{f_\pi a_L} \pi_{\rm max}L^3\,.
\end{split}
\end{equation}
The circuit uses $n^{\rm anc}_{D\pi} = \CO(\log (L)+n_b)$ block-encoding ancillas and $\mathcal{O}(\log(L) + n_b)$ clean ancillas. Furthermore, $\SELECT_{D\pi}^2 = \unit$.
\end{theorem}
The detailed cost along with a proof are given in App.~\ref{app:detailed_circuits_dynamical_pion}.

\begin{table*}[t!]
\centering
\footnotesize
\renewcommand{\arraystretch}{1.35}
\setlength{\tabcolsep}{4pt}
\begin{tabular}{lllll}
    \toprule
    \textbf{Component} & \textbf{Indices iterated over} & \textbf{Rule} & \textbf{T gates} & \textbf{Detailed cost}
    \\
    \midrule
    $\SELECT_{\rm hop}$ & 2 acc. $\times$ $4L^3$ modes & \labelcref{rule:accum}, \labelcref{rule:product} & $32L^3+\mathcal{O}(1)$ & \cref{thm:sel_Hhop}
    \\
    $\SELECT_{C}^{\rm I,II,III}$ & $L^3$ sites $\times$ 2 strings, each & \labelcref{rule:unary} & $3 \times 8L^3+\mathcal{O}(1)$ & \cref{lemma:BE_fermion_contact_dynamical}
    \\
    $\SELECT_{C}^{\rm off}$ & $L^3$ sites $\times$ 8 strings & \labelcref{rule:unary} & $32L^3+\mathcal{O}(1)$ & \cref{lemma:BE_fermion_contact_dynamical}
    \\
    $\SELECT_{\pi^{(\pi)}}$ & $2 \times 3L^3$ cmp. & \labelcref{rule:comparator}, \labelcref{rule:product} & $24(n_b+1)L^3+\mathcal{O}(1)$ & \cref{lemma:circuits_Hpi_pi}
    \\
    $\SELECT_{\Pi}$ & $4 \times 3L^3$ cmp. $+$ $2 \times 12L^3$ ferm. $+$ $6L^3$ QFTs & \labelcref{rule:comparator}, \labelcref{rule:unary} & $48(n_b+3)L^3 + 6L^3 T_{\rm QFT}+\mathcal{O}(1)$ & \cref{lemma:circuits_HPi}
    \\
    $\SELECT_{\rm AV}$ & $36L^3$ ferm. $+$ $3L^3$ cmp. & \labelcref{rule:unary}, \labelcref{rule:comparator} & $12(n_b+13)L^3+\mathcal{O}(1)$ & \cref{lemma:circuits_HAV}
    \\
    Recursive $\SELECT$ overhead & 8 terms & \labelcref{rule:recursive} & $\mathcal{O}(1)$ & \cref{thm:BE_of_Hdpi_detailed}
    \\
    \midrule
    & \textbf{Coefficients loaded} & & &
    \\
    \cmidrule(lr){2-2}
    $\PREPARE_{\rm hop}$ & uniform over $24L^3$ physical terms & \labelcref{rule:uniform}, \labelcref{rule:generate} & $\mathcal{O}(\log L)$ & \cref{thm:prep_Hhop}
    \\
    $\PREPARE_{C}^{\rm I,II,III,off}$ & uniform & \labelcref{rule:uniform} & $\mathcal{O}(\log L)$ & \cref{lemma:BE_fermion_contact_dynamical}
    \\
    $\PREPARE_{\pi^{(\pi)}}$ & uniform $+$ neighbor arithmetic & \labelcref{rule:uniform}, \labelcref{rule:generate} & $\mathcal{O}(\log L)$ & \cref{lemma:circuits_Hpi_pi}
    \\
    $\PREPARE_{\Pi}$ & 3 subterm weights $+$ uniform & \labelcref{rule:uniform}, \labelcref{rule:recursive} & $\mathcal{O}(\log L)$ & \cref{lemma:circuits_HPi}
    \\
    $\PREPARE_{\rm AV}$ & uniform $+$ neighbor arithmetic & \labelcref{rule:uniform}, \labelcref{rule:generate} & $\mathcal{O}(\log L)$ & \cref{lemma:circuits_HAV}
    \\
    $\PREPARE_F$ & 8 amplitudes & \labelcref{rule:recursive} & $\mathcal{O}(1)$ rot. & \cref{thm:BE_of_Hdpi_detailed}
    \\
    \midrule
    \textbf{Total:} $\SELECT + 2\PREPARE$ & \multicolumn{3}{r}{$4L^3(21n_b+103) + 6L^3 T_{\rm QFT} + \mathcal{O}(\log L)$} & \cref{thm:BE_of_Hdpi_detailed}
    \\
    \bottomrule
\end{tabular}
\caption{Leading T-gate cost of the block encoding of each term in $H_{D\pi}$~(\cref{thm:BE_of_Hdynamical_main_text}). The second column gives the quantity that sets the cost, and the third the rule of \cref{ssec:be_rules} that fixes it. There, ``acc.'' and ``ferm.'' denote accumulator and fermionic unary-iteration indices, each costing 4 T gates~(\cref{rule:unary,rule:accum}); ``cmp.'' a comparator index, costing $4(n_b+1)$~(\cref{rule:comparator}); and QFT a QFT on a single mode, costing $T_{\rm QFT}$. Here, $n_b$ is the number of qubits per bosonic mode, scaling as $n_b = \CO\left(\log (\pi_{\rm max}\Pi_{\rm max})\right)$, and $T_{\rm QFT}$ is the number of T gates used to implement each QFT on $n_b$ qubits to error $\epsilon_{\rm QFT}$. The final column points to the detailed circuits and exact costs in App.~\ref{app:detailed_circuits_dynamical_pion}. The full block encoding uses $\mathcal{O}(1)$ rotation gates, and each gate is synthesized using a number of T gates given in \cref{eq:rotation-synth}.}
\label{tab:dynamical_cost}
\end{table*}

\section{Error analysis of nuclear-EFT simulations}
\label{sec:error_analysis}
Throughout, the simulated model is the lattice-EFT Hamiltonian at fixed lattice spacing $a_L$, lattice size $L$, and the leading chiral-EFT order. We do not analyze discretization, finite-volume, and EFT errors; discretization and finite-volume errors are controlled by repeating the calculation at several values of $a_L$ and $L$, while EFT truncation errors can be assessed by comparing results across successively higher orders in the chiral expansion. Relative to this lattice-EFT Hamiltonian, one can then assess other errors. Concretely, our algorithms include the following sources of approximation error:
\begin{enumerate}
    \item Error from approximate implementation of the block encoding.
    \item 
    In the case of the dynamical-pion Hamiltonian, errors associated with working with truncated bosonic-fields' Hilbert space.
    \item Errors from approximate synthesis of rotation gates, including those that occur in QFT circuits.
    \item Algorithmic errors in phase estimation, time evolution, and eigenstate filtering.
\end{enumerate}

In \cref{ssec:be_error_alloc,ssec:boson_error_alloc}, we bound errors 1 and 2. Neither compounds with repeated calls to the block encoding and the walk operator $W_H$, since both amount to exactly simulating a fixed Hamiltonian. Once these are quantified, the errors in phase estimation, time evolution, and eigenstate filtering, can be obtained, including how the block encoding and truncation errors propagate into the final result. Rotation-synthesis errors are simply treated as accumulating linearly with the number of rotation gates. We distribute these different sources of error heuristically, aiming to achieve a close-to-the-minimal cost.

\subsection{Block-encoding errors}
\label{ssec:be_error_alloc}

Inexactness in block encoding arises from several sources: approximate encoding of coefficients in a Hamiltonian; the finite precision synthesis of rotation gates involved in the block encoding; and approximate QFTs, if any. For the dynamical-pion EFT, the block-encoding error is defined relative to the Hamiltonian with truncated bosonic fields, i.e., $H$ in \cref{lem:be_error} is the truncated Hamiltonian.
The error from the truncation itself is treated separately in \cref{ssec:boson_error_alloc}.
\begin{lemma}[Block-encoding error]
\label{lem:be_error}
Let $H$ be a (potentially truncated) particle-number-conserving Hamiltonian with scale factor $\lambda$, and let $H_{\epsilon}$ be the Hamiltonian that is actually block encoded. Define the intermediate approximation $H_\mu$, obtained from $H$ by replacing its coefficients with those loaded with QROM and alias sampling with precision parameter $\mu$ according to \cref{lemma:subprep_cost},
and let $\epsilon_\mu = \|H-H_\mu\|_\eta$. $H_{\epsilon}$ is subsequently obtained from $H_\mu$ after including rotation-synthesis and inexact QFT errors. Then the block-encoding error $\epsilon_{\rm BE} =\|H-H_{\epsilon}\|_\eta$ is bounded by
\begin{equation}
\label{eq:be_error_bound}
    \epsilon_{\rm BE} \leq \epsilon_\mu+ 2\lambda\, R\,\epsilon_{\rm synth} + \lambda N_{\rm QFT} \epsilon_{\rm QFT}\,,
\end{equation}
where $R$ is the number of rotation gates in $\PREPARE$, $\epsilon_{\rm synth}$ is the synthesis error per rotation gate, and $N_{\rm QFT}$ is the number of approximate-QFT circuits used in the block encoding, each implemented with error $\epsilon_{\rm QFT}$.
\end{lemma}
\begin{proof}    
    The bound follows from the triangle inequality
    \begin{equation}
        \|H - H_\epsilon\|_\eta \leq \|H-H_\mu\|_\eta + \|H_\mu - H_\epsilon\|_\eta\,,
    \end{equation}
    together with a bound on the rotation-synthesis error in $\PREPARE$ obtained from the definition of the block encoding,
    \begin{equation}
        \left\| \frac{H_\mu-H_\epsilon}{\lambda}\right\|_\eta= \left\| (\bra{0}\otimes \unit) (U_{H_\mu}-U_{H_\epsilon})(\ket{0}\otimes \unit) \right\|_\eta \leq \left \|U_{H_\mu}-U_{H_\epsilon} \right\|_\eta \leq 2 \epsilon_{P} + \epsilon_S\,,
    \end{equation}
    where $\epsilon_P = \|\PREPARE_\mu - \PREPARE_\epsilon\|_\eta$ is the error in the $\PREPARE$ oracle and $\epsilon_S$ is the error in $\SELECT$. If $\epsilon_{\rm synth}$ is the synthesis error per rotation gate and $\PREPARE$ uses $R$ rotation gates, then $\|H_\mu -H_\epsilon \|_\eta \leq 2\lambda R\epsilon_{\rm synth}$. $\SELECT$, on the other hand, does not use individual rotations, rather it involves rotations from approximate QFT, and only for the dynamical-pion EFT; adding the error $\epsilon_{\rm QFT}$ from each of the $N_{\rm QFT}$ queries gives $\epsilon_{S} \leq \lambda N_{\rm QFT} \epsilon_{\rm QFT}$, and completes the proof.
\end{proof}

We use the approximate-QFT circuit in Ref.~\cite{Nam:2019sox} which, for an $n$-qubit circuit to error $\epsilon_{\rm QFT}$, uses $T_{\rm QFT}(n, \epsilon_{\rm QFT}) = \mathcal{O}(n \log^2(n/\epsilon_{\rm QFT}))$ T gates. When $\SUBPREPARE$ is not used, $H_\mu \to H$, implying $\epsilon_{\mu}=0$. We now apply this lemma to the three Hamiltonians considered in this work.

\begin{corollary}[Block-encoding error for pionless EFT]
\label{cor:be_error_pionless}
Let $H_{\slashed{\pi}}$ be the pionless-EFT Hamiltonian and $H_{\slashed{\pi}, \epsilon}$ be the approximate block-encoded Hamiltonian using the circuits in \cref{thm:BE_of_Hpionless_detailed}. No truncation or queries to $\SUBPREPARE$ are used, and \cref{lem:be_error} gives
\begin{equation}
    \epsilon_{\rm BE} \leq 2\lambda_{\slashed{\pi}} R_{\pislash} \,\epsilon_{\rm synth}\,,
\end{equation}
where $\lambda_{\slashed{\pi}}$ and $R_{\pislash}$ are given in \cref{thm:BE_of_Hpionless_detailed}.
\end{corollary}

\begin{corollary}[Block-encoding error for static-pion chiral EFT]
\label{cor:be_error_ope}
    Let $H_{{S\pi}}$ be the static-pion chiral-EFT Hamiltonian and $H_{{S\pi}, \epsilon}$ be the approximate block-encoded Hamiltonian using the circuits in \cref{thm:be_of_Hope_detailed}. Using \cref{thm:qrom_error_Hint} to bound $\epsilon_\mu$ and setting $\epsilon_{\rm QFT}=0$ in \cref{lem:be_error}, the block-encoding error is bounded by
    \begin{equation}
        \epsilon_{\rm BE} \leq 2 \lambda_{S\pi} R_{S\pi} \epsilon_{\rm synth} +  \eta\Big(36 \lambda_{G}^{r>0} + \frac{\lambda_{\widetilde G}^{r=0}}{8}\Big)2^{-\mu}\,,
    \end{equation}
    where $\lambda_{S\pi}, \lambda_{\rm int}^{r=0}, \lambda_{\rm int}^{r>0}$, and $R_{S\pi}$ are given in \cref{thm:be_of_Hope_detailed} and \cref{def:prep_ope_app}.
\end{corollary}
Reducing $\epsilon_\mu$, i.e., the error from the approximate coefficients loaded by $\SUBPREPARE$, is significantly more costly than reducing the rotation-synthesis error, so we allocate $99\%$ of the error budget $\epsilon_{\rm BE}$ to $\epsilon_{\mu}$ and $1\%$ to the total rotation-synthesis error; typical values of $\mu$ are $\sim 45$.

\begin{corollary}[Block-encoding error for dynamical-pion EFT]
\label{cor:be_error_dpi}
    Let $H_{D\pi}$ be the dynamical-pion EFT Hamiltonian and $H_{D\pi, \epsilon}$ be the approximate block-encoded Hamiltonian using the circuits in \cref{thm:BE_of_Hdpi_detailed}. Using \cref{lem:be_error}, the block-encoding error is bounded by
    \begin{equation}
        \epsilon_{\rm BE} \leq 2 \lambda_{D\pi} R_{D\pi} \epsilon_{\rm synth} + 6\lambda_{D\pi}L^3 \epsilon_{\rm QFT}\,,
    \end{equation}
    where $\lambda_{D\pi}$ and $R_{D\pi}$ are given in \cref{thm:BE_of_Hdpi_detailed}.
\end{corollary}
Because $R_{D\pi}=\mathcal{O}(1)$, while the block encoding uses $6L^3$ approximate QFTs, we allocate $99\%$ of the block-encoding error to $\epsilon_{\rm QFT}$ and $1\%$ to rotation synthesis in $\PREPARE$.

\subsection{Bosonic-truncation errors}
\label{ssec:boson_error_alloc}

The dynamical-pion Hamiltonian also incurs error from truncating the bosonic fields. We denote the truncated Hamiltonian by $H$ and the untruncated one by $H^{(\infty)}$ (for the pionless and static-pion EFTs, $H^{(\infty)} = H$). Unlike the block-encoding error, this error cannot be bounded in operator norm because the field operators are unbounded, so the difference between $H^{(\infty)}$ and $H$ has no finite norm. Instead, following Refs.~\cite{Jordan:2012xnu, Yang:2026zpa}, one can use the fact that a state with bounded energy has small support at large field values, and quantify the truncation error by an upper bound $\epsilon_{\rm cut}$ on the infidelity between a state and its truncated counterpart. This bound is stated in \cref{thm:boson_truncation_main_text} below. This state-level error enters the time-evolution, filtering, and phase-estimation bounds, as will be shown later.
\begin{restatable}[Boson-truncation error for dynamical-pion EFT]{theorem}{bosonTruncationError}
\label{thm:boson_truncation_main_text}
    Let $\ket{\psi_\eta}$ be any state with $\eta$ fermions such that $\langle H_{D\pi}^{(\infty)} \rangle_\eta  \equiv \langle \psi_\eta | H_{D\pi}^{(\infty)} | \psi_\eta \rangle \leq E$ and $\sket{\psi_{\eta, {\rm cut}}}$ be the associated state with bosonic-field values truncated in the ranges $\pi_I(\bm{x}) \in (-\pi_{\rm max}, \pi_{\rm max}]$ and $\Pi_I(\bm{x}) \in (-\Pi_{\rm max}, \Pi_{\rm max}]$. Then, to guarantee $1-|\langle \psi_\eta | \psi_{\eta,{\rm cut}}\rangle| \leq \epsilon_{\rm cut}$, it is sufficient to choose
\begin{align}
    \label{eq:pimax-bound}
   &\pi_{\rm max} \geq \left(\sqrt{\frac{3}{\epsilon_{\rm cut}}} + 1\right)\sqrt{\frac{1}{A}\left(E +8\eta |C| + 4\eta |C_{I^2}| + \frac{9 g_A}{\sqrt{2}f_\pi a_L}\sqrt{\eta}\xi \right)}\,,
    \\
    \label{eq:Pimax-bound}
    &\Pi_{\rm max} \geq \left(\sqrt{\frac{3}{\epsilon_{\rm cut}}} + 1\right)\sqrt{\frac{1}{B}\left(E +8\eta |C| + 4\eta |C_{I^2}| + \frac{9 g_A}{\sqrt{2}f_\pi a_L}\sqrt{\eta}\xi \right)}\,,
\end{align}
where
\begin{align}
\label{eq:A-def}
    &A = \frac{a_L^3 m_{\pi}^2}{2} - \frac{1}{2c a_Lf_\pi^2} - \frac{3g_A \sqrt{\eta}}{\sqrt{2}f_\pi a_L \xi}\,,
    \\
    &B = \frac{a_L^3}{2}-\frac{c a_L}{2f_\pi^2}\,,
    \label{eq:B-def}
\end{align}
for lattice spacing $a_L$ and positive constants $c$ and $\xi$ such that both $A$ and $B$ are positive. The parameters $c$ and $\xi$ are further tuned to minimize the scale factor of the dynamical-pion Hamiltonian block encoding.
\end{restatable}

\begin{proof}
    The complete proof is provided in App.~\ref{app:boson_truncation_bounds}.
\end{proof}

The above boson-truncation bounds scale as $\pi_{\rm max},\Pi_{\rm max} = \mathcal{O}(\sqrt{E/\epsilon} + \sqrt{\eta/\epsilon})$, which is asymptotically improved in system size $L$ compared to the bounds in Ref.~\cite{Watson:2023oov}, which require $\pi_{\rm max},\Pi_{\rm max} = \mathcal{O}(\sqrt{L^3E/\epsilon} + \sqrt{L^3\eta/\epsilon})$. In the energy-based bounds, $E$ usually includes the vacuum energy of the pion fields, which grows with the lattice volume. As discussed in App.~\ref{app:boson_truncation_bounds}, much of this contribution can be removed using the methods of Ref.~\cite{Yang:2026zpa}, so we take $E$ to be the nonrelativistic energy of the nucleus, measured relative to the pion vacuum.

The values of $\pi_{\rm max}$ and $\Pi_{\rm max}$ obtained from these bounds must be modified to ensure $n_b$ in \cref{eq:nb} is an integer. To do so, we choose to fix $\pi_{\rm max}$ to the smallest value satisfying the bound in \cref{eq:pimax-bound} and increase $\Pi_{\rm max}$, if needed, to satisfy the integer-valued condition on $n_b$ in addition to the bound on its value in \cref{eq:Pimax-bound}. Considering the scale factors of the boson-field dependent terms in the dynamical-pion Hamiltonian [see \cref{eq:all-scale-factors-dyn-pion}], the above choice results in the smallest scale factor, and therefore the smallest cost, across all parameter regimes.

To determine how one should account for $\epsilon_{\rm BE}$ and $\epsilon_{\rm cut}$ in the final algorithmic error budget, we first note that the scale factor grows as $\lambda_{D\pi} = \mathcal{O}(\pi_{\rm max}^2+\Pi_{\rm max}^2+\pi_{\rm max}\Pi_{\rm max})$, according to \cref{thm:BE_of_Hdynamical_main_text}. Therefore, the above error bounds on $\pi_{\rm max}$ and $\Pi_{\rm max}$ imply $\lambda_{D\pi} = \mathcal{O}(1/\epsilon_{\rm cut})$. The truncation error, hence, is the most expensive to reduce and should receive the largest fraction of the time-evolution and filtering budgets below. For the pionless and static-pion Hamiltonians, there is no bosonic truncation, so for those EFTs, $\epsilon_{\rm cut}$ will be set to zero.

Some care is needed when interpreting \cref{thm:boson_truncation_main_text} and propagating $\epsilon_{\rm cut}$ into the algorithmic error budgets. First note that the theorem does not bound the difference between the energies of $H^{(\infty)}$ and $H$. It only bounds the infidelity between the state $\sket{\psi_\eta}$ and the state $\sket{\psi_{\eta, \rm cut}}$, which is obtained from $\sket{\psi_\eta}$ by applying the cutoff projectors of \cref{thm:boson_truncation_main_text} and normalizing. We use this bound to choose the cutoffs, and then build---from the truncated and digitized operators in \cref{eq:boson_op_digitized}---the digitized Hamiltonian $H$ that is simulated. Truncating a state, however, is not the same as diagonalizing a truncated Hamiltonian, i.e., even if $\sket{\psi_\eta}$ is an eigenstate of $H^{(\infty)}$, $\sket{\psi_{\eta, \rm cut}}$ is in general not an exact eigenstate of $H$. Additionally, the projectors $P_\pi$ and $P_\Pi$ onto the truncated field and conjugate-momentum ranges do not commute, so there is no subspace on which both cutoffs hold exactly, and $H$ is not simply $H^{(\infty)}$ restricted to a given subspace. We, nonetheless, expect that the resulting mismatch between $\sket{\psi_{\eta, \rm cut}}$ and the corresponding eigenstate of $H$ to be $\mathcal{O}(\epsilon_{\rm cut})$ in infidelity. 

We therefore proceed as follows. For time evolution and state preparation, we propagate the infidelity $\epsilon_{\rm cut}$ into the error of the evolved or prepared state, and assume that the true truncation error is of the same order. For energy estimation, we instead assume that the error in the energy from truncation is $\mathcal{O}(\epsilon_{\rm cut})$ in units of some target energy scale. Since the energy-based bounds of \cref{thm:boson_truncation_main_text} are expected to be loose~\cite{Tong:2021rfv}, we expect our resource estimates to remain conservative under these assumptions. Further details are given in App.~\ref{app:boson_truncation_bounds}.

\subsection{Time-evolution error analysis}

Our algorithms implement time evolution with GQSP~\cite{Motlagh:2023oqc}, using a degree-$d$ polynomial approximation, as described in \cref{ssec:alg_review}. The errors contributing to the total simulation error arise from finite-degree polynomial approximation, approximate block encoding, and boson truncation. The dependence of the time-evolution error bound on the various sources are summarized in the following lemma.

\begin{restatable}{lemma}{simError}
\label{lemma:sim_error}
    Let $\ket{\psi}$ be a state with $\eta$ nucleons and $\ket{\psi_{\rm cut}}$ the associated state with truncated boson fields, with its phase fixed such that $\langle \psi | \psi_{\rm cut}\rangle \geq 0$, and let $1-|\langle \psi|\psi_{\rm cut}\rangle| \leq \epsilon_{\rm cut}$. Further, let $H$ be the dynamical-pion Hamiltonian with truncated pion and conjugate-pion fields acting on the truncated Hilbert space (and extended to the full Hilbert space trivially by setting it to zero on the complement).
    Also let $H_\epsilon$ be the Hermitian operator that is block encoded by our circuits, which conserves the nucleon number, satisfies $\|H_\epsilon\|_\eta \leq \lambda$, and approximates $H$ with error $\epsilon_{\rm BE} = \|H-H_{\epsilon}\|_\eta$. Finally, let $p_d(x)$ be the degree-$d$ Jacobi-Anger expansion of $e^{-i\lambda t x}$ and let $\epsilon_d$ be an upper bound on its truncation error, $\max_{x\in[-1,1]}|e^{-i\lambda t x}-p_d(x)| \leq \epsilon_d$. If $\widetilde p_d = p_d/(1+\epsilon_d)$ is the rescaled, GQSP-implementable polynomial, the simulation error is bounded by
\begin{equation}
\label{eq:err_sim_bound}
    \epsilon_{\rm sim} = \|e^{-i tH}\ket{\psi} - \widetilde p_d(H_\epsilon / \lambda)\ket{\psi_{\rm cut}}\| \leq \sqrt{2\epsilon_{\rm cut}} + 2\epsilon_d + t\epsilon_{\rm BE}\,.
\end{equation}
\end{restatable}
\begin{proof}
    The proof is presented in App.~\ref{app:error_prop}.
\end{proof}

The error allocation for each Hamiltonian is given in \cref{tab:err_alloc_sim}.
For the pionless and static-pion Hamiltonians, $\epsilon_{\rm cut}=0$. 
Then because the number of queries to $W_H$ scales as $\widetilde{\mathcal{O}}\left(\lambda t +\log (1/\epsilon_d)\right)$, the cost is minimized by choosing $\epsilon_d \ll t \epsilon_{\rm BE}$.
For the dynamical-pion Hamiltonian, the cost is minimized by allocating the majority of the error budget to boson-truncation error $\epsilon_{\rm cut}$.
Once $\epsilon_d$ is specified, the degree $d$ is given by \cref{lemma:cost_of_sim_gqsp}.
\begin{table}[]
    \centering
    \begin{tabular}{lccc}
        \toprule
        EFT & $\sqrt{2\epsilon_{\rm cut}}$ & 
        $2\epsilon_d$
        & $t \epsilon_{\rm BE}$
        \\
        \midrule
         Pionless &--& $0.05 \epsilon_{\rm sim}$ & $0.95\epsilon_{\rm sim}$
         \\
         Static pion &--& $0.05 \epsilon_{\rm sim}$ & $0.95\epsilon_{\rm sim}$
         \\
         Dynamical pion & $0.75\epsilon_{\rm sim}$ & $0.05\epsilon_{\rm sim}$ & $0.20\epsilon_{\rm sim}$
         \\
         \bottomrule
    \end{tabular}
    \caption{Our chosen distribution of time-evolution error $\epsilon_{\rm sim}$ between different sources in \cref{eq:err_sim_bound}. The allocation of $\epsilon_{\rm BE}$ among different sources is given in \cref{ssec:be_error_alloc}. Our choice is informed by the scaling of the cost with each type of error, as discussed in the text.}
    \label{tab:err_alloc_sim}
\end{table}
%

\subsection{Eigenstate-filtering error analysis}

Recall from \cref{ssec:alg_review} that the eigenstate-filtering algorithm assumes access to a circuit $U_I$ that prepares an initial state $\sket{\psi_{\rm ini}}$ with overlap $|\langle {\psi_{\rm ini}} \sket{E_{0}}| \geq \gamma > 0$, and to parameters $\mufilt$ and $\Delta$ such that $E_0 \leq \mufilt - \Delta/2 < \mufilt+\Delta/2 \leq E_1$. The filter is a polynomial $\widetilde{P}_{< \mufilt}$ of degree ${\mathcal{O}}\left(\frac{\lambda}{\Delta}\log(\frac{1}{\gamma\epsilon})\right)$ that approximates the ideal filter $\unit- \Theta(H-\mufilt)$. The resulting filtered stated state has at least fidelity $1-\epsilon$ to the ground state. The total error in the state prepared via eigenstate filtering has two sources: the error from approximating the filter with a finite-degree polynomial, and the error arising because the algorithm prepares the ground state of the block-encoded Hamiltonian, which itself is approximate. The total error can be bounded analogously to the time-evolution case, as stated in the following lemma.

\begin{restatable}{lemma}{filtError}
\label{lemma:error_filtering}
    Let $\ket{\psi}$ be a state with $\eta$ nucleons satisfying $|\langle \psi|E_0\rangle| \geq \gamma$ for some $\gamma>0$, and let $\ket{\psi_{\rm cut}}$ be the associated state with truncated boson fields, satisfying $1-|\langle \psi|\psi_{\rm cut}\rangle| \leq \epsilon_{\rm cut}$ (with the global phase of $\ket{\psi_{\rm cut}}$ chosen such that $\langle\psi|\psi_{\rm cut}\rangle\geq 0$). Further, let $H$ denote the Hamiltonian with truncated boson fields as in \cref{lemma:sim_error}, with nondegenerate ground state $\ket{E_0}$ in the $\eta$-nucleon sector of the truncated Hilbert space, and let $\mufilt$ and $\Delta$ satisfy $E_0 \leq \mufilt - \Delta/2 < \mufilt + \Delta/2 \leq E_1$. Also, let $H_\epsilon$ be the approximately block-encoded Hamiltonian of \cref{lemma:sim_error} with scale factor $\lambda$ and $\epsilon_{\rm BE} = \|H-H_\epsilon\|_\eta < \Delta/2$. Denote by $P_{<\mufilt}(X/\lambda)$ the projector onto the eigenstates of $X$ (for $X \in \{ H, H_\epsilon\}$) with eigenvalues below $\mufilt$. If $\widetilde P_{<\mufilt}(H_\epsilon/\lambda)$ is the polynomial approximation to the exact projector in \cref{thm:cost_filt_qsvt}, constructed with parameters $\mufilt$ and $\widetilde \Delta = \Delta-2\epsilon_{\rm BE}$, then all eigenvalues of $H_\epsilon$ in the $\eta$-nucleon sector lie at least $\widetilde\Delta/2$ away from $\mufilt$ and one is guaranteed to prepare the ground state of $H_{\epsilon}$, with a filtering error that is bounded by
    \begin{equation}
    \label{eq:err_bound_filt}
        \epsilon_{\rm fil} = \|P_{<\mufilt}(H/\lambda)\ket{\psi} - \widetilde P_{<\mufilt}(H_\epsilon/ \lambda)\ket{\psi_{\rm cut}}\| \leq \sqrt{2\epsilon_{\rm cut}} + \epsilon_{\rm poly} + \frac{\epsilon_{\rm BE}}{\Delta - \epsilon_{\rm BE}}\,,
    \end{equation}
    where
    \begin{equation}
        \epsilon_{\rm poly} = \|P_{<\mufilt}(H_\epsilon/\lambda)- \widetilde{P}_{< \mufilt}(H_\epsilon/\lambda)\|_\eta\leq \epsilon_{\rm sgn}/2\,,
    \end{equation}
    with $\epsilon_{\rm sgn}$ being the accuracy of the sign-function polynomial in \cref{thm:cost_filt_qsvt}.
\end{restatable}
\begin{proof}
    The proof is presented in App.~\ref{app:error_prop}.
\end{proof}

The error allocation for each nuclear-EFT Hamiltonian is given in \cref{tab:err_alloc_filt}. The polynomial degree (and the number of queries to the block encoding) used to guarantee a polynomial-approximation error $\epsilon_{\rm poly}$ is given in \cref{thm:cost_filt_qsvt}, and scales as $\mathcal{O}(\lambda \widetilde \Delta^{-1} \log(1/\epsilon_{\rm poly}))$. For the pionless and static-pion Hamiltonians, we split $\epsilon_{\rm fil}$ evenly between the two sources: \cref{thm:cost_filt_qsvt} requires $\epsilon_{\rm sgn} \leq 0.1$, so $\epsilon_{\rm poly} \leq \epsilon_{\rm sgn}/2$ can be at most $\epsilon_{\rm fil}/2$ for $\epsilon_{\rm fil} = 0.1$.
For the dynamical-pion Hamiltonian, after allocating $\epsilon_{\rm cut}$, more of the remaining budget is given to $\epsilon_{\rm BE}$ than the other EFTs. The reason is that the approximate-QFT circuit contributes to $\epsilon_{\rm BE}$ and is the dominant block-encoding cost.
\begin{table}[]
    \centering
    \begin{tabular}{lccc}
        \toprule
        EFT & $\sqrt{2\epsilon_{\rm cut}}$ & $\epsilon_{\rm poly}$ & $\epsilon_{\rm BE} / (\Delta-\epsilon_{\rm BE})$
        \\
        \midrule
         Pionless &--& $0.5 \epsilon_{\rm fil}$ & $0.5\epsilon_{\rm fil}$
         \\
         Static pion &--& $0.5 \epsilon_{\rm fil}$ & $0.5\epsilon_{\rm fil}$
         \\
         Dynamical pion & $0.75\epsilon_{\rm fil}$ & $0.05\epsilon_{\rm fil}$ & $0.20\epsilon_{\rm fil}$
         \\
         \bottomrule
    \end{tabular}
    \caption{Our chosen distribution of eigenstate-filtering error $\epsilon_{\rm fil}$ between different sources in \cref{eq:err_bound_filt}. The allocation of $\epsilon_{\rm BE}$ among different sources is given in \cref{ssec:be_error_alloc}. Our choice is informed by the scaling of the cost with each type of error, as discussed in the text.}
    \label{tab:err_alloc_filt}
\end{table}
%

\subsection{Phase-estimation error analysis}
\label{ssec:phase_estimation_error_main_text}
Phase estimation of the walk operator uses $m$ ancillary qubits to obtain an approximate measurement of the phase $\phi = \arccos(E/\lambda)$, as described in \cref{ssec:alg_review}. Our goal is to bound the total error $\Delta E$ in the estimated energy relative to the corresponding eigenvalue of the untruncated Hamiltonian $H^{(\infty)}$. There are four sources of error. The phase estimation error $\epsilon_{\rm PEA}$ from the finite-precision measurement of $\phi$; the error $\epsilon_{\rm BE}$ from the approximate block-encoded Hamiltonian which shifts the eigenvalues; the error $\epsilon^{\rm QFT}_{\rm PEA}$ in the approximate QFT at the end of the phase-estimation circuit; and the shift $\delta_{\rm cut}$ between the eigenvalues of $H$ and those of the truncated and digitized Hamiltonian $H$. The first three are bounded rigorously, while $\delta_{\rm cut}$ enters as an assumption, as discussed in \cref{ssec:boson_error_alloc}. For the pionless and static-pion EFTs, $H^{\infty}=H$ and $\delta_{\rm cut}=0$. The total error is bounded in the following lemma.
\begin{restatable}{lemma}{qpeErrorWalkOp}
    Let $H^{(\infty)}$ be the Hamiltonian with untruncated boson fields, with eigenvalues $E_n^{(\infty)}$ in the $\eta$-nucleon sector, and let $H$ be the truncated and digitized Hamiltonian, with eigenvalues $E_{n}$, such that $|E_n^{(\infty)} - E_{n}| \leq \delta_{\rm cut}$. Further, let $H_\epsilon$ be the approximately block-encoded Hamiltonian with eigenvalues $E_{\epsilon,n}$ and with error $\epsilon_{\rm BE} = \|H-H_{\epsilon}\|_\eta$, and $W_{H_\epsilon}$ be the qubitized walk operator of $H_\epsilon$ with scale factor $\lambda$, and eigenphases $e^{\pm i \arccos(E_n/\lambda)}$. If $\epsilon_{\rm PEA}$ is the root-mean-square error in the measured phase $\phi = \arccos(E_n/\lambda)$ and $\epsilon^{\rm QFT}_{\rm PEA}$ is the error in the QFT circuit used at the end of the phase-estimation procedure, then for an outcome associated with eigenvalue $E_{\epsilon,n}$, the root-mean-square error $\Delta E$ of the energy estimate relative to $E_n^{(\infty)}$ is bounded by
    \begin{equation}
    \label{eq:err_bound_qpe}
        \Delta E \leq \sqrt{(\lambda\epsilon_{\rm PEA})^2 + (\epsilon_{\rm BE} + \lambda \pi \epsilon^{\rm QFT}_{\rm PEA}
        + \delta_{\rm cut})^2}\,.
    \end{equation}
\end{restatable}
\begin{proof}
    The proof is presented in App.~\ref{app:error_prop}.
\end{proof}

As discussed in \cref{ssec:boson_error_alloc}, we do not bound $\delta_{\rm cut}$ rigorously. We instead assume $\delta_{\rm cut} = c_{\rm cut} \epsilon_{\rm cut} \mathcal{E}$, with $\mathcal{E}$ an energy scale independent of $\lambda$ and $c_{\rm cut}$ is an $\mathcal{O}(1)$ constant. This accounts for the contribution of the boson truncation to $\Delta E$, but it can also affect the probability of obtaining the outcome associated with the target eigenvalue. If the overlap $\gamma$ of the initial state with the target eigenstate is known for the truncated, digitized Hamiltonian $H$, no correction is needed. If $\gamma$ is instead obtained from the untruncated theory, the success probability $\gamma^2$ is bounded from below by $\gamma^2 - \mathcal{O}(\sqrt{\epsilon_{\rm cut}})$. Details are given in App.~\ref{app:error_prop}.

Our chosen allocation of the phase-estimation error $\Delta E$ among its sources for each Hamiltonian is given in \cref{tab:err_alloc_qpe}. Because the inverse QFT is performed immediately before a measurement, one can use a semi-classical implementation~\cite{Griffiths:1995mz, Babbush:2018ywg}, which uses only $m-1$ rotation gates, where $m = \mathcal{O}\left(\log(1/\epsilon_{\rm PEA})\right)$. Because these rotations can be synthesized to precision $\epsilon$ using only $\mathcal{O}(m\log(m/\epsilon))$ T gates, they can be approximated to precision far below the other error sources for negligible additional cost; hence we set $\epsilon^{\rm QFT}_{\rm PEA} \approx 0$.

For the pionless and static-pion Hamiltonians, the number of queries to $W_H$ scales as $\mathcal{O}(1/\epsilon_{\rm PEA})$, so $\epsilon_{\rm PEA}$ is the most expensive error to reduce and we allocate to it the majority of the error budget; the number of queries is given by \cref{lemma:cost_qpe}. Once $\epsilon_{\rm PEA}$ is specified, the number of queries to $W_H$ is chosen according to \cref{lemma:cost_qpe}. For the dynamical-pion Hamiltonian, we set $c_{\rm cut} = 1$ and the energy scale $\mathcal{E}$ to be the pion mass, $\mathcal{E} = 140$ MeV, as done in Ref.~\cite{Watson:2023oov}. In this case, reducing the cost favors a more balanced split between boson-truncation error $\delta_{\rm cut}$ and phase-estimation error $\epsilon_{\rm PEA}$. We give $35\%$ of $\Delta E^2$ to the phase readout and split the remaining systematic error with $99\%$ to $\delta_{\rm cut}$ and $1\%$ to $\epsilon_{\rm BE}$, since the cost depends on $\epsilon_{\rm BE}$ only logarithmically. 
\begin{table}[t]
\setlength{\tabcolsep}{10pt}
\renewcommand{\arraystretch}{1.4}
    \centering
    \begin{tabular}{lcccc}
        \toprule
        EFT & $\lambda \epsilon_{\rm PEA}$ & $\epsilon_{\rm BE}$ & $\lambda \pi \epsilon^{\rm QFT}_{\rm PEA}$ & $\delta_{\rm cut}$
        \\
        \midrule
        Pionless       & $\sqrt{0.99}\Delta E$ & $\sqrt{0.01}\Delta E$ & -- & --
        \\
        Static pion    & $\sqrt{0.99}\Delta E$ & $\sqrt{0.01}\Delta E$ & -- & --
        \\
        Dynamical pion & $\sqrt{0.35}\,\Delta E$ & $0.01\sqrt{0.65}\,\Delta E$ & 0 & $0.99\sqrt{0.65}\,\Delta E$
        \\
        \bottomrule
    \end{tabular}
    \caption{Our distribution of the quantum-phase-estimation error $\Delta E$ among the different sources in \cref{eq:err_bound_qpe}.
    The allocation of the different error sources contributing to $\epsilon_{\rm BE}$ is given in \cref{ssec:be_error_alloc}. Our choice is informed by the scaling of the cost with each type of error, as discussed in the text.}
    \label{tab:err_alloc_qpe}
\end{table}
%

\section{Resource estimates and comparisons}
\label{sec:resource_estimates}

In this section, we present quantitative resource estimates for time evolution, phase estimation, and eigenstate filtering with the pionless, static-pion, and dynamical-pion Hamiltonians, using the block-encoding circuits developed in the previous sections, and compare with existing results in the literature where possible. Example physical systems and their costs for time evolution are shown in \cref{tab:what_can_we_simulate}. When studying the dependence on system size $L$, we target the $^{40}$Ar nucleus and fix $\eta=40$; when studying dependence on particle number $\eta$, we fix $L=8$. All pionless-EFT results use $a_L = 1.4$ fm, with low-energy constants given in \cref{tab:param_vals_pionless}; the static-pion and dynamical-pion EFTs use $a_L=1.97$ fm, with low-energy constants given in \cref{tab:param_vals_ope}.

\begin{figure}[t!]
    \centering
    \includegraphics[width=\textwidth]{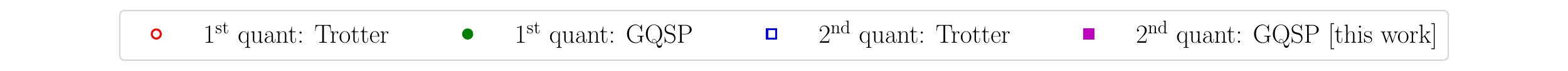}\\[2pt]
    \includegraphics[width=0.48\linewidth]{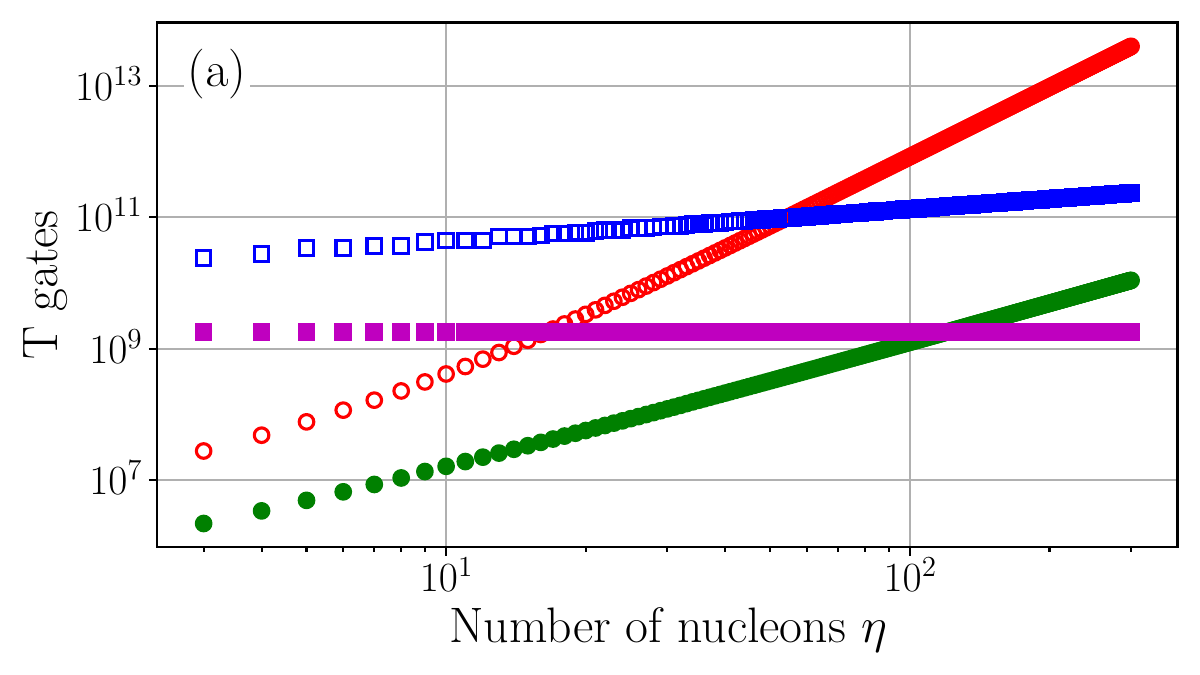}
    \includegraphics[width=0.48\linewidth]{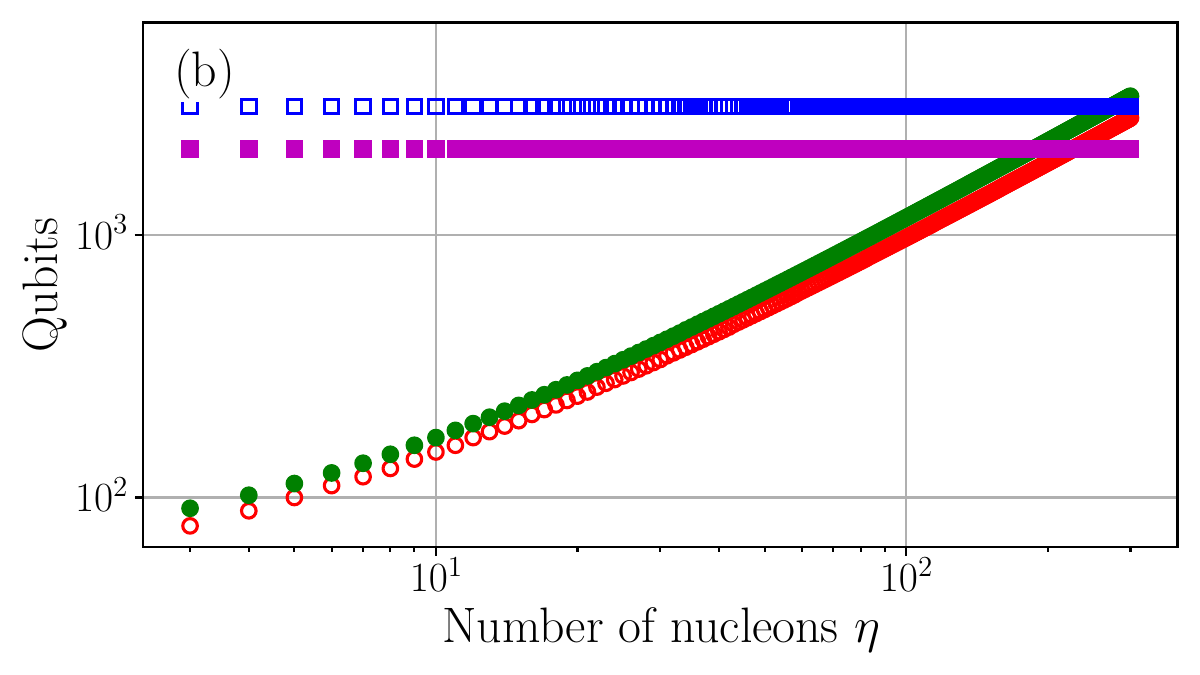}
    \includegraphics[width=0.48\linewidth]{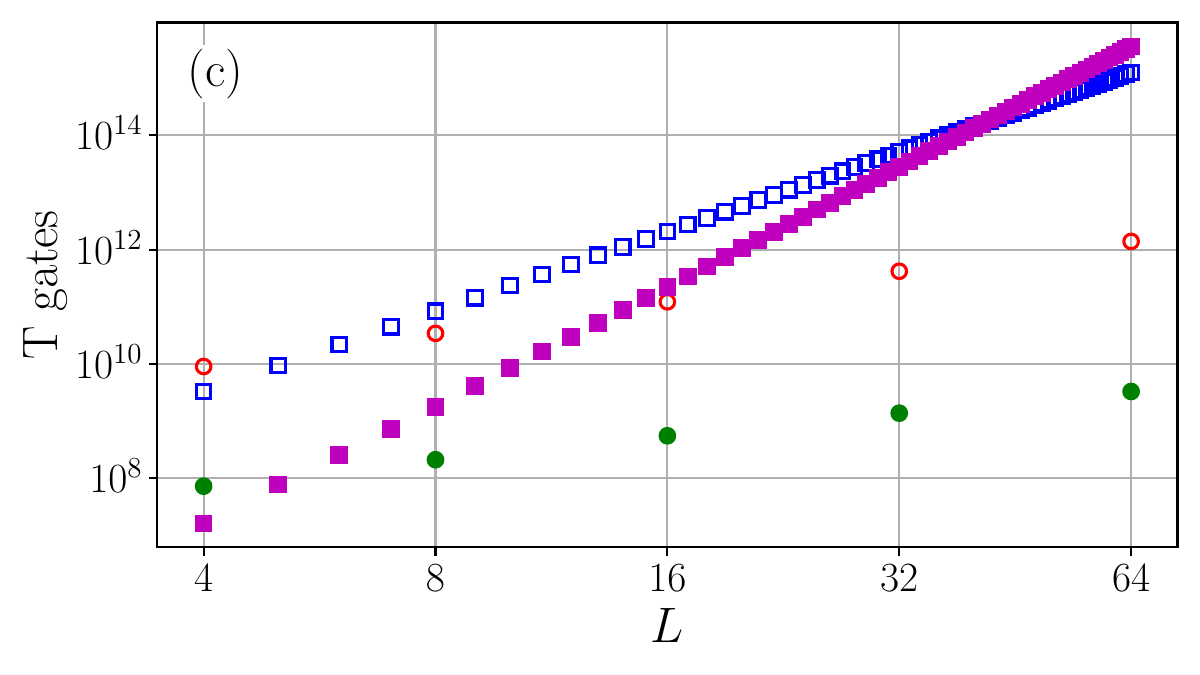}
    \includegraphics[width=0.48\linewidth]{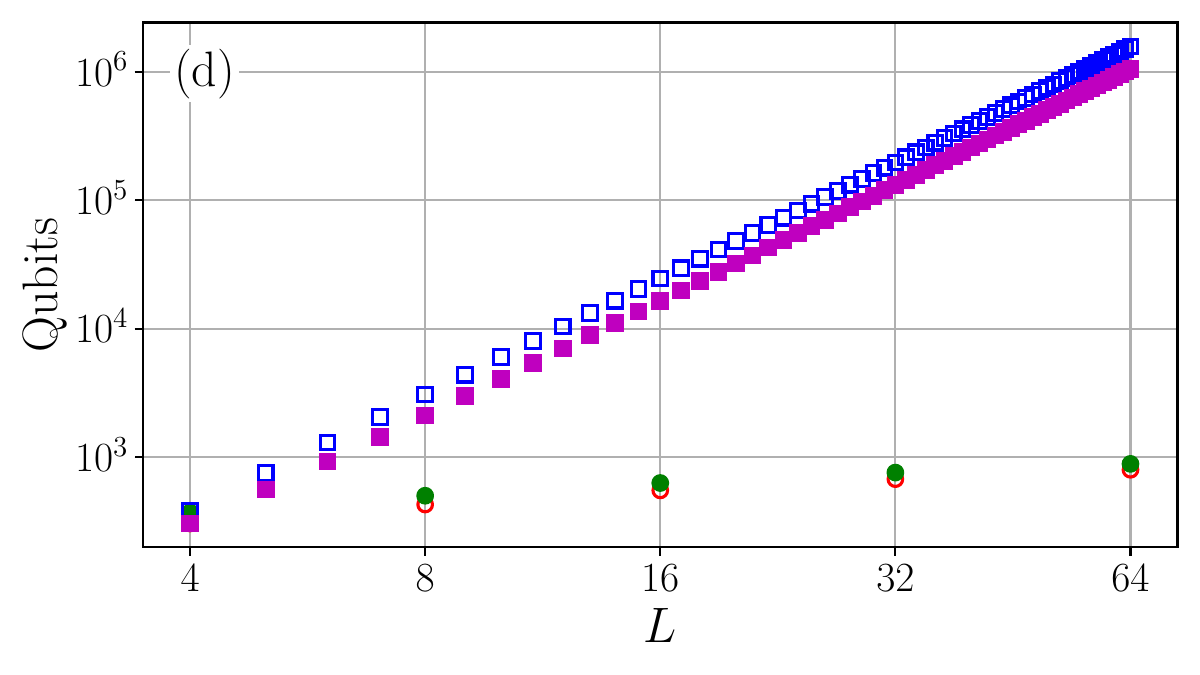}
    \caption{Resources to simulate evolution for time $T_{\rm cross}$ to error $\epsilon_{\rm sim} = 0.1$ for the pionless EFT with $a_L = 1.4$ fm. First-quantized results are from Ref.~\cite{Spagnoli:2025xvk}, second-quantized Trotter from Ref.~\cite{Watson:2023oov}, and second-quantized GQSP from this work. (a,b) Number of T gates and total qubit count as a function of particle number $\eta$ with fixed $L=8$. (c,d) Same but as a function of $L$ with fixed $\eta=40$.}
    \label{fig:time_evolution_pionless}
\end{figure}

First, we consider time evolution. We set the evolution time to the crossing time $T_{\rm cross} = a_L L\sqrt{M_N/(2E_{\rm kin})}$, i.e., the typical time scale for a nucleon with kinetic energy $E_{\rm kin}$ to cross the lattice. Following Ref.~\cite{Watson:2023oov}, we fix $E_{\rm kin}=10$~MeV and set the time-evolution error to $\epsilon_{\rm sim}=0.1$. Note that $T_{\rm cross}\sim L$, which adds powers of $L$ to the cost when studying $L$ dependence.

To start, we compare the pionless-EFT time-evolution resource estimates of this work with those of Ref.~\cite{Watson:2023oov} which considered Trotter methods in second quantization, and of Ref.~\cite{Spagnoli:2025xvk} which considered Trotter and GQSP methods in first quantization. Qualitatively, at fixed simulation time and precision, $p$th-order (with even $p$) Trotter- and GQSP-based methods in first quantization have T-gate costs scaling as $\widetilde{\mathcal{O}}(\eta^{1+1/{p}}(\eta^2+ \log L)\log(\eta L))$ and $\widetilde{\mathcal{O}}(\eta^2 \log L)$, respectively. Compared to Trotter- and GQSP-based second-quantized methods (see \cref{tab:asymptotics}), the first-quantized scaling is, therefore, exponentially improved with volume and polynomially worsened with particle number $\eta$.

To determine the $\eta$ crossover-point at which the first-quantized gate cost exceeds the second-quantized cost, we plot the T-gate and qubit counts as a function of $\eta$ in \cref{fig:time_evolution_pionless}(a,b) at fixed system size $L=8$. The GQSP-based first-quantized approach uses the fewest T gates until $\eta \approx 120$, at which point our second-quantized GQSP approach becomes cheaper, albeit using more qubits. Because the $\eta$ crossover point will increase exponentially with system size, first-quantized GQSP-based approaches are best suited for all but the densest systems. Qubit counts behave similarly: up to additive logarithmic corrections, the first- and second-quantized approaches use $\widetilde{\mathcal{O}}(\eta \log L)$ and $\widetilde{\mathcal{O}}(L^3)$ qubits, respectively. \Cref{fig:time_evolution_pionless}(c,d) shows the T-gate and qubit counts as a function of system size $L$ at fixed $\eta=40$. Because the crossing time $T_{\rm cross}\propto L$, the T gate counts of the first-quantized methods grow linearly with $L$ for GQSP and slightly faster for Trotter; at fixed evolution time the growth would instead be logarithmic in $L$. On small lattices with $L\lesssim5$, our second-quantized GQSP approach requires the fewest T gates compared to the Trotter and first-quantized QSP approaches, since the steeper $\mathcal{O}(L^6)$ scaling also means its cost decreases more rapidly as $L$ is reduced. Qubit counts, on the other hand, are minimized in first quantization, which uses exponentially fewer qubits in $L$ than the second-quantized methods, making the large-volume limit comparatively cheap.

We now turn to the static- and dynamical-pion chiral EFTs, for which only second-quantized approaches have been studied: Trotter in Ref.~\cite{Watson:2023oov} and GQSP in this work. We discuss the static-pion case first, then turn to the dynamical-pion case. For completeness, we also include the pionless EFT to demonstrates the cost increase due to using more complicated chiral EFTs over the simpler pionless EFT.

\begin{figure}[t!]
    \centering
    \includegraphics[width=\textwidth]{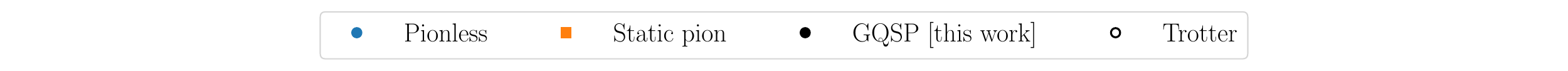}
    \includegraphics[width=0.48\linewidth]{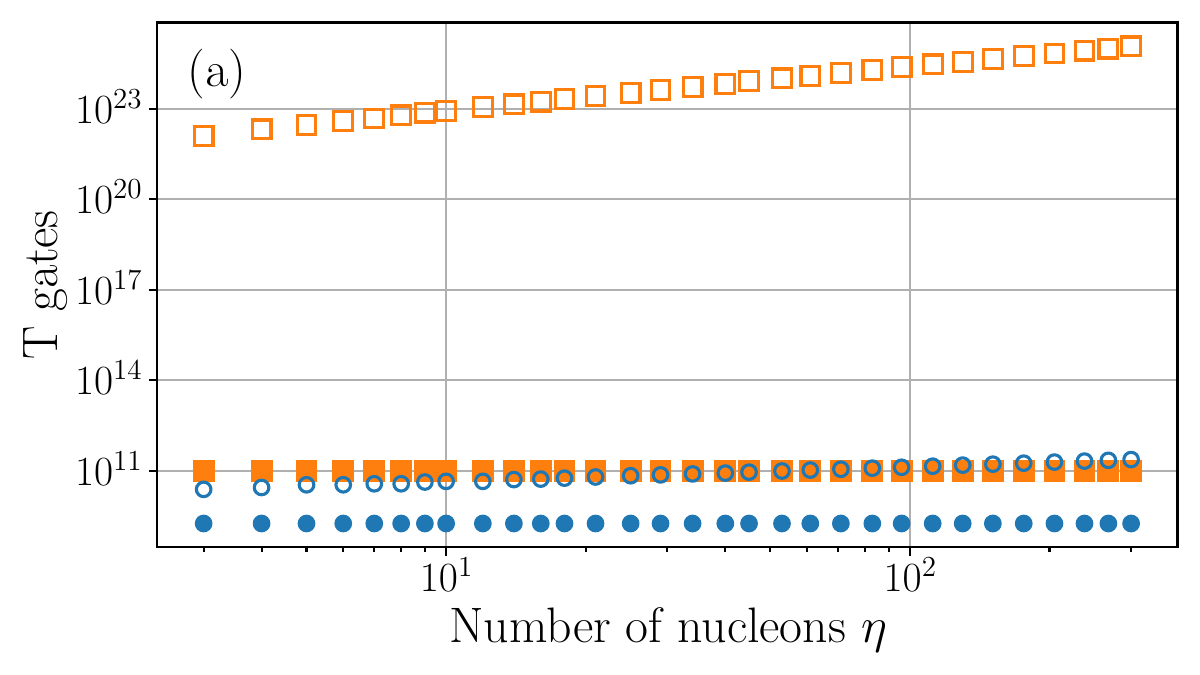}
    \includegraphics[width=0.48\linewidth]{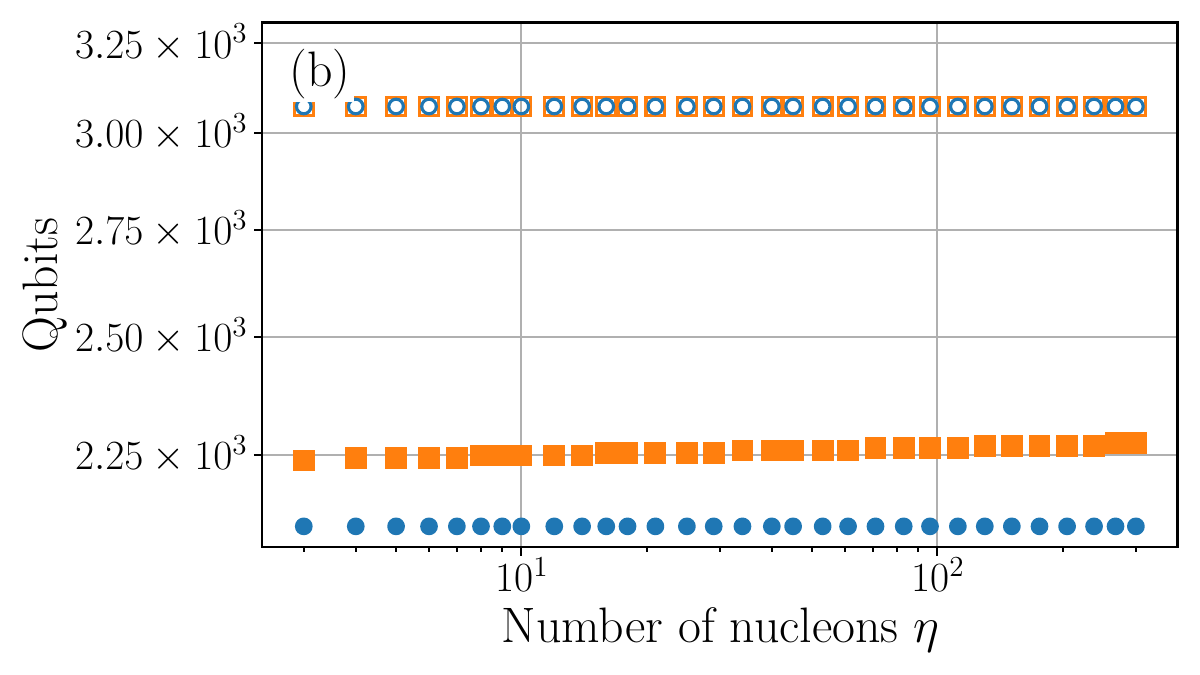}
    \includegraphics[width=0.48\linewidth]{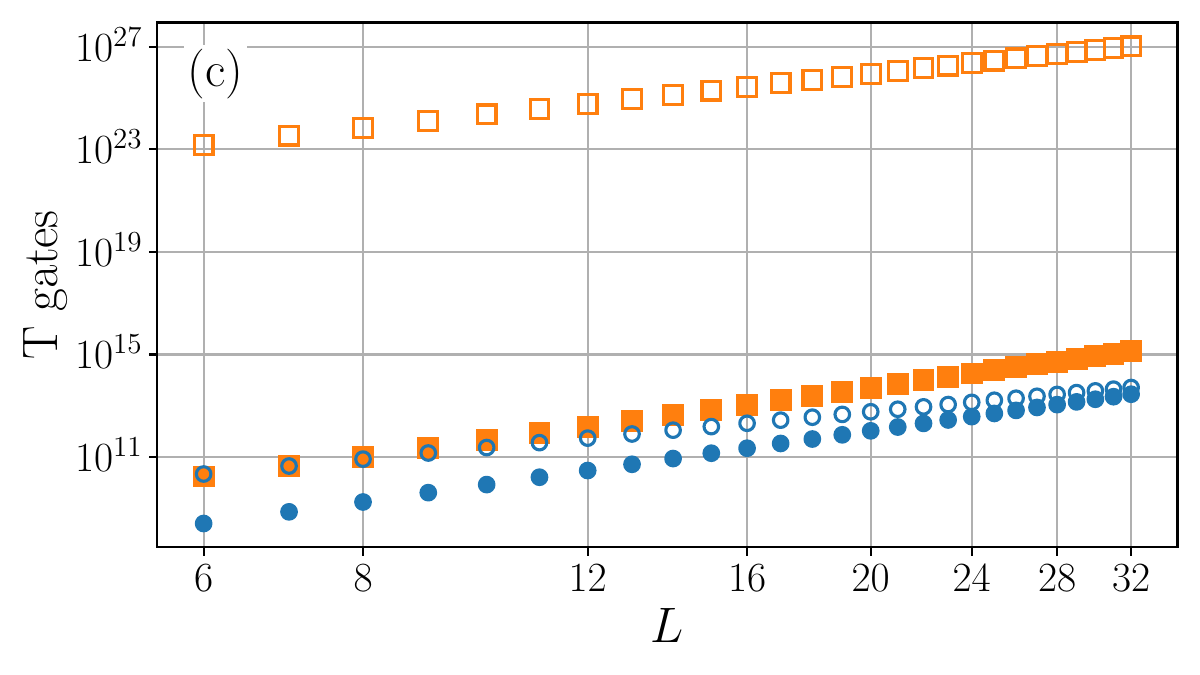}
    \includegraphics[width=0.48\linewidth]{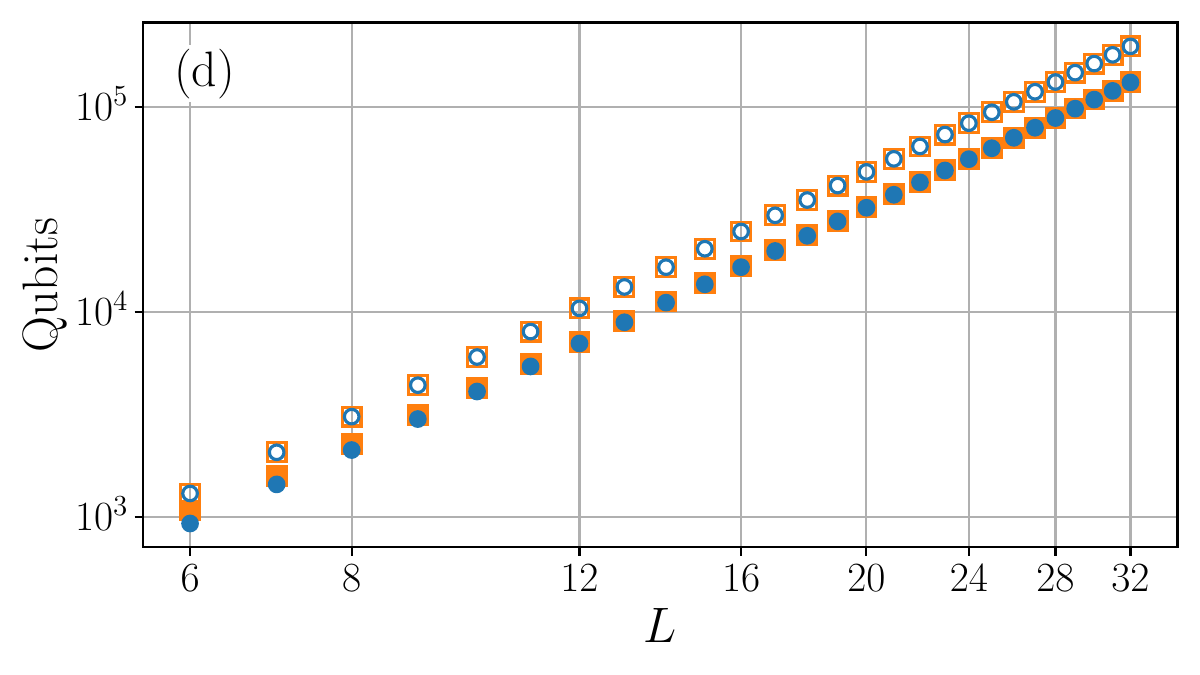}
    \caption{(a) Number of T gates to simulate evolution for time $T_{\rm cross}$ to error $\epsilon_{\rm sim} = 0.1$ as a function of particle number $\eta$ with fixed $L = 8$. Pionless EFT uses $a_L = 1.4$ fm and static-pion chiral EFT $a_L = 1.97$ fm. Trotter results are from Ref.~\cite{Watson:2023oov} and GQSP results from this work. (b) Same as (a) but showing total qubit count. (c,d) Same as (a,b) but shown as a function of $L$ at fixed $\eta = 40$.
    }
    \label{fig:second_quantized_sim_ope_gqsp_trotter}
\end{figure}

\Cref{fig:second_quantized_sim_ope_gqsp_trotter} shows the T-gate and qubit counts for simulating the pionless and static-pion Hamiltonians in second quantization using the Trotter methods of Ref.~\cite{Watson:2023oov} and the GQSP methods of this work, as a function of particle number $\eta$ at fixed $L=8$ in panels (a,b), and as a function of system size $L$ at fixed $\eta=40$ in panels (c,d). At fixed $L=8$, our GQSP T-gate and qubit counts are independent of $\eta$ for the pionless EFT and grow only as $\mathcal{O}(\log\eta)$ for the static-pion EFT, whereas the Trotter T-gate counts grow with $\eta$ at fixed qubit count. At fixed $\eta=40$, our methods offer moderate improvements for the pionless case which decrease with increasing system size $L$; the T-gate crossover is near $L \approx 40$ (see \cref{fig:time_evolution_pionless})
and moves to larger $L$ with increasing $\eta$, as seen from the asymptotics in \cref{tab:asymptotics}. Despite the ancillary qubits required for the block encoding, our approach uses fewer total qubits. The reason is that we use the Jordan-Wigner fermionic mapping while Ref.~\cite{Watson:2023oov} used the local Verstraete-Cirac encoding, which uses $50\%$ more qubits per lattice site.

\begin{figure}[t!]
    \centering
    \includegraphics[width=\textwidth]{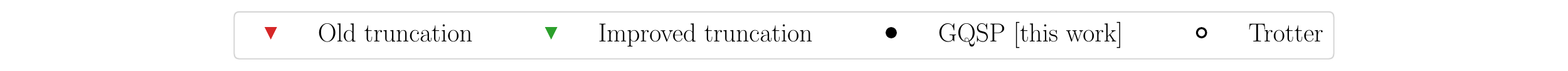}\\[2pt]
    \includegraphics[width=0.48\linewidth]{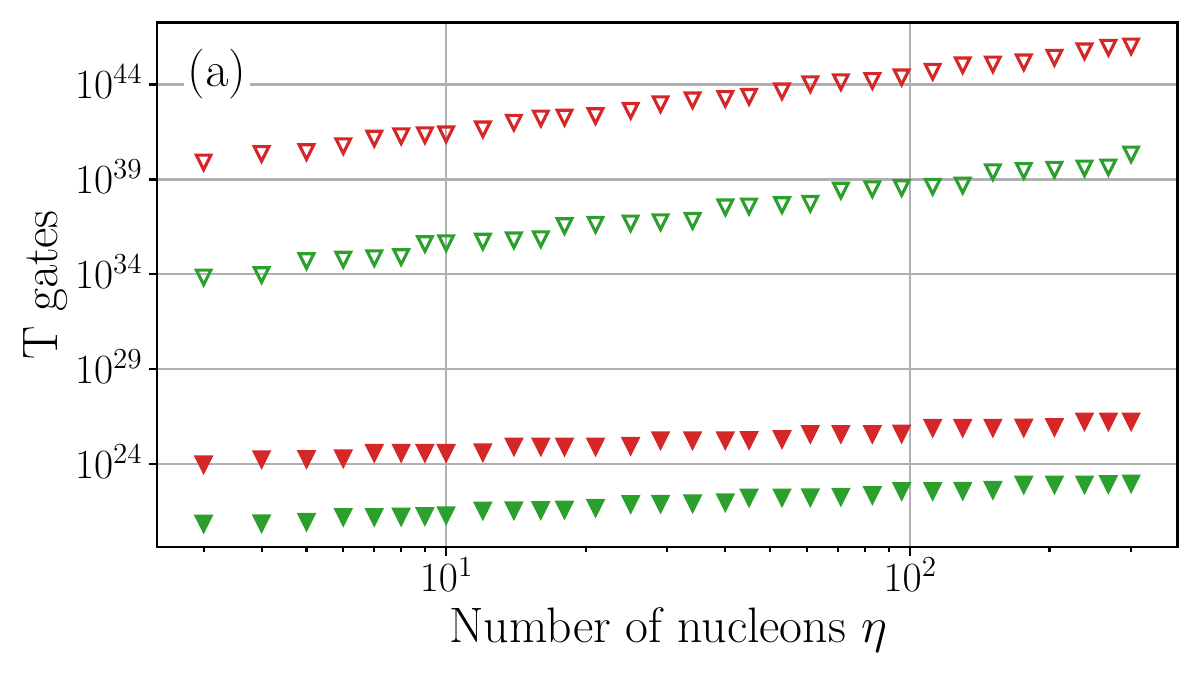}
    \includegraphics[width=0.48\linewidth]{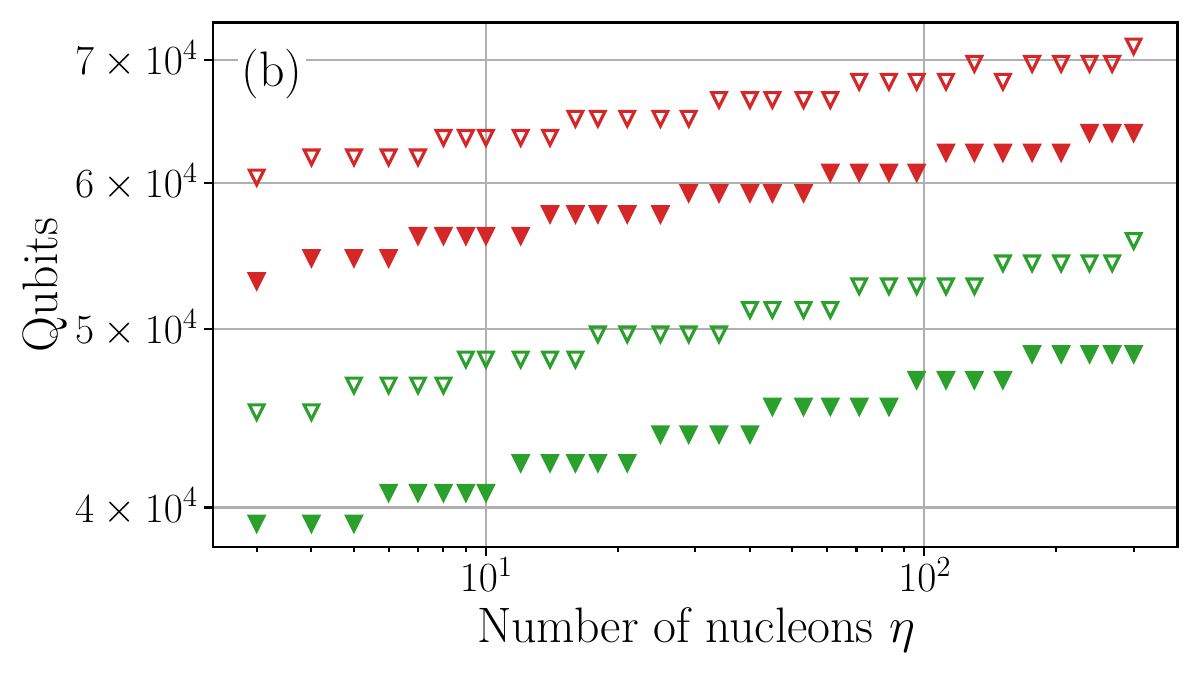}
    \includegraphics[width=0.48\linewidth]{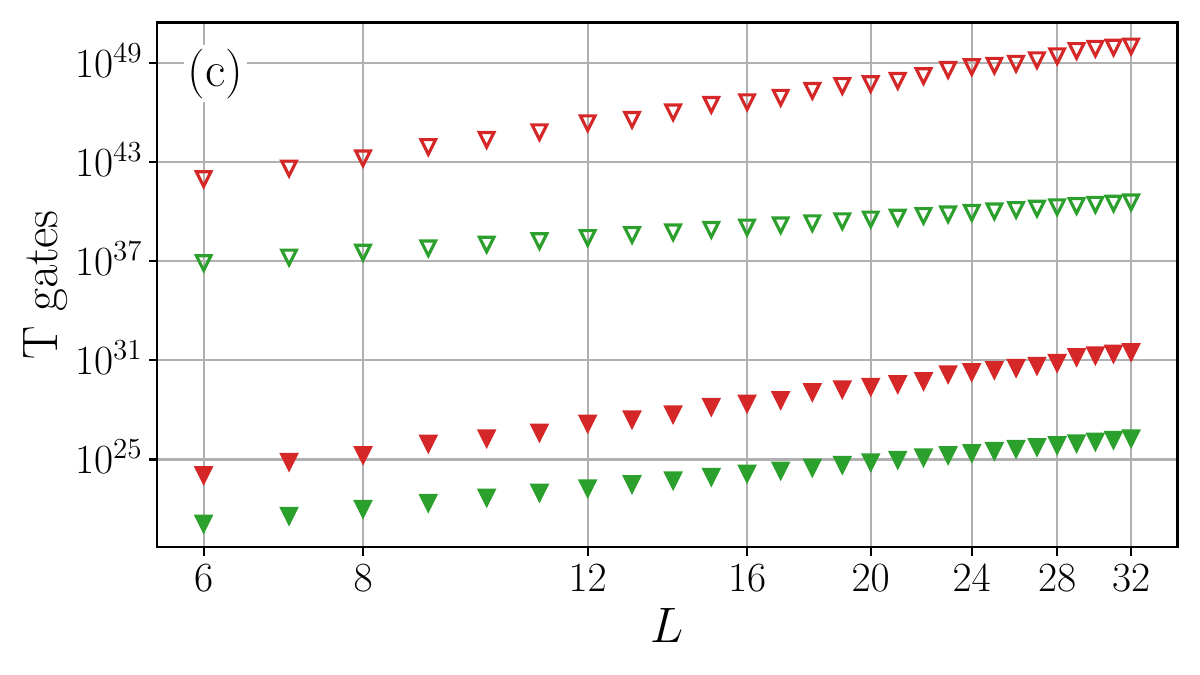}
    \includegraphics[width=0.48\linewidth]{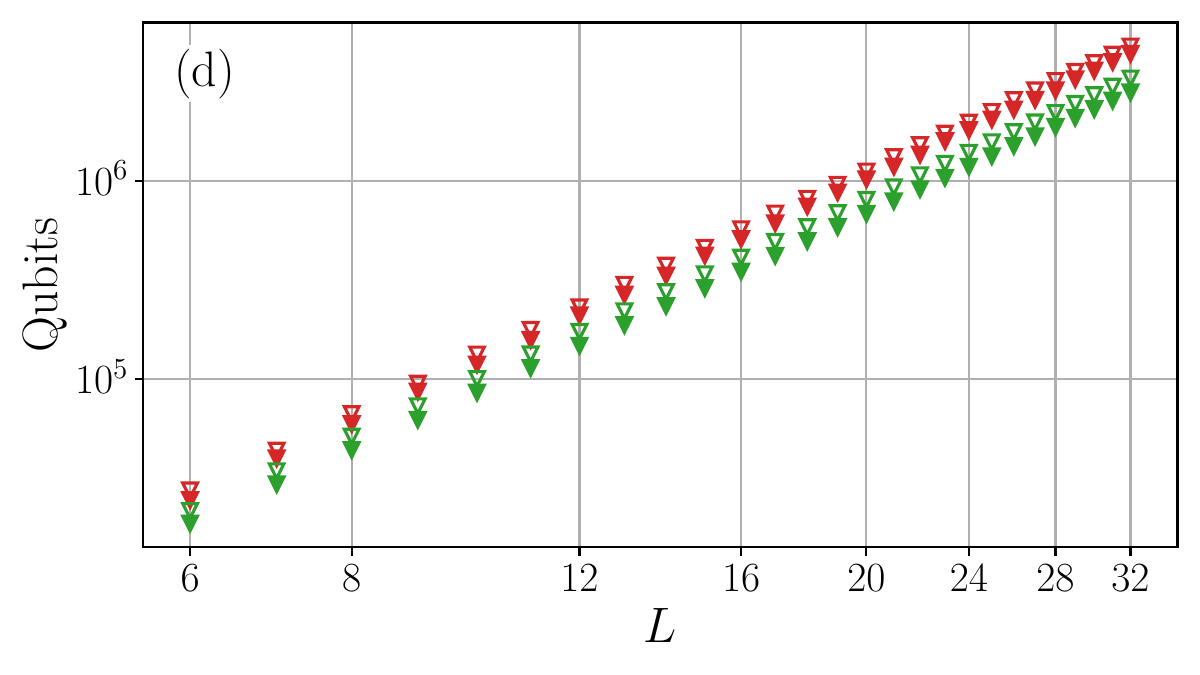}
    \caption{(a) Number of T gates to simulate evolution for time $T_{\rm cross}$ to error $\epsilon_{\rm sim} = 0.1$ for the dynamical-pion EFT, shown as a function of particle number $\eta$ at fixed $L=8$. Trotter results are from Ref.~\cite{Watson:2023oov} and GQSP results from this work. Old truncation refers to the boson-truncation bounds of Ref.~\cite{Watson:2023oov}, and improved to bounds derived in this work. (b) Same as (a) but showing the total qubit count.     (c,d) Same as (a,b) but shown as a function of $L$ at fixed $\eta = 40$.}
    \label{fig:dynamical_pion_sim_gqsp_trotter_boson_bounds}
\end{figure}

For the static-pion case, despite the worse asymptotic scaling with $L$ (see \cref{tab:asymptotics}), our GQSP-based methods use a factor of $\sim 10^{12}$ fewer gates compared to the Trotter method over the $L$ range shown. Several factors contribute to this dramatic improvement. First, Ref.~\cite{Watson:2023oov} used first-order product formulas due to the complexity of analyzing the second-order commutator error bound for this EFT; going to higher orders would likely reduce the cost. Second, the Trotter error bounds may be loose, and empirical studies, using efficient classical simulations in small systems, or using future quantum hardware, could tighten the error estimates. Finally, the improved asymptotic scaling of the Trotter approach stems from truncating the long-range interaction beyond some distance $\ell$, which reduces the cost of a single Trotter step from $\mathcal{O}(L^6)$ to $\mathcal{O}(\ell^3 L^3)$. Ensuring that the resulting truncation error stays within the time-evolution error budget requires $\ell \gtrsim 8$, so the $\mathcal{O}(\ell^3 L^3)$ behavior does not set in until $L \approx 8$. As discussed previously, truncating the interaction range offers negligible cost savings for our qubitization-based approach, and so we do not do so here. While the static-pion block encoding uses more ancillary qubits than the pionless case---these are used in $\SUBPREPARE$ to load the Yukawa-potential coefficients---the number still scales logarithmically with $L$. For $L \gtrsim 6$, the total qubit count is below that of the Trotter methods in Ref.~\cite{Watson:2023oov}.

Because GQSP exhibits nearly optimal scaling with error, $\epsilon_{\rm sim}$ can be decreased by several orders of magnitude for a negligible additive $\log (1/\epsilon_{\rm sim})$ cost. The same is not true for Trotter methods, whose cost is multiplicative and polynomial in $1/\epsilon_{\rm sim}$.

Next, we consider the dynamical-pion EFT. \Cref{fig:dynamical_pion_sim_gqsp_trotter_boson_bounds} shows the T-gate and qubit counts for simulating time evolution using the Trotter method of Ref.~\cite{Watson:2023oov} and our GQSP approach, as a function of particle number $\eta$ at fixed $L=8$ in panels (a,b), and as a function of system size $L$ at fixed $\eta=40$ in panels (c,d). The cost of each approach is evaluated with the boson-truncation bounds of Ref.~\cite{Watson:2023oov} and the improved bounds derived in App.~\ref{app:boson_truncation_bounds}. 
The physical energy of a bound nucleus relative to the pion vacuum is minus its binding energy. In \cref{thm:boson_truncation_main_text}, we use the conservative values $E = \eta E_{\rm kin}$ for time evolution and eigenstate filtering and $E = 140$~MeV for phase estimation. The cutoffs, nonetheless, are insensitive to this choice, with the T-gate count for $\eta = 40$ changing by less than $1\%$ for any $E$ between the binding energy and $4$~GeV. Our improved bounds exhibit the same asymptotic scaling of the $\pi_{\rm max}$ and $\Pi_{\rm max}$ cutoffs with $\eta$ as the original bounds, but better scaling with $L$. At fixed $L=8$, the qubit count therefore grows at roughly the same rate with $\eta$ for all curves shown, with the jumps arising from the rounding procedure in choosing $n_b$. At fixed $\eta=40$, the improved scaling with $L$ propagates into the gate counts, reducing the Trotter cost by $5$--$8$ orders of magnitude and the GQSP cost by $3$--$4$ orders of magnitude over the range $L = 6$--$16$. They also reduce the size of the boson register from $n_b = 36$--$40$ to $n_b = 27$ qubits per mode.
With both methods using the improved bounds, GQSP uses $14$--$16$ orders of magnitude fewer gates than Trotter. Because GQSP scales near-optimally with error, the polynomial-approximation error can be driven down at negligible cost. Unlike in the pionless and static-pion chiral EFTs, however, this feature does not mean the total error in the time-evolution operator can be made arbitrarily small at negligible cost: reducing the boson-truncation error to a comparable level dramatically increases the simulation cost.

\begin{figure}[t!]
    \centering
    \includegraphics[width=\textwidth]{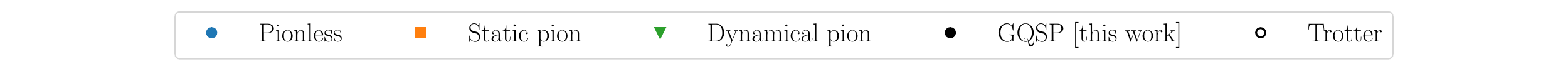}\\[2pt]
    \includegraphics[width=0.48\linewidth]{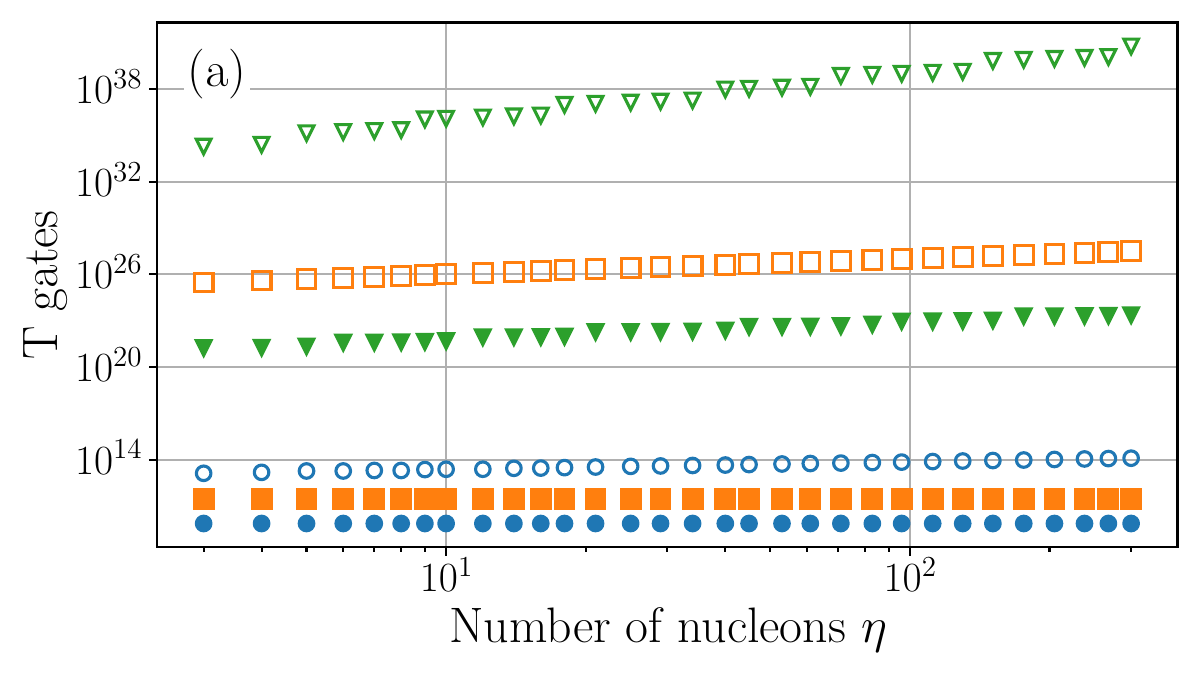}
    \includegraphics[width=0.48\linewidth]{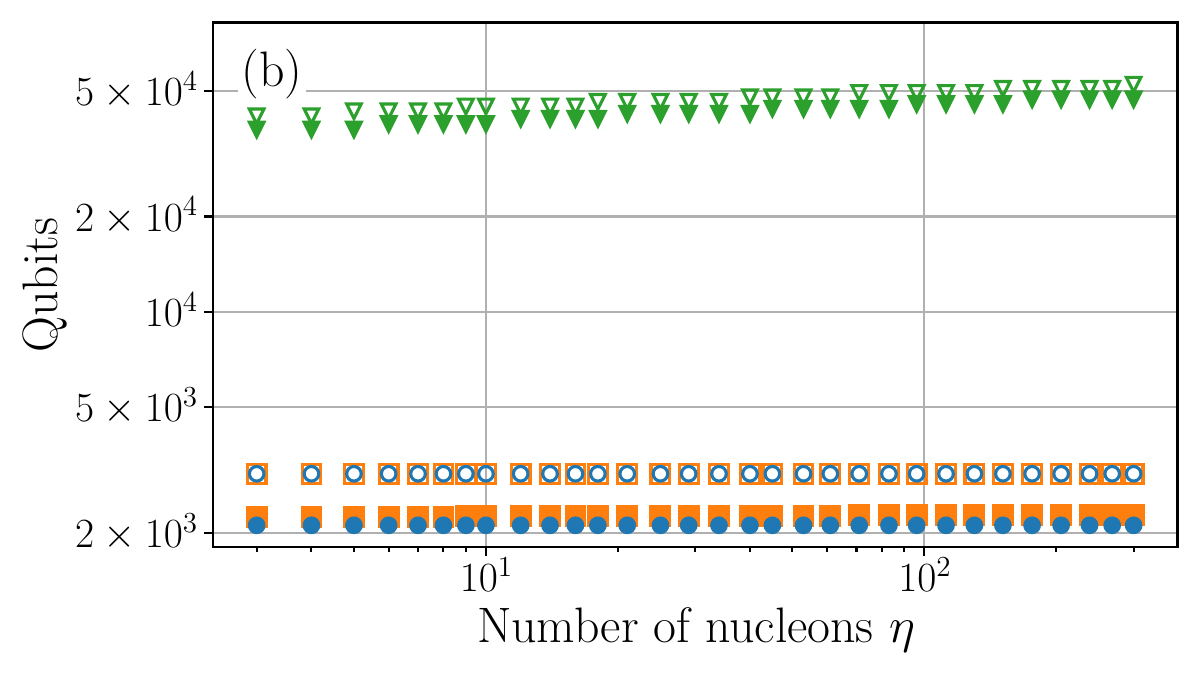}
    \includegraphics[width=0.48\linewidth]{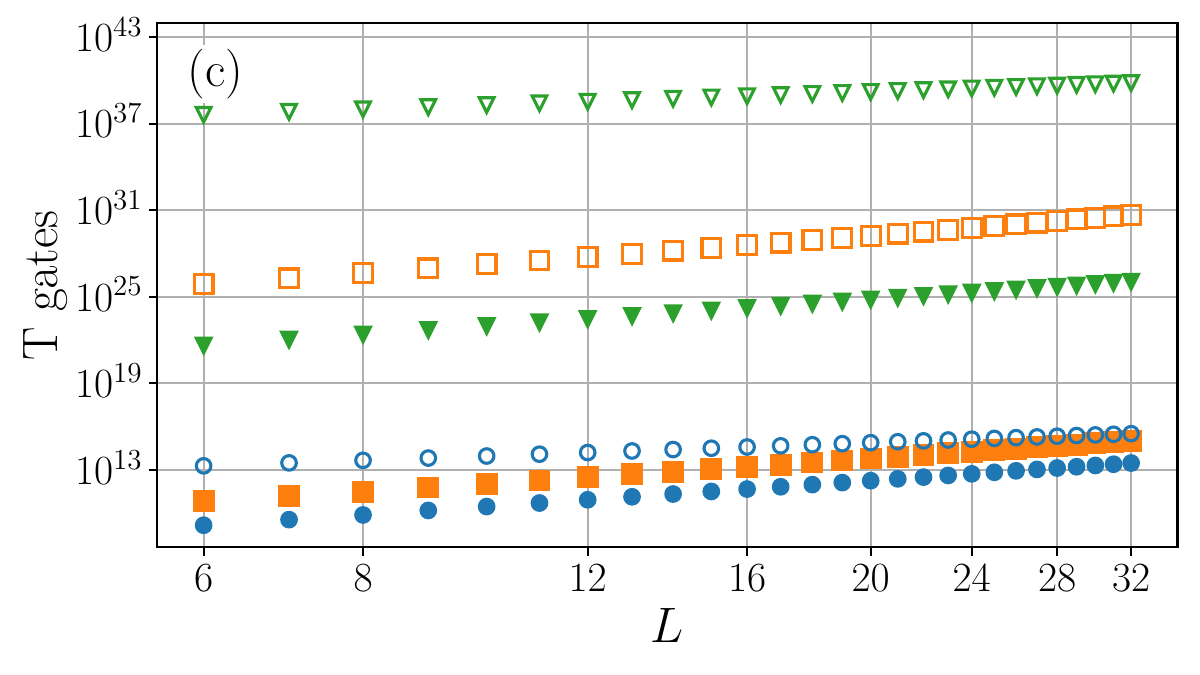}
    \includegraphics[width=0.48\linewidth]{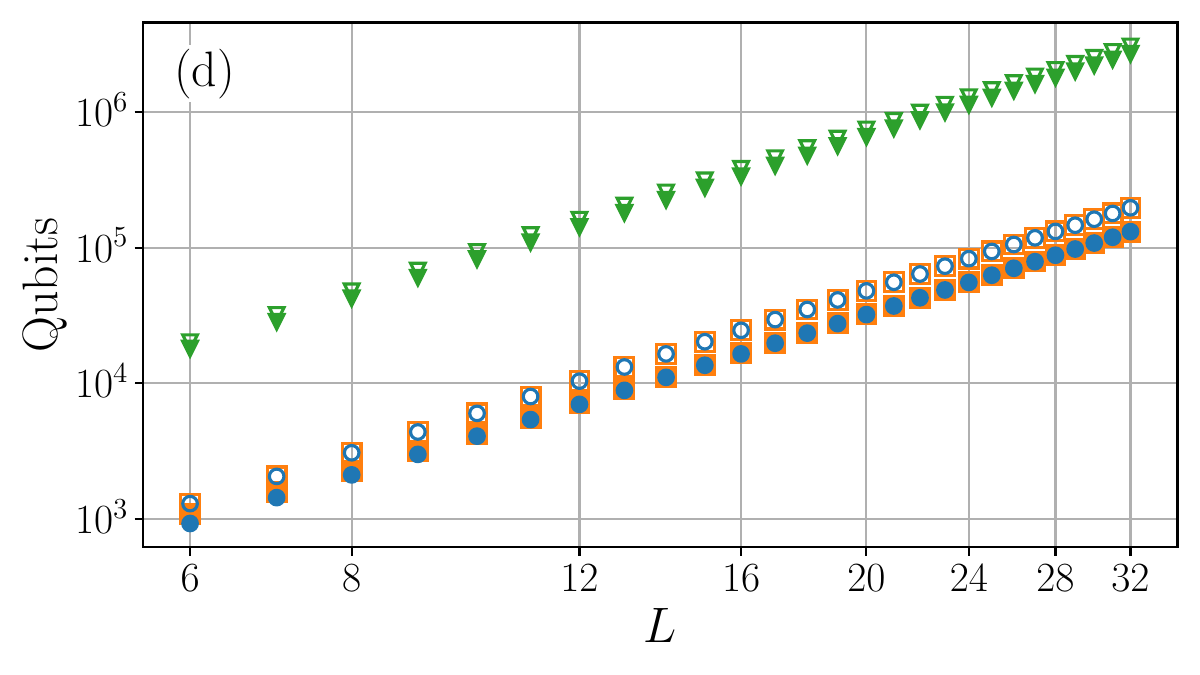}
    \caption{(a) Number of T gates to perform single-shot phase estimation to measure the energy of a state to error $\Delta E = 1$~MeV, shown as a function of particle number $\eta$ at fixed system size $L = 8$.     Trotter results are from Ref.~\cite{Watson:2023oov} and GQSP results from this work. Dynamical-pion results use the improved bounds of this work. (b) Same as (a) but showing the total qubit count. (c,d) Same as (a,b) but shown as a function of $L$ at fixed $\eta = 40$.}
    \label{fig:qpe_plots}
\end{figure}

We next compare the single-shot cost of quantum phase estimation for Trotter and GQSP~(\cref{lemma:cost_qpe}) in second quantization. Following Ref.~\cite{Watson:2023oov}, we set the error of the measured energy to $\Delta E = 1$~MeV. The resulting T-gate and qubit counts are shown in \cref{fig:qpe_plots}, as a function of particle number $\eta$ at fixed $L=8$ in panels (a,b), and as a function of system size $L$ at fixed $\eta=40$ in panels (c,d). The picture is qualitatively similar to time evolution, except that the overhead is smaller for the qubitization-based methods, since phase estimation is performed directly on the walk operator. The single-shot costs can be converted to full costs: for a trial state $\sket{\psi}$ with overlap $\gamma=|\!\bra{\psi}\ket{E_0}\!|$ with the target eigenstate, the total cost for both Trotter and qubitization is multiplied by $\mathcal{O}\left(\ln(1/\delta)/\gamma^2\right)$ to achieve success probability $1-\delta$. Using amplitude amplification, this overlap dependence can be improved to $\widetilde{\mathcal{O}}(1/\gamma)$~\cite{Poulin:2008mek}, which is nearly optimal~\cite{Lin2020b}.

\begin{figure}[t!]
    \centering
    \includegraphics[width=\textwidth]{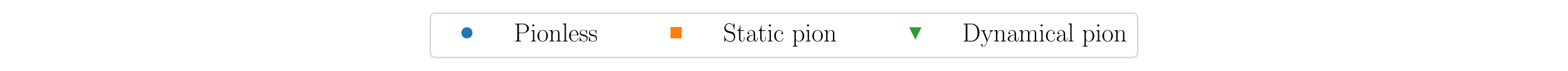}\\[2pt]
    \includegraphics[width=0.48\linewidth]{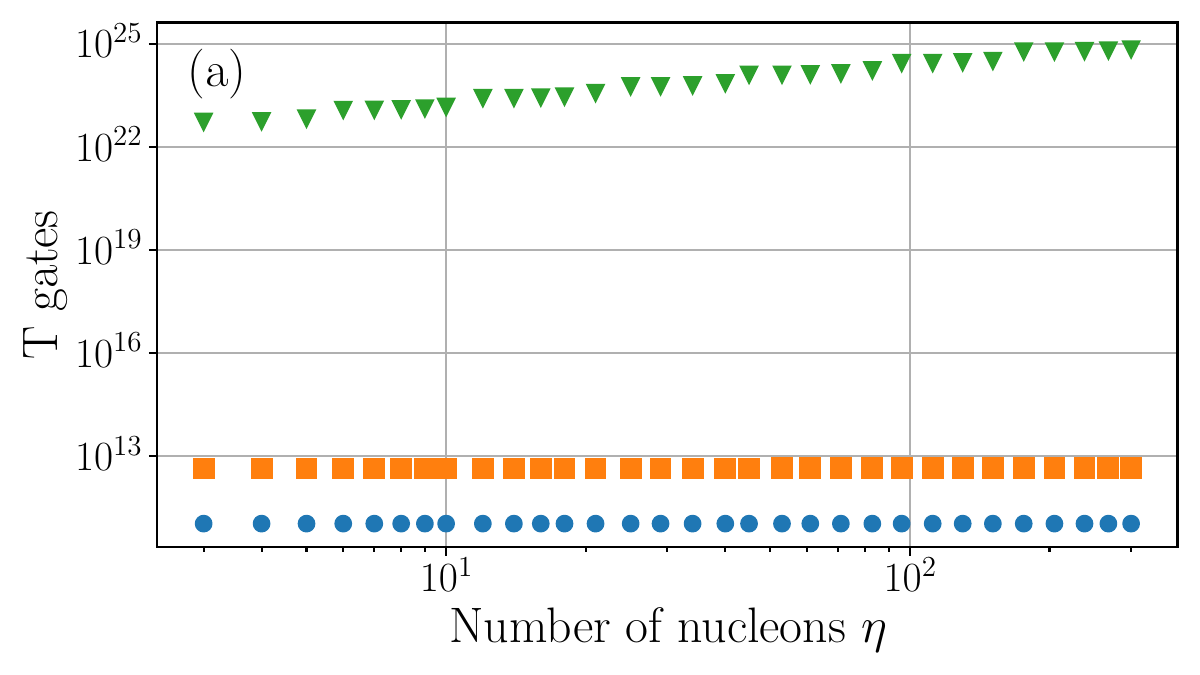}
    \includegraphics[width=0.48\linewidth]{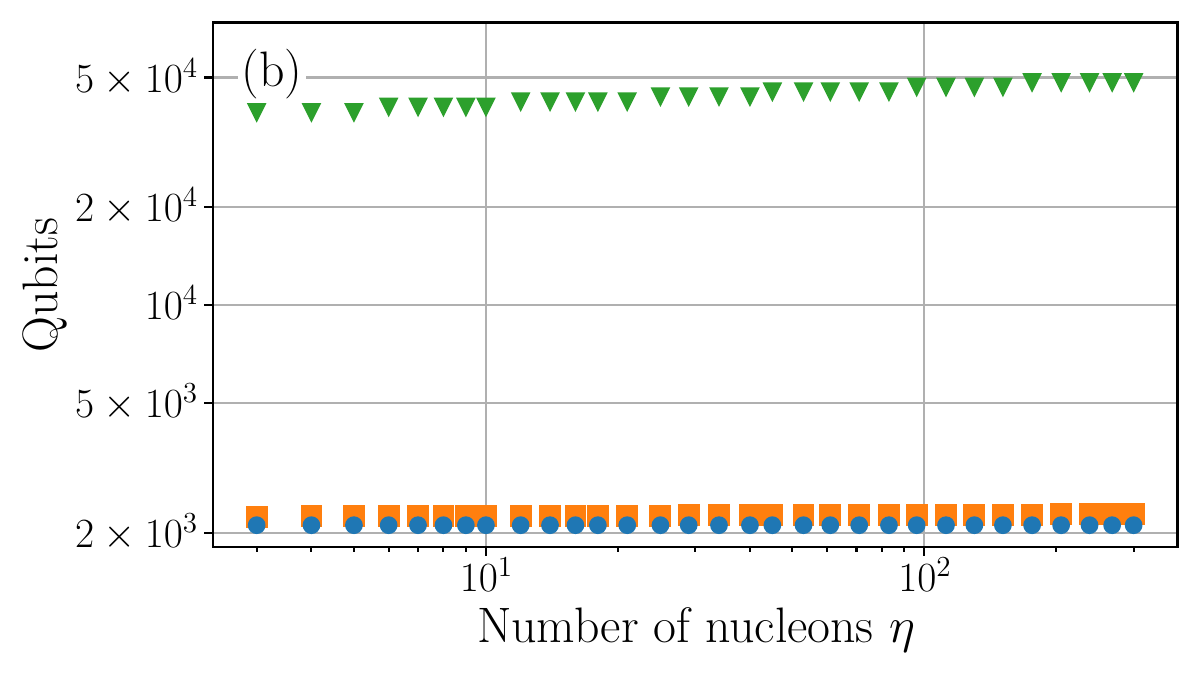}
    \includegraphics[width=0.48\linewidth]{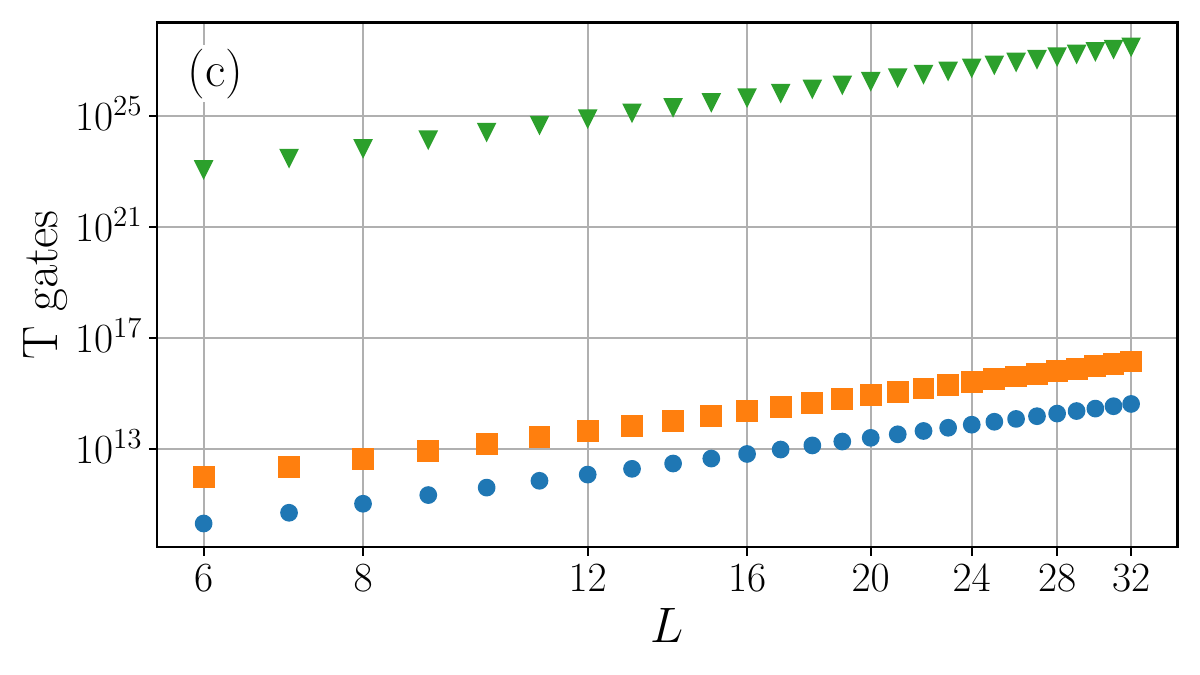}
    \includegraphics[width=0.48\linewidth]{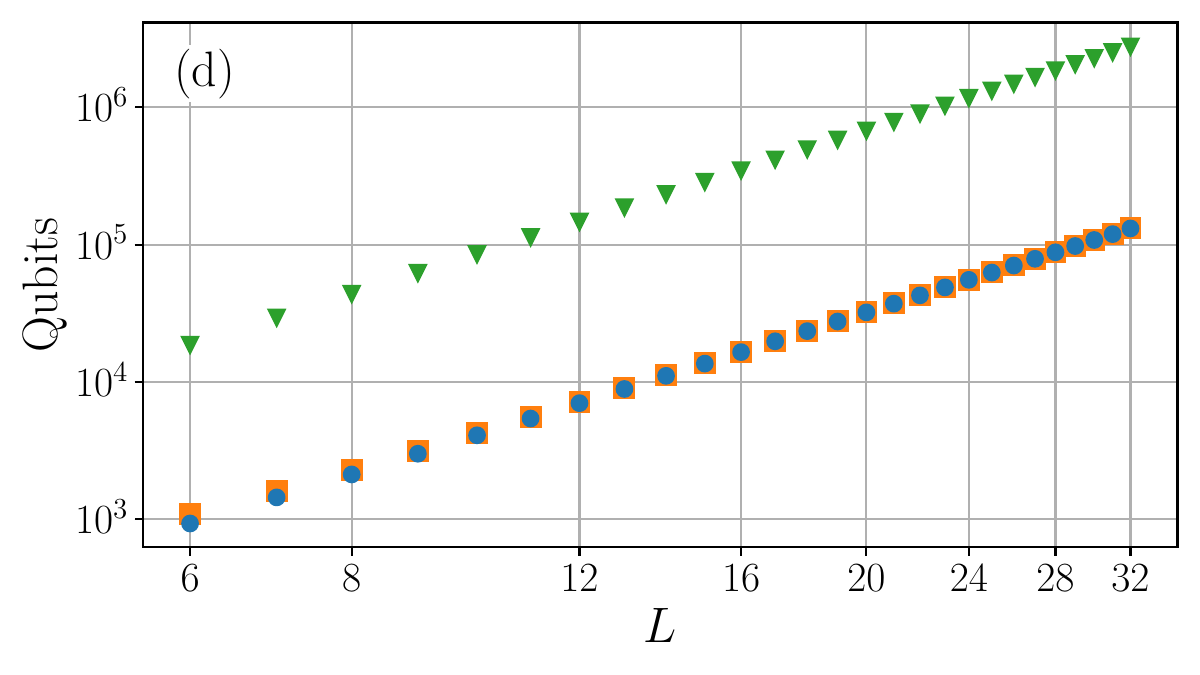}
    \caption{(a) Number of T gates required to perform single-shot eigenstate filtering to error $\epsilon_{\rm fil} = 0.1$ with the gap set to $\Delta = 1.5$~MeV, shown as a function of particle number $\eta$ at fixed system size $L = 8$. All results shown are from this work using QSVT with our block-encoding circuits. Dynamical-pion results use the improved bounds of this work.
    (b) Same as (a) but showing the total qubit count. (c,d) Same as (a,b) but shown as a function of $L$ at fixed $\eta = 40$. 
    }
    \label{fig:filt_plots}
\end{figure}

Finally, we study eigenstate filtering.
As done for phase estimation, we provide the single-shot gate counts (\cref{lemma:error_filtering}); given a trial state with overlap $\gamma$ to the target state, the results should be scaled by $\widetilde{\mathcal{O}}(1/\gamma)$~\cite{Lin2020b}. We take a target error $\epsilon_{\rm fil}=0.1$ and a spectral gap of $\Delta=1.5$~MeV, corresponding to the $^{40}$Ar gap~\cite{Chen:2017A40}. The resulting T-gate and qubit counts are shown in \cref{fig:filt_plots}, as a function of particle number $\eta$ at fixed $L=8$ in panels (a,b), and as a function of system size $L$ at fixed $\eta=40$ in panels (c,d). At $L=8$, filtering uses $\sim 50$ times more gates than time evolution, whereas phase estimation to $\Delta E = 1$~MeV uses only $2$--$4$ times more. Both ratios decrease with $L$, since $T_{\rm cross}\propto L$ while the filtering and phase-estimation costs do not depend on the evolution time; at every $L$, filtering is $15$--$30$ times more expensive than phase estimation. The filtering cost scales asymptotically with the gap as $\mathcal{O}(1/\Delta)$, so states with smaller gaps will be more expensive to prepare. These results indicate that, even with a good initial guess with $\gamma=\mathcal{O}(1)$ and gap $\Delta \approx 1.5$~MeV, initial state preparation may be the dominant cost of the simulation workflow (consisting of state preparation, time evolution, and energy estimation). Tightening the bounds on the polynomial-filter-approximation error in App.~\ref{app:filtering_error_bound} may reduce these requirements.

To provide physical context for these resource estimates, \cref{tab:what_can_we_simulate} translates the T-gate and qubit requirements into concrete nuclear systems that could be simulated at various hardware scales, for time evolution to time $T_{\rm cross}$ with simulation error $\epsilon_{\rm sim} = 0.1$. In our second-quantized approach, the lattice size dictates the qubit requirements. With a first-quantized approach, the nucleon number dominates the qubit number~\cite{Spagnoli:2025xvk}. With nearly 100 (2000) logical qubits and $\sim 10^6$ ($10^9$) T gates, one could simulate $^{3}$He within the pionless EFT using first- (second-)quantized methods. Simulating such a nucleus would serve to validate the methods and the output from the quantum hardware (in dynamical regimes accessible to classical methods). With one order of magnitude more qubits, phenomenologically relevant systems are accessible, in principle, with the limitation shifting to gate counts. With nearly 500 (2000) qubits and $10^{8}$ ($10^{9}$) T gates, one could target $^{40}$Ar within the pionless EFT in the first (second) quantization. Describing the dynamics of this nucleus with the more complex static-pion EFT requires roughly the same number of qubits and about $60$ times more T gates. Current resource estimates for the dynamical-pion EFT, although significantly improved relative to Ref.~\cite{Watson:2023oov}, are still high, demanding orders of magnitude more qubits and T gates than the purely fermionic EFT formulations.

\begin{table}[t!]
\centering\small
\begin{tabular}{l@{\hskip 10pt}cc@{\hskip 12pt}cc@{\hskip 12pt}cc}
\toprule
System & \multicolumn{2}{c}{2nd-quantized pionless} & \multicolumn{2}{c}{2nd-quantized Static pion} & \multicolumn{2}{c}{1st-quantized pionless} \\
\cmidrule(r){2-3}\cmidrule(r){4-5}\cmidrule(r){6-7}
 & Qubits & T gates & Qubits & T gates & Qubits & T gates 
\\
\midrule
$^{3}$He  & $2.1 \times 10^3$ & $1.8 \times 10^{9}$ & $2.2 \times 10^{3}$ & $1.0 \times 10^{11}$ & $91$ & $2.2 \times 10^6$  
\\
$^{12}$C  & $2.1 \times 10^3$ & $1.8 \times 10^{9}$ & $2.2 \times 10^{3}$ & $1.0 \times 10^{11}$ & $191$ & $2.2 \times 10^7$
\\
$^{40}$Ar & $2.1 \times 10^3$ & $1.8 \times 10^{9}$ & $2.3 \times 10^{3}$ & $1.0 \times 10^{11}$ & $500$ & $2.1 \times 10^8$
\\
\bottomrule
\end{tabular}
\caption{Time evolution over one lattice-crossing time $T_{\rm cross}$ to $10\%$ error using qubitization-based approaches. Second-quantized counts are obtained via GQSP from this work and first-quantized pionless counts via GQSP are from Ref.~\cite{Spagnoli:2025xvk}. Results are shown for an $L=8$ lattice. Using $a_L=1.4$~fm and $a_L=1.97$~fm for the pionless and static-pion EFTs, respectively, gives physical box lengths of $a_L L \approx 11$~fm and $a_L L \approx 16$~fm, which are large enough to allow possible reaction final states for medium-mass targets~\cite{Roggero:2019myu}.}
\label{tab:what_can_we_simulate}
\end{table}

\section{Conclusion and outlook}
\label{sec:conclusion}

We performed the first end-to-end logical resource estimates for quantum simulation of nuclear lattice effective field theories in second quantization using qubitization-based algorithms. The three Hamiltonians studied in this work are the leading-order pionless Hamiltonian, LO chiral Hamiltonian with static pions, and LO chiral Hamiltonian with dynamical pions. Our central contribution is the development of optimized circuits to block encode each Hamiltonian by extending techniques from quantum chemistry and lattice quantum field theory. For the dynamical-pion EFT, we additionally derive improved boson-truncation bounds using the methods of Ref.~\cite{Yang:2026zpa}. These improved bounds are general, and reduce the gate counts for both Trotter and qubitization-based approaches. Using our block-encoding circuits, and detailed bounding of algorithmic errors, we determine the number of T gates and qubits needed for time evolution, eigenstate filtering, and quantum phase estimation.

Let us review costs for time evolution on an $8\times8\times8$ lattice with spacing $1.4-1.97$~fm with $\eta=40$ nucleons, which is large enough to contain a medium-mass nucleus such as $^{40}$Ar together with reaction final states. For the pionless EFT, qubitization performs comparably to second-order product formulas. First-quantized methods are generally cheaper except at high particle density, and second quantization remains attractive for many-nucleon systems such as nuclear matter. For static pions, factorizing the one-pion exchange potential into products of sums over single-site operators, which involve only $\mathcal{O}(L^3)$ distinct coefficients, yields a block encoding with $\mathcal{O}(L^3)$ gates without truncating the interaction range. The resulting T-gate count is 13 orders of magnitude below the product-formula estimate of Ref.~\cite{Watson:2023oov} and only about $60$ times that of the pionless EFT. For dynamical pions, our exact block encoding of products of field operators lowers the cost of degree-$q$ powers from $\mathcal{O}(n_b^2)$ to $\mathcal{O}(qn_b)$ for $q=4$, leaving the quantum Fourier transform as the dominant cost. With the improved truncation bound used in both approaches, the T-gate count is 15 orders of magnitude below the product-formula estimate, and 20 orders below the estimate based on the original truncation bounds. A Jordan--Wigner encoding combined with accumulator circuits avoids the $50\%$ qubit overhead and the sector initialization of local encodings, and accommodates periodic boundary conditions. Finally, eigenstate filtering reuses the same block encodings, with a single filter application costing about $50$ times the corresponding time evolution. The full summary of our results are presented in \cref{sec:results_summary} and \cref{tab:asymptotics,tab:concrete_Tgates}.

While this work constitutes a complete algorithmic study of the nuclear EFTs considered within the second-quantized framework and using near-optimal algorithms, several directions remain to be explored in future work:

\vspace{0.1 cm}
\noindent
\emph{State preparation:}
The most pressing next step is finding more efficient routes to state preparation. Given a trial state with $\gamma=\mathcal{O}(1)$ overlap to the desired state and taking the $^{40}$Ar gap $\Delta \approx 1.5$~MeV, we showed that, at $L=8$, eigenstate filtering uses $\sim 50$ times more gates than time evolution, while phase estimation uses only $2$--$4$ times more. Because the cost scales as $1/\gamma^2$ (or $1/\gamma$ with amplitude amplification) where $\gamma$ is the overlap of the trial state with the true ground state, with any realistic overlap, the dominant cost of an end-to-end calculation using our methods will be state preparation and not the dynamics. Natural trial states include Hartree--Fock states~\cite{Tichai:2022bxr}, unitary coupled-cluster~\cite{Kiss:2022kkz}, adaptive variational ans\"atze~\cite{Romero:2022blx,Gu:2025yww}, and neural quantum states~\cite{Fore:2022ljl, Fore:2024exa,Wen:2025mlq}, following analogous pipelines in quantum chemistry~\cite{Fomichev:2023mtt}. Recent developments in application of efficiently-implementable matrix-product-state ansatzes in quantum chemistry~\cite{Kivlichan:2018bqq,malz2023preparation,Smith:2024nbh} can also be explored in nuclear systems. Quantifying the overlaps these states achieve with the ground states, nonetheless, is needed to determine end-to-end costs.
Tightening the bounds on the polynomial-filter approximation error in App.~\ref{app:filtering_error_bound} would also reduce state-preparation requirements directly.

\vspace{0.1 cm}
\noindent
\emph{First versus second quantization:}
Our pionless EFT comparisons show that the first-quantized GQSP approach of Ref.~\cite{Spagnoli:2025xvk} uses fewer T gates until $\eta \approx 120$ at fixed $L = 8$. Because the $\eta$ crossover grows exponentially in the volume, first quantization is preferable for all but the densest systems. This makes a first-quantized cost analysis of the static-pion chiral Hamiltonian an interesting next step. However, gate counts for time evolution are not the full story. Because second-quantized approaches scale polynomially better with particle number, they may be advantageous in studying the saturation properties of symmetric nuclear matter, which is used to constrain the low-energy constants of the EFT~\cite{Elhatisari:2022zrb}. They also connect more directly to the trial states discussed above, which are most naturally loaded in a second-quantized encoding~\cite{Babbush:2023sas,Huggins:2024hpa}. Such states, nonetheless, can be coherently converted to first quantization with polynomial overhead~\cite{ku2026optimizing,Liu:2024taj,Baker:2026udj}.

\vspace{0.1 cm}
\noindent
\emph{Improved boson-truncation error bounds:}
While we derived improved boson-truncation bounds for the dynamical-pion EFT using the recent methods in Ref.~\cite{Yang:2026zpa}, the resulting field cutoffs are still large. They, hence, lead to large costs by increasing the block-encoding scale factor. There is evidence that these bounds remain loose. The cutoff scales as $1/\sqrt{\epsilon_{\rm cut}}$, whereas simpler scalar-field-theory systems have been shown empirically to possess low-energy wavefunctions that decay exponentially with the cutoff~\cite{Klco:2018zqz}.
Truncation errors that converge exponentially in the cutoff have been developed for interacting lattice gauge theories in the electric basis, 
and for certain bosonic theories in the harmonic-oscillator basis~\cite{Tong:2021rfv, Ciavarella:2025tdl}. In the harmonic-oscillator basis, the bounds of Ref.~\cite{Tong:2021rfv} apply to every term in the dynamical-pion chiral EFT Hamiltonian except the Weinberg--Tomozawa term in \cref{eq:H_WT}. Analogous bounds for scalar field theories in the field basis used here, however, have not yet been developed and can be studied in future work.

\vspace{0.1 cm}
\noindent
\emph{Extension to higher-order EFTs and alternative bases:}
In this work, we considered LO EFTs formulated on a spatial lattice: LO pionless EFT and LO chiral EFTs (with static and dynamical pions). State-of-the-art classical computations work at high orders, see, e.g., Ref.~\cite{Tews:2022yfb}, and understanding how the cost scales with more complicated interactions is an important long-term step. Higher-order EFT interactions have the same structure that enabled efficient block encoding of LO EFTs: the additional terms (derivative contact terms, multi-pion exchanges, and three- and higher-body forces) are products of simple operators which can be generated using products of block encodings, and their coefficients are translationally invariant, which can be loaded efficiently. We, therefore, expect our circuits to extend to higher-order EFTs without fundamental modifications. Another promising route is understanding the tradeoffs between different formulations, such as using the harmonic-oscillator, momentum-space plane-wave, and collective-mode bases, compared with the lattice formulation used in this work.

\vspace{0.1 cm}
\noindent
\emph{Alternative algorithms:}
In addition to studying the representation of the EFT, studying other algorithms could further reduce costs. On the product-formula side, existing approaches for the static- and dynamical-pion EFTs use a first-order Trotter formula~\cite{Watson:2023oov}; higher-order formulas would likely reduce the cost, and while evaluating the nested commutators may be difficult, recent automated commutator codes for quantum many-body Hamiltonians could help~\cite{Chen:2026rpy} upon generalizations. The underlying Trotter error bounds, which involve repeated applications of the triangle inequality across nested commutator expansions, are also likely loose. An empirical study of their tightness, as performed for other systems~\cite{Childs:2019rty, Stetina:2020abi}, is not classically feasible here: with three spatial dimensions and internal spin-isospin (and, for the dynamical-pion EFT, bosonic) degrees of freedom, even the smallest lattices are beyond the limits of exact classical computation, though future quantum hardware may enable such studies. Tighter, state-dependent versions of the existing bounds, e.g., exploiting the low-energy nature of the state~\cite{Sahinoglu:2020dwp,Mizuta:2025aoi}, could further reduce the product-formula estimates, though they are difficult to evaluate without knowledge of the states reached during time evolution. On the qubitization side, interaction-picture algorithms may offer a more advantageous route for the dynamical-pion chiral EFT by eliminating the dependence of the cost on the large norm of various bosonic operators, as demonstrated in the context of gauge theories~\cite{Rajput:2021khs,Tong:2021rfv,Rhodes:2024zbr}. Moreover, spectral amplification methods~\cite{Zlokapa:2024olm, Low:2025wtl, King:2025ias} for time evolution and phase estimation may offer further reductions.

\vspace{0.1 cm}
\noindent
\emph{Target observables and hardware:}
Resource estimates need to target phenomenologically relevant quantities whose quantum simulation may provide advantage over current classical methods. 
Examples include nuclear response functions, reactions rates, and equations of states of dense matter.
A target quantity would turn abstract Hamiltonian-simulation costs to a concrete resource counts. One can start with modest problems whose classical computations or experimental values are known fully or partially. 
One such problem is the $\beta$ decay of $^{3}$He in pionless EFT. This problem can, therefore, serve as a benchmark against which to validate both the algorithms and the output of the hardware. On the hardware side, mapping our circuits onto a particular quantum architecture or quantum-error-correcting code would give a more complete cost estimate, as has been done for quantum-chemistry problems~\cite{Reiher:2017pnas, Lee:2021prxq, Goings:2022pnas}; tools like those in Refs.~\cite{Beverland:2022arxiv, Harrigan:2024qualtran,Huggins:2025gir} are available for this purpose. Alternative paradigms such as fermionic~\cite{Schuckert:2024qiw,Ott:2024skj} and bosonic~\cite{Joshi:2020sen,Cai:2020jvu,Davoudi:2021ney} quantum computing may also prove naturally suited to nuclear systems.

In summary, our work expands the bridge between nuclear-EFT studies and fault-tolerant quantum computing, and motivates nuclear-structure and reaction problems as quantum-advantage targets.

\section*{AI use statement}
The authors of this work are responsible for generating research ideas and execution plans, carrying out the research, and deriving all the results; the manuscript was written and proofread by the authors. We, nonetheless, acknowledge the use of Antrhopic's Claude AI's Opus and Fable models, as well as the OpenAI's ChatGPT models spanning several releases over the course of this work, in helping improve the boson-truncation bounds in App.~\ref{app:boson_truncation_bounds}, checking the correctness of results in this work, and editing aspects of the manuscript. All AI-assisted derivations were checked manually by the authors.

\section*{Acknowledgments}
C.F.K.\ thanks M.\ Sohaib Alam for helpful discussions on block encoding bosonic field operators. The work of C.F.K.\ and Z.D.\ was supported by the U.S.\ Department of Energy (DOE), Office of Science, Office of Nuclear Physics (award no. DE-SC0026067); and the Department of Physics, Maryland Center for Fundamental Physics, and the College of Computer, Mathematical, and Natural Sciences at the University of Maryland, College Park. Z.-Y.W., A.M.C., and A.V.G.~acknowledge support from the U.S.~DOE, Office of Science, National Quantum Information Science Research Centers, Quantum Systems Accelerator (award No.~DE-SCL0000121). Z.-Y.W.\ and A.V.G.\ were also supported in part by NQVL:QSTD:Design:FTL, National Science Foundation (NSF) STAQ program, AFOSR MURI, ARL (W911NF-24-2-0107), and ONR MURI. Z.-Y.W., A.M.C., A.V.G., and Z.D.~received support from NSF (QLCI grants OMA-2120757 and OMA-2553574) and from the U.S.~DOE, Office of Science, Accelerated Research in Quantum Computing, Fundamental Algorithmic Research toward Quantum Utility (FAR-Qu). Z.-Y.W., A.M.C., A.V.G. further received support from the DOE ASCR Quantum Testbed Pathfinder program (award No.~DE-SC0024220).

\appendix
\crefalias{section}{appendix} 
\section{Cost of circuit primitives}
\label{app:circuit_primitives}

In this appendix, we provide circuit constructions behind the rules of \cref{ssec:be_rules}, along with their exact costs. We first fix the conventions used for adding controls and state the costs of the arithmetic subroutines, and then treat the $\SELECT$ and $\PREPARE$ primitives in the order in which their rules appear in \cref{ssec:be_rules}. Finally, we present details of block encoding bosonic fields and their arbitrary powers.

\subsection{Conventions and arithmetic subroutines}
Throughout, Toffoli gates are synthesized using the temporary-AND construction of Ref.~\cite{Gidney:2018haa}, which uses $4$ T gates and one clean ancilla. Similarly, controlled SWAP gates are implemented using $4$ T gates and one clean ancilla, while controlled Hadamard gates are implemented using $2$ T gates. The Lemmas below are adopted from various references as stated and the proofs can be found in those references.

\vspace{0.2 cm}

Multi-controlled operations are reduced to the associated singly-controlled versions as follows.

\begin{lemma}[Multi-controlled unitaries~\cite{Gidney:2018haa}]
\label{lemma:multicontrolled_unitary}
    An arbitrary unitary $U$ controlled on $n_{\rm ctrl} \geq 2$ qubits can be implemented using $T_{\rm MCU} = 4(n_{\rm ctrl}-1)$ T gates, $Q_{\rm MCU} = n_{\rm ctrl}-1$ clean ancillas (each of which returns to $\ket{0}$), and the cost of a single application of $U$ controlled on the state of a single qubit.
\end{lemma}

\begin{remark}[Controlled implementation convention]
\label{remark:controlled_conv}
    For $n_{\rm ctrl} \geq 2$, every controlled subroutine can be reduced to its singly-controlled version via \cref{lemma:multicontrolled_unitary}, which adds $4(n_{\rm ctrl}-1)$ T gates and $n_{\rm ctrl}-1$ clean ancillas. We therefore only state costs for the uncontrolled $(n_{\rm ctrl} = 0)$ and singly-controlled $(n_{\rm ctrl}=1)$ cases; where general $n_{\rm ctrl}$-expressions are displayed for convenience, the result follows from the singly-controlled case via this reduction. When the control argument is omitted, the uncontrolled cost is meant, i.e., $T_X(\cdot) \equiv T_X(\cdot, 0)$, and analogously for $R_X$ and $Q_X$.
\end{remark}

Comparators are used by the coherent alias sampling step of \cref{lemma:subprep_cost} and to block encode the bosonic field operators in App.~\ref{app:be_bosonic}.

\begin{lemma}[Comparator cost~\cite{Luongo:2024fnn}]
    \label{lemma:cmp_circ}
    For $n$-qubit registers $\sket{x}$ and $\sket{y}$ encoding unsigned integers $x, y \in \{0, \dots, 2^n - 1\}$ and an $n_{\rm ctrl}$-qubit control register $\sket c$ (with $n_{\rm ctrl}\geq 0$), the comparator $\sket{x}\sket{y} \sket c\sket{0}\to\sket{x}\sket{y}\sket{c}\sket{c_1\cdot c_2 \dots c_{n_{\rm ctrl}} \cdot [x<y]}$ (with the empty product equal to 1 for $n_{\rm ctrl}=0$) can be implemented with
    \begin{equation}
        T_{\rm cmp}(n,n_{\rm ctrl}) = 4\,(n+n_{\rm ctrl})\,, \qquad 
        Q_{\rm cmp}(n,n_{\rm ctrl}) = n+n_{\rm ctrl}
    \end{equation}
    T gates and clean ancillas, respectively.
\end{lemma}

\begin{remark}[Controlled comparators in field-operator block encodings]
\label{remark:cmp_controlled}
    \Cref{lemma:cmp_circ} gives the cost of a comparator whose output bit is written only when the controls are satisfied. In the field-operator block encodings of App.~\ref{app:be_bosonic}, the comparator is instead computed and uncomputed unconditionally and only the $Z$ gate that extracts the phase $(-1)^{[x<y]}$ is controlled, so a controlled call costs the same number of T gates as an uncontrolled one, $T_{\rm field}(n_b,1) = T_{\rm field}(n_b,0) = 4n_b$~(\cref{lemma:be_of_X}), where $n_b$ is the size of qubit register holding each onsite bosonic mode. The additional $4$ T gates per index in \cref{rule:comparator} are those of the unary iteration step~(\cref{lemma:unary_iteration}), not of controlling the comparator.
\end{remark}

Modular addition is used to generate position pairs from a displacement vector, both for the nearest-neighbor hopping terms and for the translation-invariant potential in \cref{rule:transinv}, as described later in this appendix.

\begin{lemma}[Cost of modular addition~\cite{Luongo:2024fnn}]
\label{lemma:mod_addition}
    Let $c$ and $L$ be classically known integers with $0 \leq c < L < 2^n$ and let $\sket{x}$ and $\sket{y}$ be $n$-qubit registers with $0 \leq x, y < L$. In-place modular addition of two registers, $\sket{x}\sket{y} \to \sket{x}\sket{x+y \bmod L}$, can be implemented using
    \begin{equation}
        \begin{split}
            &T_{\rm add}(n,0) = 16n\,,
            \\
            &Q_{\rm add}(n,0) = 2n+3\,,
        \end{split}
        \qquad
        \begin{split}
            &T_{\rm add}(n,1) = 20n+4\,,
            \\
            &Q_{\rm add}(n,1) = Q_{\rm add}(n,0)\,,
        \end{split}
    \end{equation}
    T gates and clean ancillas, respectively, for the uncontrolled and singly-controlled implementations.
    In-place modular addition by a constant, $\sket{x} \to \sket{x+c \bmod L}$, can be implemented using
    \begin{equation}
        T_{\rm add}^{\rm const}(n,0) = T_{\rm add}^{\rm const}(n,1) = 16n\,, \qquad
        Q_{\rm add}^{\rm const}(n,0) = Q_{\rm add}^{\rm const}(n,1) = 3n+3\,,
    \end{equation}
    T gates and clean ancillas; the singly-controlled version costs the same as the uncontrolled one.
\end{lemma}
For $L=2^n$, modular addition reduces to $n$-bit addition with the final carry bit discarded, which uses fewer qubits and T gates compared to the counts above~\cite{Luongo:2024fnn}; those counts, therefore, serve as an upper bound.

\subsection{Circuits for \texorpdfstring{$\SELECT$}{SELECT} and \texorpdfstring{$\PREPARE$}{PREPARE}
\label{sec:sel-prep-circuits}}
We begin with unary iteration, the construction behind \cref{rule:unary}. To implement $\SELECT$ for $M$ terms, one needs a circuit that applies $U_\ell$ to the state register $\sket{\psi}_s$ when the ancillary register is in the state $\ket{\ell}_a$. The circuits used to do so are shown in \cref{fig:unary_iteration_equiv}. The left circuit shows the naive controlled implementation, where each $U_\ell$ is controlled on all $\lceil \log_2 M \rceil$ qubits in the ancillary register. To reduce the cost, we use the procedure in Ref.~\cite{Babbush:2018ywg} known as \emph{unary iteration}. By introducing $\lceil \log_2 M \rceil-1$ clean ancillas, unary iteration reduces the control logic so that each $U_\ell$ is controlled only on a single qubit, as shown in the middle circuit of \cref{fig:unary_iteration_equiv}. Unary iteration uses $4M-8$ T gates, and the clean ancillas are uncomputed and can be reused throughout the computation. When $U_\ell$ are Pauli strings with phases $\pm1$ or $\pm i$, their controlled implementations use only Clifford gates, and the T gate cost of $\SELECT$ reduces to that of unary iteration. The notation used to indicate unary iteration in circuits is shown in the right of \cref{fig:unary_iteration_equiv}.

\begin{lemma}[Unary-iteration cost~\cite{Babbush:2018ywg}]
\label{lemma:unary_iteration}
    Let $\sket{\ell}_a$ be an index register holding only values $\ell < M$, with $M \geq 2$, and $\sket{\psi}_s$ a system register. The index is stored either in a single register of $\lceil \log_2 M \rceil$ qubits, or across $r$ registers $\sket{\ell_1}\cdots\sket{\ell_r}$ of $\lceil \log_2 M_i \rceil$ qubits holding values $\ell_i < M_i$, with $M = \prod_{i=1}^r M_i$ and define $\bm M = (M_1, \dots, M_r)$ and $\ell = \sum_{i=1}^r \ell_i \prod_{k>i} M_k$ (lexicographic order, $\ell_1$ slowest). For $n_{\rm ctrl}\geq 0$, the operation $\sket{\ell}_a\sket{\psi}_s \to \sket{\ell}_a\,U_\ell\sket{\psi}_s$, controlled on $n_{\rm ctrl}$ qubits, can be implemented using
    \begin{equation}
        T_{\unary}(M, n_{\rm ctrl}) = 4M + 4(n_{\rm ctrl}-2)\,,\qquad
        Q_{\unary}(\bm M, n_{\rm ctrl}) = \sum_{i=1}^r \lceil \log_2 M_i \rceil + n_{\rm ctrl} - 1\,,
    \end{equation}
    T gates and clean ancillas, respectively, along with one application of each $U_{\ell}$ controlled on a single qubit. The T-gate cost depends only on the total number of indices $M$, while the ancilla count depends on how the index is stored. For a single register, $Q_{\unary}(M, n_{\rm ctrl}) \equiv Q_{\unary}((M), n_{\rm ctrl}) = \lceil \log_2 M \rceil + n_{\rm ctrl} - 1$.
\end{lemma}
\begin{remark}[Power-of-two layouts]
\label{remark:pow2_layout}
    If every $M_i$ is a power of two, the registers $\sket{\ell_1}\cdots\sket{\ell_r}$ concatenate to a single register of $\log_2 M$ qubits holding $\ell$, and all layout-dependent costs ($Q_{\unary}$, $Q_{\rm acc}$ of \cref{lemma:accumulator}, and the $\SUBPREPARE$ costs of \cref{lemma:subprep_cost}) coincide with their single-register values. In this case, $M$ is used in place of $\bm M$ in the cost-function arguments.
\end{remark}
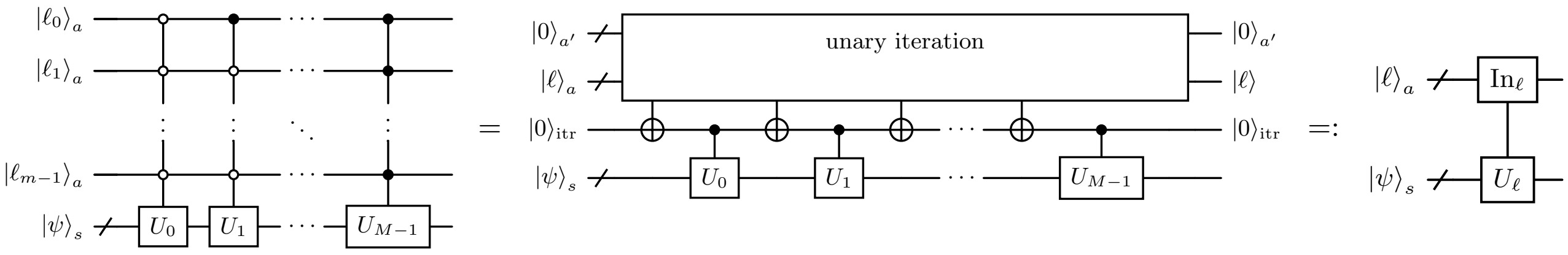
\begin{figure}[t!]
    \centering
        \scalebox{0.8}{
         \begin{quantikz}[row sep={0.7cm,between origins}, column sep=0.3cm, font=\small]
            \lstick{$\ket{\ell_0}_a$} & \qw & \octrl{1} & \ctrl{1} & \ \cdots \ & \ctrl{1} &
            \\
            \lstick{$\ket{\ell_1}_a$} & \qw & \octrl{1} & \octrl{1} & \ \cdots \ & \ctrl{1} &
            \\
             & \setwiretype{n} & \ \vdots \ & \ \vdots \ & \ \ddots \ & \ \vdots \ &
            \\
            \lstick{$\ket{\ell_{m-1}}_a$} & \qw & \octrl{1}\wire[u][1]{q} & \octrl{1}\wire[u][1]{q} & \ \cdots \ & \ctrl{1}\wire[u][1]{q}  &
            \\
            \lstick{$\ket{\psi}_s$} & \qwbundle{} & \gate{U_0}  & \gate{U_1}  & \ \cdots \ & \gate{U_{M-1}} &
        \end{quantikz}
        }
        $=$
        \scalebox{0.8}{
        \begin{quantikz}[font=\small, row sep={0.65cm,between origins}, column sep=0.35cm, wire types={q,q,q,q,q}]
            \lstick{$\ket{0}_{a'}$}
                & \qwbundle{}
                & \gategroup[2,steps=9,style={fill=white},%
                             label style={label position=center,anchor=center}]{unary iteration}
                & & & & & & & & & & \rstick{$\ket{0}_{a'}$}\\
            \lstick{$\ket{\ell}_a$} & \qwbundle{} & & & & & & & & & & & \rstick{$\ket{\ell}$}\\
            \lstick{$\sket{0}_{\rm itr}$}
                &
                & \targ{}\wire[u][1]{q}             
                & \ctrl{1}\setwiretype{q}           
                & \targ{}\wire[u][1]{q}             
                & \ctrl{1}                          
                & \targ{}\wire[u][1]{q}             
                & \ \cdots \ 
                & \targ{}\wire[u][1]{q}
                & \ctrl{1}                          
                & 
                & 
                & \rstick{$\sket{0}_{\rm itr}$} \\ 
            \lstick{$\ket{\psi}_s$}
                & \qwbundle{}
                &
                & \gate{U_0}
                &
                & \gate{U_1}
                &
                & \ \cdots \
                &
                & \gate{U_{M-1}}
                &
                &
                &
        \end{quantikz}
        }
        $=:$
        \scalebox{0.9}{
        \begin{quantikz}[row sep={1.2cm,between origins}, column sep=0.3cm,  font=\small]
            \lstick{$\ket{\ell}_a$} & \qwbundle{} & \gate{\text{In}_{\ell}} \wire[d][1]{q} & 
            \\
            \lstick{$\ket{\psi}_s$} & \qwbundle{} & \gate{U_{\ell}} & 
        \end{quantikz}
        }
    \caption{
    Left: $\SELECT$ circuit for $M = 2^m$ terms that implements $\ket{\ell}_a\ket{\psi}_s \to \ket{\ell}_a U_\ell \ket{\psi}_s$ where each $U_\ell$ is controlled on all $m$ ancillary qubits.
    Middle: Schematic $\SELECT$ circuit implemented using unary iteration~\cite{Babbush:2018ywg}.
    Using a clean ancilla register $\sket{0}_{a'}$ of size $m - 2$ and a clean iterator qubit $\sket{0}_{\rm itr}$, unary iteration reduces multi-controlled implementations of $U_\ell$ to singly-controlled calls. Unary iteration  uses $4M-8$ T gates, and the $\sket{0}_{a'}$ and $\sket{0}_{\rm itr}$ qubits are uncomputed and can be reused. 
    Right: Schematic circuit notation (taken from Ref.~\cite{Babbush:2018ywg}) indicating unary iteration over all unitary matrices $U_\ell$.}
    \label{fig:unary_iteration_equiv}
\end{figure}

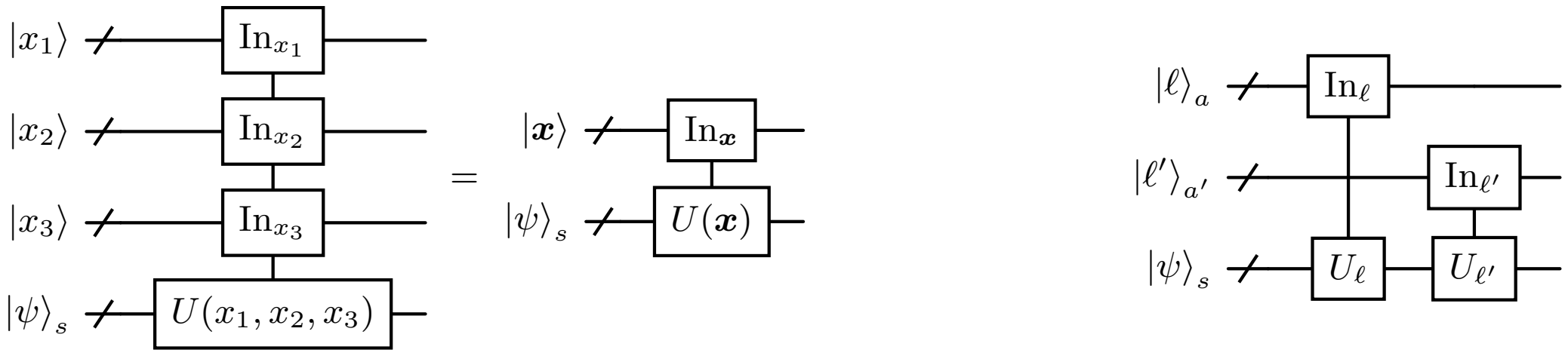
\begin{figure}[t!]
    \centering
        \begin{quantikz}[row sep={0.8cm,between origins}, column sep=0.3cm,  font=\small]
            \lstick{$\ket{x_1}$} & \qwbundle{} & \gate{\text{In}_{x_1}} \wire[d][1]{q} & 
            \\
            \lstick{$\ket{x_2}$} & \qwbundle{} & \gate{\text{In}_{x_2}} \wire[d][1]{q} &
            \\
            \lstick{$\ket{x_3}$} & \qwbundle{} & \gate{\text{In}_{x_3}} \wire[d][1]{q} & 
            \\
            \lstick{$\ket{\psi}_s$} & \qwbundle{} & \gate{U(x_1,x_2,x_3)} & 
        \end{quantikz}
        $=$
        \begin{quantikz}[row sep={0.8cm,between origins}, column sep=0.3cm,  font=\small]
            \lstick{$\ket{\bm{x}}$} & \qwbundle{} & \gate{\text{In}_{\bm{x}}} \wire[d][1]{q} & 
            \\
            \lstick{$\ket{\psi}_s$} & \qwbundle{} & \gate{U(\bm{x})} & 
        \end{quantikz}
        \,
        \hspace{0.9in}
        \begin{quantikz}[row sep={0.8cm,between origins}, column sep=0.35cm]
            \lstick{$\ket{\ell}_a$} & \qwbundle{} & \gate{\text{In}_{\ell}} \wire[d][2]{q} & &
            \\
            \lstick{$\ket{\ell'}_{a'}$} & \qwbundle{} & & \gate{\text{In}_{\ell'}} \wire[d][1]{q} &
            \\
            \lstick{$\ket{\psi}_s$} & \qwbundle{} & \gate{U_{\ell}} & \gate{U_{\ell'}} &
        \end{quantikz}
    \caption{Left: Circuit notation for unary iteration over indices $x_1, x_2$ and $x_3$ stored in three registers $\sket{x_1}\sket{x_2}\sket{x_3}$; the circuit implements $\sket{x_1}\sket{x_2}\sket{x_3}\ket{\psi} \to \sket{x_1}\sket{x_2}\sket{x_3} U(x_1,x_2,x_3) \sket{\psi}$. Each In$_{x_j}$ indicates iteration over all $L$ values of $x_j$, and unary iteration uses $4L^3-8$ T gates and $3\lceil \log_2 L\rceil - 1$ clean ancillas.
    Right: Circuit implementing a product of two $\SELECT$ oracles, i.e., $\sket{\ell}_a \sket{\ell'}_{a'} \ket{\psi} \to \sket{\ell}_a\sket{\ell'}_{a'} U_{\ell'} U_\ell \sket{\psi}_s$. This circuit generates all $M^2$ terms using only $\mathcal{O}(M)$ gates.
    }
    \label{fig:unary_multiple_registers_and_product}
\end{figure}

Unary iteration has several useful properties. First, it can be used to iterate over a number of indices $M$ that is not a power of two for the same T gate cost, i.e., $4M-8$. Second, it can iterate over indices stored in multiple registers, where the number of indices in each register need not be a power of two, with a T gate cost of $4M-8$ (without controls) that is linear in $M$ itself rather than in the next power of two. The number of clean ancillas is set by the total number of index qubits $\sum_i \lceil \log_2 M_i \rceil$. For example, to iterate over all $L^3$ positions, we can iterate over three registers $\sket{x_1}\sket{x_2}\sket{x_3}$ each of size $\lceil \log_2 L \rceil$ using $4L^3-8$ T gates and $3\lceil \log_2 L \rceil - 1$ clean ancillas. The notation for unary iteration over multiple registers is shown in \cref{fig:unary_multiple_registers_and_product}. Lastly, a controlled version of a $\SELECT$ circuit built via unary iteration uses only one additional clean ancilla and 4 additional T gates per control.

Another procedure used throughout this work is the product of block encodings~\cite{Gilyen:2018khw}. Suppose the goal is to implement a block encoding of an operator in the factorized form $\sum_{\ell, \ell'=0}^{M-1} c_\ell c_{\ell'} U_\ell U_{\ell'}$. Rather than iterate over all $M^2$ unitaries, one can implement the $\SELECT$ oracles for $U_\ell$ and $U_{\ell'}$ separately and apply them consecutively in the circuit, hence generating all $M^2$ terms using only $\mathcal{O}(M)$ gates. Here, the individual $\SELECT$ oracles act on different ancillary registers, as shown in the circuit in \cref{fig:unary_multiple_registers_and_product}.

\begin{figure}[t!]
    \centering
        \scalebox{0.75}{
        \begin{quantikz}[row sep={0.75cm,between origins}, column sep=0.2cm, font=\small]
            \lstick{$\ket{\ell_0}_a$} & \qw & \octrl{1} & \ctrl{1} & \ \cdots \ & \ctrl{1} &
            \\
            \lstick{$\ket{\ell_1}_a$} & \qw & \octrl{1} & \octrl{1} & \ \cdots \ & \ctrl{1} &
            \\
             & \setwiretype{n} & \ \vdots \ & \ \vdots \ & \ \ddots \ & \ \vdots \ &
            \\
            \lstick{$\ket{\ell_K}_a$} & \qw & \octrl{1}\wire[u][1]{q} & \octrl{1}\wire[u][1]{q} & \ \cdots \ & \ctrl{1}\wire[u][1]{q}  &
            \\
            \lstick{$\ket{\psi}_s$} & \qwbundle{} & \gate{\gamma_0}  & \gate{\gamma_1}  & \ \cdots \ & \gate{\gamma_{M-1}} &
        \end{quantikz}
        }
        $=$
        \scalebox{0.75}{
        \begin{quantikz}[font=\small, row sep={0.75cm,between origins}, column sep=0.25cm, wire types={q,q,q,q,q,q}]
            \lstick{$\ket{0}_{a'}$}
                & \qwbundle{}
                & \gategroup[2,steps=11,style={fill=white},%
                             label style={label position=center,anchor=center}]{unary iteration}
                & & & & & &[0.35cm] & & & & & & \rstick{$\sket{0}_{a'}$}
            \\
            \lstick{$\ket{\ell}_a$} & \qwbundle{} & & & & & & & & & & & & & \rstick{$\ket{\ell}_a$}
            \\
            \lstick{$\sket{0}_{\rm itr}$}
                &
                & \targ{} \wire[u][1]{q}                    
                & \ctrl{1}\setwiretype{q}           
                & \targ{}\wire[u][1]{q}             
                & \ctrl{1}                          
                & \targ{} \wire[u][1]{q}                    
                & \ \cdots \
                & \targ{} \wire[u][1]{q} 
                & \ctrl{1}\setwiretype{q}           
                & \targ{}\wire[u][1]{q}             
                & \ctrl{1}                          
                & \targ{}  \wire[u][1]{q}                    
                &  
                & \rstick{$\sket{0}_{\rm itr}$}
            \\
            \lstick{$\sket{0}_{\rm acc}$}
                & \targ{}
                &
                & \targ{}
                & \ctrl{1}\setwiretype{q}           
                & \targ{}
                & \ctrl{1}
                & \ \cdots \
                &                
                & \targ{}                
                & \ctrl{1}
                & \wire[u][1]{q} 
                &        
                & 
                & \rstick{$\sket{0}_{\rm acc}$} 
            \\
            \lstick{$\ket{\psi}_s$}
                & \qwbundle{}
                &
                & \gate{X_0}\wire[u][1]{q}
                & \gate{Z_0}
                & \gate{X_1}\wire[u][1]{q}
                & \gate{Z_1}
                & \ \cdots \
                & 
                & \gate{X_{M-2}}\wire[u][1]{q}
                & \gate{Z_{M-2}}
                & \gate{X_{M-1}}\wire[u][1]{q}
                & 
                & 
                &
        \end{quantikz}
        }
        $=:$
        \scalebox{0.82}{
        \begin{quantikz}[row sep={1.2cm,between origins}, column sep=0.3cm,  font=\small]
            \lstick{$\ket{\ell}_a$} & \qwbundle{} & \gate{\text{In}_{\ell}} \wire[d][1]{q} & 
            \\
            \lstick{$\ket{\psi}_s$} & \qwbundle{} & \gate{\gamma_{\ell}} & 
        \end{quantikz}
        }
    \caption{
    Left: $\SELECT$ circuit for $M = 2^K$ terms that implements ranged operations of the form $\ket{\ell}_a \ket{\psi}_s \to \ket{\ell}_a X_\ell \cdot Z_{\ell-1} \dots Z_0 \sket{\psi}_s$ used to block encode Majorana operators. Each ranged term is controlled on all $K$ ancillary qubits, and the length of the required Pauli strings grows with $M$. Middle: Schematic accumulator circuit implemented via unary iteration~\cite{Babbush:2018ywg} in combination with a single clean accumulator qubit. Using a clean ancilla register $\sket{0}_{a'}$ of size $K - 2$, a clean iterator qubit $\sket{0}_{\rm itr}$, and a clean accumulator qubit $\sket{0}_{\rm acc}$, this accumulator circuit reduces not only the multi-controlled implementations of Pauli strings to singly-controlled calls, but also reduces the maximum Pauli-string length to one. This accumulator circuit uses $4M-8$ T gates, and the $\sket{0}_{a'}$, $\sket{0}_{\rm itr}$, and $\sket{0}_{\rm acc}$ qubits are uncomputed and can be reused. Right: Schematic circuit notation (taken from Ref.~\cite{Babbush:2018ywg}) for the accumulator circuit implementing $\ket{\ell}_a \ket{\psi}_s \to \ket{\ell}_a \gamma_\ell \sket{\psi}_s = \ket{\ell}_a X_\ell \cdot Z_{\ell-1} \dots Z_0 \sket{\psi}_s$. When the Majorana operator $\gamma_\ell$ is replaced by $\widetilde \gamma_\ell$, the circuit implements $\ket{\ell}_a \ket{\psi}_s \to \ket{\ell}_a \widetilde \gamma_\ell \sket{\psi}_s = \ket{\ell}_a Y_\ell \cdot Z_{\ell-1} \dots Z_0 \sket{\psi}_s$.}
    \label{fig:accumulator_circ}
\end{figure}
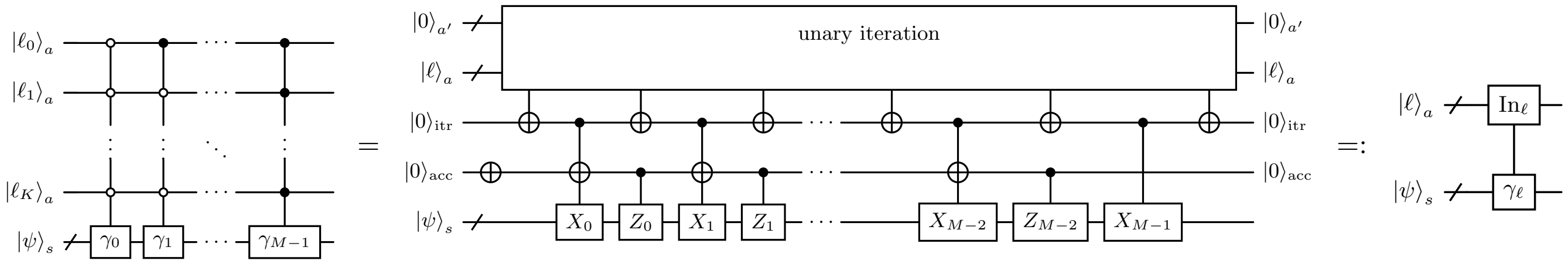

While unary iteration block encodes Pauli strings with a T-gate count independent of their length, the CNOT-gate count and depth grow with the string length. To avoid this overhead, which arises from the Jordan-Wigner mapping, one can use an accumulator circuit~\cite{Babbush:2018ywg}, shown in \cref{fig:accumulator_circ}. An additional accumulator qubit tracks the parity of the $Z$ string, which is updated incrementally over the course of the unary iteration, so that the string itself is never applied. Specifically, if $M$ is the number of fermionic degrees of freedom on the Jordan-Wigner path, ranged Majorana operations of the form $\sket{\ell}_a\ket{\psi}_s \to \sket{\ell}_a X_\ell\cdot Z_{\ell-1} \cdots Z_0\sket{\psi}_s$ (and $X_\ell \to Y_\ell$) can be implemented using $4M-8$ T gates and controlled calls to single-qubit Paulis. Accumulator circuits inherit the useful properties of unary iteration discussed previously.

\begin{lemma}[Accumulator cost~\cite{Babbush:2018ywg}]
\label{lemma:accumulator}
    Let $\sket{\ell}_a$ be an index register with layout $\bm M$ as in \cref{lemma:unary_iteration}, holding only values $\ell < M$, where for multiple registers $\ell$ denotes the position of $(\ell_1,\dots,\ell_r)$ in lexicographic order. Furthermore, let $\sket{\psi}_s$ be a system register of at least $M$ qubits whose ordering matches that of $\ell$ and let $\gamma_\ell = X_\ell Z_{\ell-1}\cdots Z_0$ and $\widetilde\gamma_\ell = Y_\ell Z_{\ell-1}\cdots Z_0$ denote the Jordan-Wigner Majorana operators. The operation $U_{\rm acc(\gamma)}\sket{\ell}\ket{\psi} = \sket{\ell}  \gamma_\ell\sket{\psi}$ (analogously with $\gamma$ replaced by $\widetilde{\gamma}$), controlled on $n_{\rm ctrl}$ qubits, can be implemented using unary iteration and a single qubit to accumulate the effect of the $Z$ string (i.e., the accumulator qubit is in $\ket{1}$ exactly while the iteration visits indices $k<\ell$ and all controls are set, so that a CZ with system qubit $k$ applies $Z_k$).
    This circuit uses $T_{\rm acc}(M, n_{\rm ctrl}) = T_{\unary}(M,n_{\rm ctrl})$ T gates and $Q_{\rm acc}(\bm{M}, n_{\rm ctrl}) = Q_{\unary}(\bm{M}, n_{\rm ctrl})+1$ clean ancillas; the additional clean ancilla is an accumulator qubit, and $T_{\unary}$ and $Q_{\unary}$ are given in \cref{lemma:unary_iteration}.
\end{lemma}

We now turn to the $\PREPARE$ oracles, whose implementation reduces to initial-state preparation. One common scenario requires preparing a vector whose first $M \neq 2^{k}$ entries are identical and whose remaining entries are zero. This can be done with the circuit in Ref.~\cite{Babbush:2018ywg}, which uses $\mathcal{O}(\log M)$ T gates, 2 rotation gates, and 1 clean ancilla qubit. Up to rotation-synthesis errors, this circuit, denoted by $\text{UNIFORM}_M$, implements
\begin{equation}
\label{eq:uniform}
    \text{UNIFORM}_M \ket{0}^{\otimes \lceil \log_2 M \rceil} = \frac{1}{\sqrt{M}}\sum_{j=0}^{M-1} \ket{j}\,.
\end{equation}
The detailed cost of this circuit is given in the following lemma.

\begin{lemma}[Uniform-superposition state preparation (adapted from Ref.~\cite{Babbush:2018ywg})]
    \label{lemma:uniform_coeffs_aa}
    For an integer $M\geq 1$, let $\nu_2(M)$ be its $2$-adic valuation and $K=M/2^{\nu_2(M)}$ its odd part. For $K\geq 3$, the state $\frac{1}{\sqrt{M}}\sum_{j=0}^{M-1}\ket{j}$ can be prepared deterministically (without postselection) by a unitary circuit with
    \begin{equation}
    \begin{split}
        &T_{\uniform}(M,0) = 8\lceil \log_2 K \rceil-8\,,
        \\
        &R_{\uniform}(M,0) = 2\,,
        \\
        &Q_{\uniform}(M,0) = \lceil \log_2 K \rceil\,,
    \end{split}
    \qquad
    \begin{split}
        &T_{\uniform}(M,1) = 8\lceil\log_2K\rceil + 2\lceil \log_2 M \rceil - 4 \,,
        \\
        &R_{\uniform}(M,1) = 2\,,
        \\
        &Q_{\uniform}(M,1) = \lceil \log_2 K \rceil + 1\,,
    \end{split}
    \end{equation}
    T gates, rotation gates, and clean ancillas for the uncontrolled and singly-controlled circuits, respectively.
    When $M$ is a power of two ($K=1$), the costs are
    \begin{equation}
        T_{\uniform}(M,0) = R_{\uniform}(M,0) = Q_{\uniform}(M,0) = 0\,, \qquad
        T_{\uniform}(M,1) = 2\lceil \log_2 M \rceil\,, \quad R_{\uniform}(M,1) = Q_{\uniform}(M,1) = 0\,,
    \end{equation}
    corresponding to preparation using only (controlled) Hadamard gates.
    Higher controlled versions are implemented via \cref{remark:controlled_conv}.
\end{lemma}

Another scenario is to produce a state with $M$ specified amplitudes proportional to $\sqrt{\rho_\ell}$. One choice is the method in Ref.~\cite{Shende:2006onn}, which uses zero ancillas and $\mathcal{O}(M)$ rotation gates. We instead follow Ref.~\cite{Babbush:2018ywg}, which uses $\mathcal{O}(\mu + \log M)$ ancillas, $\mathcal{O}(M)$ T gates, and at most 2 rotation gates. Here, $\mu$ is the number of bits in the classically precomputed ${\rm keep}_\ell$ values described below; because every index starts with the uniform weight $1/M$, this resolves each probability to a multiple of $1/(2^\mu M)$. The method starts from forming a uniform superposition $\frac{1}{\sqrt{M}}\sum_{\ell=0}^{M-1}\ket{\ell}$ using \cref{lemma:uniform_coeffs_aa}, which uses at most two rotation gates. Its most costly step is to load $\lceil\log_2 M\rceil+\mu$ bits of classically precomputed data for each $\ell$ into a quantum register.\footnote{In alias sampling, one classically precomputes, for each index $\ell$, an alternate index ${\rm alt}_\ell\in \{ 0, 1, \ldots , M-1\}$ and a $\mu$-bit integer ${\rm keep}_\ell$, such that drawing $\ell$ uniformly, keeping it with probability ${\rm keep}_\ell/2^\mu$, and replacing it with ${\rm alt}_\ell$ with the remaining probability $1-\mathrm{keep}_\ell/2^\mu$ reproduces the target distribution of coefficients. The circuit does this task coherently by comparing ${\rm keep}_\ell$ with a $\mu$-qubit register $\sigma$ in uniform superposition and swapping $\ell$ with ${\rm alt}_\ell$ when $\sigma\geq{\rm keep}_\ell$; see Ref.~\cite{Babbush:2018ywg} for details.} Iterating over $M$ indices with unary iteration uses $4M-8$ T gates, and storing these bits uses only CNOT gates.\footnote{The T gate cost of the lookup table can be reduced at the expense of additional ancillary qubits~\cite{Berry:2019tlg}. Because this cost is small relative to the $\SELECT$ circuits in this work, we do not consider this alternative here.} Coherent alias sampling converts this information into the associated amplitudes, using $\mathcal{O}(\mu+\log M)$ ancillas and $\mathcal{O}(\mu+\log M)$ T gates. The $\lceil\log_2 M\rceil+2\mu+1$ qubits holding the loaded data and the auxiliary alias-sampling registers cannot be reused, and are included in the block-encoding ancilla count; all other workspace is returned clean. If $\tilde\rho_\ell$ denotes the normalized approximation to $\rho_\ell/\sum_\ell|\rho_\ell|$ produced by alias sampling, accurate to within $1/(2^\mu M)$, then this so-called $\SUBPREPARE$ oracle enacts
\begin{equation}
    \SUBPREPARE \ket{0}^{\otimes \lceil \log_2 M\rceil} \ket{0}^{\otimes \lceil \log_2 M \rceil + 2\mu + 1}= 
    \sum_{\ell=0}^{M-1} \sqrt{
    \tilde\rho_{\ell}} \ket{\ell}\sket{{\rm temp}_\ell}\,,
\end{equation}
where $\sket{{\rm temp}_\ell}$ is a garbage state left over from alias sampling whose qubits cannot be reused for other computations; $\sket{{\rm temp}_\ell}$ does not affect the resulting block encoding. We denote by $T_{\SUBPREPARE}(M, \mu, n_{\rm ctrl})$, $R_{\SUBPREPARE}(M, \mu, n_{\rm ctrl})$, and $Q_{\SUBPREPARE}(M, \mu, n_{\rm ctrl})$ the number of T gates, rotation gates, and ancillary qubits used for $\SUBPREPARE$, respectively; the detailed circuit cost is given in the following lemma.

\begin{lemma}[Cost of $\SUBPREPARE$ (adapted from Ref.~\cite{Babbush:2018ywg})]
\label{lemma:subprep_cost}
Let the index $\ell < M$, with $M_i\geq 2$, be stored with layout $\bm M = (M_1,\dots,M_r)$ as in \cref{lemma:unary_iteration}, and define $n_{\bm M} = \sum_{i=1}^r \lceil\log_2 M_i\rceil$. Let $\tilde\rho_\ell$ be a normalized approximation to $\rho_\ell/\sum_\ell|\rho_\ell|$ to within $1/(2^\mu M)$ for each $\ell$. Further, let $\sket{\cdot}_a$ be the $n_{\bm M}$-qubit index register and $\sket{\cdot}_{b}$ a register of size $1 + 2\mu + n_{\bm M}$. There exists a circuit $\SUBPREPARE$ implementing
\begin{equation}
    \SUBPREPARE \ket{0}_a \ket{0}_b = \sum_{\ell=0}^{M-1} \sqrt{\tilde\rho_{\ell}}\,\ket{\ell}_a\ket{\mathrm{temp}_\ell}_b\,,
\end{equation}
where $\sket{\mathrm{temp}_\ell}_b$ denotes a temporary garbage register used to perform the computation; it remains entangled with $\sket{\cdot}_a$ and cannot be overwritten (hence is included in the block-encoding ancilla count). The circuit uses
\begin{equation}
\begin{split}
    &T_{\SUBPREPARE}(\bm M,\mu,0) = \sum_{i=1}^r T_{\uniform}(M_i, 0) + T_{\unary}(M, 0) + T_{\cmp}(\mu, 0) + 4 n_{\bm M} \,,
    \\
    &R_{\SUBPREPARE}(\bm M, \mu, 0) = \sum_{i=1}^r R_{\uniform}(M_i, 0)\,,
    \\
    &Q_{\SUBPREPARE}(\bm M,\mu, 0) = \max\!\big(\max_i Q_{\uniform}(M_i,0),\, Q_{\unary}(\bm M,0),\, Q_{\cmp}(\mu,0)\big)
\end{split}
\end{equation}
T gates, single-qubit rotations, and clean ancilla qubits (in addition to the $a$ and $b$ registers), respectively. The singly-controlled version uses
\begin{equation}
\begin{split}
    &T_{\SUBPREPARE}(\bm M,\mu,1) =  \sum_{i=1}^r T_{\uniform}(M_i, 1) +T_{\unary}(M, 1) + T_{\cmp}(\mu, 1) + 4 n_{\bm M} + T_{\uniform}(2^\mu, 1) + 4\,,
    \\
    &R_{\SUBPREPARE}(\bm M, \mu, 1) = \sum_{i=1}^r R_{\uniform}(M_i, 1)\,,
    \\
    &Q_{\SUBPREPARE}(\bm M,\mu, 1) = \max\!\big(\max_i Q_{\uniform}(M_i,1),\, Q_{\unary}(\bm M,1),\, Q_{\cmp}(\mu,1)\big)\,.
\end{split}
\end{equation}
For a single register, $\bm M = (M)$ and $n_{\bm M} = \lceil\log_2 M\rceil$. Higher controlled versions are implemented via \cref{remark:controlled_conv}.
\end{lemma}

In several of the $\PREPARE$ circuits in this work, the coefficients loaded by $\SUBPREPARE$ come with additional classical data that depend on the prepared index $\ell$, such as the sign of a coefficient. It is natural to load these flag qubits in the same data lookup that is already performed inside $\SUBPREPARE$, since this avoids a second iteration over the index. This must be done with some care, however.\footnote{In alias sampling, the data lookup at address $\ell$ outputs ${\rm keep}_\ell$ and ${\rm alt}_\ell$, and the index register is subsequently swapped with ${\rm alt}_\ell$ controlled on the result of a comparison with a register in uniform superposition. A flag $f(\ell)$ written at address $\ell$ is therefore correct only on the branch where the index is kept, whereas on the swapped branch the index register holds ${\rm alt}_\ell$ while the flag register still holds $f(\ell)$. To correct this, the lookup at address $\ell$ outputs both $f(\ell)$ and $f({\rm alt}_\ell)$, which adds only CNOT gates, and the two flag registers are swapped under the same control as the index, using one Toffoli gate per flag qubit. After the swap, the first register holds the flag of the prepared index in every branch, and the second becomes part of the entangled temporary state.}
The following corollary of \cref{lemma:subprep_cost} addresses the additional cost of $\SUBPREPARE$ when flag qubits are used.
\begin{corollary}[$\SUBPREPARE$ with flag qubits]
\label{cor:subprep_flags}
    Let $f(\ell)\in\{0,1\}^{n_f}$ be classical data associated with each index $\ell$. The $\SUBPREPARE$ circuit of \cref{lemma:subprep_cost} can be modified to additionally output $\sket{f(\ell)}$ for the prepared index $\ell$, using $4 n_f$ additional T gates and $n_f$ additional qubits in the temporary register. If $f(\ell)$ is instead XORed into a qubit that already holds data, the lookup writes $f(\ell)$ into that qubit and $f(\ell)\oplus f({\rm alt}_\ell)$ into the temporary qubit, and the swap is replaced by a Toffoli gate onto that qubit, controlled on the same control and the temporary qubit; the cost, therefore, remains unchanged.
\end{corollary}

Rather than block encoding $H$ using a single LCU circuit, it can be more natural to block encode groups of terms $H_\ell$ that have similar structure and then combine them. For concreteness, consider $K$ terms $H_\ell$, each with a block encoding $U_{H_\ell} = \PREPARE_\ell^\dagger\cdot\SELECT_\ell\cdot\PREPARE_\ell$ with scale factor $\lambda_\ell$. The goal is to produce a block encoding of $\sum_{\ell=0}^{K-1} \alpha_\ell H_\ell$. A natural approach is to apply another layer of LCU~\cite{Gilyen:2018khw}, with the outer $\SELECT$ applying $U_{H_\ell}$ controlled on the index $\ell$ and the outer $\PREPARE$ encoding the relative weights of the terms. Recursive LCU~\cite{Mukhopadhyay:2023jmj} instead moves the inner state preparations into the outer $\PREPARE$. This leaves the gate count unchanged (since in either form, each $\PREPARE_\ell$ and $\PREPARE_\ell^\dagger$ are applied once per call to the block encoding), but it puts the result in the standard LCU form, with an outer $\SELECT$ that is a direct sum of the $\SELECT_\ell$. Concretely, let $\bar{a}$ be a register of $\lceil \log_2 K \rceil$ ancillas and $a_\ell$ disjoint ancilla registers for each $H_\ell$. Because each $\PREPARE_\ell$ cancels against $\PREPARE_\ell^\dagger$ when the control is off, and commutes with all operations on the other registers, the individual $\PREPARE_\ell$ and $\SELECT_\ell$ can be reorganized into an outer $\PREPARE$ and $\SELECT$ as
\begin{equation}
\label{eq:recursive_be}
    \PREPARE = \PREPARE_F 
    \otimes 
    \bigotimes_{\ell=0}^{K-1} \PREPARE_\ell \otimes \unit_s \,, \qquad 
    \SELECT \sket{\ell}_{\overline a} \sket{a_0,\dots, a_{K-1}}\sket{\psi}_s = \begin{cases}
        \sket{\ell}_{\overline a} \, \SELECT_\ell \sket{a_0,\dots, a_{K-1}}\sket{\psi}_s  \text{ if } \ell < K\,
        \\
        \text{unspecified otherwise}
    \end{cases}\,,
\end{equation}
where $\SELECT_\ell$ acts only on $a_\ell$ and $s$, and $\PREPARE_F\ket{0}_{\bar{a}} = \frac{1}{\sqrt{\lambda_{\rm tot}}}\sum_{\ell=0}^{K-1} \sqrt{\alpha_\ell\lambda_\ell} \ket{\ell}_{\bar{a}}$ encodes the relative weights of the terms.
\begin{figure}
    \centering
    \begin{quantikz}[row sep={0.8cm,between origins}, column sep=0.35cm]
        \lstick{$\ket{0}_{\overline a}$} & \qw & \gate{\PREPARE_F} & \gate{\text{In}_{\ell}}\wire[d][1]{q} & \gate{\PREPARE_F^\dagger} &
        \\
        \lstick{$\ket{0}_{a_0}$} & \qw & \gate{\PREPARE_0} &  \gate[4]{\SELECT_\ell} & \gate{\PREPARE_0^\dagger} &
        \\
        \vdots & \setwiretype{n} & & & &
        \\
        \lstick{$\ket{0}_{a_{K-1}}$} & \qw & \gate{\PREPARE_{K-1}} & & \gate{\PREPARE_{K-1}^\dagger}  &
        \\
        \lstick{$\ket{\psi}_s$} & \qwbundle{} & & & &
    \end{quantikz}
    \caption{Quantum circuit implementing the recursive block-encoding procedure described in \cref{eq:recursive_be}. The full $\SELECT$ oracle is constructed using unary iteration over the individual $\SELECT_\ell$ oracles.}
    \label{fig:recursive_be}
\end{figure}
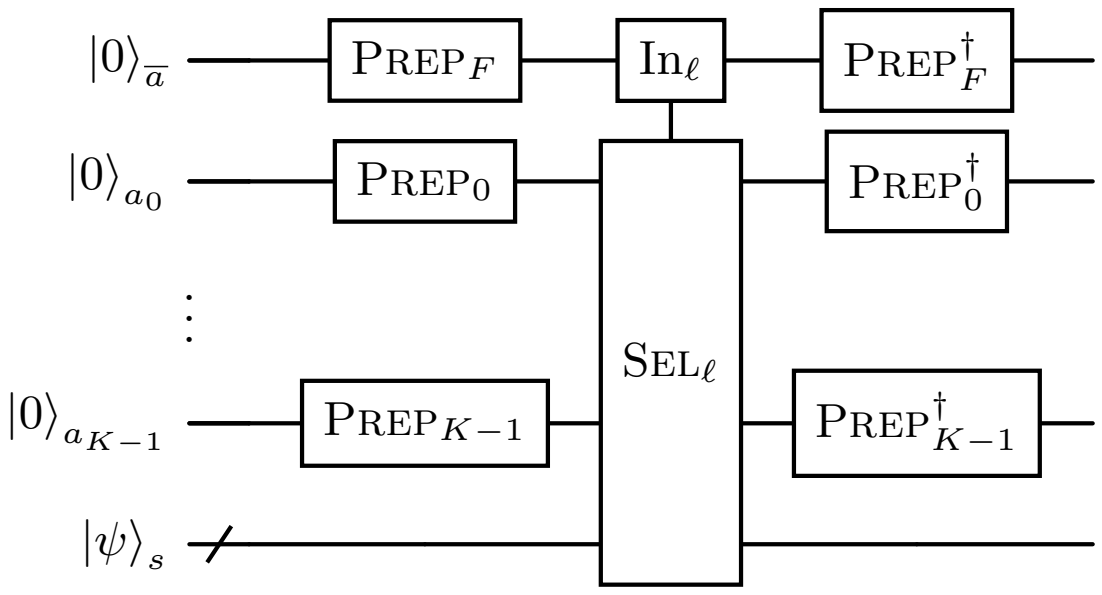
The general circuit for recursive block encoding is shown in \cref{fig:recursive_be} and its cost is given in the following lemma: 
\begin{lemma}[Cost of recursive LCU]
\label{lemma:recursive_lcu}
    For $\ell = 0, \dots, K-1$ with $K \geq 2$, let $U_{H_\ell} = \PREPARE_\ell^\dagger \cdot \SELECT_\ell \cdot \PREPARE_\ell$ be a block encoding of $H_\ell$ with scale factor $\lambda_\ell$ and its own ancilla register $a_\ell$ of $m_\ell$ qubits. Here, $\PREPARE_\ell$ uses $T_{\PREPARE_\ell}$ T gates, and $\SELECT_\ell$, controlled on a single qubit, uses $T_{\SELECT_\ell}(1)$ T gates and $Q_{\SELECT_\ell}(1)$ clean ancillas. Let $\alpha_\ell \geq 0$ and $\lambda_{\rm tot} = \sum_{\ell=0}^{K-1} \alpha_\ell \lambda_\ell$. Then the $\PREPARE$ and $\SELECT$ of \cref{eq:recursive_be} form a block encoding of $\sum_{\ell=0}^{K-1} \alpha_\ell H_\ell$ with scale factor $\lambda_{\rm tot}$ and $\lceil \log_2 K \rceil + \sum_\ell m_\ell$ block-encoding ancillas, and $\SELECT^2 = \unit$ whenever $\SELECT_\ell^2 = \unit$ for all $\ell$. The outer $\SELECT$ is a unary iteration over the $K$ singly-controlled $\SELECT_\ell$, and $W_H$ can be constructed as in \cref{ssec:be_WH_intro}. Controlled on $n_{\rm ctrl}$ qubits, $\SELECT$ uses $T_{\unary}(K, n_{\rm ctrl}) + \sum_{\ell=0}^{K-1} T_{\SELECT_\ell}(1)$ T gates and $Q_{\unary}(K, n_{\rm ctrl}) + \max_\ell Q_{\SELECT_\ell}(1)$ clean ancillas, while $\PREPARE$ uses $\sum_\ell T_{\PREPARE_\ell}$ T gates together with at most $2^{\lceil \log_2 K \rceil} - 1$ single-qubit rotations for $\PREPARE_F$~\cite{Shende:2006onn}. The $\PREPARE_\ell$ need not be controlled, since they cancel against $\PREPARE_\ell^\dagger$ when the control is off.
\end{lemma}

In this work, we use at most $K = 8$ groupings, making the overhead negligible. This procedure and its cost are summarized in rule~\ref{rule:recursive}.

\subsection{Improved methods for block encoding the bosonic-field operators}
\label{app:be_bosonic}In this appendix, we present the circuit constructions and proofs behind \cref{rule:comparator} in the main text. Throughout, $X$ denotes either $\pi_I(\bm{x})$ or $\Pi^{(p)}_I(\bm{x}) = F\Pi_I(\bm{x})F^\dagger$ acting on a single $n_b$-qubit field register, and $x_{\rm max}$ denotes the corresponding cutoff, $\pi_{\rm max}$ or $\Pi_{\rm max}$. Both operators are diagonal in the computational basis $\{\ket{k}\}$ of the field register, and by \cref{eq:pi_in_terms_of_Uj} $X/x_{\rm max}$ is the equal-weight average of the $2^{n_b}$ diagonal matrices $U^{(j)} = \sum_k (-1)^{[k<j]}\ketbra{k}{k}$.

The bosonic terms in $H_{D\pi}$ require block encodings $X$, together with its powers and products. The Pauli decomposition of $\pi_I$ and $\Pi^{(p)}_I$ contains sums of $\mathcal{O}(n_b)$ Pauli-$Z$ operators~\cite{Klco:2018zqz}, so $\pi_I^q$ is a sum of $\mathcal{O}(n_b^q)$ terms, which naively suggests a comparable block-encoding cost. For $q=4$, this cost was reduced to $\mathcal{O}(n_b^2)$ in Ref.~\cite{Hardy:2024ric}.\footnote{There are several methods for block encoding bosonic field operators in Ref.~\cite{Hardy:2024ric}, and the one we are referring to is called equal-weight LCU in the manuscript.} The asymptotic scaling was further reduced using a QSVT algorithm to $\mathcal{O}(d n_b \log n_b)$ in Ref.~\cite{Kane:2024odt} for block encoding degree-$d$ functions $f(X)$, using $\mathcal{O}(d n_b)$ rotation gates. Similar scaling was achieved for $q=2$ in Ref.~\cite{Godwood:2026yvj}, using $\mathcal{O}(n_b + \log(1/\epsilon))$ T gates to construct a block encoding of $X^2$ with spectral-norm error $\mathcal{O}(\epsilon)$. In this work, we develop new methods to block encode arbitrary powers and products exactly, using $\mathcal{O}(q n_b)$ T gates and no rotation gates.

The starting point is the comparator-based block encoding of individual field operators from Ref.~\cite{Hardy:2024ric}. 
\begin{lemma}[Block encoding of $X \in \{\pi_I$,$\Pi^{(p)}_I\}$~\cite{Hardy:2024ric}]
\label{lemma:be_of_X}
Let $\ket{\cdot}_a^{\otimes n_b}$ and $\ket{\cdot}_s^{\otimes n_b}$ be registers of $n_b$ qubits. 
Define
\begin{equation}
    \PREPARE \sket{0}_a = \frac{1}{\sqrt{2^{n_b}}}\sum_{j=0}^{2^{n_b}-1} \ket{j}_a\,, \qquad \SELECT\sket{j}_a\sket{\psi}_s = \sket{j} U^{(j)}\sket{\psi}\,.
\end{equation}
Then $\PREPARE^\dagger \cdot \SELECT \cdot \PREPARE$ is an $(x_{\rm max},n_b)$ block encoding of $X$, and $\SELECT^2 = \unit$. The circuit can be implemented using
\begin{equation}
    T_{\rm field}(n_b, 0) = T_{\rm field}(n_b, 1) = 4n_b\,, \qquad
    Q_{\rm field}(n_b, 0) = Q_{\rm field}(n_b, 1) = n_b+1
\end{equation}
T gates and clean ancillas, respectively, for the uncontrolled and singly-controlled implementations; the singly-controlled version costs the same as the uncontrolled one because only the gate $Z$ that extracts the phase must be controlled. The physical conjugate field $\Pi_I(\bm{x})$ is block encoded by conjugating the circuit that block encodes $\Pi^{(p)}_I(\bm{x})$ with a Fourier transform on the associated system register; since the FT acts only on the system register, the scale factor, the ancilla count, and $\SELECT^2 = \unit$ are unchanged.
\end{lemma}
\begin{proof}
    The proof is presented in Ref.~\cite{Hardy:2024ric}.
    To summarize, the first comparator circuit in $\SELECT$ computes whether $k<j$ into a single output ancilla using $n_b$ logical-AND computations, which costs $4n_b$ T gates and $n_b$ additional clean ancillas for the intermediate AND values, giving $n_b+1$ clean ancillas in total. Because the comparator computes and uncomputes its ancillas unconditionally, a controlled call requires controlling only the phase-extraction $Z$ gate, giving $T_{\rm field}(n_b,1) = T_{\rm field}(n_b,0)$.
\end{proof}

Products of field operators acting on \emph{different} registers (e.g., $\pi_I(\bm{x})\pi_J(\bm{y})$ with $\bm{x} \neq \bm{y}$ or $I \neq J$) can be block encoded by multiplying the individual block-encoding circuits. Because the two $\SELECT$ oracles act on disjoint registers, they commute, so the $\SELECT^2 = \mathds{1}$ property is preserved and the cost is simply additive~\cite{Hardy:2024ric}.
 
For powers of a \emph{single} field operator, such as $\pi_I^2(\bm{x})$, the situation is more subtle, because multiple copies of $\SELECT$ act on the same system register. The method of Ref.~\cite{Hardy:2024ric} handles $\pi^2$ using quantum arithmetic as a preprocessing step, using $\mathcal{O}(n_b^2)$ T gates. We give an improved construction that reduces this to $\mathcal{O}(n_b)$ while preserving the $\SELECT^2 = \mathds{1}$ property.
 
\begin{theorem}[Block encoding of $X^2$]
\label{thm:be_of_Xsq}
Let $X$ denote either $\pi_I$ or $\Pi^{(p)}_I$ acting on a single mode. For $n_{\rm ctrl} \in \{0,1\}$, there exists an $(x_{\rm max}^2,2n_b)$ block encoding of $X^2$ whose implementation controlled on $n_{\rm ctrl}$ qubits uses $2T_{\rm field}(n_b, n_{\rm ctrl})$ T gates and $Q_{\rm field}(n_b, n_{\rm ctrl})$ clean ancillas. Clean ancillas are reused between the two sequentially implemented comparator circuits. A controlled call requires controlling only the two $Z$ gates that extract the necessary phases. The $\SELECT$ oracle satisfies $\SELECT^2 = \mathds{1}$.
\end{theorem}
\begin{proof}
The construction follows by multiplying two block-encoding circuits of individual $\pi_I$ (or $\Pi^{(p)}_I$) operators from \cref{lemma:be_of_X}. Using two independent ancillary registers $\ket{\cdot}_{a_1}$ and $\ket{\cdot}_{a_2}$ each of size $n_b$, we define $\PREPARE = H^{\otimes n_b}_{a_1} \otimes H^{\otimes n_b}_{a_2}$ and $\SELECT = \SELECT_1 \cdot \SELECT_2$, where each $\SELECT_\ell$ is the comparator circuit from \cref{lemma:be_of_X} acting on ancillary register $a_\ell$. The key observation is that, although $\SELECT_1$ and $\SELECT_2$ act on the same system register, they commute because each $\SELECT_\ell$ fully uncomputes its scratch register, leaving only the phases $(-1)^{[k<j_\ell]}$ extracted by the $Z$ gate. Since phases commute, $\SELECT_1 \SELECT_2 = \SELECT_2 \SELECT_1$, and therefore $\SELECT^2 = \SELECT_1^2 \SELECT_2^2 = \mathds{1}$.
\end{proof}

\begin{corollary}[Block encoding of $X^q$]
\label{cor:be_of_Xp}
Let $X$ denote $\pi_I$ or $\Pi_I^{(p)}$. Then, for any integers $q \geq 1$ and $n_{\rm ctrl} \in \{0,1\}$, there exists a circuit constructing an $(x_{\rm max}^q,q n_b)$ block encoding of $X^q$ whose implementation controlled on $n_{\rm ctrl}$ qubits uses $qT_{\rm field}(n_b, n_{\rm ctrl})$ T gates and $Q_{\rm field}(n_b, n_{\rm ctrl})$ clean ancillas, with $\SELECT^2 = \mathds{1}$.
\end{corollary}
\begin{proof}
    Higher powers are generated by multiplying additional block-encoding circuits, as in \cref{thm:be_of_Xsq}.
\end{proof}

Together with the preceding observation for operators on different registers, this result gives exact block encodings of arbitrary products $\prod_m X_m^{q_m}$ of field operators at a cost additive in the cost of each factor.

Note that when block encoding sums involving many $\pi_I(\bm{x})$ and $\Pi_I^{(p)}(\bm{x})$ terms, one does not need a separate set of $n_b$ ancillas per operator appearing in the sum. To see this, consider block encoding $\sum_{\bm{x},I} \pi_I(\bm{x})^2$. Expanding in terms of $U^{(j)}$ operators via \cref{eq:pi_in_terms_of_Uj}, one gets
\begin{equation}
    \sum_{\bm{x},I} \pi_I(\bm{x})^2 = \frac{\pi_{\rm max}^2}{2^{2n_b}} \sum_{\bm{x},I}\sum_{j,j'=0}^{2^{n_b}-1} U^{(j)}_I(\bm{x})U_I^{(j')}(\bm{x})\,,
\end{equation}
which shows that, irrespective of the number of modes in the sum, each unitary term in the sum can be indexed using $3\lceil \log_2 L \rceil$ qubits for position, $2$ qubits for isospin, and $2n_b$ qubits for the pair of indices $(j,j')$. In other words, a common register is placed in superposition over all $(\bm{x},I,j,j')$, with each basis state labeling the corresponding unitary $U_I^{(j)}(\bm{x})U_I^{(j')}(\bm{x})$ to be applied by $\SELECT$. Therefore, a separate set of ancillas is not required for each field operator in the sum.

\section{Detailed block-encoding circuits for nuclear EFTs
\label{app:BE-details}}
In this appendix, we provide detailed circuits for block encoding the pionless and static- and dynamical-pion EFT Hamiltonians. These circuits follow the rules outlined in \cref{ssec:be_rules} and the algorithms detailed in App.~\ref{app:circuit_primitives}.

\subsection{Circuit construction for pionless EFT}
\label{app:detailed_circuits_pionless}
In this section, we provide detailed circuits for block encoding the pionless EFT Hamiltonian. We first present the circuits that block encode the individual terms $\widetilde H_{ZZ}$, $\widetilde H_{ZZZ}$, and $\widetilde H_{\rm hop}$ [introduced in \cref{eq:Hhop,eq:Hzz,eq:Hzzz}], and then the recursive-LCU circuit that combines them. Both the cost of controlled queries to each $\SELECT$ oracle and uncontrolled queries to each $\PREPARE$ oracle will be quoted, since these are the operations relevant to recursive LCU [see \cref{eq:recursive_be}].

\begin{lemma}[Block encoding of onsite interactions $\widetilde H_{ZZ}$ and $\widetilde H_{ZZZ}$]
\label{lemma:BE_Hzz_Hzzz}
Let $X \in \{ZZ, ZZZ\}$ with $M_{ZZ} = 6L^3$ and $M_{ZZZ} = 4L^3$. There exists a circuit implementing a $(\widetilde \lambda_{X},n_{X}) = (M_X,\lceil \log_2 M_X \rceil)$ block encoding of $\widetilde H_{X}$ of the form $\PREPARE^\dagger_X \cdot \SELECT_X \cdot \PREPARE_X$, whose singly-controlled implementation uses one controlled $\SELECT_X$ and two uncontrolled $\PREPARE_X$ oracles, with
\begin{equation}
    \begin{split}
        &T_{\SELECT_X}(L,1) = T_\unary(M_X, 1)\,,
        \\
        &R_{\SELECT_X}(L,1) = 0\,,
        \\
        &Q_{\SELECT_X}(L,1) = Q_{\unary}(M_X, 1)\,,
    \end{split}
    \qquad \quad
    \begin{split}
        &T_{\PREPARE_X}(L) = T_\uniform(M_X)\,,
        \\
        &R_{\PREPARE_X}(L) = R_{\uniform}(M_X)\,,
        \\
        &Q_{\PREPARE_X}(L) = Q_{\uniform}(M_X)\,,
    \end{split}
\end{equation}
T gates, rotation gates, and clean ancillas per oracle, respectively. Expanding via \cref{lemma:unary_iteration,lemma:uniform_coeffs_aa} and writing the odd part of $M_X$ as $K_X = M_X/2^{\nu_2(M_X)}$ gives
\begin{equation}
    \begin{split}
        &T_{\SELECT_X}(L,1) = 4M_X - 4\,,
        \\
        &R_{\SELECT_X}(L,1) = 0\,,
        \\
        &Q_{\SELECT_X}(L,1) = \lceil \log_2 M_X \rceil\,,
    \end{split}
    \qquad \quad
    \begin{split}
        &T_{\PREPARE_X}(L) = \begin{cases} 8\lceil \log_2 K_X \rceil - 8\,, & K_X \geq 3\,,\\ 0\,, & K_X = 1\,,\end{cases}
        \\
        &R_{\PREPARE_X}(L) = \begin{cases} 2\,, & K_X \geq 3\,,\\ 0\,, & K_X = 1\,,\end{cases}
        \\
        &Q_{\PREPARE_X}(L) = \begin{cases} \lceil \log_2 K_X \rceil\,, & K_X \geq 3\,,\\ 0\,, & K_X = 1\,.\end{cases}
    \end{split}
\end{equation}
The block encoding uses $\max(Q_{\SELECT_X}(L,1), Q_{\PREPARE_X}(L)) = \lceil \log_2 M_X \rceil$ clean ancillas.
\end{lemma}
\begin{proof}
    Since no operation other than the unary iteration acts on the position or spin-isospin labels individually, we store the combined index $\ell < M_X$ in a single register of $\lceil \log_2 M_X \rceil$ qubits. Compared with separate registers, this choice uses fewer ancilla qubits and a single $\text{UNIFORM}_{M_X}$, at the same T cost for unary iteration. Then, $\SELECT_X$ is unary iteration (\cref{lemma:unary_iteration}) over $M_X$ Pauli operators, whose controlled implementations are Clifford and contribute no T or rotation gates. $\PREPARE_X$ is uniform state preparation over $M_X$ states (\cref{lemma:uniform_coeffs_aa}); $\PREPARE_X^\dagger$ has the same cost. The oracles run sequentially, so clean ancillas are reused.
\end{proof}

We now discuss the hopping term $\widetilde H_{\rm hop}$. Here, we use accumulator circuits (\cref{lemma:accumulator}) to avoid the long Pauli strings that would result from the Jordan-Wigner mapping in three spatial dimensions with periodic boundary conditions. The accumulator circuits keep both the T-gate and CNOT-gate counts as $\mathcal{O}(L^3)$. To implement $\SELECT_{\rm hop}$, we use two accumulator circuits to implement products of Majorana operators $\gamma_\sigma(\bm{x})$ and $\widetilde{\gamma}_{\sigma'}(\bm{y})$. This circuit generates all combinations of hopping terms, including unphysical interactions. The $\PREPARE_{\rm hop}$ oracle is then constructed to ensure these have zero amplitude in the resulting block encoding.

\begin{figure*}[t]    
\scalebox{0.8}{
\begin{quantikz}[row sep={0.8cm,between origins}, column sep=0.4cm]
    \lstick{$\sket{\rm ctrl}$} & & \ctrl{1} & \ctrl{5} &
    \\
    \lstick{$\sket{x_1}$} & \qwbundle{} & \gate{\text{In}_{x_1}} \wire[d][1]{q} &&
    \\
    \lstick{$\sket{x_2}$} & \qwbundle{} & \gate{\text{In}_{x_2}} \wire[d][1]{q} &&
    \\
    \lstick{$\sket{x_3}$} & \qwbundle{} & \gate{\text{In}_{x_3}} \wire[d][1]{q} &&
    \\
    \lstick{$\sket{\sigma}$} & \qwbundle{} & \gate{\text{In}_{\sigma}} \wire[d][5]{q} &&
    \\
    \lstick{$\sket{y_1}$} & \qwbundle{} & & \gate{\text{In}_{y_1}} \wire[d][1]{q} &
    \\
    \lstick{$\sket{y_2}$} & \qwbundle{} & & \gate{\text{In}_{y_2}} \wire[d][1]{q} &
    \\
    \lstick{$\sket{y_3}$} & \qwbundle{} & & \gate{\text{In}_{y_3}} \wire[d][1]{q} & 
    \\
    \lstick{$\sket{\sigma'}$} & \qwbundle{} & & \gate{\text{In}_{\sigma'}} \wire[d][1]{q} &
    \\
    \lstick{$\sket{\psi}$} & \qwbundle{} & \gate{\gamma_{\sigma}(\bm{x})} & \gate{\widetilde{\gamma}_{\sigma'}(\bm{y})} & 
\end{quantikz}
}
\hspace{0.25in}
\scalebox{0.8}{
\begin{quantikz}[row sep={0.8cm,between origins}, column sep=0.4cm]
    \lstick{$\sket{0}_{x_1}$} & \qwbundle{} & \gate{\text{UNIFORM}_L} & \ctrl{4} &&&&&&&&& \swap{4} & &&
    \\
    \lstick{$\sket{0}_{x_2}$} & \qwbundle{} & \gate{\text{UNIFORM}_L} & & \ctrl{4} &&&&&&&&& \swap{4} &&
    \\
    \lstick{$\sket{0}_{x_3}$} & \qwbundle{} & \gate{\text{UNIFORM}_L} & & & \ctrl{4} &&&&&&&&& \swap{4} &
    \\
    \lstick{$\sket{0}_{\sigma}$} & \qwbundle{} & \gate{\mathsf{H}^{\otimes 2}} & & & & \ctrl{4} &&&&&&&&&
    \\
    \lstick{$\sket{0}_{y_1}$} & \qwbundle{} & & \targ{} & & & & \swap{1} & \swap{2} & \gate{+1 \text{ mod } L} & \swap{2} & \swap{1} & \swap{6} & &&
    \\
    \lstick{$\sket{0}_{y_2}$} & \qwbundle{} & & & \targ{} & & & \swap{3} & & & & \swap{3} & & \swap{5} &&
    \\
    \lstick{$\sket{0}_{y_3}$} & \qwbundle{} & & & & \targ{} & & & \swap{2} & & \swap{2} & & & & \swap{4} &
    \\
    \lstick{$\sket{0}_{\sigma'}$} & \qwbundle{} & & & & & \targ{} & & & & & & &&&
    \\
    \lstick{$\sket{0}_{d_0}$} & & \gate[2]{\text{UNIFORM}_3} & & & & & \octrl{1} & \ctrl{1} & & \ctrl{1} & \octrl{1} & &&&
    \\
    \lstick{$\sket{0}_{d_1}$} & & & & & & & \ctrl{0} & \octrl{0} & & \octrl{0} & \ctrl{0} &&&&
    \\
    \lstick{$\sket{0}_{fb}$} & & \gate{\mathsf{H}} & &&&&&&&& & \ctrl{0} & \ctrl{0} & \ctrl{0} &
\end{quantikz}
}
\caption{Left and right show the $\SELECT_{\rm hop}$ (singly controlled) and $\PREPARE_{\rm hop}$ oracles, respectively, for block encoding the hopping Hamiltonian $\widetilde H_{\rm hop}$ in lattice nuclear EFTs of this work. The circuit in the left follows the example in \cref{fig:unary_multiple_registers_and_product}, with the unary-iteration circuit defined in \cref{fig:unary_iteration_equiv}. The circuit in the right uses the uniform-superposition state-preparation subcircuit, implementing \cref{eq:uniform} on the associated register via \cref{lemma:uniform_coeffs_aa}.
}
\label{fig:lcu_oracles_hop}
\end{figure*}
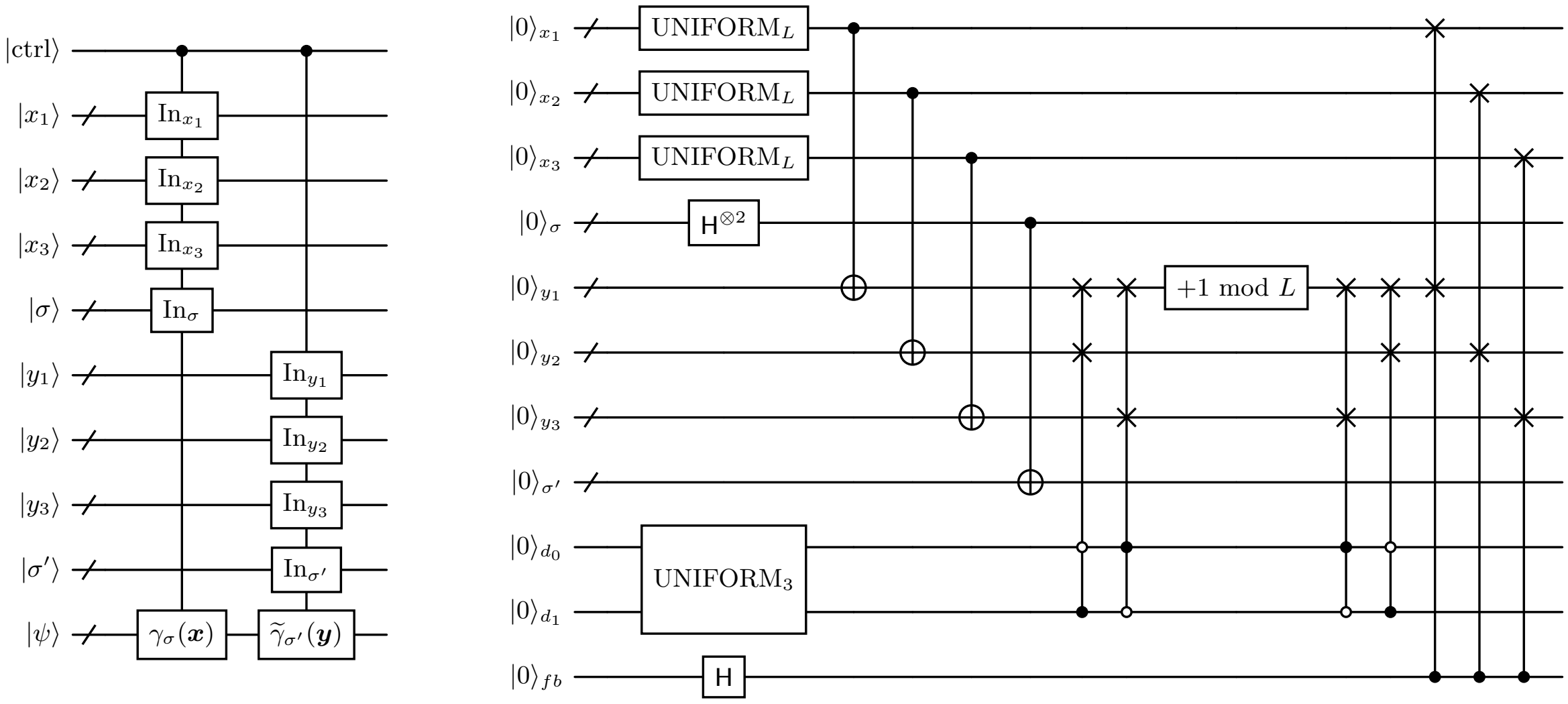

Consider the ancillary registers $\ket{0}_{\bm{x}}^{\otimes 3\lceil\log_2 L\rceil}\ket{0}_{\sigma}^{\otimes 2} \ket{0}_{\bm{y}}^{\otimes 3\lceil \log_2 L\rceil} \ket{0}_{\sigma'}^{\otimes 2}$ that store the lattice-site and spin-isospin indices used by the two accumulator circuits. The $\PREPARE$ oracle uses a register $\sket{0}_d^{\otimes 2}$ to index the three hopping directions and a qubit $\sket{0}_{fb}$ to index between forward and backward hopping. To block encode $\widetilde{H}_{\rm hop}$, the following oracles are constructed.
\begin{definition}[Oracles for block encoding $\widetilde{H}_{\rm hop}$]
\label{def:be_Hhop}
    Let $\SELECT_{\rm hop}$ and $\PREPARE_{\rm hop}$ be oracles satisfying
    \begin{equation}
    \label{eq:sel-hop-def}
        \SELECT_{\rm hop} \ket{\bm{x}} \ket{\sigma} \ket{\bm{y}} \ket{\sigma'} \ket{\psi} = \ket{\bm{x}} \ket{\sigma} \ket{\bm{y}} \ket{\sigma'}\, \widetilde\gamma_{\sigma'}(\bm{y})\,\gamma_{\sigma}(\bm{x}) \ket{\psi}\,,
    \end{equation}
    and
    \begin{equation}
    \begin{split}
        \PREPARE_{\rm hop} \ket{0}_{\bm{x}}\ket{0}_{\sigma} \ket{0}_{\bm{y}} \ket{0}_{\sigma'}\sket{0}_d \sket{0}_{fb} = \frac{1}{\sqrt{24L^3}}\sum_{\bm{x},\sigma} \sum_{d}\Big( &\ket{\bm{x}} \ket{\sigma}\ket{\bm{x} + \hat e_d} \ket{\sigma}\ket{d}\ket{0}_{fb} 
        + \ket{\bm{x}} \ket{\sigma}\ket{\bm{x} - \hat e_d} \ket{\sigma}\ket{d}\ket{1}_{fb}\Big)\,,
    \end{split}
    \end{equation}
    where addition is modulo $L$.
    Then $\PREPARE^\dagger_{\rm hop} \cdot \SELECT_{\rm hop} \cdot \PREPARE_{\rm hop}$ is a $(\widetilde \lambda_{\rm hop},n_{\rm hop})$ block encoding of $\widetilde{H}_{\rm hop}$ with $n_{{\rm hop}} = 6\lceil \log_2 L\rceil +7$ and scale factor $\widetilde \lambda_{\rm hop} = 24L^3$.
\end{definition}

We now describe the circuit that implements the controlled-$\SELECT$ oracle.
\begin{theorem}[Circuit for $\SELECT$ oracle for $\widetilde{H}_{\rm hop}$]
\label{thm:sel_Hhop}
    The left circuit in \cref{fig:lcu_oracles_hop} implements the controlled $\SELECT_{\rm hop}$ oracle in \cref{def:be_Hhop} using
    \begin{equation}
        \begin{split}
            &T_{\SELECT_{\rm hop}}(L, 1) =2T_{\rm acc}(4L^3, 1) = 32L^3 - 8\,,
            \\
            &R_{\SELECT_{\rm hop}}(L, 1) = 0\,,
            \\
            &Q_{\SELECT_{\rm hop}}(L, 1) = Q_{\rm acc}\big((L,L,L,4), 1\big) = 3\lceil \log_2 L \rceil + 3\,,
        \end{split}
    \end{equation}
    T gates, rotation gates, and clean ancillas, respectively.
\end{theorem}
\begin{proof}
    By \cref{lemma:accumulator}, applying $U_{{\rm acc}(\gamma)}$ to the registers $\sket{\bm{x}}\sket{\sigma}$ followed by $U_{{\rm acc}(\widetilde\gamma)}$ to the registers $\sket{\bm{y}}\sket{\sigma'}$ gives
    \begin{equation}
        U_{{\rm acc}(\widetilde\gamma)}\, U_{{\rm acc}(\gamma)} \ket{\bm{x}}\ket{\sigma}\ket{\bm{y}}\ket{\sigma'} \ket{\psi} = \ket{\bm{x}}\ket{\sigma}\ket{\bm{y}}\ket{\sigma'}\, \widetilde\gamma_{\sigma'}(\bm{y})\,\gamma_{\sigma}(\bm{x}) \ket{\psi}\,,
    \end{equation}
    which is $\SELECT_{\rm hop}$ as defined in \cref{eq:sel-hop-def}.
    Both accumulator circuits (\cref{lemma:accumulator}) iterate over all $4L^3$ fermionic DOFs, with the registers nested in the order of the Jordan-Wigner path $\ind(\bm{x},\sigma)$ in \cref{eq:jw_path}, using $2T_{\rm acc}(4L^3,1)$ T gates.
    These circuits are implemented sequentially, so clean ancillas are reused, needing only $Q_{\rm acc}\big((L,L,L,4), 1\big)$ such ancillas.
\end{proof}

We now describe the $\PREPARE$ circuit and its controlled implementation. The controlled implementation appears in App.~\ref{app:detailed_circuits_OPE} when we block encode the static-pion Hamiltonian using a procedure different from recursive LCU.

\begin{theorem}[Circuit for $\PREPARE$ oracle for $\widetilde{H}_{\rm hop}$]
\label{thm:prep_Hhop}
    The right circuit in \cref{fig:lcu_oracles_hop} implements the $\PREPARE$ oracle for $\widetilde{H}_{\rm hop}$ specified in \cref{def:be_Hhop} using 
    \begin{align}
        &T_{\PREPARE_{\rm hop}}(L) = 3T_{\uniform}(L,0) + T_{\uniform}(3,0) + T_{\rm add}^{\rm const}(\lceil \log_2 L \rceil) + 28\lceil \log_2 L \rceil + 16\,, \nonumber
        \\
        &R_{\PREPARE_{\rm hop}}(L) = 3R_{\uniform}(L,0) + R_{\uniform}(3,0)\,,
        \\
        &Q_{\PREPARE_{\rm hop}}(L) = \max(Q_{\uniform}(L,0)\,, Q_{\rm add}^{\rm const}( \lceil \log_2 L \rceil))\,, \nonumber
    \end{align}
    T gates, rotation gates, and clean ancillas, respectively. The singly-controlled implementation uses 
    \begin{align}
        &T_{\PREPARE_{\rm hop}}(L,1) = 3T_{\uniform}(L,1) + T_{\uniform}(3,1) + T_{\rm add}^{\rm const}(\lceil \log_2 L \rceil, 1) + 40\lceil \log_2 L \rceil + 42\,,  \nonumber
        \\
        &R_{\PREPARE_{\rm hop}}(L,1) = 3R_{\uniform}(L, 1) + R_{\uniform}(3, 1)\,,
        \\
        &Q_{\PREPARE_{\rm hop}}(L,1) = \max(Q_{\uniform}(L, 1)\,, Q_{\rm add}^{\rm const}( \lceil \log_2 L \rceil, 1))\,.\nonumber
    \end{align}
    Expanding via \cref{lemma:uniform_coeffs_aa,lemma:mod_addition} with $\bar L$ the odd part of $L$ gives
    \begin{align}
        &T_{\PREPARE_{\rm hop}}(L) = \begin{cases} 44\lceil \log_2 L \rceil + 24\lceil \log_2 \bar L \rceil\,, & \bar L \geq 3\,,\\ 44\log_2 L + 24\,, & \bar L = 1\,,\end{cases} \nonumber
        \\
        &R_{\PREPARE_{\rm hop}}(L) = \begin{cases} 8\,, & \bar L \geq 3\,,\\ 2\,, & \bar L = 1\,,\end{cases}
        \\
        &Q_{\PREPARE_{\rm hop}}(L) = 3\lceil \log_2 L \rceil + 3\,, \nonumber
    \end{align}
    and the singly-controlled implementation uses
    \begin{align}
        &T_{\PREPARE_{\rm hop}}(L,1) = \begin{cases} 62\lceil \log_2 L \rceil + 24\lceil \log_2 \bar L \rceil + 46\,, & \bar L \geq 3\,,\\ 62\log_2 L + 58\,, & \bar L = 1\,,\end{cases} \nonumber
        \\
        &R_{\PREPARE_{\rm hop}}(L,1) = \begin{cases} 8\,, & \bar L \geq 3\,,\\ 2\,, & \bar L = 1\,,\end{cases}
        \\
        &Q_{\PREPARE_{\rm hop}}(L,1) = 3\lceil \log_2 L \rceil + 3\,. \nonumber
    \end{align}
\end{theorem}

\begin{proof}
    The circuit in \cref{fig:lcu_oracles_hop} proceeds in three steps:
    \begin{enumerate}
        \item Place the $\sket{0}_{\bm{x}} \sket{0}_{\sigma}$ register in an equal superposition using three queries to the uniform state-preparation circuit (each acting on one of the $x_1$, $x_2$, and $x_3$ qubit registers) and two Hadamard gates (acting on the two-qubit $\sigma$ register), and then use a CNOT ladder to copy $\bm{x}$ and $\sigma$ component-wise into the $\sket{0}_{\bm{y}} \sket{0}_{\sigma'}$ register. The state after this step is
        \begin{equation}
        \label{eq:prep_Hhop_step1}
            \ket{0}_{\bm{x}}\ket{0}_{\sigma} \ket{0}_{\bm{y}} \ket{0}_{\sigma'} \mapsto \frac{1}{\sqrt{4L^3}}\sum_{\bm{x},\sigma} \ket{\bm{x}} \ket{\sigma} \ket{\bm{x}} \ket{\sigma}\,.
        \end{equation}
        Using \cref{lemma:uniform_coeffs_aa}, this step uses $3 T_{\uniform}(L,0)$ T gates, $3R_{\uniform}(L,0)$ rotation gates, and $Q_{\uniform}(L,0)$ clean ancillas (reused among each uniform state-preparation circuit). 

        \item To generate the forward-hopping terms, initialize $\sket{0}_d^{\otimes 2}$ in a uniform superposition of $\ket{0}, \ket{1}$, and $\ket{2}$. Controlled on $\sket{d}$, swap the $\sket{y_2}$ and $\sket{y_3}$ registers into the active $\sket{y_1}$ register; in this way, one only has to apply the $+1 \mod{L}$ circuit to the single active register. After incrementing the active register, undo the controlled SWAP operations, yielding
        \begin{equation}
        \label{eq:prep_Hhop_step2}
             {\rm Eq}.\,\eqref{eq:prep_Hhop_step1} \mapsto \frac{1}{\sqrt{12L^3}}\sum_{\bm{x},\sigma} \sum_{d}\ket{\bm{x}} \ket{\sigma}\ket{\bm{x} + \hat e_d} \ket{\sigma}\ket{d}\,.
        \end{equation}
        Initializing $\sket{\cdot}_d^{\otimes 2}$ using uniform-superposition state preparation uses $T_{\uniform}(3,0)$ T gates, $R_{\uniform}(3,0)$ rotation gates, and $Q_{\uniform}(3,0)$ clean ancillas. The four sets of $\lceil \log_2 L\rceil$ SWAP gates controlled on two qubits are reduced to singly-controlled implementations via \cref{remark:controlled_conv} using $4\times 4 = 16$ T gates and $1$ clean ancilla. The $4\lceil \log_2 L \rceil$ singly-controlled SWAP gates each then use $4$ T gates and 1 ancilla (reused among all SWAP gates). This step, therefore, uses $16\lceil \log_2 L \rceil + 16$ total T gates and 2 clean ancillas. The adder circuit uses $T_{\rm add}^{\rm const}(\lceil \log_2 L \rceil)$ T gates and $Q_{\rm add}^{\rm const}(\lceil \log_2 L \rceil)$ clean ancillas (see \cref{lemma:mod_addition}).

        \item To generate forward- and backward-hopping terms, first apply a Hadamard gate to $\sket{0}_{fb}$. Controlled on the state of $\ket{fb}$, swap the $\sket{\bm{x}}$ and $\sket{\bm{y}}$ registers component-wise giving
        \begin{equation}
             {\rm Eq}.\,\eqref{eq:prep_Hhop_step2} \mapsto \frac{1}{\sqrt{24L^3}}\sum_{\bm{x},\sigma} \sum_{d}\Big( \ket{\bm{x}} \ket{\sigma}\ket{\bm{x} + \hat e_d} \ket{\sigma}\ket{d}\ket{0}_{fb} + \ket{\bm{x}} \ket{\sigma}\ket{\bm{x} - \hat e_d} \ket{\sigma}\ket{d}\ket{1}_{fb}\Big)\,,
        \end{equation}
        which is the desired state. The $3\lceil \log_2 L \rceil$ controlled SWAP gates each use $4$ T gates and 1 clean ancilla (reused), leading to a total of $12 \lceil \log_2 L \rceil $ T gates.
    \end{enumerate}
    The clean ancillas are reused among different circuit primitives; the primitive that uses the most ancillas determines the ancilla-qubit costs (which is the adder circuit here). This, with summing the gate contributions from each step, gives the stated result for the uncontrolled implementation.

    The controlled implementations of uniform state preparation and adder circuits are in \cref{lemma:uniform_coeffs_aa,lemma:mod_addition}, respectively. The two Hadamard gates acting on $\sket{0}_\sigma$ and the Hadamard gate acting on $\sket{0}_{fb}$ are promoted to controlled Hadamard gates using $6$ T gates total. The CNOT ladder becomes a ladder of $3\lceil \log_2 L\rceil + 2$ Toffoli gates, implemented using $12\lceil \log_2 L \rceil + 8$ T gates. The controlled SWAP gates on either side of the adder circuit do not need to be controlled because they multiply to the identity when the control is off. The final ladder of SWAP gates are controlled on two qubits, so there are 7 sets of $\lceil \log_2 L \rceil$ SWAP gates controlled on two qubits. Reducing them to singly-controlled queries via \cref{remark:controlled_conv} uses $4$ T gates per set, and in total they use $7(4\lceil \log_2 L \rceil + 4)$ T gates. Summing the gate counts and taking the max over clean ancillas used at once gives the stated result.
\end{proof}

We now combine the individual block encodings into the final block encoding of $H_{\pislash}$ using recursive LCU (\cref{rule:recursive}).

\begin{theorem}[Block-encoding cost of the LO pionless-EFT Hamiltonian]
\label{thm:BE_of_Hpionless_detailed}
Let $X$ index the three terms $H_X \in \{\widetilde H_{\rm hop}, \widetilde H_{ZZ}, \widetilde H_{ZZZ}\}$. There exists a circuit that constructs a $(\lambda_{\pislash},n_{\rm \pislash})$ block encoding of $H_{\slashed{\pi}}$ with
\begin{align}
    &n_{\pislash} = n_{ZZ} + n_{{ZZZ}} + n_{{\rm hop}} + 2\,,
    \\
    &\lambda_{\pislash} = \left(\frac{3}{2} |C_{\pislash} + D_{\pislash}| + \frac{1}{2}|D_{\pislash}| +12 h\right)L^3\,,
\end{align}
using 
\begin{align}
    &T_{{\slashed{\pi}}}(L) = \sum_X \Big(T_{\SELECT_X}(L,1) + 2 T_{\PREPARE_X}(L)\Big) + T_{\unary}(3,0)\,,
    \\
    &R_{{\slashed{\pi}}}(L) = \sum_X \Big(R_{\SELECT_X}(L,1) + 2 R_{\PREPARE_X}(L)\Big) + 6 \,,
    \\
    &Q_{\pislash}(L) = \max_X\Big[\max(Q_{\SELECT_{X}}(L,1)+Q_{\unary}(3,0)\,, Q_{\PREPARE_X}(L))\Big] \,,
\end{align}
T gates, rotation gates, and clean ancillas, respectively. Expanding via \cref{lemma:BE_Hzz_Hzzz} and \cref{thm:sel_Hhop,thm:prep_Hhop} gives
\begin{align}
    &n_{\pislash} = \lceil \log_2 6L^3 \rceil + \lceil \log_2 L^3 \rceil + 6\lceil \log_2 L \rceil + 11\,,
    \\
    &T_{\slashed{\pi}}(L) = \begin{cases}
        72L^3 + 88\lceil \log_2 L \rceil + 48\lceil \log_2 \bar L \rceil + 16\lceil \log_2 \bar L^3 \rceil + 16\lceil \log_2 3\bar L^3 \rceil - 44
        \,, & \bar L \geq 3\,,
        \\
        72L^3 + 88\log_2 L + 52\
        ,, & \bar L = 1\,,
    \end{cases}
    \\
    &R_{\slashed{\pi}}(L) = \begin{cases} 30\,, & \bar L \geq 3\,,\\ 14\,, & \bar L = 1\,,\end{cases}
    \\
    &Q_{\pislash}(L) = 3\lceil \log_2 L \rceil + 4\,,
\end{align}
with $\bar L$ being the odd part of $L$ defined in \cref{lemma:uniform_coeffs_aa}.
Furthermore, $\SELECT_{\slashed{\pi}}^2 = \unit$.
\end{theorem}

\begin{proof}
    We use recursive LCU to add the individual block encodings of $\widetilde{H}_{ZZ}$ and $\widetilde{H}_{ZZZ}$ from \cref{lemma:BE_Hzz_Hzzz} and of $\widetilde{H}_{\rm hop}$ from \cref{thm:sel_Hhop,thm:prep_Hhop}. To do so, recall that the pionless EFT Hamiltonian is decomposed as
    \begin{equation}
        H_{\pislash} = i\frac{h}{2}\widetilde{H}_{\rm hop} + \frac{C_{\pislash} + D_{\pislash}}{4}\widetilde{H}_{ZZ} + \frac{D_{\pislash}}{8}\widetilde{H}_{ZZZ} \,.
    \end{equation}
    To combine these terms with the correct relative weights, we define the weights
    \begin{equation}
        \lambda_{\rm hop} = \frac{h}{2} \widetilde \lambda_{\rm hop}\,, \qquad \lambda_{ZZ} = \frac{|C_{\pislash} + D_{\pislash}|}{4} \widetilde \lambda_{ZZ}\,, \qquad \lambda_{ZZZ} = \frac{|D_{\pislash}|}{8} \widetilde \lambda_{ZZZ}\,,
    \end{equation}
    where $\widetilde \lambda_{\rm hop} = 24L^3$, $\widetilde \lambda_{ZZ} = 6L^3$, and $\widetilde \lambda_{ZZZ} = 4L^3$. The final scale factor for the block encoding of $H_{\pislash}$ is $\lambda_{\pislash}= \lambda_{\rm hop} + \lambda_{ZZ} + \lambda_{ZZZ}$, as stated. The signs removed by the absolute values, i.e., $s_{ZZ} = \mathrm{sgn}(C_{\pislash}+D_{\pislash})$ and $s_{ZZZ} = \mathrm{sgn}(D_{\pislash})$, are restored in $\SELECT_{\pislash}$ below.

    Introducing a two-qubit $\sket{0}^{\otimes 2}_{\overline{a}}$ register to index the three terms, the recursive prepare oracle is 
    \begin{equation}
        \PREPARE_{\pislash} = \PREPARE_F \otimes \PREPARE_{\rm hop} \otimes \PREPARE_{ZZ} \otimes \PREPARE_{ZZZ} \otimes \unit_s\,,
    \end{equation}
    where the top-level prepare oracle $\PREPARE_F$ ensures that the three terms are added with the correct relative weights
    \begin{equation}
        \PREPARE_{F} \ket{0}_{\overline{a}} = \frac{1}{\sqrt{\lambda_{\pislash}}}\left( \sqrt{\lambda_{ZZ}}\ket{0}_{\overline{a}} + \sqrt{\lambda_{ZZZ}}\ket{1}_{\overline{a}} + \sqrt{\lambda_{\rm hop}} \ket{2}_{\overline{a}} \right)\,.
    \end{equation}
    Using exact state preparation for real amplitudes, $\PREPARE_F$ and $\PREPARE_F^\dagger$ can each be implemented using $3$ rotation gates~\cite{Shende:2006onn}, contributing $6$ rotations total. The individual $\PREPARE_{\rm hop}, \PREPARE_{ZZ}$, and $\PREPARE_{ZZZ}$ circuits are not controlled.

    The $\SELECT_{\pislash}$ circuit is
    \begin{equation}
        \SELECT_{\pislash} = \ket{0}_{\overline{a}}\bra{0}_{\overline{a}}\otimes (s_{ZZ}\SELECT_{ZZ}) + \ket{1}_{\overline{a}}\bra{1}_{\overline{a}}\otimes (s_{ZZZ}\SELECT_{ZZZ}) + \ket{2}_{\overline{a}}\bra{2}_{\overline{a}}\otimes (i\SELECT_{\rm hop}) + \sket{3}_{\overline a} \sbra{3}_{\overline a} \otimes \unit_s\,.
    \end{equation}
    The phase $i$ accounts for the factor $i$ multiplying $\widetilde{H}_{\rm hop}$ in \cref{eq:Hpionless_pauli_form}. It is applied by an $S$ gate, and the signs $s_{ZZ}$ and $s_{ZZZ}$ by $Z$ gates, on the qubit that controls the corresponding branch in the unary iteration, so all phases are Clifford.
    Iterating over the three terms in the recursive $\SELECT$ uses $T_{\unary}(3)$ T gates and $Q_{\unary}(3)$ clean ancillas; the remaining cost is that of controlled queries to the individual $\SELECT_{\rm hop}, \SELECT_{ZZ}$, and $\SELECT_{ZZZ}$ circuits. Summing the circuit costs of each step gives the stated result. 

    Both $\SELECT_{ZZ}$ and $\SELECT_{ZZZ}$ are sums of controlled Pauli strings, which square to the identity. The term $i\SELECT_{\rm hop}$ squares to the identity because $\big(\widetilde\gamma_{\sigma'}(\bm{y})\gamma_{\sigma}(\bm{x})\big)^2 = -\unit$ for all $\bm{x},\sigma,\bm{y},\sigma'$, so that $(i\SELECT_{\rm hop})^2 = \unit$. Thus, $\SELECT_{\pislash}^2 = \unit$, and the walk operator can be constructed using the method in \cref{ssec:be_WH_intro}.
\end{proof}

\subsection{Circuit construction for chiral EFT with static pions}
\label{app:detailed_circuits_OPE}

In this section, we describe our circuit constructions for block encoding the static-pion chiral Hamiltonian $H_{S\pi} = H_{\rm int}^{r>0} + H_{\rm int}^{r=0} + H_{\rm hop}$ in \cref{eq:H-Spi}. As discussed in the main text, the interaction term is separated into pieces with $\bm{x}\neq \bm{y}$ ($r>0$) and $\bm{x}=\bm{y}$ ($r=0$). 
The $r=0$ contact terms are treated separately because, as we show below, the signs and phases that arise when writing the interaction in terms of Majorana operators depend on which fermionic modes coincide, and additional coincidences occur when $\bm{x}=\bm{y}$. In addition, the $r=0$ coefficients are real and there are only $\mathcal{O}(1)$ of them, which allows for a simpler $\PREPARE$ circuit. Nonetheless, instead of block encoding each of the three terms in $H_{S\pi}$ separately and combining them using recursive LCU, we use a single $\SELECT$ and $\PREPARE$ oracle. This is motivated by the common operator structure of $H_{\rm int}$ and $H_{\rm hop}$; terms in $H_{\rm int}$ and $H_{\rm hop}$ are products of four and two Majorana operators, respectively. In this way, the accumulator circuits can be reused for $H_{\rm int}$ in $H_{\rm hop}$, reducing the overall circuit cost.

The rest of this section is organized as follows.
We first discuss the factorization of the Yukawa potential into spin and isospin components. Next, we discuss the symmetries of the spin and isospin tensors. Translation invariance leaves only $\mathcal{O}(L^3)$ unique coefficients, and exchange symmetry further reduces the number loaded by $\PREPARE$ by a constant factor. We then rewrite $H_{\rm int}$ in terms of Majorana operators, keeping track of the signs and phases that arise from combining terms with their Hermitian conjugates; these are tracked via a set of indicator variables $\theta_c, \theta_\pm, \theta_i, \phi_{\pm}$, summarized in \cref{tab:majorana_specifics}. With these details in place, we then describe the circuits used for $\SELECT_{S\pi}$ and $\PREPARE_{S\pi}$, concluding with the final block-encoding cost in \cref{thm:be_of_Hope_detailed}.

\tocless\subsubsection{Majorana form of the Hamiltonian
\label{sec:majorana-forms}}

Define the interaction kernel $\widetilde{G}$ as
\begin{align}
\widetilde{G}_{\alpha'\beta'\gamma'\delta'\alpha \beta \gamma \delta}(\bm{x}-\bm{y})=\begin{dcases}
        G_{\alpha'\beta'\gamma'\delta'\alpha \beta \gamma \delta}(\bm{x}-\bm{y})  & r \neq 0
        \\
        \widetilde{G}_{\alpha'\beta'\gamma'\delta'\alpha \beta \gamma \delta}(\bm{0})  & r = 0
    \end{dcases} \,.
\end{align}
Here, the tensor $\widetilde{G}_{\alpha'\beta'\gamma'\delta'\alpha \beta \gamma \delta}(\bm{0})$ (appearing in $H_{\rm int}^{r=0}$ in \cref{eq:H_int-r0}) includes pieces from $H_C, H_{C_{I^2}}$, and the $r=0$ contact terms in $H_{\rm LR}$. Using the identity $\sum_{j}(\sigma^j)_{ab}(\sigma^j)_{cd}=2\delta_{ad}\delta_{bc}-\delta_{ab}\delta_{cd}$ for Pauli matrices $\sigma^j$, it can be simplified to
\begin{align}
\label{eq:Hint_contact_potential_Hope}
    \widetilde{G}_{\alpha'\beta'\gamma'\delta'\alpha \beta \gamma \delta}(\bm{0}) &=\big(1-\delta_{\alpha'\alpha}\delta_{\beta'\beta}\big)\big(1-\delta_{\gamma'\gamma}\delta_{\delta'\delta}\big) \Big[2\left(b+\frac{C_{I^2}}{2}\right) \delta_{\alpha \gamma} \delta_{\alpha' \gamma'} \delta_{\beta' \delta} \delta_{\delta'\beta} +
    \nonumber\\
    &\quad \left(\frac{C}{2}-\frac{C_{I^2}}{2}-b\right) \delta_{\alpha \gamma} \delta_{\alpha' \gamma'}\delta_{\beta' \delta'} \delta_{\beta \delta} 
    + 2b \delta_{\alpha' \gamma} \delta_{\gamma'\alpha}( \delta_{\beta' \delta'} \delta_{\beta \delta}-2\delta_{\beta' \delta} \delta_{\delta'\beta} )\Big]\,,
\end{align}
where $b = \frac{1}{9a_L^3}\left(\frac{g_A}{2f_\pi}\right)^2$. The different Kronecker deltas correspond to interactions between different spin and isospin combinations, and the prefactor removes the entries with $\sigma_1'=\sigma_1$ or $\sigma_2'=\sigma_2$ which multiply $a^\dagger_{\sigma}a^\dagger_{\sigma}=0$ or $a_{\sigma}a_{\sigma}=0$ and therefore do not contribute to $H_{\rm int}^{r=0}$. There are in total 32 nonzero $\widetilde{G}_{\alpha'\beta'\gamma'\delta'\alpha \beta \gamma \delta}(\bm{0})$ values. $G(\bm{x}-\bm{y}) \equiv G(\bm{r})$, on the other hand, is the Yukawa potential in \cref{eq:G-def}, which factorizes cleanly into spin and isospin components, with the isospin components being position independent. Explicitly, 
\begin{align}
    G_{\alpha'\beta'\gamma'\delta'\alpha \beta \gamma \delta}(\bm{r}) = \mathcal{I}_{\beta'\delta'\beta \delta} \mathcal{S}_{\alpha'\gamma' \alpha \gamma}(\bm{r}),
\end{align}
where the isospin tensor is given by
\begin{equation}
\label{eq:isospin-tensor-def}
    \mathcal{I}_{\beta'\delta'\beta \delta} = \sum_{I=1,2,3} [\tau_I]_{\beta'\delta'} [\tau_I]_{\beta \delta}\,,
\end{equation}
and has only 6 nonzero entries, which are real valued. In fact, there are only 3 unique entries:
\begin{equation}
\label{eq:isospin-tensor-values}
    \mathcal{I}_{pppp} = \mathcal{I}_{nnnn} = 1\,, \qquad \mathcal{I}_{ppnn} = \mathcal{I}_{nnpp}=-1\,, \qquad \mathcal{I}_{pnnp} = \mathcal{I}_{nppn}=2\,.
\end{equation}
Furthermore, the spin tensor is given by:
\begin{equation}
\label{eq:spin-tensor-def}
    \mathcal{S}_{\alpha' \gamma' \alpha \gamma}(\bm{r}) = 
        \frac{1}{12\pi}\left(\frac{g_A}{2 f_\pi}\right)^2m_\pi^2 \frac{e^{-m_\pi r}}{r} \Big[[S_{12}]_{\alpha'\gamma' \alpha \gamma} \left(1 + \frac{3}{m_\pi r} + \frac{3}{m_\pi^2 r^2} \right)  + \sum_{S=1,2,3} [\sigma_S]_{\alpha' \gamma'} [\sigma_S]_{\alpha \gamma}\Big] \,, \qquad r \neq 0\, .
\end{equation}

It will be useful later to note that the expressions $\beta \oplus \delta = \beta'\oplus \delta'$ determine whether the isospin of the ladder operators at site $\bm{x}$ and $\bm{y}$ are common. The spin tensor can have complex values due to the Pauli-$Y$ matrices in the tensor piece $[S_{12}]_{\alpha' \gamma' \alpha \gamma}$. We will discuss the symmetries of the real and imaginary parts of $\mathcal{S}_{\alpha' \gamma' \alpha \gamma}(\bm{r})$ in more detail later, when we discuss the $\PREPARE$ circuits that loads these coefficients.

We now work out $H_{\rm int}$ in \cref{eq:Hint_main_text} in terms of Hermitian Majorana operators. As a first step, one can expand the ladder operators in terms of Majorana operators as $a_\sigma(\bm{x}) = \frac{1}{2}(\gamma_\sigma(\bm{x})+i\widetilde \gamma_\sigma(\bm{x}))$. Using the notation $\Gamma^{(0)}_\sigma(\bm{x}) \coloneq \gamma_\sigma(\bm{x})$ and $\Gamma^{(1)}_\sigma(\bm{x}) \coloneq \widetilde{\gamma}_\sigma(\bm{x})$, the expression for $H_{\rm int}$ becomes
\begin{align}
\label{eq:H-int-I}
    H_{\rm int} &= -\sum_{\sigma_1',\sigma_2',\sigma_1,\sigma_2} \sum_{\bm{x}, \bm{y}} \widetilde{G}_{\sigma_1'\sigma_2'\sigma_1 \sigma_2}(\bm{x}-\bm{y})\,a^\dagger_{\sigma_1'}(\bm{x})a^\dagger_{\sigma_1}(\bm{y}) a_{\sigma_2'}(\bm{x})  a_{\sigma_2}(\bm{y})
    \\
    &= -\frac{1}{16}\sum_{\sigma_1',\sigma_2',\sigma_1,\sigma_2} \sum_{\bm{x}, \bm{y}} \sum_{a',b',a,b=0}^1 c_{a'b'} c_{ab} \, \widetilde{G}_{\sigma_1'\sigma_2'\sigma_1 \sigma_2}(\bm{x}-\bm{y}) \,\Gamma^{(a')}_{\sigma_1'}(\bm{x})\Gamma^{(a)}_{\sigma_1}(\bm{y}) \Gamma^{(b')}_{\sigma_2'}(\bm{x})  \Gamma^{(b)}_{\sigma_2}(\bm{y}),
    \label{eq:H-int-II}
\end{align}
where the Majorana prefactors give $c_{ab} = i^{(b-a)}$. To simplify the expression further, one can group each term with its Hermitian conjugate. Every Majorana string $M$ satisfies $M^\dagger = \pm M$, so each pair along with their coefficients gives $cM + c^*M^\dagger = (c \pm c^*)M$. After this grouping, therefore, every Majorana term appears with a coefficient that is either real if $M$ is Hermitian and purely imaginary if $M$ is anti-Hermitian. The magnitude of the coefficient is loaded by $\PREPARE$, and $\SELECT$ applies the string times the phase of its coefficient ($\pm 1$ or $\pm i$), which is therefore Hermitian. Since a product of Majorana operators times a phase is also unitary, each operator applied by $\SELECT$ is Hermitian and unitary, and therefore squares to the identity. 

Reordering the Hermitian-conjugate term to match the original incurs a sign that depends on how many unique Majorana operators are present. As an example, consider $h(\bm{x},\bm{y})_{\sigma_1'\sigma_2'\sigma_1\sigma_2}$ to be the average of a term in \cref{eq:H-int-I} and its Hermitian conjugate:
\begin{align}
    h(\bm{x},\bm{y})_{\sigma_1'\sigma_2'\sigma_1\sigma_2} \coloneq  -\frac{1}{2}\left(\widetilde{G}_{\sigma_1'\sigma_2'\sigma_1 \sigma_2} a^\dagger_{\sigma_1'}(\bm{x})a^\dagger_{\sigma_1}(\bm{y})  a_{\sigma_2'}(\bm{x}) a_{\sigma_2}(\bm{y}) + {\rm h.c.}\right)\,.
\end{align}
Note that since $H_{\rm int}$ is Hermitian, summing $h$ over all $\bm{x}, \bm{y}$ and spin-isospin indices reproduces $H_{\rm int}$. Now consider the case when there are 4 unique Majorana operators, which is guaranteed when $\bm{x}\neq \bm{y}$, $\sigma_1' \neq \sigma_2'$ and $\sigma_1 \neq \sigma_2$. In this case, all Majorana operators anticommute, and so rearranging the order of terms in the Hermitian conjugate picks up a factor of $(-1)^2 = 1$ and the expression simplifies to
\begin{align}
    h(\bm{x},\bm{y})_{\sigma_1'\sigma_2'\sigma_1\sigma_2} &=  -\frac{1}{16} \sum_{a,b,a',b'=0}^1 \text{Re}[ \widetilde{G}_{\sigma_1'\sigma_2'\sigma_1\sigma_2}c_{ab}c_{a'b'}]\Gamma^{(a')}_{\sigma_1'}(\bm{x}) \Gamma^{(a)}_{\sigma_1}(\bm{y}) \Gamma^{(b')}_{\sigma_2'}(\bm{x}) \Gamma^{(b)}_{\sigma_2}(\bm{y})\,.
\end{align}
Because the product $c_{ab} c_{a'b'}$ can be one of $\pm1,\pm  i$, both the relative sign and whether or not the real or imaginary part of $\widetilde{G}$ appears are different for different $a'$, $b'$, $a$, and $b$. When $\bm{x}\neq \bm{y}$ and either $\sigma_1=\sigma_2$ or $\sigma_1'=\sigma_2'$, some Majorana operators in the product can be identical and therefore commute, changing whether or not one takes the real or imaginary piece of $\widetilde{G}_{\sigma_1'\sigma_2'\sigma_1\sigma_2} c_{ab}c_{a'b'}$. When $\bm{x}=\bm{y}$, one must also check if $\sigma_1=\sigma_2'$ or $\sigma_2=\sigma_1'$ (the coincidences $\sigma_1'=\sigma_1$ and $\sigma_2'=\sigma_2$ give vanishing terms, since $(a^\dagger)^2=a^2=0$). This subtlety implies that, for fixed $a'$, $b'$, $a$, and $b$, whether the real or imaginary piece of $\widetilde{G}_{\sigma_1'\sigma_2'\sigma_1\sigma_2}$ is applied depends on which mode labels coincide. Since certain coincidence patterns can only occur for $r=0$, it is simpler to treat the $r=0$ and $r \neq 0$ scenarios separately, which we discuss in more detail later.

In general, after combining each Majorana contribution with its Hermitian conjugate, each set of indices has a coefficient that belongs to
\begin{equation}
    \left\{\pm \text{Re}[\widetilde{G}], \pm i \text{Re}[\widetilde{G}], \pm \text{Im}[\widetilde{G}], \pm i\text{Im}[\widetilde{G}]\right\}\,.
\end{equation}
To parameterize the coefficients, we introduce several variables. First, we introduce $\theta_{c}\in \{0,1\}$, an index that determines if the real or imaginary part of $\widetilde{G}$ needs to be applied, with the notation: $\widetilde{G}^{(0)}=\text{Re}[\widetilde{G}]$ and $\widetilde{G}^{(1)}=\text{Im}[\widetilde{G}]$. $\theta_{c}$ depends on the Majorana and spin-isospin indices only through the parities $a'\oplus b'$, $a \oplus b$, $\alpha'\oplus\gamma'$, $\alpha\oplus\gamma$, $\beta\oplus\delta$ (using that $\beta'\oplus\delta'=\beta\oplus\delta$ for all nonzero entries of the potential), on whether $\bm{x}=\bm{y}$, and, when $\bm{x}=\bm{y}$, on whether $(\alpha',\beta')=(\gamma,\delta)$ (see \cref{tab:majorana_specifics}). We also introduce $\theta_\pm$ with $(-1)^{\theta_\pm} \in \{-1,1\}$ and $(i)^{\theta_i} \in \{1,i\}$ to specify, respectively, the sign and phase from the $c_{a'b'}c_{ab}$ factor. Additionally, we introduce $\phi^{(\theta_c)}_\pm \in \{0,1\}$ to flag the sign of $\widetilde{G}^{(\theta_c)}$; the flag variables and their dependencies are summarized in \cref{tab:flag_qubit_ope}. Note that, after $\theta_{c}$ has been specified, $\phi^{(\theta_c)}_{\pm}$ depends on $\sigma'_1, \sigma_2', \sigma_1, \sigma_2$, and also on the vector $\bm{r}$, but not on $a,b,a'$, and $b'$. Using this notation, the interaction Hamiltonian becomes
\begin{align}
\label{eq:Hint_majorana_form_appendix}
    H_{\rm int} &= \frac{1}{16}\sum_{\sigma_1',\sigma_2',\sigma_1,\sigma_2} \sum_{\bm{x}, \bm{y}} \sum_{a',b',a,b=0}^1 (-1)^{1+\theta_\pm} (i)^{\theta_i}(-1)^{\phi^{(\theta_c)}_\pm} \left|\widetilde{G}^{(\theta_c)}_{\sigma_1'\sigma_2'\sigma_1 \sigma_2}(\bm{x}-\bm{y})\right| \,\Gamma^{(a')}_{\sigma_1'}(\bm{x})\Gamma^{(a)}_{\sigma_1}(\bm{y}) \Gamma^{(b')}_{\sigma_2'}(\bm{x})  \Gamma^{(b)}_{\sigma_2}(\bm{y}) \nonumber
    \\
    &= \frac{1}{16}\widetilde{H}_{\rm int}^{r>0} + \frac{1}{16}\widetilde H_{\rm int}^{r=0}\,,
\end{align}
where $(-1)^{1+\theta_\pm}$ also incorporates the overall minus sign out front of \cref{eq:H-int-I}, and $\widetilde H_{\rm int}^{r>0}$ and $\widetilde H_{\rm int}^{r=0}$ contain terms in the sum where $\bm{x}\neq \bm{y}$ and $\bm{x}=\bm{y}$, respectively. 
\begin{table}[t!]
    \centering
    \begin{tabular}{c|c|c}
         \toprule
         Flag variable & Flag purpose & Register dependencies 
         \\
         \midrule
         $\phi_{\pm}^{(\theta_c)}$ & Sign of $\widetilde G_{\sigma_1'\sigma_2'\sigma_1\sigma_2}^{(\theta_c)}(\bm{r})$ & Spin-isospin $\sigma_1',\sigma_2',\sigma_1,\sigma_2$, distance $\bm{r}$
         \\
         $\theta_c$ & Real or imaginary part of $\widetilde G_{\sigma_1'\sigma_2'\sigma_1\sigma_2}(\bm{r})$ & Spin-isospin $\sigma_1',\sigma_2',\sigma_1,\sigma_2$, if $\bm{r}=\bm{0}$, Majorana types $a',b',a,b$
         \\
         $\theta_\pm$ & Sign from combining Majorana operators with h.c. & Spin-isospin $\sigma_1',\sigma_2',\sigma_1,\sigma_2$, if $\bm{r}=\bm{0}$, Majorana types $a',b',a,b$
         \\
         $\theta_i$ & Phase from combining Majorana operators with h.c. & Spin-isospin $\sigma_1',\sigma_2',\sigma_1,\sigma_2$, if $\bm{r}=\bm{0}$, Majorana types $a',b',a,b$
         \\
         \bottomrule
    \end{tabular}
    \caption{Purpose of flag variables used to block encode $H_{S\pi}$ and the quantum registers they depend on.}
    \label{tab:flag_qubit_ope}
\end{table}
\begin{table*}[t!]
\centering
\renewcommand{\arraystretch}{1.4}
\begin{tabular}{c|c|c|c|c|c|c|c|c|c|c}
\toprule
\multirow{2}{*}{Sub-case} & \multicolumn{2}{c|}{$j\neq k,\ \ell\neq m$} & \multicolumn{2}{c|}{$j=k,\ \ell\neq m$} & \multicolumn{2}{c|}{$j\neq k,\ \ell=m$} & \multicolumn{2}{c|}{$j=k,\ \ell=m$} & \multicolumn{2}{c}{$j=m,\ k=\ell$ ($r=0$)} \\
\cline{2-11}
& $\theta_c, \theta_i$ & $(-1)^{\theta_\pm}$ & $\theta_c, \theta_i$ & $(-1)^{\theta_\pm}$ & $\theta_c, \theta_i$ & $(-1)^{\theta_\pm}$ & $\theta_c, \theta_i$ & $(-1)^{\theta_\pm}$ & $\theta_c, \theta_i$ & $(-1)^{\theta_\pm}$ \\
\midrule
$(a=b)\wedge(a'=b')$         & $0, 0$ & $+1$          & $1, 1$ & $+1$          & $1, 1$ & $+1$          & $0, 0$ & $+1$          & $0, 0$ & $+1$          \\
$(a=b)\wedge(a'\neq b')$     & $1, 0$ & $(-1)^{b'}$   & $1, 0$ & $(-1)^{b'}$   & $0, 1$ & $(-1)^{a'}$   & $0, 1$ & $(-1)^{a'}$   & $0, 1$ & $(-1)^{a'}$   \\
$(a\neq b)\wedge(a'=b')$     & $1, 0$ & $(-1)^{b}$    & $0, 1$ & $(-1)^{a}$    & $1, 0$ & $(-1)^{b}$    & $0, 1$ & $(-1)^{a}$    & $0, 1$ & $(-1)^{a}$    \\
$(a\neq b)\wedge(a'\neq b')$ & $0, 0$ & $(-1)^{a+b'}$ & $0, 0$ & $(-1)^{a+b'}$ & $0, 0$ & $(-1)^{a+b'}$ & $0, 0$ & $(-1)^{a+b'}$ & $0, 0$ & $(-1)^{a+b'}$ \\
\bottomrule
\end{tabular}
\caption{Flag-qubit values for the coefficient of $A a^\dagger_j a^\dagger_\ell a_k a_m + {\rm h.c.}$ in the Majorana representation, where we use the shorthand notation $j = \{\alpha',\beta',\bm{x}\}$, $k=\{\gamma',\delta',\bm{x}\}$, $\ell=\{\alpha,\beta,\bm{y}\}$, and $m=\{\gamma,\delta,\bm{y}\}$, and $\Gamma^{(0)}\equiv\gamma$, $\Gamma^{(1)}\equiv\widetilde{\gamma}$. The factor applied by $\SELECT$ to the product $\Gamma^{(a')}_j\Gamma^{(a)}_\ell\Gamma^{(b')}_k\Gamma^{(b)}_m$ (in this order, with repeated Majorana operators not canceled) is $(-1)^{1+\theta_\pm}\,i^{\theta_i}\,(-1)^{\phi_\pm^{(\theta_c)}}$, whereas $|A^{(\theta_c)}|$ is loaded with $\PREPARE$. Here, $A^{(0)} = \text{Re}[A]$ and $A^{(1)} = \text{Im}[A]$. The sign flag $\phi_\pm^{(\theta_c)}$ encodes the sign of $A^{(\theta_c)}$ and is not shown here. Sub-cases enumerate the four possible equality cases of the 16 combinations of $(a, b, a', b')$. For $r>0$, neither $j$ nor $k$ can equal $\ell$ or $m$ because they are at different lattice sites, so only the first four columns occur. For $r=0$, terms with $j=\ell$ or $k=m$ vanish, and one must also check whether $j=m$ and $k=\ell$. For this case, which corresponds to the last column, the sub-case conditions and the entries of the last column should be read with $b \leftrightarrow b'$ (e.g., the last entry becomes $(-1)^{a+b}$). Of the 32 nonzero $\widetilde{G}(\bm{0})$ values, 12 have $j=m$ and $k=\ell$ (last column), 12 have $j=k$ and $\ell=m$ (fourth column), and 8 have four distinct modes (first column). Because $\widetilde G(\bm{0})$ is real, the combinations with $\theta_c=1$ in the first column carry zero coefficient.
}
\label{tab:majorana_specifics}
\end{table*}

Rather than block encoding $\widetilde H_{\rm int}^{r>0}, \widetilde H_{\rm int}^{r=0}$, and $\widetilde H_{\rm hop}$, then combining them using recursive block encoding, we use a single $\SELECT$ and $\PREPARE$ oracle with control logic to choose between the three terms. This method allows us to take advantage of the similar structure of the $\SELECT$ oracles for each term and simplify the circuit implementation.  To that end, it will be useful to also rewrite $H_{\rm hop}$ in terms of Majorana operators $\Gamma_\sigma^{(a)}(\bm{x})$ as
\begin{equation}
    \widetilde H_{\rm hop} = \sum_{\langle \bm{x},\bm{y}\rangle} \sum_\sigma \left( \Gamma^{(1)}_{\sigma}(\bm{x}) \Gamma^{(0)}_\sigma(\bm{y}) + \Gamma^{(1)}_\sigma(\bm{y})\Gamma^{(0)}_\sigma(\bm{x}) \right)
    \,.
\end{equation}

\tocless\subsubsection{LCU oracle definitions}

In this section, we define the actions of the $\SELECT$ and $\PREPARE$ circuits used to block encode $H_{S\pi}$. Detailed circuits are presented in the following section, and the final block-encoding theorem is stated in \cref{thm:be_of_Hope_detailed}. As motivated above, a single $\SELECT$ and $\PREPARE$ pair can be used instead of recursive block encoding. For the hopping term, we use slightly modified $\SELECT_{\rm hop'}$ and $\PREPARE_{\rm hop'}$ oracles, which allows for reuse of accumulator circuits between terms in $H_{\rm hop}$ and $H_{\rm int}$, reducing the circuit cost; these are defined in \cref{lemma:modified_lcu_hop_proof}. A two qubit register $\sket{0}^{\otimes 2}_{\overline a}$ indexes between the three Hamiltonian terms $H_{\rm int}^{r>0}$, $H_{\rm int}^{r=0}$, and $H_{\rm hop}$. Abstracting away low-level details, the circuit implementation of $\SELECT_{S\pi}$ is defined as:
\begin{definition}[Definition for $\SELECT_{S\pi}$]
\label{def:sel_HOPE}
    The oracle for $\SELECT_{S\pi}$ is specified by
    \begin{equation}
        \SELECT_{S\pi} = \ket{0}_{\overline{a}}\bra{0}_{\overline{a}} \otimes \SELECT_{\rm int} + \ket{1}_{\overline{a}}\bra{1}_{\overline{a}} \otimes \SELECT_{\rm int} + \ket{2}_{\overline{a}}\bra{2}_{\overline{a}} \otimes (i\SELECT_{\rm hop'}) + \ket{3}_{\overline{a}}\bra{3}_{\overline{a}} \otimes U_{\rm unspecified}\,,
        \label{eq:sel-def-static}
    \end{equation}    
    where $\SELECT_{\rm int}$ and $\SELECT_{\rm hop'}$ are defined below in \cref{def:sel_int} and \cref{lemma:modified_lcu_hop_proof}, respectively, and $U_{\rm unspecified}$ is any unitary matrix whose contribution will be set to zero by $\PREPARE_{S\pi}$.
\end{definition}

Because the $r>0$ and $r=0$ terms are both sums of products of four Majorana operators, they share a single $\SELECT_{\rm int}$ but two distinct $\PREPARE$ oracles, hence the two separate controls introduced in \cref{eq:sel-def-static} for $\SELECT_{\rm int}$.
The hopping term, by contrast, consists of products of only two Majorana operators and therefore requires its own $\SELECT_{\rm hop'}$.

The $\PREPARE_{S\pi}$ oracle has a similar structure, except that, like in the recursive block-encoding case, it must initialize $\sket{0}_{\overline a}^{\otimes 2}$ such that the three terms appear in the final block encoding with the correct relative weights. To determine the relative weights, we note that $H_{S\pi}$ is written in terms of the normalized Hamiltonians as
\begin{equation}
\label{eq:H_Spi-tilde-def}
    H_{S\pi} = \frac{1}{16} \widetilde H_{\rm int}^{r>0} + \frac{1}{16}\widetilde H_{\rm int}^{r=0} +  i\frac{h}{2}\widetilde H_{\rm hop}\,.
\end{equation}
The $\PREPARE_{S\pi}$ oracle is defined as follows.
\begin{definition}[Definition for $\PREPARE_{S\pi}$]
\label{def:prep_ope_app}
    Let $\PREPARE_{\rm int}^{r>0}$, $\PREPARE_{\rm int}^{r=0}$, and $\PREPARE_{\rm hop'}$ be the $\PREPARE$ oracles for $H_{\rm int}^{r>0}$, $H_{\rm int}^{r=0}$ and $H_{\rm hop}$ given in \cref{thm:prep_Hint_r_neq_zero,thm:prep_Hint_r_zero,lemma:modified_lcu_hop_proof} below. Further, let $\widetilde \lambda_{\rm int}^{r>0}, \widetilde \lambda_{\rm int}^{r=0}$, and $\widetilde \lambda_{\rm hop}$ be the scale factors associated with the normalized terms and define the weights
    \begin{equation}
    \label{eq:lambda_Spi-tilde-def}
        \lambda_{\rm int}^{r>0} = \frac{1}{16}\widetilde \lambda_{\rm int}^{r>0}\,, \qquad \lambda_{\rm int}^{r=0} = \frac{1}{16} \widetilde \lambda_{\rm int}^{r=0}\,, \qquad \lambda_{\rm hop} = \frac{h}{2} \widetilde \lambda_{\rm hop}\,,
    \end{equation}
    then the final $\PREPARE$ oracle is defined as
    \begin{equation}
        \PREPARE_{S\pi} = (\sket{0}_{\overline a}\sbra{0}_{\overline a} \otimes \PREPARE_{\rm int}^{r>0} + \sket{1}_{\overline a}\sbra{1}_{\overline a} \otimes \PREPARE_{\rm int}^{r=0} + \sket{2}_{\overline a}\sbra{2}_{\overline a} \otimes \PREPARE_{\rm hop'}) \cdot \PREPARE_F
    \end{equation}
    where $\PREPARE_F$ acts on the ancillary register as
    \begin{equation}
        \PREPARE_F \sket{0}_{\overline a}^{\otimes 2} = \frac{1}{\sqrt{\lambda_{S\pi}}} \left(\sqrt{\lambda_{\rm int}^{r>0}} \sket{00} + \sqrt{\lambda_{\rm int}^{r=0}} \sket{01} + \sqrt{\lambda_{\rm hop}} \sket{10}  \right)
    \end{equation}
    where $\lambda_{S\pi} = \lambda_{\rm int}^{r>0} + \lambda_{\rm int}^{r=0} + \lambda_{\rm hop}$.
\end{definition}

\begin{figure*}[t]    
\begin{quantikz}[row sep={0.8cm,between origins}, column sep=0.4cm]
    \lstick{$\ket{0}_{{\overline a}_0}$} & \gate[2]{\PREPARE_F} & \octrl{1} & \octrl{1} & \ctrl{1} & 
    \\
    \lstick{$\ket{0}_{{\overline a}_1}$} &                            & \octrl{1} & \ctrl{1} & \octrl{1} &
    \\
    \lstick{$\sket{\rm anc}$} &  \qwbundle{}                     & \gate{\PREPARE_{\rm int}^{r>0}} & \gate{\PREPARE_{\rm int}^{r=0}} & \gate{\PREPARE_{\rm hop'}} &
\end{quantikz}
\caption{$\PREPARE_{S\pi}$ oracle for the static-pion chiral Hamiltonian defined in \cref{def:prep_ope_app}. When $\ket{\overline a}$ is equal to $\ket{00}, \ket{01}$, and $\ket{10}$, $\PREPARE$ oracles for $H_{\rm int}^{r>0}$, $H_{\rm int}^{r=0}$ and $H_{\rm hop}$ are applied, respectively; the application of $\PREPARE_F$ gives the $\sket{11}$ state zero amplitude. The state $\sket{{\rm anc}}$ is shorthand for all additional ancillary qubits.}
\label{fig:prep_HOPE}
\end{figure*}
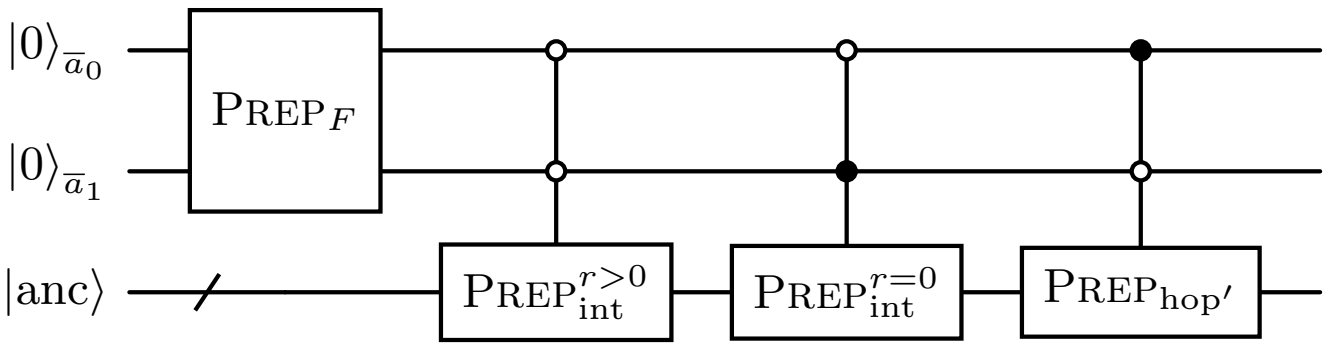

\Cref{fig:prep_HOPE} shows the circuit for $\PREPARE_{S\pi}$. We use unary iteration for the control logic, which reduces the doubly-controlled implementations to those controlled on a single qubit.
In what follows, we therefore work out the cost of $\PREPARE_{\rm int}^{r>0}$, $\PREPARE_{\rm int}^{r=0}$, and $\PREPARE_{\rm hop'}$ controlled only on the state of a single qubit.

\tocless\subsubsection{Modified oracles for $H_{\rm hop}$}

In this section, we describe the modifications to the original LCU oracles used to block encode $H_{\rm hop}$ in the pionless-EFT case in order to reduce the circuit cost of $\SELECT_{S\pi}$. The need for modifications can be understood as follows. At a high level, $\SELECT_{S\pi}$ needs to generate all products of four Majorana operators of the form $\Gamma^{(a')}_{\sigma_1'}(\bm{x}) \Gamma^{(a)}_{\sigma_1}(\bm{y}) \Gamma^{(b')}_{\sigma_2'}(\bm{x}) \Gamma^{(b)}_{\sigma_2}(\bm{y})$. This can be done in a straightforward way as products of accumulator circuits controlled on Majorana types $a',b',a,b$, for a total of eight Majorana circuits (two per each $\Gamma$ factor). Through control logic on the $\sket{\overline a}$ register (which indexes the three Hamiltonian terms), one can isolate products of just two Majorana operators needed for $H_{\rm hop}$, i.e., turn off the application on the other two Majorana operators.

While this control logic isolates two Majorana operators, it generates all four combinations of Majorana types, i.e., all combinations of $(a',a)$, while $H_{\rm hop}$ only uses one, specifically $(a',a)=(1,0)$. To overcome this, the original $\PREPARE_{\rm hop}$ can be modified to $\PREPARE_{\rm hop'}$, which ensures all unwanted Majorana operators appear with zero amplitude in the block encoding.

We summarize the modified $\SELECT_{\rm hop'}$ and $\PREPARE_{\rm hop'}$ in the following lemma.
\begin{lemma}[Modified LCU oracles for $H_{\rm hop}$]
\label{lemma:modified_lcu_hop_proof}
    Let $\SELECT_{\rm hop'}$ and $\PREPARE_{\rm hop'}$ be oracles with behavior
    \begin{equation}
        \SELECT_{\rm hop'} \ket{a'a} \sket{\sigma_1'\sigma_1}\sket{\bm{x}\bm{y}}\ket{\psi} = \ket{a'a} \sket{\sigma_1'\sigma_1}\sket{\bm{x}\bm{y}} \Gamma^{(a')}_{\sigma_1'}(\bm{x}) \Gamma^{(a)}_{\sigma_1}(\bm{y}) \sket{\psi}
    \end{equation}
    and
    \begin{equation}
        \PREPARE_{\rm hop'} \ket{0}_{a'a}\sket{00}_{\sigma_1'\sigma_1}\sket{00}_{\bm{x},\bm{y}} = \ket{10}_{a'a} \PREPARE_{\rm hop} \sket{00}_{\sigma_1'\sigma_1}\sket{00}_{\bm{x},\bm{y}}\,,
    \end{equation}
    then, $\PREPARE_{\rm hop'}^\dagger \cdot \SELECT_{\rm hop'} \cdot \PREPARE_{\rm hop'}$ is a $(\widetilde \lambda_{\rm hop},6\lceil \log_2 L \rceil + 9)$ block encoding of $\widetilde H_{\rm hop}$ with scale factor $\widetilde \lambda_{\rm hop} = 24L^3$.
\end{lemma}
\begin{proof}
    Because $\PREPARE_{\rm hop'}$ assigns nonzero amplitude only when $(a',a)=(1,0)$, all unwanted Majorana operators do not contribute to the block encoding, and the block encoding reduces to the original one for $H_{\rm hop}$ as in \cref{thm:prep_Hhop}. Therefore, the block-encoding ancilla count is $n_{\rm hop'} = n_{\rm hop} + 2 = 6\lceil\log_2 L\rceil+9$.

    Unlike $\SELECT_{\rm hop}$, the modified $\SELECT_{\rm hop'}$ does not satisfy $(i\SELECT_{\rm hop'})^2 = \unit$ at the operator level; when $a'=a$, $\sigma_1'=\sigma_1$ and $\bm{x}=\bm{y}$, the Majorana operators are identical and multiply to the identity and do not need the $i$ correction. As discussed in \cref{ssec:be_dynamical}, because these configurations are not populated by $\PREPARE_{\rm hop'}$, the walk-operator construction is unaffected, and it suffices to scale $\SELECT_{\rm hop'}$ by $i$.
\end{proof}

With the modified oracles for $H_{\rm hop}$, we turn to the full $\SELECT_{S\pi}$ oracle.

\tocless\subsubsection{$\SELECT_{S\pi}$ circuits}

The action of the $\SELECT_{\rm int}$ oracle for $H_{\rm int} = H_{\rm int}^{r>0} + H_{\rm int}^{r=0}$ needs to apply products of four Majorana operators as well as the appropriate signs and phases. We define this oracle as follows:
\begin{definition}[Definition of $\SELECT_{\rm int}$]
\label{def:sel_int}
    Let $\ket{\rm anc} = \sket{\theta_{c}}\sket{\theta_\pm}\sket{\theta_i} \sket{\phi_\pm^{(\theta_c)}}\sket{a'} \ket{b'}\ket{a}\ket{b}\ket{\sigma_1'}\ket{\sigma_2'}\ket{\sigma_1}\ket{\sigma_2} \ket{\bm{x}} \ket{\bm{y}}$ denote the ancillary qubit registers.
    Let $\SELECT_{\rm int}$ be the oracles for $H_{\rm int}^{r>0}$ and $H_{\rm int}^{r=0}$.
    Its action is defined by 
    \begin{align}
        \SELECT_{\rm int}\ket{\rm anc}\ket{\psi} = \ket{\rm anc} (-1)^{1+\theta_{\pm}} (i)^{\theta_i} (-1)^{\phi_\pm^{(\theta_c)}}\Gamma^{(a')}_{\sigma_1'}(\bm{x}) \Gamma^{(a)}_{\sigma_1}(\bm{y}) \Gamma^{(b')}_{\sigma_2'}(\bm{x}) \Gamma^{(b)}_{\sigma_2}(\bm{y})\ket{\psi}\,.
    \end{align}
\end{definition}

We now show that $\SELECT_{\rm int}$ can be factorized into $\SELECT_{\rm hop'}$ and a simpler $\SELECT_{\overline{\rm int}}$ oracle.
This factorization will be useful for simplifying the full $\SELECT_{S\pi}$ oracle and reducing the number of accumulator circuits from $10$ to $8$.

\begin{lemma}[$\SELECT_{\rm int}$ factorization in terms of $\SELECT_{\rm hop'}$]
\label{lemma:select_int_factorization}
    Let $\SELECT_{\rm int}$ and $\SELECT_{\rm hop'}$ be the oracles defined in \cref{def:sel_int} and \cref{lemma:modified_lcu_hop_proof}.
    Then $\SELECT_{\rm int}$ factorizes as
    \begin{equation}
        \SELECT_{\rm int} = \SELECT_{\rm hop'} \cdot \SELECT_{\overline{\rm int}}
    \end{equation}
    where
    \begin{equation}
        \SELECT_{\rm \overline{int}} \sket{\theta_\pm}\sket{\theta_i} \sket{\phi_\pm^{(\theta_c)}}\sket{b'b}\sket{\sigma_2'\sigma_2}\sket{\bm{x}\bm{y}} \sket{\psi} = \sket{\theta_\pm}\sket{\theta_i} \sket{\phi_\pm^{(\theta_c)}}\sket{b'b}\sket{\sigma_2'\sigma_2}\sket{\bm{x}\bm{y}}
        \cdot (-1)^{1+\theta_\pm} (i)^{\theta_i} (-1)^{\phi^{(\theta_c)}_\pm} \Gamma^{(b')}_{\sigma_2'}(\bm{x}) \Gamma^{(b)}_{\sigma_2}(\bm{y}) \sket{\psi}\,. 
    \end{equation}
\end{lemma}
\begin{proof}
    Because both $\SELECT_{\rm \overline{int}}$ and $\SELECT_{\rm hop'}$ do not change the state of the ancillary register, the action of their product simply produces products of the individual operators. With $\sket{{\rm anc}}$ defined in \cref{def:sel_int},
    \begin{equation}
    \begin{split}
        \SELECT_{\rm hop'} \cdot \SELECT_{\overline{\rm int}} \sket{{\rm anc}}\sket{\psi} &= \SELECT_{\rm hop'}\sket{{\rm anc}} \cdot (-1)^{1+\theta_\pm} (i)^{\theta_i} (-1)^{\phi^{(\theta_c)}_\pm} \Gamma^{(b')}_{\sigma_2'}(\bm{x}) \Gamma^{(b)}_{\sigma_2}(\bm{y}) \sket{\psi}
        \\
        &=(-1)^{1+\theta_\pm} (i)^{\theta_i} (-1)^{\phi^{(\theta_c)}_\pm}  \sket{{\rm anc}} \cdot \Gamma^{(a')}_{\sigma_1'}(\bm{x}) \Gamma^{(a)}_{\sigma_1}(\bm{y}) \Gamma^{(b')}_{\sigma_2'}(\bm{x}) \Gamma^{(b)}_{\sigma_2}(\bm{y}) \sket{\psi}
        \\
        &= \SELECT_{\rm int} \sket{{\rm anc}} \sket{\psi}\,,
    \end{split}
    \end{equation}
    completing the proof.
\end{proof}

\begin{figure*}[t]
\begin{quantikz}[row sep={0.8cm,between origins}, column sep=0.3cm]
    \lstick{$\ket{\overline a_0}$} & & \octrl{12} & \octrl{12} & \octrl{7} & \octrl{7} & & & & & \gate{S} & \octrl{2} &
    \\
    \lstick{$\ket{\overline a_1}$} & & & & & & & & & & & &
    \\
    \lstick{$\sket{\theta_\pm}$} & & & & & & & & & & & \gate{XZX} \wire[d][1]{q} &
    \\
    \lstick{$\sket{\theta_i}$} & & & & & & & & & & & \gate{S} \wire[d][1]{q} &
    \\
    \lstick{$\sket{\phi_\pm^{(\theta_c)}}$} & & & & & & & & & & & \gate{Z} &
    \\
    \lstick{$\sket{a'}$} & & & & & & & & \octrl{1} & \ctrl{1} & & &
    \\
    \lstick{$\sket{\sigma_1'}$} & \qwbundle{} & & & & & & & \gate{\text{In}_{\sigma_1'}} \wire[d][3]{q} & \gate{\text{In}_{\sigma_1'}} \wire[d][3]{q} & & &
    \\
    \lstick{$\sket{b'}$} & \qw & & & \octrl{1} & \ctrl{1} & & & & & & &
    \\
    \lstick{$\sket{\sigma_2'}$} & \qwbundle{} & & & \gate{\text{In}_{\sigma_2'}} \wire[d][1]{q} & \gate{\text{In}_{\sigma_2'}} \wire[d][1]{q} & & & & & & &
    \\
    \lstick{$\sket{\bm{x}}$} & \qwbundle{} & & & \gate{\text{In}_{\bm{x}}} \wire[d][6]{q} & \gate{\text{In}_{\bm{x}}} \wire[d][6]{q} & & & \gate{\text{In}_{\bm{x}}} \wire[d][6]{q} & \gate{\text{In}_{\bm{x}}} \wire[d][6]{q} & & &
    \\
    \lstick{$\sket{a}$} & & & & & & \octrl{1} & \ctrl{1} & & & & &
    \\
    \lstick{$\sket{\sigma_1}$} & \qwbundle{} & & & & & \gate{\text{In}_{\sigma_1}} \wire[d][3]{q} & \gate{\text{In}_{\sigma_1}} \wire[d][3]{q} & & & & &
    \\
    \lstick{$\sket{b}$} & \qw & \octrl{1} & \ctrl{1} & & & & & & & & &
    \\
    \lstick{$\sket{\sigma_2}$} & \qwbundle{} & \gate{\text{In}_{\sigma_2}} \wire[d][1]{q} & \gate{\text{In}_{\sigma_2}} \wire[d][1]{q} & & & & & & & & &
    \\
    \lstick{$\sket{\bm{y}}$} & \qwbundle{} & \gate{\text{In}_{\bm{y}}} \wire[d][1]{q} & \gate{\text{In}_{\bm{y}}} \wire[d][1]{q} & & & \gate{\text{In}_{\bm{y}}} \wire[d][1]{q} & \gate{\text{In}_{\bm{y}}} \wire[d][1]{q} & & & & &
    \\
    \lstick{$\sket{\psi}$} & \qwbundle{} & \gate{\Gamma^{(0)}_{\sigma_2}(\bm{y})} & \gate{\Gamma^{(1)}_{\sigma_2}(\bm{y})} & \gate{\Gamma^{(0)}_{\sigma_2'}(\bm{x})} & \gate{\Gamma^{(1)}_{\sigma_2'}(\bm{x})} & \gate{\Gamma^{(0)}_{\sigma_1}(\bm{y})} & \gate{\Gamma^{(1)}_{\sigma_1}(\bm{y})} & \gate{\Gamma^{(0)}_{\sigma_1'}(\bm{x})} & \gate{\Gamma^{(1)}_{\sigma_1'}(\bm{x})} & & &
\end{quantikz}
\caption{$\SELECT_{S\pi}$ oracle for the static-pion chiral Hamiltonian defined in \cref{def:sel_HOPE}. When $\ket{\overline a_0}=\ket{1}$, the circuit applies the hopping unitaries $i\,\Gamma^{(a')}_{\sigma_1'}(\bm{x})\Gamma^{(a)}_{\sigma_1}(\bm{y})$ (using four accumulator circuits), with the phase $i$ supplied by the $S$ gate on $\overline a_0$; the amplitude of the unwanted Majorana types is set to zero in the $\PREPARE$ oracle [i.e., only $(a',a)=(1,0)$ is prepared]. When $\ket{\overline a_0}=\ket{0}$, the circuit additionally applies $\Gamma^{(b')}_{\sigma_2'}(\bm{x})\Gamma^{(b)}_{\sigma_2}(\bm{y})$ via the remaining four accumulator circuits, which are the terms in $H_{\rm int}$. The factor $(-1)^{1+\theta_\pm}(i)^{\theta_i}(-1)^{\phi_\pm^{(\theta_c)}}$ for this branch is applied by operating single-qubit $Z$, $S$, or $XZX$ gates on the corresponding flag qubits, controlled on $\overline a_0=0$.}
\label{fig:sel_HOPE}
\end{figure*}
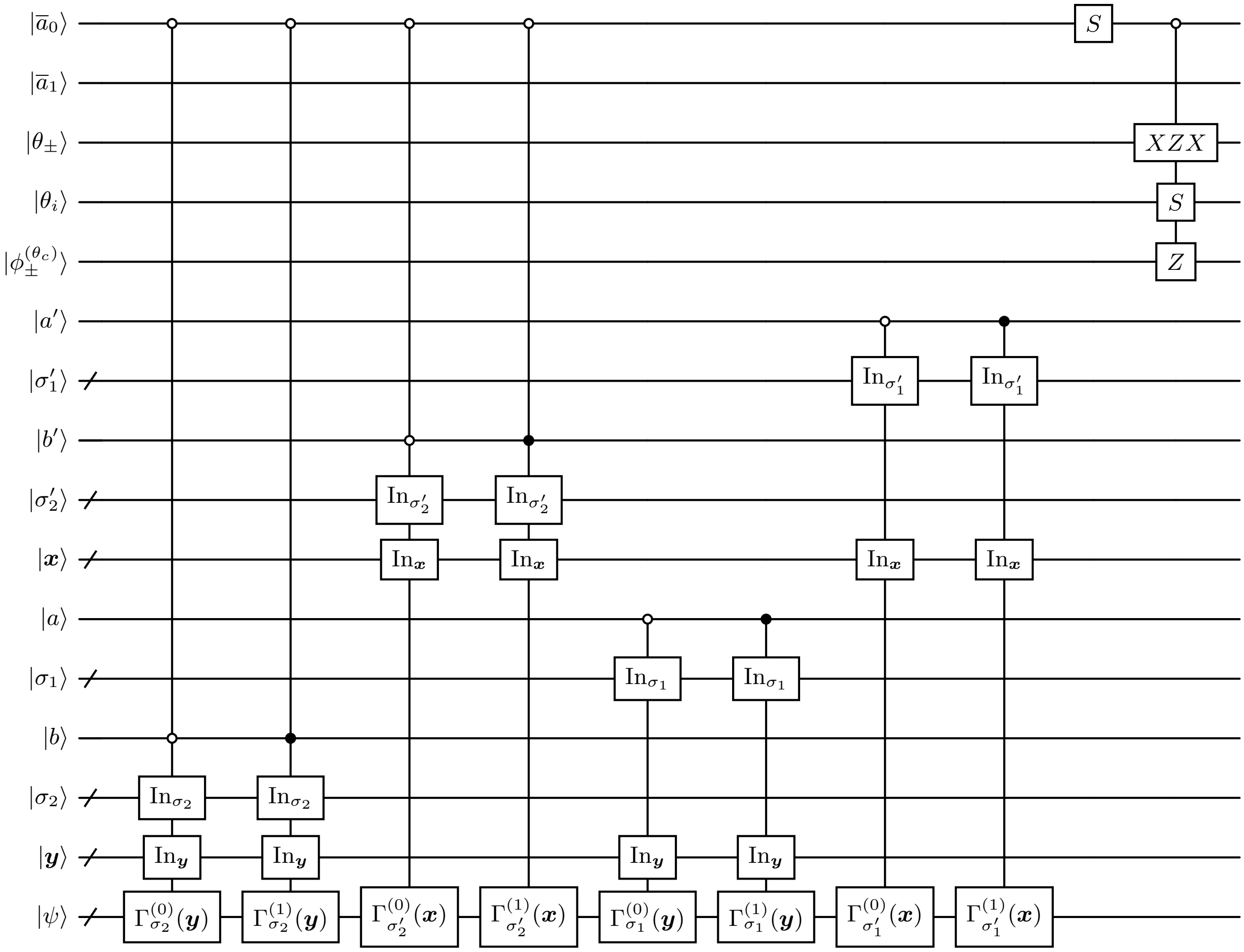

Using this factorization, we now describe the circuit that implements $\SELECT_{S\pi}$. 
\begin{theorem}[Circuit for $\SELECT_{S\pi}$]
\label{thm:sel_HOPE}
    The circuit in \cref{fig:sel_HOPE} implements the $\SELECT_{S\pi}$ oracle specified in \cref{def:sel_HOPE} using
    \begin{align}
        &T_{\SELECT_{S\pi}}(L) = 4T_{\rm acc}(4L^3, 1) + 4T_{\rm acc}(4L^3, 2) + 3\,,
        \\
        &R_{\SELECT_{S\pi}}(L) = 0\,,
        \\
        &Q_{\SELECT_{S\pi}}(L) = Q_{\rm acc}((L,L,L,4), 2)
    \end{align}
    T gates, rotation gates, and clean ancillas, respectively. Expanding via \cref{lemma:accumulator} gives
    \begin{equation}
        T_{\SELECT_{S\pi}}(L) = 128L^3 - 13\,, \qquad
        Q_{\SELECT_{S\pi}}(L) = 3\lceil \log_2 L \rceil + 4\,.
    \end{equation}
\end{theorem}
\begin{proof}
    To simplify the $\SELECT_{S\pi}$ oracle, we use the factorized form of $\SELECT_{\rm int}$ in \cref{lemma:select_int_factorization} and also the freedom to set $U_{\rm unspecified} = i\SELECT_{\rm hop'}$.
    Substituting these expressions in to \cref{def:sel_HOPE}, we have
    \begin{equation}
    \begin{split}
        \SELECT_{S\pi} &= (\ket{0}_{\overline a}\bra{0}_{\overline a} +\ket{1}_{\overline a}\bra{1}_{\overline a})\otimes  \SELECT_{\rm hop'} \cdot \SELECT_{\rm \overline{int}} +\ket{2}_{\overline a}\bra{2}_{\overline a} \otimes (i\SELECT_{\rm hop'}) + \ket{3}_{\overline a}\bra{3}_{\overline a} \otimes (i\SELECT_{\rm hop'})
        \\
        &= \Big[\left(\ket{0}_{\overline a}\bra{0}_{\overline a} +\sket{1}_{\overline a}\sbra{1}_{\overline a} + i \ket{2}_{\overline a}\bra{2}_{\overline a} +i\sket{3}_{\overline a}\sbra{3}_{\overline a}\right) \otimes \SELECT_{\rm hop'}\Big]\cdot \Big[\left(\ket{0}_{\overline a}\bra{0}_{\overline a} +\sket{1}_{\overline a}\sbra{1}_{\overline a}\right) \otimes \SELECT_{\rm \overline{int}} +
        \\
        & \hspace{10 cm} (\ket{2}_{\overline a}\bra{2}_{\overline a} + \ket{3}_{\overline a}\bra{3}_{\overline a})\otimes \unit\Big]\,.
    \end{split}
    \end{equation}
    To implement $\SELECT_{S\pi}$, one then implements the following steps:
    \begin{enumerate}
        \item Apply a phase $i$ to the $\sket{2}_{\overline a}$ and $\sket{3}_{\overline a}$ state in the ancillary register using a single $S$ gate (applied to the most significant bit of $\overline{a}$, namely $\overline{a}_0$).
        \item Apply $\SELECT_{\rm \overline{int}}$ controlled on $\overline a_0 = 0$, i.e., on $\sket{\overline a} \in \{ \sket{00}, \sket{01}\}$. This circuit uses four accumulator circuits controlled on two qubits, which totals $4T_{\rm acc}(4L^3,2)=64L^3$ T gates (\cref{lemma:accumulator}).
        \item Apply an uncontrolled implementation of $\SELECT_{\rm hop'}$  (i.e., $\SELECT_{\rm hop'}$ not controlled on $\overline{a}$). This step uses four accumulator circuits, each controlled on a single qubit, using $4T_{\rm acc}(4L^3,1)$ T gates.
        \item Extract the phase and signs $(-1)^{1+\theta_\pm} (i)^{\theta_i} (-1)^{\phi_\pm^{(\theta_c)}}$ from the flag qubits through $Z$, $S$, and $XZX$ gates controlled on $\overline a_0 = 0$, i.e., on the $H_{\rm int}$ branches $\sket{\overline a} \in \{\sket{00}, \sket{01}\}$.
        The only non-Clifford operation is a controlled-$S$ gate, which uses 3 T gates.
    \end{enumerate}
    The accumulator circuits are implemented sequentially and clean ancillas are reused, for a total of $Q_{\rm acc}((L,L,L,4), 2)$.

    Recall that $(i\SELECT_{\rm hop'})^2 = \unit$ on all configurations populated by $\PREPARE_{\rm hop'}$ (see \cref{lemma:modified_lcu_hop_proof}).
    Furthermore, for flag-qubit values populated by $\PREPARE_{\rm int}$, each product of phases and four Majorana operators is Hermitian, and, because Hermitian Pauli strings square to the identity, we have $\SELECT_{\rm int}^2 = \unit$ on these configurations. This implies $\SELECT_{S\pi}^2 = \unit$ on all configurations populated by $\PREPARE_{S\pi}$, as required for the walk-operator construction (see \cref{ssec:be_WH_intro}).
\end{proof}

\tocless\subsubsection{$\PREPARE_{S\pi}$ circuits}
The $\PREPARE_{S\pi}$ oracle used to block encode the static-pion chiral Hamiltonian consists of individual $\PREPARE$ circuits for $\widetilde{H}_{\rm int}^{r>0}$, $\widetilde{H}_{\rm int}^{r=0}$, and $\widetilde H_{\rm hop}$, which are ultimately combined into a single $\PREPARE$. Using unary iteration, the control logic reduces to calls to each individual $\PREPARE$ controlled only on a single qubit. In what follows, we therefore quote the cost of a controlled implementation of $\PREPARE_{\rm int}^{r>0}$, $\PREPARE_{\rm int}^{r=0}$, and $\PREPARE_{\rm hop'}$.

\vspace{0.1 cm}
\noindent
\emph{The $\PREPARE_{\rm hop'}$ circuit}: $\PREPARE_{\rm hop'}$ is almost identical to $\PREPARE_{\rm hop}$ used in the pionless EFT block encoding, except that it must ensure only the desired Majorana types contribute to the final block encoding. A simple way to achieve this is by allowing the ancillas $\sket{a'a}$ to have nonzero amplitude only when $\sket{a'a} = \sket{10}$.
\begin{theorem}[Circuit for $\PREPARE_{\rm hop'}$]\label{thm:prep_hop_prime}
    There exists a circuit for the controlled implementation of $\PREPARE_{\rm hop'}$ defined in \cref{lemma:modified_lcu_hop_proof} using
    \begin{align}
        &T_{\PREPARE_{\rm hop'}}(L,1) = T_{\PREPARE_{\rm hop}}(L,1) \,,
        \\
        &R_{\PREPARE_{\rm hop'}}(L,1) = R_{\PREPARE_{\rm hop}}(L,1)\,, 
        \\
        &Q_{\PREPARE_{\rm hop'}}(L,1) = Q_{\PREPARE_{\rm hop}}(L,1)\,,
    \end{align}
    T gates, rotation gates, and clean ancillas, respectively.
    Expanding via \cref{thm:prep_Hhop} gives
    \begin{align}
        &T_{\PREPARE_{\rm hop'}}(L,1) = \begin{cases} 62\lceil \log_2 L \rceil + 24\lceil \log_2 \bar L \rceil + 46\,, & \bar L \geq 3\,,\\ 62\log_2 L + 58\,, & \bar L = 1\,,\end{cases} \nonumber
        \\
        &R_{\PREPARE_{\rm hop'}}(L,1) = \begin{cases} 8\,, & \bar L \geq 3\,,\\ 2\,, & \bar L = 1\,,\end{cases}
        \\
        &Q_{\PREPARE_{\rm hop'}}(L,1) = 3\lceil \log_2 L \rceil + 3\,, \nonumber
    \end{align}
    with $\bar L$ being the odd part of $L$ defined in \cref{lemma:uniform_coeffs_aa}.
\end{theorem}
\begin{proof}
    The desired Majorana types can be isolated by simply applying an $X$ gate, flipping $\sket{00}_{a'a} \to \sket{10}_{a'a}$. After this flip, one simply applies the $\PREPARE_{\rm hop}$ oracle from \cref{thm:prep_Hhop}. After unary iteration, this circuit appears in $\PREPARE_{S\pi}$ (see \cref{def:prep_ope_app}) as a singly-controlled implementation.
\end{proof}

\vspace{0.1 cm}
\noindent
\emph{The $\PREPARE_{\rm int}^{r=0}$ circuit}: The $\PREPARE_{\rm int}^{r=0}$ oracle that needs to be constructed to be used in $\PREPARE_{S\pi}$ is defined as follows.
\begin{definition}[$\PREPARE_{\rm int}^{r=0}$ oracle]
\label{def:prep_rint_r_zero}
    The oracle for $\PREPARE_{\rm int}^{r=0}$ is specified by
    \begin{align}
        &\PREPARE_{\rm int}^{r=0} \sket{00}_{\sigma_1',\sigma_1}\sket{00}_{\sigma_2',\sigma_2}\sket{00}_{\bm{x},\bm{y}}\sket{0000}_{a',b',a,b}\sket{00}_{\theta_\pm,\theta_i} \sket{0}_{\phi_\pm^{(\theta_c)}}\sket{0}_{\rm temp}
        \nonumber\\
        & \qquad \qquad = \frac{1}{\sqrt{\widetilde \lambda_{\rm int}^{r=0}}} \sum_{\bm{x}} \sum_{a'b'ab}\sum_{\sigma_1'\sigma_2'\sigma_1\sigma_2} \sqrt{|\widetilde{G}_{\sigma_1'\sigma_2'\sigma_1\sigma_2}(\bm{0})|} \ket{\sigma_1'\sigma_2'} \ket{\sigma_1\sigma_2}\ket{\bm{x},\bm{x}}\ket{a'b'ab}\ket{\theta_\pm, \theta_i}\sket{\phi_{\pm}^{(\theta_c)}}\sket{{\rm temp}}\,,
    \end{align}
    where $\sket{{\rm temp}}$ is a temporary entangled garbage state from alias sampling as well as a coefficient-symmetrization ancilla $\sket{s}$, and is included in the block-encoding ancilla count (its size is given in \cref{thm:prep_Hint_r_zero}); the state $\sket{\theta_\pm}\ket{\theta_i}\sket{\phi_{\pm}^{(\theta_c)}}$ flags the signs and phase from the associated Majorana operator and coefficient $\widetilde G$, and depends on $\sigma_1',\sigma_2',\sigma_1,\sigma_2,a',b',a$, and, $b$. Finally, the scale factor is $\widetilde \lambda_{\rm int}^{r=0} = 16 \lambda^{r=0}_{\widetilde G}L^3$ with $\lambda_{\widetilde G}^{r=0} = \sum_{\sigma_1',\sigma_2',\sigma_1,\sigma_2} | \widetilde G_{\sigma_1'\sigma_2'\sigma_1\sigma_2}(0)|$.
\end{definition}

To implement $\PREPARE_{\rm int}^{r=0}$, one must load the unique coefficients $\widetilde G_{\sigma_1'\sigma_2'\sigma_1\sigma_2}(0)$ as well as initialize the flag-qubits state $\sket{\theta_\pm, \theta_i, \phi_\pm^{(\theta_c)}}$. While there are $\mathcal{O}(1)$ unique coefficients, the signs and phases are complicated functions of the spin, isospin, and Majorana indices as discussed earlier in this section. Instead of computing the sign and phase qubits coherently using quantum arithmetic, one can load them with unary iteration, i.e., iterate over all nonzero coefficients $\widetilde G_{\sigma_1'\sigma_2'\sigma_1\sigma_2}(0)$, and then, for each coefficient, iterate over the Majorana indices $\{a',b',a,b\}$ and set the associated flag values. While computing the flag values coherently may require less gates, the loading procedure is conceptually simpler and uses a number of gates that is negligible compared to the more complicated $\PREPARE_{\rm int}^{r>0}$ oracle that will be discussed shortly. The circuit and its cost is given in the following theorem.

\begin{theorem}[Circuit for controlled $\PREPARE_{\rm int}^{r=0}$]
\label{thm:prep_Hint_r_zero}
    There exists a circuit that implements a controlled implementation of the $\PREPARE_{\rm int}^{r=0}$ oracle in \cref{def:prep_rint_r_zero}, up to errors from loading approximate coefficients (with the accuracy parameter $\mu$), using
    \begin{align}
        &T_{\PREPARE_{\rm int}^{r=0}}(L, \mu, 1) = T_{\SUBPREPARE}(2^8,\mu,1) + 4 + 3T_{\uniform}(L,1) + 12\lceil \log_2 L \rceil + 32T_{\unary}(2^4,9) + 26 \,,
        \\
        &R_{\PREPARE_{\rm int}^{r=0}}(L, \mu, 1) = R_{\SUBPREPARE}(2^8,\mu,1) + 3R_{\uniform}(L,1)\,, 
        \\
        &Q_{\PREPARE_{\rm int}^{r=0}}(L, \mu, 1) = \max\big(Q_{\SUBPREPARE}(2^8,\mu,1),\, Q_{\unary}(2^4,9),\, Q_{\uniform}(L,1)\big)\,,
    \end{align}
    T gates, rotation gates, and clean ancillas, respectively, and a temporary register $\ket{\rm temp}$ of $2\mu + 11$ qubits.
    Expanding via \cref{lemma:subprep_cost,lemma:unary_iteration,lemma:uniform_coeffs_aa}, with $T_{\SUBPREPARE}(2^8,\mu,1) = 6\mu + 1076$ and $32T_{\unary}(16,9) = 2944$, gives
    \begin{align}
        &T_{\PREPARE_{\rm int}^{r=0}}(L, \mu, 1) = \begin{cases} 6\mu + 18\lceil \log_2 L \rceil + 24\lceil \log_2 \bar L \rceil + 4038\,, & \bar L \geq 3\,,\\ 6\mu + 18\log_2 L + 4050\,, & \bar L = 1\,,\end{cases} \nonumber
        \\
        &R_{\PREPARE_{\rm int}^{r=0}}(L, \mu, 1) = \begin{cases} 6\,, & \bar L \geq 3\,,\\ 0\,, & \bar L = 1\,,\end{cases}
        \\
        &Q_{\PREPARE_{\rm int}^{r=0}}(L, \mu, 1) = \begin{cases} \max\big(12,\, \mu + 1,\, \lceil \log_2 \bar L \rceil + 1\big)\,, & \bar L \geq 3\,,\\ \max(12,\, \mu + 1)\,, & \bar L = 1\,,\end{cases} \nonumber
    \end{align}
    with $\bar L$ being the odd part of $L$ defined in \cref{lemma:uniform_coeffs_aa}.
\end{theorem}
\begin{proof}
        Within the full $\PREPARE_{S\pi}$ oracle, $\PREPARE_{\rm int}^{r=0}$ only fires when the ancillary register is in state $\sket{\overline a} = \sket{01}$. In this proof, therefore, we focus on the ancilla state $\sket{\overline a} = \sket{01}$. The circuit costs, however, correspond to singly-controlled implementations of $\PREPARE_{\rm int}^{r=0}$, which is what arises from a unary iteration over $\PREPARE_{\rm int}^{r=0}$, $\PREPARE_{\rm int}^{r>0}$, $\PREPARE_{\rm hop'}$ in $\PREPARE_{S\pi}$. The circuit proceeds in three steps:
        \begin{enumerate}
            \item When $r=0$, all coefficients are real, and for fixed spin and isospin values, all combinations of $a',b',a$, and $b$ with $\theta_c=0$ have coefficient magnitude $|\widetilde G_{\sigma_1'\sigma_2'\sigma_1\sigma_2}(\bm{0})|$, while those with $\theta_c=1$ (i.e., half of the terms in the first column of \cref{tab:majorana_specifics}) have coefficient zero. Since the Majorana indices will be prepared in a uniform superposition (step 2 below), the $\theta_c=1$ contributions are nonetheless loaded with the same weight as the others, and their contributions must cancel. This is automatic since the partner entries $(\sigma_1',\sigma_2',\sigma_1,\sigma_2)$ and $(\sigma_2',\sigma_1',\sigma_2,\sigma_1)$ with Majorana types $(a,b,a',b')$ and $(b,a,b',a')$, respectively, yield the same Majorana string with opposite signs when $\theta_c=1$, so these contributions cancel exactly provided the two partners are prepared with identical weights.
            
            Then, the step proceeds as follows. Using the $\SUBPREPARE$ circuit (see \cref{lemma:subprep_cost}), with the flag loaded in the same data lookup (see \cref{cor:subprep_flags}), initialize coefficients for all $4^4$ values of spin and isospin indices $\sigma_1',\sigma_2',\sigma_1$ and $\sigma_2$, as well as the flag qubit $\sket{\phi_\pm^{(\theta_c)}}$ indicating the sign of $\widetilde{G}_{\sigma_1'\sigma_2'\sigma_1\sigma_2}(\bm{0})$. A controlled implementation uses $T_{\SUBPREPARE}(2^8, \mu, 1)$ T gates, $R_{\SUBPREPARE}(2^8, \mu, 1)$ rotation gates, and $Q_{\SUBPREPARE}(2^8, \mu,1)$ clean ancillas, and its temporary register holds $1+2\mu+8$ qubits plus one qubit holding the second copy of the flag required by \cref{cor:subprep_flags}.
            The state after this step is
            \begin{equation}
                \to \frac{1}{\sqrt{\lambda^{r=0}_{\widetilde{G}}}} \sum_{\sigma_1'\sigma_2'\sigma_1\sigma_2} \sqrt{|\widetilde{G}_{\sigma_1'\sigma_2'\sigma_1\sigma_2}(\bm{0})|} \ket{\sigma_1'\sigma_2'\sigma_1\sigma_2}\sket{\phi_{\pm}^{(\theta_c)}}\sket{{\rm temp}}\,,
            \end{equation}
            where $\sket{{\rm temp}}$ is the register used in the $\SUBPREPARE$ circuit; we drop this register for brevity from here on. Note that given the spin-isospin structure of $\widetilde{G}$ in \cref{eq:Hint_contact_potential_Hope}, only 32 of the $4^4$ values in this sum contribute. For simplicity of the circuit implementation, nonetheless, SUBPREPARE runs over all $2^8$ index values and assigns zero weight to the noncontributing ones.

            As a final remark, we note that since independently rounded $\SUBPREPARE$ coefficients need not be identical, one needs to enforce the equality of the partner coefficients described above. One way to achieve this is via the symmetrization of these partner coefficients. Concretely, one applies a Hadamard gate to an ancilla qubit $\sket{0}_{s}$, and controlled on this ancilla, swaps $\sigma_1'\leftrightarrow\sigma_2'$ and $\sigma_1\leftrightarrow\sigma_2$. Each index value $(\sigma_1',\sigma_2',\sigma_1,\sigma_2)$ then appears with weight equal to the average of the weights loaded for it and for its partner, so the two partners have identical weights. Note that entries that are their own partner are unaffected by this procedure. The sign flag $\sket{\phi_\pm^{(\theta_c)}}$ is unaffected because $\widetilde G_{\sigma_1'\sigma_2'\sigma_1\sigma_2}(\bm{0}) = \widetilde G_{\sigma_2'\sigma_1'\sigma_2\sigma_1}(\bm{0})$. The ancilla $\sket{s}$ remains entangled with the index registers and is included in $\sket{\rm temp}$. The controlled Hadamard uses 2 T gates and the four controlled swaps use one Toffoli gate (4 T gates) each, for 18 T gates in total.

            \item Next, initialize the register $a',b',a$, and $b$ that stores the Majorana types in a uniform superposition, which can be done using 4 Hadamard gates (controlled implementations use 2 T gates each). Then, initialize the flag qubits $\sket{\theta_\pm, \theta_i}$ storing the sign and phase from combining Majorana terms (see \cref{tab:majorana_specifics}). To do so, for each of the 32 states in $\ket{\sigma_1'\sigma_2'\sigma_1\sigma_2}$ associated with nonzero coefficients of $\widetilde{G}_{\sigma_1'\sigma_2'\sigma_1\sigma_2}(\bm{0})$, perform unary iteration over the 16 possible $a',b',a$, and $b$ indices and set the flag qubits. Each unary iteration is controlled on the state of 8 qubits in $\ket{\sigma_1'\sigma_2'\sigma_1\sigma_2}$, and one qubit for incorporating $\PREPARE_{\rm int}^{r=0}$ in the full $\PREPARE_{S\pi}$. From \cref{lemma:unary_iteration}, 32 queries to this unary iteration protocol uses $32\times T_{\unary}(2^4,9)$ T gates; clean ancillas among each query are reused, totaling $Q_{\unary}(2^4, 9)$. After this step the state is
            \begin{equation}
                \to \frac{1}{\sqrt{16\lambda^{r=0}_{\widetilde{G}}}} \sum_{a'b'ab}\sum_{\sigma_1'\sigma_2'\sigma_1\sigma_2} \sqrt{|\widetilde{G}_{\sigma_1'\sigma_2'\sigma_1\sigma_2}(\bm{0})|} \ket{\sigma_1'\sigma_2'\sigma_1\sigma_2}\ket{a'b'ab}\ket{\theta_\pm, \theta_i}\sket{\phi_{\pm}^{(\theta_c)}}\,.
            \end{equation}
            
            \item Finally, initialize the $\sket{0}_{\bm{x}}$ register in a uniform superposition over all $L^3$ values, and perform a qubit-wise CNOT ladder to entangle the $\bm{y}$ register, which gives
            \begin{equation}
                \to \frac{1}{\sqrt{16\lambda^{r=0}_{\widetilde{G}}L^3}} \sum_{\bm{x}} \sum_{a'b'ab}\sum_{\sigma_1'\sigma_2'\sigma_1\sigma_2} \sqrt{|\widetilde{G}_{\sigma_1'\sigma_2'\sigma_1\sigma_2}(\bm{0})|}\, \ket{\sigma_1'\sigma_2'} \ket{\sigma_1\sigma_2}\ket{\bm{x},\bm{x}}\ket{a'b'ab}\ket{\theta_\pm, \theta_i}\sket{\phi_{\pm}^{(\theta_c)}}\,.
            \end{equation}
            Three queries to the controlled uniform state preparation is required, associated with each Cartesian direction, which in total use $3 T_{\uniform}(L,1)$ T gates, $3R_{\uniform}(L,1)$ rotations, and $Q_{\uniform}(L,1)$ clean ancillas (reused among each implementation). The controlled CNOT ladder uses $4(3\lceil \log_2 L\rceil)$ T gates and one reused clean ancilla.
        \end{enumerate}
        Adding the costs of each step and taking the maximum of clean ancillas used at each step gives the result stated in the theorem.
\end{proof}

\vspace{0.1 cm}
\noindent
\emph{The $\PREPARE_{\rm int}^{r>0}$ circuit}: The $\PREPARE_{\rm int}^{r>0}$ oracle for $H_{\rm int}^{r>0}$ is the most involved of the three individual $\PREPARE$ oracles. It must produce a state which is a superposition over all $\widetilde G_{\sigma_1'\sigma_2'\sigma_1\sigma_2}(\bm{r})$ values and load the phase and sign information into the flag qubits. To reduce this cost, we exploit the structure and symmetry of the coefficients in three ways: (i) the factorization of $\widetilde G$ into isospin and spin tensors allows us to load them in separate stages; (ii) at fixed $\bm{r}$, the spin tensor $\mathcal{S}$ has only 6 unique sets of magnitudes, reducing the number of $\SUBPREPARE$ circuits from 32 (16 for both real and imaginary pieces) to 6; (iii) for each unique set of magnitudes, translation invariance allows us to first load the $\mathcal{O}(L^3)$ unique coefficients for all separations $\bm{r}$ and spread them out over all $\mathcal{O}(L^6)$ pairs of sites using modular addition for only $\mathcal{O}(\log L)$ extra gates.

This oracle discussion is organized as follows. We first describe in detail the symmetries of the real and imaginary part of the spin tensor $\mathcal{S}_{\alpha'\gamma'\alpha\gamma}(\bm{r})$ in \cref{eq:spin-tensor-def}, and then describe the circuits used to identify which of the six unique sets of coefficients a given set of spin indices $\{\alpha',\gamma',\alpha,\gamma\}$ corresponds to. Next, we describe the logic that determines whether, for a given set of Majorana indices $\{a',b',a,b\}$, one should apply the real or imaginary part of $\widetilde G_{\sigma_1'\sigma_2'\sigma_1\sigma_2}(\bm{r})$. Using this, we will define the relevant scale factors that appear in intermediate steps of the circuit to ensure all coefficients appear with the correct relative weights. Finally, we construct the full $\PREPARE_{\rm int}^{r>0}$ oracle and state the circuit cost.

\begin{figure*}[t!]
\begin{quantikz}[row sep={0.6cm,between origins}, column sep=0.2cm]
    \lstick{$\ket{\alpha'}$} & \gate[7]{\text{Which}_{\text{Re}[\mathcal{S}]}} & \rstick{$\ket{\alpha'}$}
    \\
    \lstick{$\ket{\gamma'}$} & & \rstick{$\ket{\gamma'}$}
    \\
    \lstick{$\ket{\alpha}$} & & \rstick{$\ket{\alpha}$}
    \\
    \lstick{$\ket{\gamma}$} & & \rstick{$\ket{\gamma}$}
    \\
    \lstick{$\sket{0}_{j_1}$} & & \rstick{$\sket{\alpha'\oplus\gamma'}$}
    \\
    \lstick{$\sket{0}_{j_2}$} & & \rstick{$\sket{\alpha'\oplus\gamma'\oplus\alpha \oplus \gamma}$}
    \\
    \lstick{$\sket{0}_{j_3}$} & & \rstick{$\sket{\alpha\oplus\gamma'}$}
\end{quantikz}
$=$
\begin{quantikz}[row sep={0.6cm,between origins}, column sep=0.2cm]
    \lstick{$\ket{\alpha'}$} & \ctrl{1} & & \ctrl{1} &&&&&&&&
    \\
    \lstick{$\ket{\gamma'}$} & \targ{} & \ctrl{3} & \targ{} & & & & \ctrl{1} & & \ctrl{1} &&
    \\
    \lstick{$\ket{\alpha}$} & & & & \ctrl{1} & & \ctrl{1} \slice{2}  & \targ{} & \ctrl{4} & \targ{}\slice{3} &&
    \\
    \lstick{$\ket{\gamma}$} & & & & \targ{} & \ctrl{2} & \targ{} & & & & &
    \\
    \lstick{$\sket{0}_{j_1}$} & & \targ{} & \ctrl{1} & & & & & & & &
    \\
    \lstick{$\sket{0}_{j_2}$} & & & \targ{}\slice{1} & & \targ{} & & & & & &
    \\
    \lstick{$\sket{0}_{j_3}$} & & & & & & & & \targ{} & & &
\end{quantikz}
\caption{Circuit $\text{Which}_{\text{Re}[\mathcal{S}]}$ that computes the three parity bits used in \cref{eq:Q_re_unique_coeff_logic} to implements control logic that determines which of the four possible cases a given $\text{Re}(\mathcal{S}_{\alpha'\gamma' \alpha \gamma})$ corresponds to. After step 1, qubits $j_1$ and $j_2$ are in the state $\sket{\alpha'\oplus\gamma'}$. After step 2, qubit $j_2$ is in the state $\sket{\alpha'\oplus\gamma'\oplus\alpha\oplus \gamma}$. After step 3 qubit $j_3$ is in the state $\sket{\alpha\oplus \gamma'}$. Explicitly, $\mathcal{S}^{(0)}_{\rm IV}$ is picked if $j_2=1$; when $j_2=0$, $\mathcal{S}^{(0)}_{\rm II}$ is picked if $j_1=0$, $\mathcal{S}^{(0)}_{\rm I}$ is picked if $j_1=j_3=1$, and $\mathcal{S}^{(0)}_{\rm III}$ is picked if $j_1=1$ and $j_3=0$. The $\PREPARE_\mathcal{S}^{(0)}$ circuit of \cref{fig:prep_Q_real} prepares each $\mathcal{S}^{(0)}_{I,II,III,IV}$ according to these cases.  
The control logic for the three possible cases for imaginary pieces $\text{Im}(\mathcal{S}_{\alpha'\gamma' \alpha \gamma})$, $\text{Which}_{\text{Im}[\mathcal{S}]}$, uses the same three bits [see \cref{eq:Q_im_unique_coeff_logic}], so the same circuit and its outputs can be used.
Explicitly, $\mathcal{S}^{(1)}_{\rm II}$ is picked if $j_2=1$; when $j_2=0$ and $j_1=j_3=1$, $\mathcal{S}^{(1)}_{\rm I}$ is picked; otherwise the zero value is picked. 
}
\label{fig:circ_which_q_re}
\end{figure*}
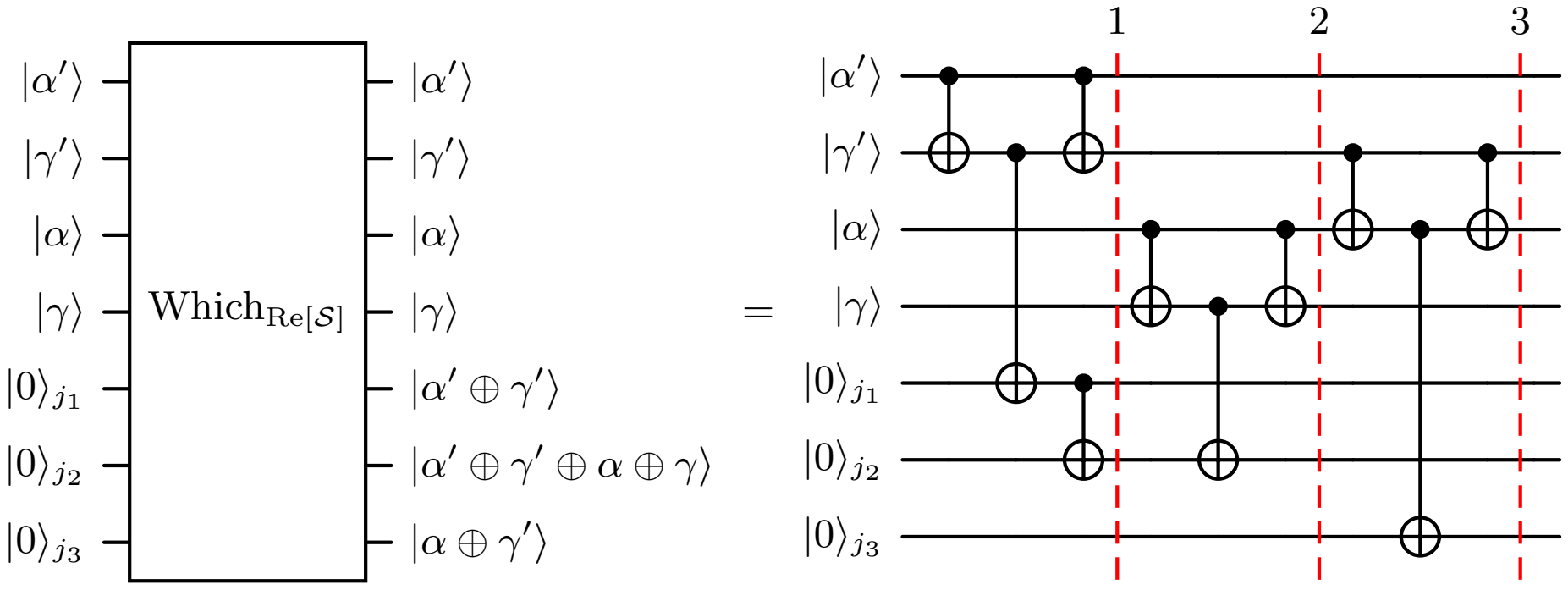

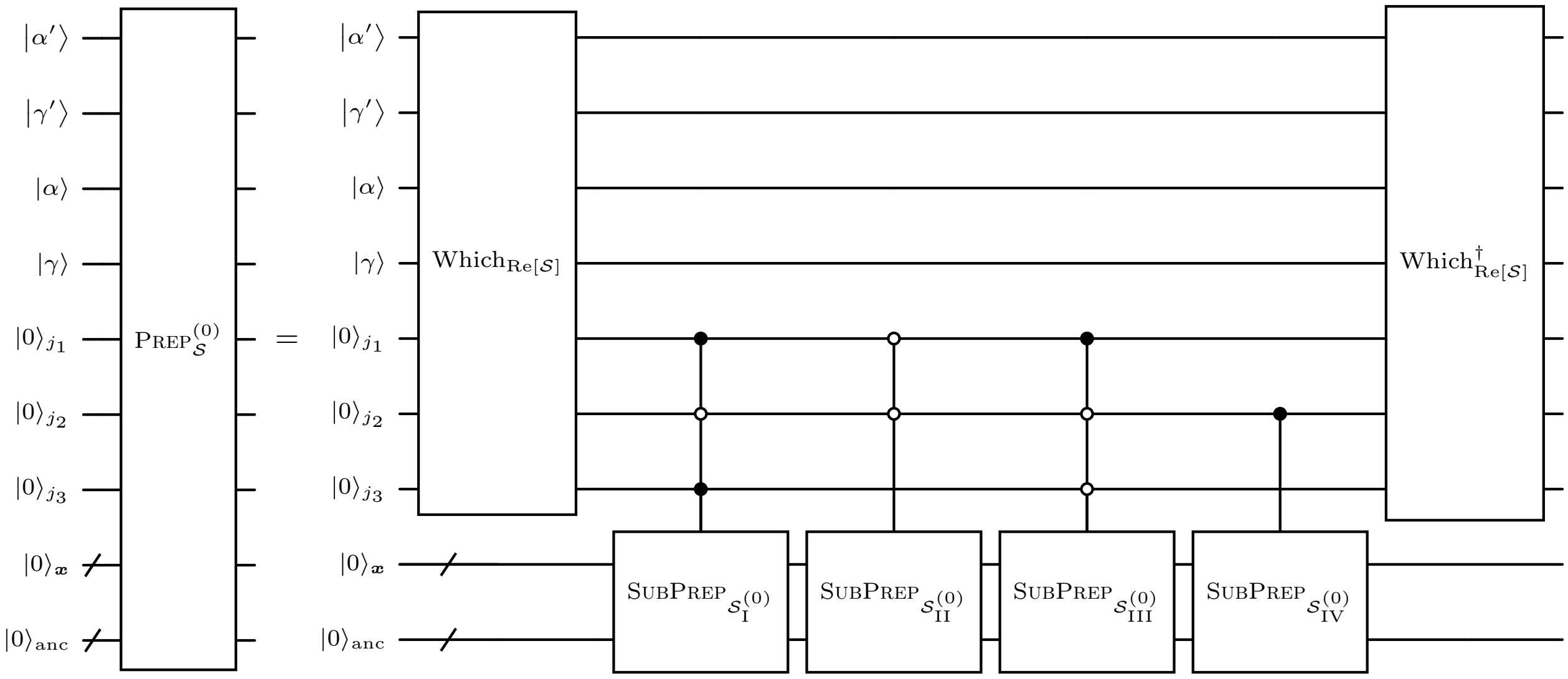
\begin{figure*}[t!]
\begin{quantikz}[row sep={0.8cm,between origins}, column sep=0.2cm, font=\scriptsize]
    \lstick{$\ket{\alpha'}$} & & \gate[9]{\PREPARE^{(0)}_{\mathcal{S}}} & 
    \\
    \lstick{$\ket{\gamma'}$} & &&
    \\
    \lstick{$\ket{\alpha}$} & &&
    \\
    \lstick{$\ket{\gamma}$} & &&
    \\
    \lstick{$\sket{0}_{j_1}$} & &&
    \\
    \lstick{$\sket{0}_{j_2}$} & &&
    \\
    \lstick{$\sket{0}_{j_3}$} & &&
    \\
    \lstick{$\sket{0}_{\bm{x}}$} & \qwbundle{} &&
    \\
    \lstick{$\sket{0}_{\rm anc}$} & \qwbundle{} & &
\end{quantikz}
$=$
\begin{quantikz}[row sep={0.8cm,between origins}, column sep=0.2cm, font=\scriptsize]
    \lstick{$\ket{\alpha'}$} & \gate[7]{\text{Which}_{\text{Re}[\mathcal{S}]}} & &&&&& \gate[7]{\text{Which}_{\text{Re}[\mathcal{S}]}^\dagger} & 
    \\
    \lstick{$\ket{\gamma'}$} & & &&&&& &
    \\
    \lstick{$\ket{\alpha}$} & & &&&&& &
    \\
    \lstick{$\ket{\gamma}$} & & &&&&& &
    \\
    \lstick{$\sket{0}_{j_1}$} & & & \ctrl{1} & \octrl{1} & \ctrl{1} & &&
    \\
    \lstick{$\sket{0}_{j_2}$} & & & \octrl{2} & \octrl{2} & \octrl{2} & \ctrl{2} &&
    \\
    \lstick{$\sket{0}_{j_3}$} & & & \ctrl{1} & & \octrl{1} & && 
    \\
    \lstick{$\sket{0}_{\bm{x}}$} & \qw \qwbundle{} & & \gate[2]{\SUBPREPARE_{\mathcal{S}^{(0)}_{\rm I}}} & \gate[2]{\SUBPREPARE_{\mathcal{S}^{(0)}_{\rm II}}} & \gate[2]{\SUBPREPARE_{\mathcal{S}^{(0)}_{\rm III}}} & \gate[2]{\SUBPREPARE_{\mathcal{S}^{(0)}_{\rm IV}}} &&
    \\
    \lstick{$\sket{0}_{\rm anc}$} & \qwbundle{} & &&&&&&
\end{quantikz}
\caption{Circuit that loads the magnitudes of the four unique sets of real coefficients $\mathcal{S}_{\rm I}^{(0)}$, $\mathcal{S}_{\rm II}^{(0)}$, $\mathcal{S}_{\rm III}^{(0)}$, and $\mathcal{S}_{\rm IV}^{(0)}$ in \cref{eq:Q_re_unique_coeff_logic} associated with the spin tensor $\mathcal{S}_{\alpha'\gamma'\alpha\gamma}(\bm{r})$. For each set of indices $\{\alpha',\gamma',\alpha,\gamma\}$, the circuit $\text{Which}_{\text{Re}[\mathcal{S}]}$ (see \cref{fig:circ_which_q_re}) computes the logic in \cref{eq:Q_re_unique_coeff_logic} to determine the associated set of unique coefficients. Controlled on the output of $\text{Which}_{\text{Re}[\mathcal{S}]}$, $\SUBPREPARE$ oracles load in the magnitudes of $\mathcal{S}_{\rm I}^{(0)}$, $\mathcal{S}_{\rm II}^{(0)}$, $\mathcal{S}_{\rm III}^{(0)}$, and $\mathcal{S}_{\rm IV}^{(0)}$ for all $\bm{r}$; the register $\sket{0}_{\rm anc}$ are the ancillary qubits for each $\SUBPREPARE$ (see \cref{lemma:subprep_cost}), and are reused for each implementation. $\text{Which}_{\text{Re}[\mathcal{S}]}$ is then uncomputed. Here, the $\ket{\cdot}_{\bm{x}}$ register holds the $\bm{r}$ values but will eventually hold the $\bm{x}$ values as descried in \cref{fig:prep_Hint_r_geq_zero}.}
\label{fig:prep_Q_real}
\end{figure*}

To analyze the symmetries of the real and imaginary pieces of the spin tensor $\mathcal{S}$ under exchange of spin indices, first define $\text{Re}[\mathcal{S}_{\alpha' \gamma' \alpha \gamma}(\bm{r})] = \mathcal{S}^{({0})}_{\alpha' \gamma' \alpha \gamma}(\bm{r})$ and $\text{Im}[\mathcal{S}_{\alpha' \gamma' \alpha \gamma}(\bm{r})] = \mathcal{S}^{({1})}_{\alpha' \gamma' \alpha \gamma}(\bm{r})$. Then for fixed $\bm{r}$, the real and imaginary pieces of the tensor satisfy the following relations:
\begin{align}
\label{eq:Qcoeffs_re}
    &\mathcal{S}^{(0)}_{\rm I} \equiv \CQ^{(0)}_{0101} = \CQ^{(0)}_{1010}=3AB\,\big(\hat r_1^2-\hat r_2^2\big)
    \,,
    \\
    &\mathcal{S}^{(0)}_{\rm II} \equiv \CQ^{(0)}_{0000} = \CQ^{(0)}_{1111} =- \CQ^{(0)}_{0011} = -\CQ^{(0)}_{1100}
    = A\,\big(1-B+3B\,\hat r_3^2\big)\,, \nonumber
    \\
    &\mathcal{S}^{(0)}_{\rm III} \equiv \CQ^{(0)}_{0110} =  \CQ^{(0)}_{1001}
    = A\,\big(2+B-3B\,\hat r_3^2\big) \,, \nonumber
    \\
    &\mathcal{S}^{(0)}_{\rm IV} \equiv \CQ^{(0)}_{0010} = \CQ^{(0)}_{1000} = \CQ^{(0)}_{0001} = \CQ^{(0)}_{0100} = -\CQ^{(0)}_{1011} = - \CQ^{(0)}_{1110} = -\CQ^{(0)}_{0111} = -\CQ^{(0)}_{1101}
    = 3AB\,\hat r_1\hat r_3\,,
    \nonumber
\end{align}
and
\begin{align}
\label{eq:Qcoeffs_im}
    &\mathcal{S}^{(1)}_{\rm I} \equiv \CQ^{(1)}_{1010} = -\CQ^{(1)}_{0101}
    = 6AB\,\hat r_1\hat r_2\,,
    \nonumber\\
    &\CQ^{(1)}_{0000} = \CQ^{(1)}_{0011} = \CQ^{(1)}_{1100} = \CQ^{(1)}_{1111} = \CQ^{(1)}_{1001} =\CQ^{(1)}_{0110}=0\,,
    \\
    &\mathcal{S}^{
    (1)}_{\rm II} \equiv \CQ^{(1)}_{0001} = \CQ^{(1)}_{0100} = \CQ^{(1)}_{1011} = \CQ^{(1)}_{1110} = -\CQ^{(1)}_{0010} = - \CQ^{(1)}_{1000} = - \CQ^{(1)}_{0111} = -\CQ^{(1)}_{1101}
    = -3AB\,\hat r_2\hat r_3\,,
    \nonumber
\end{align}
where we have defined $A(r) = \tfrac{1}{12\pi}\big(\tfrac{g_A}{2f_\pi}\big)^2m_\pi^2\tfrac{e^{-m_\pi r}}{r}$ and $B(r)=1+\tfrac{3}{m_\pi r}+\tfrac{3}{m_\pi^2r^2}$ with $\hat{\bm{r}}=(\hat{r}_1,\hat{r}_2,\hat{r}_3)$ and $|\hat{\bm{r}}|=1$. These relations imply there are only 6 sets of position-dependent magnitudes that must be loaded in the $\PREPARE_{\rm int}^{r>0}$ oracle: $\mathcal{S}^{(0)}_{\rm I}, \mathcal{S}^{(0)}_{\rm II}, \mathcal{S}^{(0)}_{\rm III}, \mathcal{S}^{(0)}_{\rm IV}, \mathcal{S}^{(1)}_{\rm I}$, and $\mathcal{S}^{(1)}_{\rm II}$. Given indices $\{\alpha',\gamma',\alpha,\gamma\}$, the circuit-level logic to determine the associated coefficient set is
\begin{equation}
\label{eq:Q_re_unique_coeff_logic}
    |\mathcal{S}^{(0)}_{\alpha'\gamma'\alpha\gamma}| = \begin{cases}
        |\mathcal{S}^{(0)}_{\rm I}|\,, & (\alpha'\oplus \gamma'\oplus \alpha \oplus \gamma = 0) \wedge (\alpha'\oplus\gamma'=1)\wedge (\alpha\oplus\gamma'=1)
        \\
        |\mathcal{S}^{(0)}_{\rm II}|\,, & (\alpha'\oplus \gamma'\oplus \alpha \oplus \gamma = 0) \wedge (\alpha'\oplus\gamma'=0) 
        \\
        |\mathcal{S}^{(0)}_{\rm III}|\,, & (\alpha'\oplus \gamma'\oplus \alpha \oplus \gamma = 0) \wedge (\alpha'\oplus\gamma'= 1 ) \wedge (\alpha\oplus\gamma'=0 )
        \\
        |\mathcal{S}^{(0)}_{\rm IV}|\,, & (\alpha'\oplus \gamma'\oplus \alpha \oplus \gamma = 1)
    \end{cases}\,,
\end{equation}
and
\begin{equation}
\label{eq:Q_im_unique_coeff_logic}
    |\mathcal{S}^{(1)}_{\alpha'\gamma'\alpha\gamma}| = \begin{cases}
        |\mathcal{S}^{(1)}_{\rm I}|\,, & (\alpha'\oplus \gamma'\oplus \alpha \oplus \gamma = 0) \wedge (\alpha'\oplus \gamma'=1) \wedge (\alpha\oplus\gamma'=1)
        \\
        |\mathcal{S}^{(1)}_{\rm II}|\,, & (\alpha'\oplus \gamma'\oplus \alpha \oplus \gamma = 1)
        \\
        0\,, & \text{otherwise}
    \end{cases}\,.
\end{equation}
These truth values can be computed and stored in a temporary register of three qubits $\sket{0}_{j_1}\sket{0}_{j_2}\sket{0}_{j_3}$; these circuits can be implemented using only CNOT gates. \Cref{fig:circ_which_q_re} depicts the circuit that implements the logic for $\mathcal{S}^{(0)}_{\alpha'\gamma'\alpha\gamma}$; $\mathcal{S}^{(1)}_{\alpha'\gamma'\alpha\gamma}$ uses the same circuit. The sign of $\mathcal{S}_{\alpha'\gamma'\alpha\gamma}$ for each set $\{\alpha',\gamma',\alpha,\gamma\}$ will be stored in a flag qubit in a separate step and extracted during $\SELECT_{\rm int}$. Controlled on the truth values stored in the temporary register, the associated set of coefficients are then loaded via $\SUBPREPARE$. The circuit is shown in \cref{fig:prep_Q_real}.

A subtlety arises because the initial-state preparation is conditioned on another quantum register. As the final scale factor generally differs across conditionals, the conditionals end up with incorrect relative weights. To correct this, the conditional register can be initialized with modified weights, chosen so the final coefficients have the correct relative weights. We define the required prefactors here, which are used in \cref{thm:prep_Hint_r_neq_zero} shortly.

To design a circuit for $\PREPARE^{r>0}_{\rm int}$, one needs to decide an order for when the various coefficients are loaded. Two observations inform this decision. First, whether the real or imaginary part of $\mathcal{S}$ is applied depends on the number of common Majorana operators in the product. 
Second, the nonzero structure of the isospin tensor $\mathcal{I}_{\beta'\delta'\beta\delta}$ defined in \cref{eq:isospin-tensor-def} implies that $\beta\oplus\delta = \beta'\oplus\delta'$ for every nonzero entry. A single bit, $\beta\oplus\delta$, therefore indicates whether the two Majorana operators at site $\bm{y}$ have the same isospin index and, simultaneously, whether the two at site $\bm{x}$ do. This bit is used to select the flag-qubit values from \cref{tab:majorana_specifics}. The isospin tensor $\mathcal{I}_{\beta'\delta'\beta \delta}$ is real and is loaded first, then the spin tensor $\mathcal{S}$ is loaded conditioned on $\theta_c$. Hence, it will be convenient to write $\theta^{\beta \oplus \delta}_c$ for $\theta_c$ evaluated at fixed $\beta \oplus \delta$, suppressing its dependence on the remaining parities $a'\oplus b'$, $a\oplus b$, $\alpha'\oplus\gamma'$, and $\alpha\oplus\gamma$ (see \cref{sec:majorana-forms}).

For each unique set of coefficients in the spin tensor $\mathcal{S}^{(\theta_c)}_R$, indexed by 
\begin{equation}
\label{eq:S_R}
    (\theta_c, R)\in \big\{(0,I), (0,II), (0,III), (0,IV),(1,I), (1,II)\big\}\,,
\end{equation}
the scale factor associated with $\SUBPREPARE_{\CQ_R^{(\theta_c)}}$ is given by
\begin{equation}
\label{eq:lambda_r_theta_c}
    \lambda_{R}^{(\theta_c)} = \sum_{\bm{r}\neq 0 } |\CQ^{(\theta_c)}_{R}(\bm{r})|\,,
\end{equation}
where $R$ depends on $\{\alpha',\gamma',\alpha,\gamma\}$ values as well as the $\theta_c$ value; where $\theta_c$ is evaluated at the corresponding parities (here with $\bm{x}\neq\bm{y}$).
We also define
\begin{equation}
\label{eq:lambda_Q_beta_oplus_delta}
    \lambda_\CQ^{(\beta\oplus \delta)} = \sum_{a',b',a,b}\sum_{\alpha',\gamma',\alpha,\gamma}\lambda_{R}^{(\theta_c^{\beta\oplus \delta})}\,.
\end{equation}
The final scale factor to define is 
\begin{align}
\label{eq:scale_factor_lam_r_geq_zero_G}
        \lambda^{r>0}_{G} &= \sum_{\zeta \in \{0,1\}} \lambda_\CQ^{(\zeta)}\sum_{\substack{\beta,\delta,\beta',\delta' \\ \beta\oplus\delta = \zeta}}|\CS_{\beta' \delta' \beta \delta}|
        \\
        &= 8\sum_{\sigma_1',\sigma_2',\sigma_1,\sigma_2}  \sum_{\bm{r}\neq 0 } \Big[ (1 + \delta_{\sigma_1',\sigma_2'}\delta_{\sigma_1,\sigma_2})\big|\text{Re}[G_{\sigma_1'\sigma_2'\sigma_1\sigma_2}(\bm{r})]\big| + \big|\text{Im}[G_{\sigma_1'\sigma_2'\sigma_1\sigma_2}(\bm{r})]\big|\Big]\,,
\end{align}
where the prefactors of the real and imaginary pieces are found by counting how many combinations of Majorana indices $\{a',b',a,b\}$ in \cref{tab:majorana_specifics} contribute real $(\theta_c=0)$ and imaginary $(\theta_c=1)$ pieces. When $\sigma_1'=\sigma_2'$ and $\sigma_1=\sigma_2$, only the real part contributes, leading to a factor of 16; for all other spin and isospin indices, 8 combinations of Majorana indices come with $\theta_c=0$ and 8 with $\theta_c=1$. Because the magnitude of $G_{\sigma_1'\sigma_2'\sigma_1\sigma_2}(\bm{r})$ decays exponentially with $r$ (as $L$ grows at fixed lattice spacing), $\lambda_{G}^{r>0} = \mathcal{O}(1)$, and so $\widetilde\lambda_{\rm int}^{r>0} = \lambda_G^{r>0}L^3 = \mathcal{O}(L^3)$.

We are now in a position to determine the circuit for $\PREPARE_{\rm int}^{r>0}$. The desired action of $\PREPARE_{\rm int}^{r>0}$ can be stated as:
\begin{definition}[Oracle for $\PREPARE_{\rm int}^{r>0}$]
\label{def:prep_Hint_r_neq_zero}
The oracle for $\PREPARE_{\rm int}^{r>0}$ is specified by
    \begin{align}
        &\PREPARE_{\rm int}^{r>0} 
        \ket{0}_{\bm{x}} \ket{0}_{\bm{y}} 
        \ket{0000}_{a',b',a,b} 
        \ket{0000}_{\sigma_1',\sigma_2',\sigma_1,\sigma_2} 
        \ket{000}_{\theta_c,\theta_\pm,\theta_i} 
        \ket{0}_{\phi_\pm^{(\theta_c)}}\sket{0}_{\beta\oplus\delta}\sket{0}_{\rm temp}
        \nonumber\\
        & = \frac{1}{\sqrt{\widetilde \lambda_{\rm int}^{r>0}}} 
        \sum_{\bm{x} \neq \bm{y}} 
        \sum_{\substack{\sigma_1',\sigma_2', \sigma_1,\sigma_2}} 
        \sum_{a',b',a,b} 
        \sqrt{|G^{(\theta_c)}_{\sigma_1'\sigma_2'
        \sigma_1\sigma_2}
        (\bm{x}-\bm{y}\bmod L)|} 
        \ket{\bm{x}} \ket{\bm{y}} 
        \ket{a'b'ab} 
        \ket{\sigma_1'\sigma_2'\sigma_1\sigma_2} 
        \ket{\theta_c,\theta_\pm,\theta_i} 
        \sket{\phi_\pm^{(\theta_c)}}\sket{\beta\oplus\delta}\sket{\rm temp}\,,
    \end{align}
    where $\widetilde \lambda_{\rm int}^{r>0} = \lambda_G^{r>0} L^3$, and $\sket{\rm temp}$ is a temporary entangled garbage state from alias sampling; it is included in the block-encoding ancilla count  and its size is given in \cref{thm:prep_Hint_r_neq_zero}.
\end{definition}

The associated circuit and its cost is given in the following theorem.
\begin{theorem}[Construction of $\PREPARE_{\rm int}^{r>0}$]
\label{thm:prep_Hint_r_neq_zero}
    The circuit in \cref{fig:prep_Hint_r_geq_zero}  implements the $\PREPARE_{\rm int}^{r>0}$ oracle in \cref{def:prep_Hint_r_neq_zero} whose singly-controlled version uses
    \begin{alignat}{2}
        T_{\PREPARE_{\rm int}^{r>0}}(L,\mu,1) &= T_{\unary}(2^4,1) + 4 
        \qquad &&(\text{step 1}) 
        \nonumber
        \\
        &\quad + 2\Big(T_{\SUBPREPARE}(2^8,\mu,2)+ 16 \Big) && (\text{step 2}) \nonumber
        \nonumber
        \\
        &\quad + 2T_{\SUBPREPARE}((L,L,L),\mu,3) + T_{\SUBPREPARE}((L,L,L),\mu,4) + 3T_{\SUBPREPARE}((L,L,L),\mu,5) + 24 \qquad &&  (\text{step 3}) \nonumber
        \\
        &\quad + 3T_{\uniform}(L,1) + 3T_{\rm add}(\lceil \log_2 L \rceil, 1)\,, \qquad &&  (\text{step 4}) 
        \\[1ex]
        R_{\PREPARE_{\rm int}^{r>0}}(L,\mu,1) &= 30 + 6 R_{\SUBPREPARE}((L,L,L),\mu,0) + 3R_{\uniform}(L,1)\,,
        \\
        Q_{\PREPARE_{\rm int}^{r>0}}(L,\mu,1) &= \max\Big(Q_{\SUBPREPARE}(2^8,\mu,2),\, Q_{\SUBPREPARE}(
        (L,L,L),\mu,5) + 3\Big) 
    \end{alignat}
    T gates, rotation gates, and clean ancillas, respectively, and a temporary register $\sket{\rm temp}$ of $4\mu+3\lceil\log_2 L\rceil+15$ qubits.
    Expanding via \cref{lemma:unary_iteration,lemma:subprep_cost,lemma:uniform_coeffs_aa,lemma:mod_addition}, and \cref{cor:subprep_flags}, with $T_{\SUBPREPARE}(2^8,\mu,1)=6\mu+1076$ and $T_{\SUBPREPARE}((L,L,L),\mu,1)=4L^3+6\mu+18\lceil\log_2L\rceil+24\lceil\log_2\bar L\rceil-8$ for $\bar L\geq3$ ($4L^3+6\mu+18\log_2L+4$ for $\bar L=1$), gives
    \begin{align}
        &T_{\PREPARE_{\rm int}^{r>0}}(L,\mu,1) = \begin{cases} 24L^3 + 48\mu + 174\lceil\log_2 L\rceil + 168\lceil\log_2\bar L\rceil + 2308\,, & \bar L\geq 3\,,\\ 24L^3 + 48\mu + 174\log_2 L + 2392\,, & \bar L = 1\,,\end{cases} \nonumber\\
        &R_{\PREPARE_{\rm int}^{r>0}}(L,\mu,1) = \begin{cases} 72\,, & \bar L\geq 3\,,\\ 30\,, & \bar L=1\,,\end{cases}\\
        &Q_{\PREPARE_{\rm int}^{r>0}}(L,\mu,1) = \max\big(3\lceil\log_2 L\rceil+7,\, \mu+8\big)\,. \nonumber
    \end{align}
\end{theorem}
\begin{figure*}[t]
\begin{quantikz}[row sep={0.8cm,between origins}, column sep=0.3cm, font=\small]
    \lstick{$\ket{\beta'}$} & &
      \gate[5]{\PREPARE_{\mathcal{I}}}
      \gategroup[20,steps=1,style={draw=none}]{Step 1}
      \slice[style={black,dashed}]{} &
      \gategroup[20,steps=2,style={draw=none}]{Step 2} &
      \slice[style={black,dashed}]{} &
      \gategroup[20,steps=2,style={draw=none}]{Step 3} &
      \slice[style={black,dashed}]{} & &
      \gategroup[20,steps=2,style={draw=none}]{Step 4} & &
    \\
    \lstick{$\ket{\delta'}$} & & & & & & & & & &
    \\
    \lstick{$\ket{\beta}$} & & & & & & & & & &
    \\
    \lstick{$\ket{\delta}$} & & & & & & & & & &
    \\
    \lstick{$\ket{0}_{\beta \oplus \delta}$} & & & \octrl{1} & \ctrl{1} & & & & & &
    \\
    \lstick{$\ket{0}_{\phi_\pm^{(\theta_c)}}$} & & \gate{\oplus \phi_\mathcal{I}}\wire[u][1]{q} & \gate{\oplus \phi_{\sigma}^{(\theta_c)}}\wire[d][1]{q} & \gate{\oplus \phi_{\sigma}^{(\theta_c)}}\wire[d][1]{q} & \gate{\oplus \phi_{\bm{r}}^{(0)}}\wire[d][3]{q} & \gate{\oplus \phi_{\bm{r}}^{(1)}}\wire[d][3]{q} & & & &
    \\
    \lstick{$\ket{0}_{\theta_\pm}$} & & & \gate[11]{\SUBPREPARE^{(\beta\oplus\delta=0)}} & \gate[11]{\SUBPREPARE^{(\beta\oplus\delta=1)}} & & & & & &
    \\
    \lstick{$\ket{0}_{\theta_i}$} & & & & & & & & & &
    \\
    \lstick{$\ket{0}_{\theta_c}$} & & & & & \octrl{5} & \ctrl{5} & & & &
    \\
    \lstick{$\ket{a'}$} & & & & & & & & & &
    \\
    \lstick{$\ket{b'}$} & & & & & & & & & &
    \\
    \lstick{$\ket{a}$} & & & & & & & & & &
    \\
    \lstick{$\ket{b}$} & & & & & & & & & &
    \\
    \lstick{$\ket{\alpha'}$} & & & & & \gate[6]{\PREPARE_{\mathcal{S}}^{(0)}} & \gate[6]{\PREPARE_{\mathcal{S}}^{(1)}} & & & &
    \\
    \lstick{$\ket{\gamma'}$} & & & & & & & & & &
    \\
    \lstick{$\ket{\alpha}$} & & & & & & & & & &
    \\
    \lstick{$\ket{\gamma}$} & & & & & & & & & &
    \\
    \lstick{$\sket{0}_{j}^{\otimes 3}$} & \qwbundle{} & & & & & & & & &
    \\
    \lstick{$\sket{0}_{\bm{x}}$} & \qwbundle{} & & & & & & & & \gate{+\bm{y} \,\, \text{mod}\,\, L} &
    \\
    \lstick{$\sket{0}_{\bm{y}}$} & \qwbundle{} & & & & & & & \gate{\text{UNIFORM}_L^{\otimes 3}} & \gate{\text{In}_{\bm{y}}}\wire[u][1]{q} &
\end{quantikz}
\caption{Circuit that implements \cref{thm:prep_Hint_r_neq_zero} for the $\PREPARE_{\rm int}^{r>0}$ oracle defined in \cref{def:prep_Hint_r_neq_zero}. $\PREPARE_{\mathcal{I}}$ loads the isospin amplitudes, computes $\beta\oplus\delta$, and loads the sign of $\mathcal{I}_{\beta'\delta'\beta\delta}$ into $\sket{\phi_\pm^{(\theta_c)}}$ (Step 1). Controlled on $\sket{\beta\oplus\delta}$, the two $\SUBPREPARE^{(\beta \oplus \delta)}$ circuits load the Majorana and spin indices together with the flags $\theta_\pm$, $\theta_i$, and $\theta_c$, and add the $\bm{r}$-independent relative sign $\phi_{\sigma}^{(\theta_c)}$ of the spin indices into $\sket{\phi_\pm^{(\theta_c)}}$ (Step 2). Controlled on $\sket{\theta_c}$, $\PREPARE^{(\theta_c)}_{\mathcal{S}}$ computes the parity bits $\sket{j}$ from the spin indices, uses controlled $\SUBPREPARE^{(\theta_c)}_{\mathcal{S}_R}$ queries to load the $\bm{r}$-dependent amplitudes into the $\bm{x}$ register and their signs $\phi_{\bm{r}}^{(\theta_c)}$ into $\sket{\phi_\pm^{(\theta_c)}}$, and uncomputes $\sket{j}$ (Step 3). A uniform superposition over $\bm{y}$ is prepared and added modulo $L$ into the $\bm{x}$ register, which holds the separation $\bm{r}$ during Step 3 and $\bm{x}=\bm{r}+\bm{y} \bmod L$ at the end of the circuit (Step 4). The temporary $\SUBPREPARE$ registers, the clean ancillas, and the control on the qubit from $\PREPARE_{S\pi}$ are not shown.
}
\label{fig:prep_Hint_r_geq_zero}
\end{figure*}
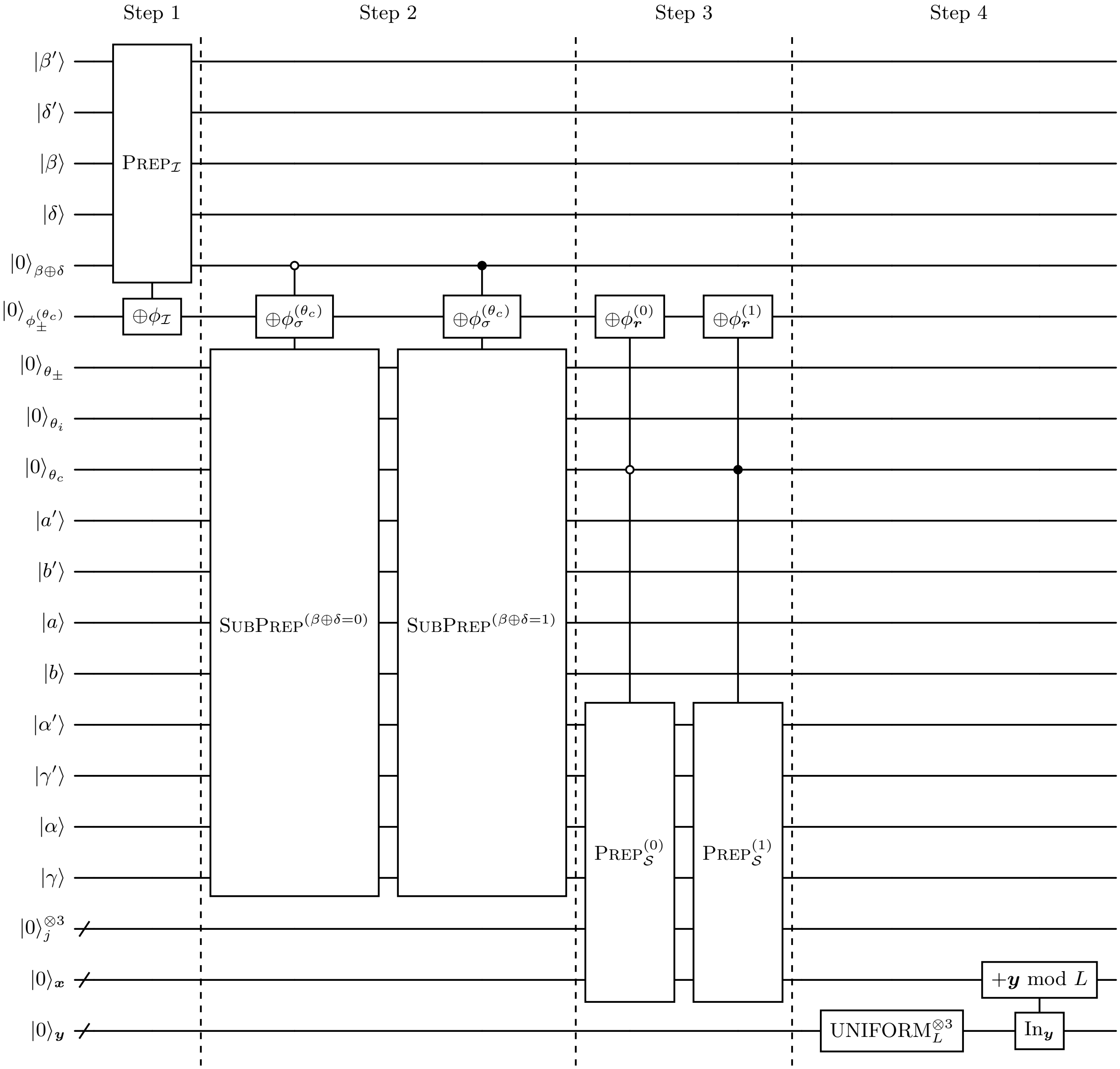
\begin{proof}

First, the following ancillas are used: $\ket{0}_{\theta_c}$ to flag the real and imaginary pieces of $\mathcal{S}^{(\theta_c)}_{\alpha'\gamma'\alpha\gamma}(\bm{r})$; $\ket{0}_{\beta \oplus \delta}$ to flag  if the two Majorana operators at site $\bm{y}$ have the same isospin index and, simultaneously, whether the two at site $\bm{x}$ do; $\sket{0}_{j_1}\sket{0}_{j_2}\sket{0}_{j_3}$ to flag the unique sets of real and imaginary coefficients $\mathcal{S}^{(\theta_c)}_{R}(\bm{r})$ [see \cref{eq:S_R}] for given $\alpha',\gamma',\alpha,\gamma$; $\ket{0}^{\otimes 8 + 2\mu + 5}_{{\rm qrom},\lambda}$ to load in approximations to the coefficients $\lambda_R^{(\theta_c)}$ in \cref{eq:lambda_r_theta_c} with precision parameter $\mu$ (including the four flag qubits of \cref{cor:subprep_flags}); and $\ket{0}^{\otimes 3\lceil \log_2 L\rceil + 2\mu + 2}_{{\rm qrom},\mathcal{S}}$ to load in approximations to the coefficients $\mathcal{S}^{(\theta_c)}_{R}(\bm{r})$ for all $\bm{r}$ (including one flag qubit). Of these registers, only $\sket{0}_{j_1}\sket{0}_{j_2}\sket{0}_{j_3}$ is uncomputed back to the all-zero state. All others cannot be reused and are grouped into the block-encoding ancilla count. The flag qubits' states $\sket{\phi_\pm^{(\theta_c)}}, \sket{\theta_\pm}, \sket{\theta_i}$, and $\sket{\theta_c}$, and their dependencies on the spin, isospin, and Majorana indices are given in \cref{tab:flag_qubit_ope}. The sign flag is assembled from three contributions, $\phi_\pm^{(\theta_c)} = \phi_{\mathcal{I}} \oplus \phi_{\sigma}^{(\theta_c)}\oplus \phi_{\bm{r}}^{(\theta_c)} $, which encode the sign of the isospin tensor, the $\bm{r}$-independent sign of each spin component $\alpha',\gamma',\alpha,\gamma$ relative to $\mathcal{S}^{(\theta_c)}_{R}(\bm{r})$, and the sign of the unique coefficient $\mathcal{S}^{(\theta_c)}_{R}(\bm{r})$, respectively [see \eqref{eq:Qcoeffs_re} and \eqref{eq:Qcoeffs_im}]. These are loaded in steps 1, 2, and 3, respectively.
    
The circuit proceeds in four steps:
    \begin{enumerate}
        \item \textbf{Load isospin coefficients.}
        Using exact state preparation, prepare a state over the 6 nonzero entries of $\CS_{\beta'\delta'\beta\delta}$ with amplitudes proportional to $\sqrt{\lambda_\CQ^{(\beta \oplus \delta)}|\CS_{\beta'\delta'\beta\delta}|}$, where the factor $\lambda_\CQ^{(\beta \oplus \delta)}$ ensures correct relative magnitudes in later steps.
        We use exact state preparation here instead of $\SUBPREPARE$ because the state lives on only four qubits and requires only a few rotations to be prepared, which is cheaper and avoids the approximation error of $\SUBPREPARE$.
        Next, compute $\beta \oplus \delta$ into an ancillary register. Then use unary iteration  over all $2^4$ indices $\sket{\beta',\delta',\beta,\delta}$ and load the sign of $\CS_{\beta'\delta'\beta\delta}$ into the $\sket{\phi_\pm^{(\theta_c)}}$ qubit. Denote this circuit by $\PREPARE_\mathcal{I}$. After this step, the state is
        \begin{align}
        \label{eq:prep_r_geq_0_step1}
            \PREPARE_\mathcal{I}\, 
            \sket{0}_{\phi_\pm^{(\theta_c)}} \ket{0000}_{\beta',\delta',\beta,\delta}\ket{0}_{\beta\oplus\delta}\to
            \frac{1}{\sqrt{\lambda_{G}^{r>0}}} \sum_{\beta',\delta',\beta,\delta} 
            \sqrt{\lambda_\CQ^{(\beta\oplus \delta)} 
            |\CS_{\beta'\delta'\beta\delta}|} 
            \,
            \sket{\phi_\mathcal{I}}
            \ket{\beta',\delta',\beta,\delta}\ket{\beta\oplus\delta}\,.
        \end{align}
        Exact state preparation of real amplitudes for a 4-qubit state uses at most $2^4-1$ rotation gates and $2^4-2$ CNOT gates, respectively~\cite{Mottonen:2004dis, Shende:2006onn}; a controlled implementation uses $2^{5}-2$ rotations and additional CNOT gates, but no Toffoli gates (since the CNOT gates of the uniformly controlled rotations cancel when the rotations are switched off). Computing $\beta \oplus \delta$ uses 
        3 CNOT gates, and controlled implementations use 1 Toffoli gate implemented with $4$ T gates. Controlled unary iteration over $2^4$ indices uses $T_\unary(2^4, 1)$ T gates and $Q_\unary(2^4,1)$ clean ancillas.
        
        \item \textbf{Load spin and Majorana indices.}
        Controlled on the value of the $\ket{\beta \oplus \delta}$ register, use $\SUBPREPARE$ to initialize the states $\ket{a'b'ab}$ and $\ket{\alpha',\gamma',\alpha, \gamma}$, along with the flag qubits $\sket{\theta_c}, \sket{\theta_\pm}$, and $\sket{\theta_i}$ for both $\beta \oplus\delta = 1$ and $\beta \oplus \delta = 0$. The $\bm{r}$-independent sign $\phi_{\sigma}^{(\theta_c)}$ of each spin component $\alpha',\gamma',\alpha,\gamma$ relative to $\mathcal{S}^{(\theta_c)}_{R}(\bm{r})$ is also added into $\sket{\phi_\pm^{(\theta_c)}}$ in this step. After this step the state becomes
        \begin{align}
            \text{\cref{eq:prep_r_geq_0_step1}} &\to \frac{1}{\sqrt{\lambda_G^{r>0}}}  
            \sum_{\beta',\delta',\beta,\delta} \sqrt{|\CS_{\beta'\delta'\beta\delta}|} \sum_{\alpha',\gamma',\alpha,\gamma}  \sum_{a',b',a,b} 
            \sqrt{\lambda_\CQ^{(\beta\oplus \delta)} 
            } \sqrt{\frac{\lambda_{R}^{(\theta_c)}}{\lambda_\CQ^{(\beta\oplus \delta)} }}  \nonumber
            \\
            &\hspace{0.5in} \times\ket{\theta_c\theta_\pm\theta_i}
            \sket{\phi_\mathcal{I} \oplus \phi_{\sigma}^{(\theta_c)}}
            \ket{\beta',\delta',\beta,\delta}\ket{\beta\oplus\delta}\ket{\alpha',\gamma',\alpha,\gamma} \ket{a',b',a,b} \sket{{\rm temp}}\nonumber
            \\[1ex]
            &=\frac{1}{\sqrt{\lambda_G^{r>0}}} 
            \sum_{\substack{\sigma_1',\sigma_2',\sigma_1,\sigma_2}} 
            \sqrt{|\CS_{\beta'\delta'\beta\delta}|} 
            \sum_{a',b',a,b} 
            \sqrt{\lambda_{R}^{(\theta_c)}} 
            \ket{\theta_c\theta_\pm\theta_i} 
            \sket{\phi_\mathcal{I} \oplus \phi_{\sigma}^{(\theta_c)}}
            \ket{a'b'ab} 
            \ket{\sigma_1'\sigma_2'\sigma_1\sigma_2}\sket{\beta \oplus \delta} \sket{{\rm temp}}\,,
        \end{align}
        where $\sket{{\rm temp}}$ is entangled with the rest of the qubits and depends on spin, isospin, and Majorana indices.
        By design, the factors of $\lambda_\CQ^{(\beta\oplus \delta)}$ [defined in \cref{eq:lambda_Q_beta_oplus_delta}] loaded in step 1 cancel against the normalization of this step.
        
        Because each of the two $\SUBPREPARE$ circuits is controlled on the value of $\sket{\beta \oplus \delta}$ and implemented sequentially, one can reuse the ancillary qubits between them. Each $\SUBPREPARE$ is controlled on $\sket{\beta \oplus \delta}$ and one additional qubit in the overall $\PREPARE_{S\pi}$ circuit. Using \cref{lemma:subprep_cost} and \cref{cor:subprep_flags}, two such queries to load $2^8$ amplitudes with $\mu$-bit precision uses $2 \Big(T_{\SUBPREPARE}(2^8,\mu, 2)+16\Big)$ T gates (where $16=4\times4$ T gates load the four flags $\theta_c$, $\theta_\pm$, $\theta_i$, and $\phi_\sigma^{(\theta_c)}$ in the same data lookup), and, because $M=2^8$ is a power of two, zero rotation gates; each $\SUBPREPARE$ is implemented sequentially, so clean ancillas are reused totaling $Q_{\SUBPREPARE}(2^8, \mu, 2)$.
 
        \item \textbf{Load position-dependent coefficients.}
        For fixed $\bm{r}$, there are 6 unique nonzero magnitudes of $\CQ^{(\theta_c)}_{R}(\bm{r})$ (4 real, 2 imaginary) to load. This step proceeds as follows:
        \begin{enumerate}
            \item 
            Compute from $\ket{\alpha'\gamma'\alpha\gamma}$ the three parity bits $\sket{j}$ that determine which of the 4 (2) sets of real (imaginary) coefficients the spin indices correspond to, and store the result in the ancillary register $\sket{j}$ (see \cref{fig:circ_which_q_re} for the circuit). The same bits serve for both values of $\theta_c$ [see \cref{eq:Q_re_unique_coeff_logic,eq:Q_im_unique_coeff_logic}].
            \item Load in the 6 sets of coefficients $\mathcal{S}^{(\theta_c)}_{R}(\bm{r})$ using $\SUBPREPARE$; this is done controlled on both the ancilla qubits $\sket{j}$---computed in the previous step that store which $\CQ^{(\theta_c)}_{R}(\bm{r})$ to load---and $\sket{\theta_c}$. Furthermore, each $\SUBPREPARE$ loads the sign $\phi_{\bm{r}}^{(\theta_c)}$ of $\mathcal{S}^{(\theta_c)}_{R}(\bm{r})$ into $\sket{\phi_\pm^{(\theta_c)}}$. Subsequently, uncompute the register from step 3(a).
        \end{enumerate}
        After this step, the state is
        \begin{align}
            \to \frac{1}{\sqrt{\lambda_G^{r>0}}} \sum_{\substack{\sigma_1',\sigma_2',\sigma_1,\sigma_2}} \sum_{a',b',a,b} 
            \sum_{\bm{r}\neq 0}\sqrt{|G^{(\theta_c)}_{\sigma_1'\sigma_2' \sigma_1\sigma_2}(\bm{r})|} \,\ket{\bm{r}} \ket{a'b'ab} \ket{\sigma_1'\sigma_2'\sigma_1\sigma_2} \ket{\theta_c,\theta_\pm,\theta_i} \sket{\phi_\pm^{(\theta_c)}}\,.
        \end{align}
        Here and in the following, we suppress $\sket{\beta\oplus\delta}$ and the temporary $\SUBPREPARE$ registers, which depend only on the indices shown; the final state matches \cref{def:prep_Hint_r_neq_zero} once these registers are restored. 
        
        Because $\sket{j_1,j_2,j_3}$ is computed with only CNOT gates and is ultimately uncomputed, the circuits $\text{Which}_{\text{Re}[\mathcal{S}]}$ and $\text{Which}_{\text{Im}[\mathcal{S}]}$ (which are equivalent) do not need to be controlled and require zero T gates. Loading the 6 unique coefficients uses controlled implementations of $\SUBPREPARE_{\mathcal{S}_R}^{(\theta_c)}$. Each query is controlled on $\sket{\theta_c}$, which selects between the real and imaginary sets, and on the qubits of $\sket{j}$ that determine $R$ [see \cref{eq:Q_re_unique_coeff_logic,eq:Q_im_unique_coeff_logic}]: two queries are controlled on one qubit of $\sket{j}$, one query is controlled on two qubits of $\sket{j}$, and three queries are controlled on all three qubits of $\sket{j}$. Each is additionally controlled on one qubit from the $\PREPARE_{S\pi}$ circuit. The separation $\bm r$ is stored in three registers of $\lceil\log_2 L\rceil$ qubits, i.e., with layout $(L,L,L)$, and each query loads the sign flag $\phi_{\bm r}^{(\theta_c)}$ in the same data lookup. This gives for a T cost $2T_{\SUBPREPARE}((L,L,L),\mu,3) + T_{\SUBPREPARE}((L,L,L),\mu,4) + 3T_{\SUBPREPARE}((L,L,L),\mu,5) + 24$ and $6 R_{\SUBPREPARE}((L,L,L),\mu,0)$ rotations (recall from \cref{lemma:subprep_cost} that $R_{\SUBPREPARE}$ is independent of $n_{\rm ctrl}$). Each $\SUBPREPARE$ is implemented sequentially, so clean ancillas are reused totaling $Q_{\SUBPREPARE}((L,L,L),\mu,5)+3$, with the three for $\sket{j_1,j_2,j_3}$.
        
        \item \textbf{Generate all site pairs.}
        Initialize the $\ket{0}_{\bm{y}}$ register in a uniform superposition over all $L^3$ values and then perform component-wise modular addition of $\ket{\bm{y}}$ into the $\ket{\bm{r}}$ register. Relabeling $\bm{x} = \bm{r} + \bm{y} \bmod L$, the final state is
        \begin{align}
            \to \frac{1}{\sqrt{\lambda_G^{r>0} L^3}} \sum_{\bm{x} \neq \bm{y}} \sum_{\substack{\sigma_1',\sigma_2', \\            \sigma_1,\sigma_2}} \sum_{a',b',a,b} \sqrt{|G^{(\theta_c)}_{\sigma_1'\sigma_2'\sigma_1\sigma_2}(\bm{x}-\bm{y}\bmod L)|} \,\ket{\bm{x}} \ket{\bm{y}} \ket{a'b'ab} \ket{\sigma_1'\sigma_2'\sigma_1\sigma_2} \ket{\theta_c,\theta_\pm,\theta_i} \sket{\phi_\pm^{(\theta_c)}}\,,
        \end{align}
        as desired.
        
        In this step, $3 T_{\uniform}(L, 1)$ T gates and $3R_{\uniform}(L,1)$ rotation gates are used for uniform state preparation while $3T_{\rm add}(\lceil \log_2 L \rceil,1)$ T gates apply modular addition. Clean ancillas (at most $\max\left(Q_{\uniform}(L,1),\,Q_{\rm add}(\lceil \log_2 L \rceil,1)\right)$ are needed here) are reused from the previous steps.
    \end{enumerate}
    Summing the costs of each step gives the stated T and rotation counts. For the clean ancillas, the subroutines are implemented sequentially, so the count is the maximum over all subroutines, which satisfy $Q_{\unary}(2^4,1) \leq Q_{\SUBPREPARE}(2^8,\mu,2)$
    and, separately, $\max\{Q_{\uniform}(L,1),\, Q_{\rm add}(\lceil \log_2 L \rceil,1)\} \leq Q_{\SUBPREPARE}((L,L,L),\mu,5)+3$ for all $L\geq 2$, hence the stated result.
\end{proof}

We are now in a position to determine the cost of the full $\PREPARE_{S\pi}$.
\begin{lemma}[Circuit for $\PREPARE_{S\pi}$]
\label{lemma:circuit_prep_ope}
    There exists a circuit that implements the $\PREPARE_{S\pi}$ oracle in \cref{def:prep_ope_app} using
    \begin{align}
        T_{\PREPARE_{S\pi}}(L,\mu) &= T_{\PREPARE_{\rm hop'}}(L,1) + T_{\PREPARE_{\rm int}^{r=0}}(L,\mu,1) + T_{\PREPARE_{\rm int}^{r>0}}(L,\mu,1) + T_{\unary}(3)\,,
        \\
        R_{\PREPARE_{S\pi}}(L,\mu) &= R_{\PREPARE_{\rm hop'}}(L,1) + R_{\PREPARE_{\rm int}^{r=0}}(L,\mu,1) + R_{\PREPARE_{\rm int}^{r>0}}(L,\mu,1) + 3\,,
        \\
        Q_{\PREPARE_{S\pi}}(L,\mu) &= Q_{\unary}(3,0) + \max(Q_{\PREPARE_{\rm hop'}}(L,1)\,, Q_{\PREPARE_{\rm int}^{r=0}}(L,\mu,1)\,, Q_{\PREPARE_{\rm int}^{r>0}}(L,\mu,1))
    \end{align}
    T gates, rotation gates, and clean ancillas, respectively. 
    Expanding via \cref{thm:prep_hop_prime}, \cref{thm:prep_Hint_r_zero}, and \cref{thm:prep_Hint_r_neq_zero} gives
    \begin{align}
        &T_{\PREPARE_{S\pi}}(L,\mu) = T_{\PREPARE_{\rm hop'}}(L,1) + \begin{cases} 24L^3 + 54\mu + 192\lceil\log_2 L\rceil + 192\lceil\log_2\bar L\rceil + 6350\,, & \bar L\geq 3\,,\\ 24L^3 + 54\mu + 192\log_2 L + 6446\,, & \bar L = 1\,,\end{cases} \nonumber\\
        &R_{\PREPARE_{S\pi}}(L,\mu) = R_{\PREPARE_{\rm hop'}}(L,1) + \begin{cases} 81\,, & \bar L\geq 3\,,\\ 33\,, & \bar L = 1\,,\end{cases}\\
        &Q_{\PREPARE_{S\pi}}(L,\mu) = 1 + \max\big(Q_{\PREPARE_{\rm hop'}}(L,1),\, 12,\, 3\lceil\log_2 L\rceil+7,\, \mu+8\big)\,.\nonumber
    \end{align}
\end{lemma}
\begin{proof}
    Using exact state preparation, the $\PREPARE_F$ oracle can be implemented using $2^2-1=3$ rotation gates~\cite{Shende:2006onn}. The multi-qubit control logic for implementing controlled queries to $\PREPARE_{\rm int}^{r>0}$, $\PREPARE_{\rm int}^{r=0}$, and $\PREPARE_{\rm hop'}$ is reduced to calls controlled on a single qubit via unary iteration, using $T_{\unary}(3)$ T gates and $Q_{\unary}(3)$ clean ancillas (which are active throughout the entire circuit and are not reused among the individual $\PREPARE$ circuits). Summing these costs with the costs for controlled implementations of $\PREPARE_{\rm int}^{r>0}$, $\PREPARE_{\rm int}^{r=0}$, and $\PREPARE_{\rm hop'}$ from \cref{thm:prep_hop_prime}, \cref{thm:prep_Hint_r_zero}, and \cref{thm:prep_Hint_r_neq_zero}, respectively, gives the stated cost (assuming clean-ancilla reuse).
\end{proof}

\tocless\subsubsection{Full block-encoding circuits}

\begin{theorem}[Block-encoding cost of the LO static-pion chiral-EFT Hamiltonian]
\label{thm:be_of_Hope_detailed}
There exists a circuit that constructs a $(\lambda_{S\pi},n^{\rm anc}_{S\pi})$ block encoding of $H_{S\pi}$, with
\begin{align}
    &n_{S\pi}^{\rm anc} = 9\lceil \log_2 L \rceil + 4\mu + 35 \,,
    \\
    &\lambda_{S\pi} = \lambda_{\rm int}^{r>0} + \lambda_{\rm int}^{r=0} + \lambda_{\rm hop}\,,
\end{align}
using 
\begin{align}
    &T_{H_{S\pi}}(L,\mu) = T_{\SELECT_{S\pi}}(L) + 2T_{\PREPARE_{S\pi}} (L,\mu)\,,
    \\
    &R_{H_{S\pi}}(L, \mu) = 2R_{\PREPARE_{S\pi}}(L, \mu)\,,
    \\
    &Q_{H_{S\pi}}(L,\mu) = \max(Q_{\SELECT_{S\pi}}(L), Q_{\PREPARE_{S\pi}}(L,\mu))
\end{align}
T gates, rotation gates, and clean ancillas, respectively. Expanding via \cref{thm:sel_HOPE} and \cref{lemma:circuit_prep_ope} gives
\begin{align}
    &T_{H_{S\pi}}(L,\mu) = 2T_{\PREPARE_{\rm hop'}}(L,1) + \begin{cases} 176L^3 + 108\mu + 384\lceil\log_2 L\rceil + 384\lceil\log_2\bar L\rceil + 12687\,, & \bar L\geq 3\,,\\ 176L^3 + 108\mu + 384\log_2 L + 12879\,, & \bar L = 1\,,\end{cases} \nonumber\\
    &R_{H_{S\pi}}(L,\mu) = 2R_{\PREPARE_{\rm hop'}}(L,1) + \begin{cases} 162\,, & \bar L\geq 3\,,\\ 66\,, & \bar L = 1\,,\end{cases}\\
    &Q_{H_{S\pi}}(L,\mu) = 1 + \max\big(Q_{\PREPARE_{\rm hop'}}(L,1),\, 12,\, 3\lceil\log_2 L\rceil+7,\, \mu+8\big)\,, \nonumber
\end{align}
Furthermore, $\SELECT_{S\pi}^2 = \unit$ on all configurations populated by $\PREPARE_{S\pi}$.
\end{theorem}
\begin{proof}
    The block encoding uses one query to $\SELECT_{S\pi}$, one to $\PREPARE_{S\pi}$, and one to $\PREPARE_{S\pi}$ inverse, and summing their costs in \cref{thm:sel_HOPE} and \cref{lemma:circuit_prep_ope} gives the stated result.
    
    The maximum number of clean ancillas used at one time is the maximum of those used for $\PREPARE_{S\pi}$ and $\SELECT_{S\pi}$. Additionally, the block-encoding ancilla count $n_{S\pi}^{\rm anc}$ is obtained by summing those used in \cref{thm:prep_Hint_r_neq_zero}: $6\lceil \log_2 L \rceil + 8$ to index positions $\bm{x}$ and $\bm{y}$ and spin and isospin $\sigma_1',\sigma_2',\sigma_1,\sigma_2$; $4$ to index Majorana indices $a',b',a,b$, $4$ for the flag qubits $\theta_c, \theta_i, \theta_\pm, \phi^{(\theta_c)}_\pm$, and one to store $\beta\oplus \delta$; $8+2\mu+5$ to load approximations to $\lambda_R^{(\theta_c)}$; and $3\lceil \log_2 L \rceil + 2\mu + 2$ to load approximate coefficients $\mathcal{S}_R^{(\theta_c)}(\bm{r})$, both with the precision parameter $\mu$. 
    The temporary register of $\PREPARE_{\rm int}^{r=0}$ ($2\mu+11$ qubits, including the symmetrization qubit of \cref{thm:prep_Hint_r_zero}) and the three qubits $\sket{d}\sket{fb}$ of $\PREPARE_{\rm hop'}$ (see \cref{def:be_Hhop}) reuse qubits of the $(2\mu+13)$-qubit register of $\PREPARE_{\rm int}^{r>0}$ that loads $\lambda_R^{(\theta_c)}$. The reason is that the sub-oracles of $\PREPARE_{S\pi}$ are controlled on distinct values of $\sket{\overline a}$, leave this register in $\sket{0}$ when inactive, and $\SELECT_{S\pi}$ does not act on it. Adding these qubit counts, plus the two additional qubits used in the $\sket{0}_{\overline a}^{\otimes 2}$ register to index the three subterms in $\PREPARE_{S\pi}$ in \cref{def:prep_ope_app}, gives the stated $n_{S\pi}^{\rm anc}$.

    The property that $\SELECT_{S\pi}^2 = \unit$ on populated configurations is shown in \cref{thm:sel_HOPE} and suffices for the walk-operator construction (see \cref{ssec:be_WH_intro}).
\end{proof}

We will bound the error in the block-encoded $H_{\rm int}$ from finite-bit precision in $\PREPARE$ in App.~\ref{app:BE-error}.

\subsection{Circuit construction for chiral EFT with dynamical pions}
\label{app:detailed_circuits_dynamical_pion}

In this section, we provide detailed circuits for block encoding the dynamical-pion chiral Hamiltonian in \cref{eq:dynamical_ham}. We first present the circuits that block encode the individual terms $H_{C}^{\rm I}, H_{C}^{\rm II}, H_{C}^{\rm III}, H_C^{\rm off}, H_{\pi}^{(\pi)},H_\Pi$, and $ H_{\rm AV}$ [see \cref{eq:fermion_contact_term_split,eq:Hpi-HPi,eq:H-AV}]; then the recursive-LCU circuit that combines them (along with $H_{\rm hop}$). We quote the cost of controlled queries to each $\SELECT$ oracle and uncontrolled queries to each $\PREPARE$ oracle, as required by recursive LCU [see \cref{eq:recursive_be}].

Starting with the fermionic contact terms in \cref{eq:fermion_contact_term_split}, we define the normalized terms
\begin{equation}
    H_C^{s} = w_C^{s}\,\widetilde H_C^{s}\,,
\end{equation}
where $s \in \{\mathrm{I},\mathrm{II},\mathrm{III}\}$ label the three diagonal contact terms and $s \in \{\mathrm{off}\}$ the off-diagonal one, with coefficients
\begin{equation}
    w_C^{\mathrm{I}}=\frac{C-C_{I^2}}{4}\,,\quad
    w_C^{\mathrm{II}}=\frac{C+3C_{I^2}}{4}\,,\quad
    w_C^{\mathrm{III}}=\frac{C+C_{I^2}}{4}\,,\quad
    w_C^{\mathrm{off}}=\frac{C_{I^2}}{4}\,.
\end{equation}
Block-encoding circuits for the normalized terms are presented in the following lemma.
\begin{lemma}[Block-encoding cost of fermionic contact terms]
\label{lemma:BE_fermion_contact_dynamical}
Let $H \in$ $\{H_{C}^{\rm{I}}$, $H_{C}^{{\rm II}}$, $H_{C}^{\rm III}$, $H_C^{\rm off}\}$ with $M_{H_{C}^{\rm I}} = M_{H_{C}^{\rm II}} = M_{H_{C}^{\rm III}} = 2L^3$ and $M_{H_C^{\rm off}} = 8L^3$. There exists a circuit implementing a $(\widetilde \lambda_{H},n_{H}) = (M_H,\lceil \log_2 M_H \rceil)$ block encoding of $\widetilde H$ of the form $\PREPARE^\dagger_H \cdot \SELECT_H \cdot \PREPARE_H$, whose singly-controlled implementation uses one controlled $\SELECT_H$ and two uncontrolled $\PREPARE_H$ oracles, with
\begin{equation}
    \begin{split}
        &T_{\SELECT_H}(L,1) = T_\unary(M_H, 1)\,,
        \\
        &R_{\SELECT_H}(L,1) = 0\,,
        \\
        &Q_{\SELECT_H}(L,1) = Q_\unary(M_H, 1)\,,
    \end{split}
    \qquad
    \begin{split}
        &T_{\PREPARE_H}(L) = T_\uniform(M_H,0) \,,
        \\
        &R_{\PREPARE_H}(L) = R_\uniform(M_H,0)\,,
        \\
        &Q_{\PREPARE_H}(L) = Q_\uniform(M_H,0)
    \end{split}
    \end{equation}
    T gates, rotation gates, and clean ancillas per oracle. A block-encoding implementation uses $\max\big(Q_{\SELECT_H}(M_H,1),\allowbreak Q_{\PREPARE_H}(M_H)\big)$ clean ancillas.
    Expanding via \cref{lemma:unary_iteration,lemma:uniform_coeffs_aa}, and denoting $\bar L$ the odd part of $L$, gives
    \begin{equation}
        \begin{split}
            &T_{\SELECT_H}(L,1) = 4M_H - 4 = \begin{cases} 8L^3-4\,, & H \in \{H_C^{\rm I}, H_C^{\rm II}, H_C^{\rm III}\}\,,\\ 32L^3-4\,, & H = H_C^{\rm off}\,,\end{cases}
            \\
            &R_{\SELECT_H}(L,1) = 0\,,
            \\
            &Q_{\SELECT_H}(L,1) = \lceil \log_2 M_H \rceil = \begin{cases} \lceil \log_2 L^3 \rceil + 1\,, & H \in \{H_C^{\rm I}, H_C^{\rm II}, H_C^{\rm III}\}\,,\\ \lceil \log_2 L^3 \rceil + 3\,, & H = H_C^{\rm off}\,,\end{cases}
        \end{split}
        \qquad
        \begin{split}
            &T_{\PREPARE_H}(L) = \begin{cases} 8\lceil \log_2 \bar L^3 \rceil - 8\,, & \bar L \geq 3\,,\\ 0\,, & \bar L = 1\,,\end{cases}
            \\
            &R_{\PREPARE_H}(L) = \begin{cases} 2\,, & \bar L \geq 3\,,\\ 0\,, & \bar L = 1\,,\end{cases}
            \\
            &Q_{\PREPARE_H}(L) = \begin{cases} \lceil \log_2 \bar L^3 \rceil\,, & \bar L \geq 3\,,\\ 0\,, & \bar L = 1\,,\end{cases}
        \end{split}
    \end{equation}
    so that the block encoding uses $\lceil \log_2 M_H \rceil$ clean ancillas.
\end{lemma}
\begin{proof}
    These Hamiltonians are sums of onsite purely fermionic terms with uniform coefficients, so their block encoding proceeds via unary iteration for $\SELECT$ and uniform state preparation for $\PREPARE$.
\end{proof}

Now consider terms involving bosonic fields, namely $H_{\pi}^{(\pi)}$, $H_\Pi$, and $H_{\rm AV}$ in \cref{eq:H-pi,,eq:H_Pi,eq:H-AV}. First define the normalized terms
\begin{align}
    H_{\pi}^{(\pi)} = w_\pi^{(\pi)} \widetilde H_\pi^{(\pi)}\,, \quad H_\Pi = w_\Pi \widetilde H_\Pi \,, \quad  H_{\rm AV} = w_{\rm AV} \widetilde H_{\rm AV}\,,
\end{align}
with coefficients
\begin{equation}
    w_\pi^{(\pi)} =  (3a_L+\frac{1}{2}a_L^3 m_\pi^2)\frac{\pi_{\rm max}^2}{2^{2n_b}}\,, \quad w_\Pi = \frac{1}{8 f_\pi^2}\frac{\pi_{\rm max} \Pi_{\rm max}}{2^{2n_b}} \,, \quad w_{\rm AV} = \frac{g_A}{4f_\pi a_L} \frac{\pi_{\rm max}}{2^{n_b}}\,.
\end{equation}

Considering now $\widetilde H_\pi^{(\pi)}$, one can write it as a sum of unitaries using the expression for $\pi_I(\bm{x})$ in \cref{eq:pi_in_terms_of_Uj} as
\begin{equation}
\begin{split}
    \widetilde H_\pi^{(\pi)} &= \sum_{\bm{x}, I}\sum_{j,j'=0}^{2^{n_b}-1}\sum_{d}\left(\frac{1}{3} U_I^{(j)}(\bm{x})U_I^{(j')}(\bm{x}) - \beta_\pi\, U_I^{(j)}(\bm{x}) U_I^{(j')}(\bm{x}-\hat e_d)\right)\,,
\end{split}
\end{equation}
where $\beta_\pi = 2/(6+a_L^2m_\pi^2)$. To block encode $\widetilde H_\pi^{(\pi)}$, we aim to construct the following oracles.
\begin{definition}[Oracles for block encoding $\widetilde H_\pi^{(\pi)}$]
\label{def:lcu_oracles_Hpipi}
    Let $\SELECT_{\pi^{(\pi)}}$ and $\PREPARE_{\pi^{(\pi)}}$ be oracles satisfying
    \begin{equation}
        \SELECT_{\pi^{(\pi)}} \sket{I}\sket{\bm{x}}\sket{\bm{y}} \sket{j}\sket{j'} \sket{\theta} \sket{d}\sket{\psi} = \sket{I}\sket{\bm{x}}\sket{\bm{y}} \sket{j}\sket{j'}\sket{\theta}  \sket{d}(-1)^\theta U_I^{(j)}(\bm{x}) U_I^{(j')}(\bm{y}) \sket{\psi}
    \end{equation}
    and
    \begin{equation}
    \begin{split}
        \PREPARE_{\pi^{(\pi)}} & \sket{0}_I\sket{0}_{\bm{x}}\sket{0}_{\bm{y}}\sket{0}_j \sket{0}_{j'} \sket{0}_\theta \sket{0}_d 
        \\
        &= \frac{1}{\sqrt{\widetilde \lambda_{\pi^{(\pi)}}}}\sum_{\bm{x}, I}\sum_{j,j'=0}^{2^{n_b}-1}\sum_{d}\sket{I}\Big(\frac{1}{\sqrt{3}}\, \sket{\bm{x}}_{\bm{x}}\sket{\bm{x}}_{\bm{y}}\,\sket{j}\sket{j'}\, \sket{0}_\theta + \sqrt{\beta_\pi}\, \sket{\bm{x}}_{\bm{x}}\sket{\bm{x}-\hat e_d}_{\bm{y}}\,\sket{j}\sket{j'}\, \sket{1}_\theta\Big)\sket{d}\,.
    \end{split}
    \end{equation}
    Then, $\PREPARE_{\pi^{(\pi)}}^\dagger \cdot \SELECT_{\pi^{(\pi)}} \cdot \PREPARE_{\pi^{(\pi)}}$ is a $(\widetilde \lambda_{{\pi}^{(\pi)}},n_{\pi^{(\pi)}})$ block encoding of $\widetilde{H}_{\pi}^{(\pi)}$ with $n_{\pi^{(\pi)}} = 6\lceil\log_2 L \rceil +2n_b + 5$ and scale factor $\widetilde \lambda_{{\pi}^{(\pi)}}= 3 L^3\cdot 2^{2n_b} (1 + 3\beta_\pi)$. Furthermore, $(\SELECT_{\pi^{(\pi)}})^2 = \unit$.
\end{definition}

We now describe the oracles used in the LCU circuit.
\begin{lemma}[Circuits to block encode $\widetilde H_\pi^{(\pi)}$]
\label{lemma:circuits_Hpi_pi}
    There exist circuits implementing the block encoding of $\widetilde H_\pi^{(\pi)}$ in \cref{def:lcu_oracles_Hpipi} whose singly-controlled implementation uses one controlled $\SELECT_{\pi^{(\pi)}}$ and two uncontrolled $\PREPARE_{\pi^{(\pi)}}$ oracles, with
    \begin{equation}
    \begin{split}
        &T_{\SELECT_{\pi^{(\pi)}}}(L,n_b,1) = 2 T_{\unary}(3L^3,1) + 6L^3 T_{\rm field}(n_b,1)\,,
        \\
        &R_{\SELECT_{\pi^{(\pi)}}}(L,n_b,1) = 0\,,
        \\
        &Q_{\SELECT_{\pi^{(\pi)}}}(L,n_b,1) = Q_{\unary}((L,L,L,3), 1)+Q_{\rm field}(n_b,1)\,,
    \end{split}
    \end{equation}
    and
    \begin{equation}
    \begin{split}
        &T_{\PREPARE_{\pi^{(\pi)}}}(L) = 3T_{\uniform}(L,0) + 2T_{\uniform}(3,0) + 3T_{\rm add}^{\rm const}(\lceil \log_2 L \rceil, 3)\,,
        \\
        &R_{\PREPARE_{\pi^{(\pi)}}}(L) = 2R_{\uniform}(3,0) + 3R_{\uniform}(L,0) + 1\,,
        \\
        &Q_{\PREPARE_{\pi^{(\pi)}}}(L) = \max\big(Q_{\uniform}(L,0),\, Q_{\uniform}(3,0),\, Q_{\rm add}^{\rm const}(\lceil \log_2 L \rceil,3)\big)
    \end{split}
\end{equation}
T gates, rotation gates, and clean ancillas per oracle; a block-encoding implementation uses $\max\big(Q_{\SELECT_{\pi^{(\pi)}}}(L,n_b,1)\,,$ $Q_{\PREPARE_{\pi^{(\pi)}}}(L)\big)$ clean ancillas.     Expanding via \cref{lemma:unary_iteration,lemma:be_of_X,lemma:uniform_coeffs_aa,lemma:mod_addition} and \cref{remark:controlled_conv}, with $\bar L$ the odd part of $L$, gives
    \begin{equation}
    \begin{split}
        &T_{\SELECT_{\pi^{(\pi)}}}(L,n_b,1) = 24L^3(n_b+1) - 8\,,
        \\
        &R_{\SELECT_{\pi^{(\pi)}}}(L,n_b,1) = 0\,,
        \\
        &Q_{\SELECT_{\pi^{(\pi)}}}(L,n_b,1) = 3\lceil \log_2 L \rceil + n_b + 3\,,
    \end{split}
    \qquad
    \begin{split}
        &T_{\PREPARE_{\pi^{(\pi)}}}(L) = \begin{cases} 48\lceil \log_2 L \rceil + 24\lceil \log_2 \bar L \rceil + 16\,, & \bar L \geq 3\,,\\ 48\log_2 L + 40\,, & \bar L = 1\,,\end{cases}
        \\
        &R_{\PREPARE_{\pi^{(\pi)}}}(L) = \begin{cases} 11\,, & \bar L \geq 3\,,\\ 5\,, & \bar L = 1\,,\end{cases}
        \\
        &Q_{\PREPARE_{\pi^{(\pi)}}}(L) = 3\lceil \log_2 L \rceil + 5\,,
    \end{split}
    \end{equation}
    so that the block encoding uses $3\lceil \log_2 L \rceil + \max(n_b+3,\,5)$ clean ancillas.
\end{lemma}
\begin{proof}
    The $\SELECT_{\pi^{(\pi)}}$ circuit generates products $U_I^{(j)}(\bm{x})U_I^{(j')}(\bm{y})$, where $U^{(j)}$ are the diagonal unitaries in \cref{eq:pi_in_terms_of_Uj}. To implement $U_I^{(j)}(\bm{x})$, one first iterates over $I$ and $\bm{x}$ via unary iteration, and then iterate over $j$ using the comparator circuit in \cref{lemma:be_of_X}; one then repeats the same for $U_I^{(j')}(\bm{y})$. A controlled implementation of unary iteration over $3L^3$ indices in the layout $(L,L,L,3)$ uses $T_\unary(3L^3, 1)$ T gates and $Q_{\unary}((L,L,L,3),1)$ clean ancillas. Each of the $6L^3$ controlled comparator circuits uses $T_{\rm field}(n_b,1)$ T gates and $Q_{\rm field}(n_b,1)$ clean ancillas. Summing the T gate counts gives $T_{\SELECT_{\pi^{(\pi)}}}(L,n_b,1) = 2 T_\unary(3L^3, 1) + 6L^3 T_{\rm field}(n_b,1)
    $. Since the comparator's ancillas are allocated while the unary-iteration control ancillas are live, $Q_{\SELECT_{\pi^{(\pi)}}} = Q_{\unary}((L,L,L,3),1)+Q_{\rm field}(n_b,1)$. The sign $(-1)^\theta$ is extracted using a $CZ$ gate on the flag qubit $\sket{\theta}$.

    The $\PREPARE_{\pi^{(\pi)}}$ circuit proceeds in two steps:\begin{enumerate}
        \item Initialize the $\sket{0}_I$, $\sket{0}_j$, $\sket{0}_{j'}, \sket{0}_{\bm{x}}$, and $\sket{0}_d$ registers in a uniform superposition, and the flag qubit $\sket{0}_\theta$ with the associated relative weights. The state after this step is
        \begin{equation}
             \ket{0}_I\sket{0}_{\bm{x}}\sket{0}_{\bm{y}}\sket{0}_j \sket{0}_{j'} \sket{0}_\theta \sket{0}_d \to \frac{1}{\sqrt{\widetilde\lambda_{{\pi}^{(\pi)}}}} \sket{0}_{\bm{y}} \sum_{\bm{x},I}\sum_{j,j'=0}^{2^{n_b}-1}\sum_{d}\sket{I} \sket{j}\sket{j'} \sket{\bm{x}} \sket{d} \left(\frac{1}{\sqrt{3}}\sket{0}_\theta + \sqrt{\beta_\pi} \sket{1}_\theta\right)\,.
        \end{equation}
        Initializing $\sket{j}$ and $\sket{j'}$ over a uniform superposition of all $2^{n_b}$ values is done using Hadamard gates. Initializing $\sket{I}, \sket{d}$, and $\sket{\bm{x}}$ uses $T_{\uniform}(3,0)+ T_{\uniform}(3,0)+3T_{\uniform}(L,0)$ T gates, $R_{\uniform}(3,0)+R_{\uniform}(3,0)+3R_{\uniform}(L,0)$ rotation gates, and $\max\big(Q_{\uniform}(3,0),\,Q_{\uniform}(L,0)\big)$ clean ancillas, where $Q_{\uniform}(3,0)=2$. Initializing the $\theta$ register is done with a single $R_y(2\arccos(1/\sqrt{1+3\beta_\pi}))$ gate.

        \item Use a CNOT ladder to copy $\sket{\bm{x}}$ into $\sket{0}_{\bm{y}}$ component-wise. Then, controlled simultaneously on $\sket{\theta}$ being in the $\sket{1}_\theta$ state and on the state of the $\sket{d}$ register, perform modular subtraction on the copied register, $\sket{\bm{x}}_{\bm{y}} \to \sket{\bm{x}-\hat e_d}_{\bm{y}}$, which prepares the desired state in \cref{def:lcu_oracles_Hpipi}. This step uses $3 T_{\rm add}^{\rm const}(\lceil \log_2 L \rceil,3)$ T gates and $Q_{\rm add}^{\rm const}(\lceil \log_2 L\rceil, 3)$ clean ancillas.
    \end{enumerate}
    Summing the cost of each step gives the stated result.
\end{proof}

For the axial-vector Hamiltonian $\widetilde H_{\rm AV}$, after performing the Jordan-Wigner transformation and collecting terms with their associated Hermitian conjugates, for fixed $\{\bm{x}, S, I\}$, the sum over spin and isospin indices $\{\alpha,\beta,\gamma,\delta\}$ contains 4 local Pauli strings. For example, when $I=1$ and $S=2$, one has (using $\tau_1\equiv \tau_x$ and $\sigma_2 \equiv \sigma_y$), 
\begin{equation}
\begin{split}
    \sum_{\alpha,\beta,\gamma,\delta} &a^\dagger_{\alpha\beta}(\bm{x}) a_{\gamma\delta}(\bm{x})[\tau_{x}]_{\beta \delta} [\sigma_{y}]_{\alpha \gamma} \left(\pi_1(\bm{x}) - \pi_1(\bm{x}-\hat{e}_y)\right) 
    \\
    &= \frac{1}{2}\,\Big(X_{\uparrow p}(\bm{x}) Z_{\downarrow p}(\bm{x})Z_{\uparrow n}(\bm{x})  Y_{\downarrow n}(\bm{x})- Y_{\uparrow p}(\bm{x})  Z_{\downarrow p}(\bm{x})Z_{\uparrow n}(\bm{x})  X_{\downarrow n}(\bm{x}) +Y_{\downarrow p}(\bm{x})  X_{\uparrow n}(\bm{x}) - X_{\downarrow p}(\bm{x}) Y_{\uparrow n}(\bm{x}) \Big) 
    \\
    &\hspace{11.5 cm} \times \left(\pi_1(\bm{x}) - \pi_1(\bm{x}-\hat{e}_y)\right)\,.
\end{split}
\end{equation}
Denote by $P_\Gamma^{(S,I)}$ the $\Gamma$th term in the sum of fermionic operators for indices $(S,I)$ and let $\theta^{(S,I)}_\Gamma$ be 0 or 1 if, respectively, the sign is positive or negative. Then the Hamiltonian becomes
\begin{equation}
    \widetilde H_{\rm AV} =\sum_{\bm{x}} \sum_{I,S} \sum_{j=0}^{2^{n_b}-1}\sum_{\Gamma=0}^3 (-1)^{\theta_\Gamma^{(S,I)}} P_\Gamma^{(S,I)}(\bm{x})\big(U^{(j)}_I(\bm{x}) - U^{(j)}_I(\bm{x}-\hat e_S)\big)\,,
\end{equation}
where $\pi_I(\bm{x})$ is expanded in terms of the $U^{(j)}$ operators according to \cref{eq:pi_in_terms_of_Uj}, and the factor $1/2$ multiplying the Pauli strings is absorbed into $w_{\rm AV}$. We block encode this term using the following oracles.
\begin{definition}[Oracles to block encode $\widetilde{H}_{\rm AV}$] 
\label{def:oracles_HAV}
    Let $\SELECT_{{AV}}$ and $\PREPARE_{{AV}}$ be oracles satisfying
    \begin{equation}
        \SELECT_{{AV}} \sket{I}\sket{S}\sket{\Gamma} \sket{\theta_\Gamma^{(S,I)}} \sket{\bm{x}} \sket{\bm{y}}\sket{j}\sket{s} \sket{\psi} = \sket{I}\sket{S}\sket{\Gamma} \sket{\theta_\Gamma^{(S,I)}} \sket{\bm{x}} \sket{\bm{y}}\sket{j}\sket{s} \left((-1)^{\theta_\Gamma^{(S,I)}} (-1)^s P_\Gamma^{(S,I)}(\bm{x}) U^{(j)}_{I}(\bm{y})\right) \sket{\psi}
    \end{equation}
    and
    \begin{equation}
    \begin{split}
        &\PREPARE_{{AV}} 
        \sket{0}_I\sket{0}_S\sket{0}_{\Gamma} \sket{0}_{\theta_\Gamma^{(S,I)}} \sket{0}_{\bm{x}} \sket{0}_{\bm{y}}\sket{0}_j\sket{0}_s
        \\
        & \hspace{3 cm} = \frac{1}{\sqrt{\widetilde \lambda_{\rm AV}}}\sum_{\bm{x}}\sum_{j=0}^{2^{n_b}-1}\sum_{I,S=0}^2\sum_{\Gamma=0}^3 \sket{I}\sket{S}\sket{\Gamma} \sket{\theta_\Gamma^{(S,I)}} \sket{\bm{x}} \Big(\sket{\bm{x}}\sket{j}\sket{0}_s + \sket{\bm{x}-\hat e_S} \sket{j}\sket{1}_s\Big )  \,.
    \end{split}
    \end{equation}
    Then, $\PREPARE_{\rm AV}^\dagger \cdot \SELECT_{\rm AV} \cdot \PREPARE_{\rm AV}$ is a $(\widetilde \lambda_{\rm AV},n_{\rm AV})$ block encoding of $\widetilde{H}_{\rm AV}$ with scale factor $\widetilde \lambda_{\rm AV}= 72\cdot  2^{n_b} L^3$ and $n_{\rm AV} = 6\lceil \log_2 L \rceil + n_b + 8$.
    Furthermore, $\SELECT_{{AV}}^2 = \unit$.
\end{definition}

We now describe the circuits used to implement the necessary oracles.

\begin{lemma}[Circuits to block encode $\widetilde H_{\rm AV}$]
\label{lemma:circuits_HAV}
    There exist circuits implementing the block encoding of $\widetilde H_{\rm AV}$ in \cref{def:oracles_HAV} whose singly-controlled implementation uses one controlled $\SELECT_{\rm AV}$ and two uncontrolled $\PREPARE_{\rm AV}$ oracles, with
    \begin{equation}
    \begin{split}
        &T_{\SELECT_{\rm AV}}(L,n_b,1) = T_{\unary}(36L^3,1) + T_{\unary}(3L^3,1) + 3L^3T_{\rm field}(n_b,1)\,,
        \\
        &R_{\SELECT_{\rm AV}}(L,n_b,1) = 0\,,
        \\
        &Q_{\SELECT_{\rm AV}}(L,n_b,1) = \max\big(Q_{\unary}((L,L,L,4,3,3),1),\; Q_{\unary}((L,L,L,3),1)+Q_{\rm field}(n_b,1)\big)\,,
    \end{split}
    \end{equation}
    and
    \begin{equation}
    \begin{split}
        &T_{\PREPARE_{\rm AV}}(L) = 2T_{\uniform}(3,0)+3T_{\uniform}(L,0)+3T_{\rm add}^{\rm const}(\lceil \log_2 L \rceil,3) + T_{\unary}(36,0)\,,
        \\
        &R_{\PREPARE_{\rm AV}}(L) = 2R_{\uniform}(3,0) + 3R_{\uniform}(L,0)\,,
        \\
        &Q_{\PREPARE_{\rm AV}}(L) = \max\big(Q_{\uniform}(L,0),\, Q_{\uniform}(3,0),\, Q_{\rm add}^{\rm const}(\lceil \log_2 L \rceil,3),\, Q_{\unary}((4,3,3),0)\big)
    \end{split}
    \end{equation}
    T gates, rotation gates, and clean ancillas per oracle; a block-encoding implementation uses $\max(Q_{\SELECT_{\rm AV}}(L,n_b,1)\,,$ $Q_{\PREPARE_{\rm AV}}(L))$ clean ancillas.     Expanding via \cref{lemma:unary_iteration,lemma:be_of_X,lemma:uniform_coeffs_aa,lemma:mod_addition} and \cref{remark:controlled_conv}, with $\bar L$ the odd part of $L$, gives
    \begin{equation}
    \begin{split}
        &T_{\SELECT_{\rm AV}}(L,n_b,1) = 12L^3(n_b+13) - 8\,,
        \\
        &R_{\SELECT_{\rm AV}}(L,n_b,1) = 0\,,
        \\
        &Q_{\SELECT_{\rm AV}}(L,n_b,1) = 3\lceil \log_2 L \rceil + \max(6,\, n_b+3)\,,
    \end{split}
    \qquad
    \begin{split}
        &T_{\PREPARE_{\rm AV}}(L) = \begin{cases} 48\lceil \log_2 L \rceil + 24\lceil \log_2 \bar L \rceil + 152\,, & \bar L \geq 3\,,\\ 48\log_2 L + 176\,, & \bar L = 1\,,\end{cases}
        \\
        &R_{\PREPARE_{\rm AV}}(L) = \begin{cases} 10\,, & \bar L \geq 3\,,\\ 4\,, & \bar L = 1\,,\end{cases}
        \\
        &Q_{\PREPARE_{\rm AV}}(L) = 3\lceil \log_2 L \rceil + 5\,,
    \end{split}
    \end{equation}
    so that the block encoding uses $3\lceil \log_2 L \rceil + \max(6,\, n_b+3)$ clean ancillas. Furthermore, $\SELECT_{\rm AV}^2 = \unit$.
\end{lemma}
\begin{proof}
    The controlled $\SELECT_{\rm AV}$ circuit applies fermionic Pauli strings $P_\Gamma^{(S,I)}(\bm{x})$ and bosonic operators $U_I^{(j)}(\bm{y})$ for all $\bm{x}$ and $\bm{y}$. The fermionic piece can be implemented with unary iteration with layout $(L,L,L,4,3,3)$ over the $3\cdot3\cdot 4 L^3 = 36L^3$ terms $P_\Gamma^{(S,I)}(\bm{x})$, which uses $T_{\unary}(36L^3, 1)$ T gates and $Q_{\unary}((L,L,L,4,3,3), 1)$ clean ancillas. For the bosonic part, one iterates over the $\{I, \bm{y}\}$ indices via unary iteration with layout $(L,L,L,3)$, using $T_{\unary}(3L^3, 1)$ T gates and $Q_{\unary}((L,L,L,3), 1)$ clean ancillas, and over $j$ with a comparator circuit, using $3L^3 T_{\rm field}(n_b,1)$ T gates and $Q_{\rm field}(n_b,1)$ clean ancillas. The fermionic and bosonic stages are sequential, so $Q_{\SELECT_{\rm AV}} = \max\big(Q_{\unary}((L,L,L,4,3,3),1),\, Q_{\unary}((L,L,L,3),1)+Q_{\rm field}(n_b,1)\big)$.
    
    The $\PREPARE_{\rm AV}$ circuit is implemented in three steps:
    \begin{enumerate}
        \item Initialize $\sket{0}_I, \sket{0}_S, \sket{0}_\Gamma, \sket{0}_{\bm{x}}, \sket{0}_j$, and $\sket{0}_s$ in a uniform superposition. This step costs $T_{\uniform}(3,0)$ for each of the $\sket{I}$ and $\sket{S}$ registers and $3T_{\uniform}(L,0)$ for $\sket{\bm{x}}$; the registers $\sket{\Gamma}, \sket{j}$, and $\sket{s}$ use only Hadamard gates. This step also uses $2R_{\uniform}(3,0)+3R_{\uniform}(L,0)$ rotation gates and $\max\big(Q_{\uniform}(3,0),\,Q_{\uniform}(L,0)\big)$ clean ancillas, where $Q_{\uniform}(3,0)=2$.
        \item Use a CNOT ladder to copy the $\sket{\bm{x}}$ register into the $\sket{0}_{\bm{y}}$ register. Then, controlled on the $s$ register being in $\sket{1}_s$, perform modular subtraction on the copied register, $\sket{\bm{x}}_{\bm{y}} \to \sket{\bm{x}-\hat e_S}_{\bm{y}}$, for each direction $S$ (controlled on $\sket{S}$). This step uses $3T_{\rm add}^{\rm const}(\lceil \log_2 L \rceil, 3)$ T gates and $Q_{\rm add}^{\rm const}(\lceil \log_2 L \rceil, 3)$ clean ancillas.
        \item Load the position-independent flag qubits $\sket{\theta_\Gamma^{(S,I)}}$ with unary iteration, which uses $T_{\unary}(36,0)$ T gates and $Q_{\unary}((4,3,3),0)$ clean ancillas.
    \end{enumerate}
    Summing the cost of each step and taking the max over the number of clean ancillas used in a single step gives the stated result. Each unitary applied by $\SELECT_{\rm AV}$ is a product of a sign, a Hermitian Pauli string $P_\Gamma^{(S,I)}(\bm{x})$, and a diagonal $\pm 1$ unitary $U^{(j)}_I(\bm{y})$, and therefore squares to the identity, giving $\SELECT_{\rm AV}^2 = \unit$.
\end{proof}

Lastly for $\widetilde H_\Pi$, we group terms that multiply the same conjugate $\Pi_I(\bm{x})$ fields. Within those groups,  fermionic operators in $H_{\rm WT}$  can be further combined with their associated Hermitian conjugates, which ensures each unitary appears with real coefficients and that $\SELECT^2 = \unit$. For example, when isolating terms with $\Pi_2(\bm{x})$ from $H_\pi$ and $H_{\rm WT}$, one has (dropping the position index for brevity)
\begin{align}
    4f_\pi^2&a_L^3 \Pi_2^2 + 2\Pi_2\sum_{I_1,I_2}\epsilon_{I_1,I_2,2} \pi_{I_2}\sum_{\alpha,\beta,\delta}a^{\dagger}_{\alpha \beta}[\tau_{I_1}]_{\beta \delta} a_{\alpha \delta}
    \\
    &\to \Pi_2\Big[4f_\pi^2a_L^3 \Pi_2 + \pi_{3}\underbrace{\left(-Y_{\uparrow p} Z_{\downarrow p} Y_{\uparrow n} - X_{\uparrow p} Z_{\downarrow p} X_{\uparrow n}
    -Y_{\downarrow p} Z_{\uparrow n} Y_{\downarrow n} - X_{\downarrow p} Z_{\uparrow n} X_{\downarrow n} \right)}_{\sum_{\Gamma=0}^3 (-1)^{\theta^{(\Gamma)}_{32}}A^{(\Gamma)}_{32}} + \pi_{1}\underbrace{\left(-Z_{\uparrow p} + Z_{\uparrow n}-Z_{\downarrow p}+Z_{\downarrow n}\right)}_{\sum_{\Gamma=0}^3 (-1)^{\theta^{(\Gamma)}_{12}}A^{(\Gamma)}_{12}}\Big)\,, \nonumber
\end{align}
where $A^{(\Gamma)}_{32}$ and $A^{(\Gamma)}_{12}$ correspond to the general $\sum_{\Gamma=0}^{3}(-1)^{\theta^{(\Gamma)}_{f_{\alpha(I),I}}}A^{(\Gamma)}_{f_\alpha(I),I}(\bm{x})$ term appearing in \cref{eq:H_Pi} in the main text. Using the FT to diagonalize the conjugate fields and expanding $\pi_I(\bm{x})$ and $\Pi^{(p)}_I(\bm{x})$ in terms of the $U^{(j)}$ operators according to \cref{eq:pi_in_terms_of_Uj}, the $H_\Pi$ term is written as a sum of unitaries as
\begin{equation}
    \widetilde H_{\Pi} = \sum_{\bm{x}, I}\sum_{j,j'=0}^{2^{n_b}-1} F^\dagger U^{(j)}_I(\bm{x}) F \left[4\beta_\Pi F^\dagger U^{(j')}_I(\bm{x}) F + \sum_{\alpha=1,2} U^{(j')}_{f_\alpha(I)}(\bm{x}) \sum_{\Gamma=0}^{3} (-1)^{(\theta^{(\Gamma)}_{f_\alpha(I), I})}A^{(\Gamma)}_{f_\alpha(I), I}(\bm{x}) \right]\,,
\end{equation}
where $\beta_\Pi = f_\pi^2 a_L^3 \Pi_{\rm max} / \pi_{\rm max}$. This term can be block encoded in two steps.
First, one block encodes terms in the brackets. To do so, they are split into three groups indexed by a two-qubit register $\sket{\cdot}_\alpha^{\otimes 2}$; the $4\beta_\Pi F^\dagger U_I^{(j')}(\bm{x})F$ term corresponds to $\alpha=0$ and the terms in the sum $\sum_{\alpha=1,2}$ to $\alpha=1,2$. The four terms in the sum over $\Gamma$ are indexed using a two-qubit register $\sket{\cdot}_\Gamma^{\otimes 2}$. Using products of block encodings, these are multiplied by the outer $F^\dagger U^{(j)}_I(\bm{x}) F$. The $\SELECT_\Pi$ and $\PREPARE_\Pi$ oracles are specified in the following definition.

\begin{definition}[Oracles to block encode $\widetilde H_{\Pi}$]
\label{def:oracles_HPi}
Let $\SELECT_\Pi$ and $\PREPARE_\Pi$ be oracles satisfying
\begin{equation}
\begin{split}
    \SELECT_\Pi \sket{\bm{x}}\sket{I}\sket{\alpha}&\sket{j}\sket{j'}\sket{\Gamma}\sket{\theta} \sket{\psi} 
    \\
    &= \sket{\bm{x}}\sket{I}\sket{\alpha}\sket{j}\sket{j'}\sket{\Gamma}\sket{\theta}\begin{dcases}
    F^\dagger U^{(j)}_{I}(\bm{x}) U^{(j')}_I(\bm{x}) F \sket{\psi} & \alpha = 0
    \\
    (-1)^\theta F^\dagger U^{(j)}_I(\bm{x}) F A^{(\Gamma)}_{f_\alpha(I), I}(\bm{x}) U^{(j')}_{f_\alpha(I)}(\bm{x}) \ket{\psi} & (\alpha = 1) \vee (\alpha=2)\,,
    \\
    \text{unspecified} & \text{otherwise}
    \end{dcases}
\end{split}
\end{equation}
and
\begin{align}
    &\PREPARE_{\Pi}\sket{0}_{\bm{x}}\sket{0}_I\sket{0}_\alpha\sket{0}_j\sket{0}_{j'}\sket{0}_{\Gamma}\sket{0}_{\theta^{(\Gamma)}_{f_\alpha(I), I}} 
    \nonumber\\
    & \hspace{2.25 cm} = \frac{1}{\sqrt{\widetilde \lambda_{{\Pi}}}}\sum_{\bm{x}, I}\sum_{j,j'=0}^{2^{n_b}-1} \sum_{\Gamma=0}^3\sket{\bm{x}} \sket{I} \sket{j} \sket{j'} \sket{\Gamma} \left(\sqrt{\beta_\Pi}\sket{0}_\alpha \sket{0}_{\theta^{(\Gamma)}_{f_\alpha(I), I}}  + \sket{1}_\alpha \sket{\theta^{(\Gamma)}_{f_1(I), I}} + \sket{2}_\alpha \sket{\theta^{(\Gamma)}_{f_2(I), I}} \right)\,.
\end{align}
The $\alpha=0$ subterm carries no sign, hence unchanged flag register. For the $\alpha \in \{1,2\}$, the flag register is loaded by unary iteration over the $24$ tuples $(I,\alpha,\Gamma)$. Then, $\PREPARE_{\Pi}^\dagger \cdot \SELECT_{\Pi} \cdot \PREPARE_{\Pi}$ is a $(\widetilde \lambda_{\Pi},n_{\Pi})$ block encoding of $\widetilde{H}_{\Pi}$ with scale factor $\widetilde \lambda_{\Pi} = 12 (\beta_\Pi+2)\cdot2^{2n_b}\cdot L^3$ and $n_{\Pi} = 3\lceil \log_2 L \rceil + 2n_b +7$. Furthermore, $\SELECT_{\Pi}^2 = \unit$.
\end{definition}

The $\SELECT_\Pi$ and $\PREPARE_\Pi$ oracles are described in the following lemma.

\begin{figure*}[t]
\begin{quantikz}
    \lstick{$\sket{\rm ctrl}$} & \ctrl{8} & & \ctrl{3} & \ctrl{1} & & \ctrl{1} & \ctrl{1} & \ctrl{1} & \ctrl{1} &
    \\
    \lstick{$\sket{\alpha}_0$} & \qw & &\qw & \octrl{1} & & \octrl{1} & \octrl{1} & \ctrl{1} & \ctrl{1}  &
    \\
    \lstick{$\sket{\alpha}_1$} & \qw & &\qw & \octrl{1}  & & \ctrl{1} & \ctrl{1}  & \octrl{1} & \octrl{1} &
    \\
    \lstick{$\sket{\bm{x}}$} & \qw \qwbundle{} & &\gate{\text{In}_{\bm{x}}} \wire[d][1]{q} & \gate{\text{In}_{\bm{x}}} \wire[d][1]{q} & \qw & \gate{\text{In}_{\bm{x}}} \wire[d][1]{q} & \gate{\text{In}_{\bm{x}}} \wire[d][1]{q} & \gate{\text{In}_{\bm{x}}} \wire[d][1]{q} & \gate{\text{In}_{\bm{x}}} \wire[d][1]{q} &
    \\
    \lstick{$\sket{I}$} & \qw \qwbundle{} & &\gate{\text{In}_{I}} \wire[d][1]{q} & \gate{\text{In}_I} \wire[d][2]{q} & \qw & \gate{\text{In}_{I}} \wire[d][2]{q} & \gate{\text{In}_{I}} \wire[d][3]{q} & \gate{\text{In}_{I}} \wire[d][2]{q} & \gate{\text{In}_{I}} \wire[d][3]{q} &
    \\
    \lstick{$\sket{j}$} & \qw \qwbundle{} & &\gate{\text{In}_{j}} \wire[u][1]{q}\wire[d][1]{q} & \qw &  & \qw & \qw & & &
    \\
    \lstick{$\sket{j'}$} & \qw \qwbundle{} & &\qw \wire[u][1]{q}\wire[d][1]{q} & \gate{\text{In}_{j'}} \wire[d][3]{q} & & \gate{\text{In}_{j'}} \wire[d][3]{q} & & \gate{\text{In}_{j'}} \wire[d][3]{q}  & &
    \\
    \lstick{$\sket{\Gamma}$} & \qw \qwbundle{} & &\qw \wire[u][1]{q}\wire[d][2]{q} & \qw &  & \qw & \gate{\text{In}_\Gamma} \wire[d][2]{q} & \qw & \gate{\text{In}_\Gamma} \wire[d][2]{q} &
    \\
    \lstick{$\sket{\theta}$} & \gate{Z} &\qw  & \qw &  & \qw & & \qw & & &
    \\
    \lstick{$\sket{\psi}_s$} & \qw \qwbundle{} & \gate{\text{FT}^{\otimes 3L^3}} &\gate{U_{I}^{(j)}} & \gate{U_I^{(j')}} & \gate{(\text{FT}^\dagger)^{\otimes 3L^3}} & 
    \gate{U_{f_1(I)}^{(j')}} & \gate{A_{f_1(I), I}^{(\Gamma)}} &  
    \gate{U_{f_2(I)}^{(j')}} & \gate{A_{f_2(I), I}^{(\Gamma)}} &
\end{quantikz}
\caption{Controlled $\SELECT_\Pi$ oracle for $H_\Pi$ in \cref{eq:H_Pi}, constructed to minimize the number of QFT calls. The circuit notation for comparator circuits that block encode $\pi_I$ and $\Pi_I$ is supplied in \cref{fig:circ_be_pi}. First, the FT is applied to change to conjugate-field space, where both $\Pi^{(p)}_I$ comparator circuits ($U_I^{(j)}$ and $U_I^{(j')}$, the latter only for $\alpha = 0$) are applied. After changing basis back with $\text{FT}^\dagger$, the $\pi_{f_\alpha(I)}$ comparator circuits and fermionic operators $A_{f_\alpha(I),I}^{(\Gamma)}$ for the $\alpha = 1,2$ subterms are applied. The register $\ket{\alpha}$ selects which subterm is active. This ordering uses only $6L^3$ QFTs [one QFT and one $\text{QFT}^\dagger$ per pion mode $(\bm{x},I)$], which dominate the cost of $\SELECT_\Pi$.}
\label{fig:sel_HWT_HPi}
\end{figure*}
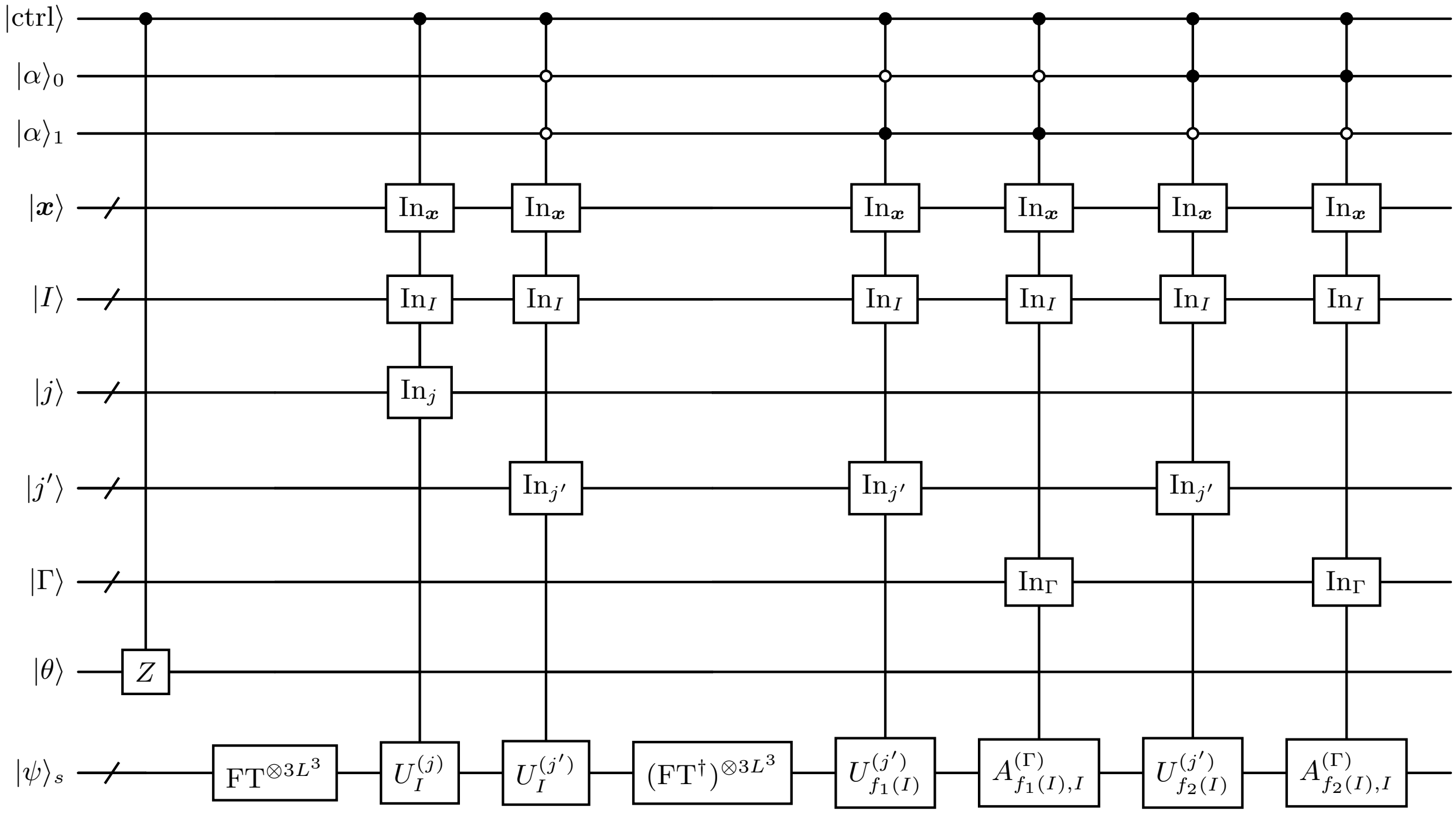

\begin{lemma}[Circuits to block encode $\widetilde H_{\Pi}$]
\label{lemma:circuits_HPi}
    There exist circuits implementing the block encoding of $\widetilde H_\Pi$ in \cref{def:oracles_HPi} whose singly-controlled implementation uses one controlled $\SELECT_{\Pi}$ and two uncontrolled $\PREPARE_{\Pi}$ oracles, with
    \begin{align}
        &T_{\SELECT_{\Pi}}(L,n_b,1) = 3T_{\unary}(3L^3, 3) + T_{\unary}(3L^3,1) +12L^3 T_{\rm field}(n_b,1) +2T_{\unary}(12L^3,3) + 6L^3T_{\rm QFT}(n_b,\epsilon_{\rm QFT})\,, \nonumber
        \\
        &R_{\SELECT_{\Pi}}(L,n_b,1) = 0\,,
        \\
        &Q_{\SELECT_{\Pi}}(L,n_b,1) = \max\big(Q_{\unary}((L,L,L,3),3)+Q_{\rm field}(n_b,1)\,, Q_{\unary}((L,L,L,3,4),3)\big)\,,\nonumber
    \end{align}
    and
    \begin{align}
        &T_{\PREPARE_{\Pi}}(L) = T_{\uniform}(3,0)+3T_{\uniform}(L,0) + T_{\unary}(24,0)\,, \nonumber
        \\
        &R_{\PREPARE_{\Pi}}(L) = R_{\uniform}(3,0) + 3R_{\uniform}(L,0) + 3\,,
        \\
        &Q_{\PREPARE_{\Pi}}(L) = \max\big(Q_{\uniform}(L,0),Q_{\uniform}(3,0),Q_{\unary}((3,3,4),0)\big)\nonumber
    \end{align}
    T gates, rotation gates, and clean ancillas per oracle; a block-encoding implementation uses $\max(Q_{\SELECT_{\Pi}}(L,n_b,1)\,,$ $Q_{\PREPARE_{\Pi}}(L))$ clean ancillas. Expanding via \cref{lemma:unary_iteration,lemma:be_of_X,lemma:uniform_coeffs_aa}, with $\bar L$ the odd part of $L$, gives
    \begin{equation}
    \begin{split}
        &T_{\SELECT_{\Pi}}(L,n_b,1) = 48L^3(n_b+3) + 16 + 6L^3\,T_{\rm QFT}(n_b,\epsilon_{\rm QFT})\,,
        \\
        &R_{\SELECT_{\Pi}}(L,n_b,1) = 0\,,
        \\
        &Q_{\SELECT_{\Pi}}(L,n_b,1) = 3\lceil \log_2 L \rceil + n_b + 5\,,
    \end{split}
    \qquad
    \begin{split}
        &T_{\PREPARE_{\Pi}}(L) = \begin{cases} 24\lceil \log_2 \bar L \rceil + 72\,, & \bar L \geq 3\,,\\ 96\,, & \bar L = 1\,,\end{cases}
        \\
        &R_{\PREPARE_{\Pi}}(L) = \begin{cases} 11\,, & \bar L \geq 3\,,\\ 5\,, & \bar L = 1\,,\end{cases}
        \\
        &Q_{\PREPARE_{\Pi}}(L) = \begin{cases} \max(5,\lceil \log_2 \bar L \rceil)\,, & \bar L \geq 3\,,\\ 5\,, & \bar L = 1\,,\end{cases}
    \end{split}
    \end{equation}
    so that the block encoding uses $3\lceil \log_2 L \rceil + n_b + 5$ clean ancillas. Furthermore, $\SELECT_{\Pi}^2 = \unit$.
\end{lemma}
\begin{proof}
    The controlled $\SELECT_\Pi$ oracle is implemented via the circuit in \cref{fig:sel_HWT_HPi}. It uses $3L^3$ queries to the $n_b$-qubit FT circuit and its inverse; because both the FT and its inverse appear on either side of additional unitaries, they do not need to be controlled. One then iterates over four sets of $U_I^{(j)}(\bm{x})$ unitaries; three are controlled on the control qubit and on the state of the $\sket{\alpha}$ register (three total controls), and one only on the control qubit. The cost of unary iteration over $I$ and $\bm{x}$ for these four circuits is $3T_{\unary}(3L^3, 3) + T_{\unary}(3L^3, 1)$ T gates and $Q_{\unary}((L,L,L,3), 3)$ clean ancillas (assuming reuse). The four sets of comparator circuits used to iterate over $j$ and $j'$ use $4\cdot3L^3 T_{\rm field}(n_b,1)$ T gates and $Q_{\rm field}(n_b,1)$ clean ancillas. Lastly, the unitaries $A^{(\Gamma)}_{f_\alpha(I),I}(\bm{x})$ are implemented via unary iteration; they are controlled on the control qubit and the $\alpha$ register, and use $2 T_{\unary}(12L^3, 3)$ T gates and $Q_{\unary}((L,L,L,3,4), 3)$ clean ancillas. Taking the maximum over the two sequential stages gives $Q_{\SELECT_{\Pi}} = \max\big(Q_{\unary}((L,L,L,3),3)+Q_{\rm field}(n_b,1),\, Q_{\unary}((L,L,L,3,4),3)\big)$.

The $\PREPARE_\Pi$ oracle proceeds in two steps:
    \begin{enumerate}
        \item Initialize $\sket{0}_{\bm{x}}$, $\sket{0}_{I}$, $\sket{0}_{j}$,  $\sket{0}_{j'}$, and $\sket{0}_{\Gamma}$ in uniform superpositions, and initialize $\sket{0}_\alpha$ with the three nonzero relative weights. This step costs $T_{\uniform}(3,0)+R_{\uniform}(3,0)$ for the $\sket{I}$ register, $3(T_{\uniform}(L)+R_{\uniform}(L,0))$ for the $\sket{\bm{x}}$ registers, and $2^{2}-1=3$ rotation gates for $\sket{\alpha}$; the $\sket{j}$, $\sket{j'}$, and $\sket{\Gamma}$ registers require only Hadamard gates.
        \item Load the position-independent flag qubits $\sket{\theta^{(\Gamma)}_{f_\alpha(I),I}}$ using unary iteration over the $I$, $\alpha$, and $\Gamma$ indices, which uses $T_{\unary}(24,0)$ T gates and $Q_{\unary}((3,3,4),0)$ clean ancillas. Note that here, $\alpha$ runs over the range $\{1,2\}$ rather than starting at zero. Since unary iteration uses one AND gate per branching node, its T cost depends only on the number of leaves ($24$), while its ancilla count is set by the six qubits of the $\sket{I}\sket{\alpha}\sket{\Gamma}$ registers.
    \end{enumerate}
    Summing the cost of each step and taking the max over the number of clean ancillas used in a single step gives the stated result.

    Each unitary applied by $\SELECT_{\Pi}$ is of the form $F^\dagger D F$ or $F^\dagger D F \cdot P$ with $D$ a diagonal $\pm 1$ unitary and $P$ a Hermitian Pauli string acting on the fermionic register; since $(F^\dagger D F)^2 = F^\dagger D^2 F = \unit$ and the fermionic and bosonic factors commute, $\SELECT_{\Pi}^2 = \unit$.
\end{proof}

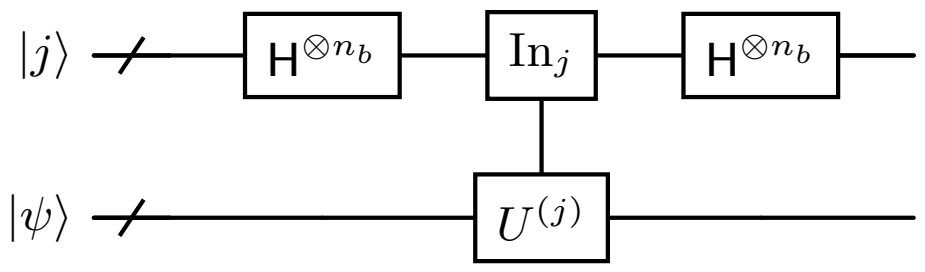
\begin{figure*}[t]
\begin{quantikz}
    \lstick{$\sket{j}$} & \qw \qwbundle{} & \gate{\mathsf{H}^{\otimes n_b}} & \gate{\text{In}_{j}} \wire[d][1]{q} & \gate{\mathsf{H}^{\otimes n_b}} & \qw
    \\
    \lstick{$\sket{\psi}$} & \qw \qwbundle{} & & \gate{U^{(j)}} & &
\end{quantikz}
\caption{Circuit that block encodes the field operator $\pi$ with scale factor $\lambda=\pi_{\rm max}$ described in \cref{lemma:be_of_X}.  The top register is composed of $n_b$ qubits.  Unary iteration over each of the $2^{n_b}$ unitaries $U^{(j)}$ represents implementing the comparator circuits and uses $4n_b$ T gates.}
\label{fig:circ_be_pi}
\end{figure*}

We are now in a position to determine the cost of block encoding the full dynamical-pion Hamiltonian.
\begin{theorem}[Block-encoding cost of the LO dynamical-pion chiral-EFT Hamiltonian]
\label{thm:BE_of_Hdpi_detailed}
Let $X$ index the eight terms
\begin{equation}
    H_X \in \{H_{\rm hop},\, H_C^{\rm I},\, H_C^{\rm II},\, H_C^{\rm III},\, H_C^{\rm off},\, H_{\pi}^{(\pi)},\, H_{\rm AV},\, H_\Pi \}\,.
\end{equation} 
Using recursive block encoding, there exists a circuit that constructs a $(\lambda_{D\pi},n_{D\pi})$ block encoding of $H_{D\pi}$ with 
\begin{equation}
    n_{D\pi} = \sum_X n_{X} + 3\,, \quad \lambda_{D\pi} = \sum_X \lambda_{X}\,,
\end{equation}
where 
\begin{equation}
\label{eq:all-scale-factors-dyn-pion}
\begin{split}
    &\lambda_{\rm hop} = 12hL^3, \quad 
    \lambda_C^{\rm I} = \frac{1}{2}|C-C_{I^2}|L^3\,, \quad \lambda_C^{\rm II} = \frac{1}{2}|C+3C_{I^2}|L^3\,, \quad \lambda_C^{\rm III} = \frac{1}{2}|C+C_{I^2}|L^3, \quad 
    \lambda_C^{\rm off} = 2|C_{I^2}|L^3\,,
    \\
    &\lambda_\pi^{(\pi)} = 3 \pi_{\rm max}^2 L^3 \left(6a_L+\frac{1}{2}a_L^3 m_\pi^2 \right)\,, \quad 
    \lambda_{\rm AV} = \frac{18g_A}{f_\pi a_L} \pi_{\rm max}L^3, \quad 
    \lambda_\Pi = \left(3 \frac{\pi_{\rm max} \Pi_{\rm max}}{f_\pi^2} + \frac{3}{2}a_L^3 \Pi_{\rm max}^2\right)L^3\,,
\end{split}
\end{equation}
using 
\begin{align}
    &T_{D\pi}(L, n_b) = \sum_X \Big(T_{\SELECT_X}(\cdot,1) + 2 T_{\PREPARE_X}(\cdot)\Big) + T_{\unary}(8,0)\,,
    \\
    &R_{D\pi}(L) = \sum_X \Big(R_{\SELECT_X}(\cdot,1) + 2 R_{\PREPARE_X}(\cdot)\Big) + 14\,,
    \\
    &Q_{D\pi}(L, n_b) = \max_X\Big(\max\big(Q_{\SELECT_{X}}(\cdot,1)+Q_{\unary}(8,0)\,,\; Q_{\PREPARE_X}(\cdot)\big)\Big)
\end{align}
T gates, rotation gates, and clean ancillas, respectively. 
Expanding via \cref{thm:sel_Hhop,thm:prep_Hhop,lemma:BE_fermion_contact_dynamical,lemma:circuits_Hpi_pi,lemma:circuits_HAV,lemma:circuits_HPi}, with $\bar L$ the odd part of $L$, gives
\begin{align}
    &n_{D\pi} = 21\lceil \log_2 L \rceil + 4\lceil \log_2 L^3 \rceil + 5n_b + 36\,,
    \\
    &T_{D\pi} = 4L^3(21n_b+103) + 6L^3 T_{\rm QFT}(n_b, \epsilon_{\rm QFT}) + \begin{cases} 280\lceil \log_2 L \rceil + 192\lceil \log_2 \bar L \rceil + 64\lceil \log_2 \bar L^3 \rceil + 416\,, & \bar L \geq 3\,,\\ 280\log_2 L + 672\,, & \bar L = 1\,,\end{cases}
    \\
    &R_{D\pi} = \begin{cases} 110\,, & \bar L \geq 3\,,\\ 46\,, & \bar L = 1\,,\end{cases}
    \\
    &Q_{D\pi} = 3\lceil \log_2 L \rceil + n_b + 7\,.
\end{align}
\end{theorem}

\begin{proof}
    We use recursive LCU [\cref{eq:recursive_be}] to combine the individual block encodings of $\widetilde H_{\rm hop}$ (\cref{thm:prep_Hhop,thm:sel_Hhop}), $\widetilde H_C^{\rm I}$, $\widetilde H_C^{\rm II}$, $\widetilde H_C^{\rm III}$, $\widetilde H_C^{\rm off}$ (\cref{lemma:BE_fermion_contact_dynamical}), $\widetilde H_{\pi}^{(\pi)}$ (\cref{lemma:circuits_Hpi_pi}), $\widetilde H_{\rm AV}$ (\cref{lemma:circuits_HAV}), and $\widetilde H_\Pi$ (\cref{lemma:circuits_HPi}). The dynamical-pion EFT Hamiltonian is
    \begin{equation}
        H_{D\pi} = \sum_X w_X\, \widetilde H_X\,,
    \end{equation}
    where each $\widetilde H_X$ is the normalized term block encoded with scale factor $\widetilde\lambda_X$ in the cited results. Applying \cref{eq:recursive_be} with relative weights $w_X$, the effective LCU coefficients are $\lambda_X = |w_X| \widetilde\lambda_X$ and the total scale factor is
    \begin{equation}
        \lambda_{D\pi} = \sum_X \lambda_X = \sum_X |w_X|\, \widetilde\lambda_X\,.
    \end{equation} 
    With a three-qubit ancillary register $\ket{0}^{\otimes 3}_{\overline{a}}$ to index the eight terms, the recursive $\PREPARE$ is
    \begin{equation}
        \PREPARE_{D\pi} = \PREPARE_F \otimes \bigotimes_X \PREPARE_X \otimes \unit_s\,,
    \end{equation}
    where the top-level prepare oracle $\PREPARE_F$ ensures the eight terms are added with the correct relative weights
    \begin{equation}
        \PREPARE_{F}\ket{0}_{\overline{a}} = \frac{1}{\sqrt{\lambda_{D\pi}}}\sum_X \sqrt{\lambda_X}\,\ket{X}_{\overline{a}}\,.
    \end{equation}
    Here, $\sket{X}$ is understood as the computational basis state associated with the index of $X$. Using exact state preparation for real amplitudes on three qubits, $\PREPARE_F$ and $\PREPARE_F^\dagger$ can be implemented using $2^3-1 = 7$ rotation gates each~\cite{Shende:2006onn}, contributing $14$ rotations total; the individual $\PREPARE_X$ circuits are not controlled.

    The $\SELECT_{D\pi}$ circuit is 
    \begin{equation}
        \SELECT_{D\pi} = \sum_X \sket{X}\sbra{X}_{\overline a} \otimes (s_X\SELECT_X)\,.
    \end{equation}
    where the phases $s_X = w_X/|w_X|$ restore the phases removed in $\lambda_X$: $s_{\rm hop} = i$ and and $s_X = \mathrm{sgn}(w_X)$ otherwise. The phase $i$ is applied by an $S$ gate, and each sign by a $Z$ gate, on the qubit that controls the corresponding branch in the unary iteration, so all phases are Clifford.
    Since each $(s_X\SELECT_X)^2 = \unit$, $\SELECT_{D\pi}^2 = \unit$, and the walk operator is constructed as in \cref{ssec:be_WH_intro}.

    Iterating over the eight terms in the recursive $\SELECT$ uses $T_{\unary}(8,0)$ T gates and $Q_{\unary}(8,0)$ clean ancillas; the remaining cost is that of controlled queries to the individual $\SELECT_X$ circuits. Summing the circuit costs of each step gives the stated result.
\end{proof}

\section{Error-analyses details
\label{app:error-details}}
A necessary step in determining concrete algorithmic costs is a systematic accounting of the errors incurred in the algorithms due to various approximations. These errors were briefly introduced and analyzed in \cref{sec:error_analysis}; details of our error analyses are presented in this appendix.

\subsection{Approximation error in block encoding the static-pion Hamiltonian}
In this section, we bound the error due to the approximate block encoding of the static-pion EFT Hamiltonian.
\label{app:BE-error}
\begin{theorem}[Finite-bit error in $H_{\rm int}$]
\label{thm:qrom_error_Hint}
    Let $H_{\rm int,\mu} = H_{\rm int,\mu}^{r=0} + H_{\rm int,\mu}^{r>0}$ denote the Hamiltonian block encoded using the $\PREPARE$ oracles in \cref{thm:prep_Hint_r_zero,thm:prep_Hint_r_neq_zero}. Then, to guarantee $\|H_{\rm int}-H_{\rm int,\mu}\|_\eta \leq \epsilon_\mu$, it is sufficient to set $\mu$ in the $\SUBPREPARE$ circuits as
    \begin{equation}
        \mu = \left \lceil \log_2 \left(\frac{\eta(36 \lambda_{G}^{r>0} +\lambda_{\widetilde G}^{r=0}/8)}{\epsilon_\mu}\right)\right \rceil\,,
    \end{equation}
    where $\lambda_{G}^{r>0}$ and $\lambda_{\widetilde G}^{r=0}$ are $\mathcal{O}(1)$ scale factors defined in \cref{eq:scale_factor_lam_r_geq_zero_G,def:prep_rint_r_zero}.
\end{theorem}
\begin{proof}
    Recall that to block encode $H_{\rm int, \mu}$, the coefficients of $H_{\rm int,\mu}^{r=0}$ and $H_{\rm int,\mu}^{r>0}$ were encoded in separate $\PREPARE$ circuits. What we actually block encode are $\widetilde H_{\rm int}^{r=0}/\widetilde \lambda_{\rm int}^{r=0}$ and $\widetilde H_{\rm int}^{r>0}/\widetilde \lambda_{\rm int}^{r>0}$ where $\widetilde{H}_{\rm int}^{r=0, r>0}$ and $\widetilde{\lambda}_{\rm int}^{r=0, r>0}$ are defined in \cref{eq:H_Spi-tilde-def,eq:lambda_Spi-tilde-def}, respectively. Let $(\cdot)_\mu$ denote operators whose approximate coefficients loaded in with $\SUBPREPARE$ circuits. The approximate $H_{\rm int, \mu}$ term is extracted from the block-encoded terms via the sum
    \begin{equation}
        H_{\rm int, \mu} =  \lambda_{\rm int}^{r=0}\Big(\frac{\widetilde H_{\rm int}^{r=0}}{\widetilde\lambda_{\rm int}^{r=0}}\Big)_\mu + \lambda_{\rm int}^{r>0}\Big(\frac{\widetilde H_{\rm int}^{r>0}}{\widetilde\lambda_{\rm int}^{r>0}}\Big)_\mu\,.
    \end{equation}
    The error in the sum can be bounded using the triangle inequality
    \begin{equation}
        \|H_{\rm int} - H_{\rm int, \mu}\|_\eta \leq \|H_{\rm int}^{r=0}-H_{\rm int,\mu}^{r=0}\|_\eta + \|H_{\rm int}^{r>0}-H_{\rm int,\mu}^{r>0}\|_\eta\,.
    \end{equation}
    Each piece can now be studied separately.

    For $r>0$, each coefficient results from the product of two approximate coefficients loaded by the $\SUBPREPARE$ circuits, and the error stems only from those coefficients. All other coefficients are prepared by rotation synthesis, whose error is budgeted separately in \cref{cor:be_error_ope} and is not part of $\epsilon_\mu$. The magnitude of each coefficient implemented in $\Big(\widetilde H_{\rm int}^{r>0}/\widetilde\lambda_{\rm int}^{r>0}\Big)_\mu$ is given by the product of the magnitudes loaded in each of the four steps enumerated in the proof of \cref{thm:prep_Hint_r_neq_zero}:
    \begin{equation}
    \label{eq:coeff_product_structure}
        \frac{\big|G^{(\theta_c)}_{\sigma_1'\sigma_2'\sigma_1\sigma_2}(\bm{r})\big|_\mu}{\widetilde \lambda_{\rm int}^{r>0}} = \frac{\lambda_{\mathcal{S}}^{(\beta \oplus \delta)}|\mathcal{I}_{\beta'\delta'\beta\delta}|}{\lambda_G^{r>0}} \times c_1^\mu \times c_2^\mu\times \frac{1}{L^3}\,,
    \end{equation}
    where $c_1^\mu = \big(\lambda_R^{(\theta_c)}/\lambda_\mathcal{S}^{(\beta \oplus \delta)}\big)_\mu$ and $c_2^\mu = \big(|\mathcal{S}^{(\theta_c)}_{R}(\bm{r})|/\lambda_R^{(\theta_c)}\big)_\mu$ are the approximate coefficients loaded in steps 2 and 3 of the $\PREPARE_{\rm int}^{r>0}$ circuit, respectively. By \cref{eq:lambda_r_theta_c,eq:lambda_Q_beta_oplus_delta}, $\sum_{\bm{r}\neq 0} c_2 = 1$ and $\sum_{a',b',a,b}\sum_{\alpha',\gamma',\alpha,\gamma} c_1 = 1$, so $0 \leq c_1,c_2 \leq 1$ with respect to the normalization of its own oracle; additionally $0 \leq c_1^\mu,c_2^\mu \leq 1$, because the loaded values are the squared amplitudes of a normalized state. 
    
    The difference between the exact and approximate coefficients is
    \begin{equation}
    \begin{split}
        \left| \Delta G^{(\theta_c)}_{\sigma_1'\sigma_2'\sigma_1\sigma_2}(\bm{r})\right| &\coloneq \left||G^{(\theta_c)}_{\sigma_1'\sigma_2'\sigma_1\sigma_2}(\bm{r})|-|G^{(\theta_c)}_{\sigma_1'\sigma_2'\sigma_1\sigma_2}(\bm{r})|_\mu \right| 
        \\
        &= \left||G^{(\theta_c)}_{\sigma_1'\sigma_2'\sigma_1\sigma_2}(\bm{r})| - \widetilde \lambda_{\rm int}^{r>0} \times \frac{\lambda_{\mathcal{S}}^{(\beta \oplus \delta)}|\mathcal{I}_{\beta'\delta'\beta\delta}|}{\lambda_G^{r>0}} \frac{c_1^\mu c_2^\mu}{L^3} \right|
        \\
        &= \left||G^{(\theta_c)}_{\sigma_1'\sigma_2'\sigma_1\sigma_2}(\bm{r})| - \lambda_{\mathcal{S}}^{(\beta \oplus \delta)}|\mathcal{I}_{\beta'\delta'\beta\delta}|c_1^\mu c_2^\mu \right|\,.
    \end{split}
    \end{equation}
    Since $G = \mathcal{I}\,\mathcal{S}$ with $\mathcal{I}$ real, the magnitude of the exact coefficient factorizes as $\big|G^{(\theta_c)}_{\sigma_1'\sigma_2'\sigma_1\sigma_2}(\bm{r})\big| = |\mathcal{I}_{\beta'\delta'\beta\delta}|\,\big|\mathcal{S}^{(\theta_c)}_{R}(\bm{r})\big| = \lambda_{\mathcal{S}}^{(\beta \oplus \delta)}|\mathcal{I}_{\beta'\delta'\beta\delta}|\,c_1 c_2$. Since the sign and phase factors $(-1)^{1+\theta_\pm} (i)^{\theta_i}(-1)^{\phi^{(\theta_c)}_\pm}$ are applied exactly, the error in the signed coefficient equals the error in its magnitude, and
    \begin{equation}
        \left| \Delta G^{(\theta_c)}_{\sigma_1'\sigma_2'\sigma_1\sigma_2}(\bm{r})\right| 
        = \lambda_{\mathcal{S}}^{(\beta \oplus \delta)}|\mathcal{I}_{\beta'\delta'\beta\delta}|\left|c_1c_2 - c_1^\mu c_2^\mu \right|\,.
    \end{equation}
    
    Using $\SUBPREPARE$ circuits, the $c_1^\mu$ and $c_2^\mu$ coefficients are loaded from tables indexed by $(a'b'ab,\alpha'\gamma'\alpha \gamma)$ (one table for each value of $\beta\oplus\delta$; with each index combination referred to as a pattern below) and $\bm{r}$, which have $M=2^8=256$ and $M=L^3$ entries, respectively. By \cref{lemma:subprep_cost}, a $\SUBPREPARE$ over $M$ entries with a $\mu$-bit keep register implements an exactly normalized distribution whose probabilities are integer multiples of $1/(2^\mu M)$. One distributes the $2^\mu M$ ``cells'' between the coefficients. Rounding each entry down and distributing the remaining cells by largest fractional part gives an error of at most one cell, which is used for $c_2$. For $c_1$, \cref{thm:prep_Hint_r_neq_zero} rounds the table so that all patterns sharing a pair $(\theta_c,R)$ receive the same cell count $n_{(\theta_c,R)}$; this is needed below so that the loaded coefficients recombine into number-conserving terms. For each value of $\beta\oplus\delta$, this rounding procedure is always possible because, from \cref{tab:majorana_specifics} and \cref{eq:Qcoeffs_re,eq:Qcoeffs_im}, the number $m_{(\theta_c,R)}$ of patterns per group $(\theta_c, R)$ is always a multiple of $16$, and $m_{(1,I)}=16$. Let $x_{(\theta_c,R)}$ be the exact (real-valued) cell count per pattern, so that $\sum_{(\theta_c,R)} m_{(\theta_c,R)}\,x_{(\theta_c,R)} = 2^{8+\mu}$, and set $n_{(\theta_c,R)} = \lfloor x_{(\theta_c,R)}\rfloor$ for every pair other than $(1,I)$ and $n_{(1,I)} = \big(2^{8+\mu} - \sum_{(\theta_c,R)\neq(1,I)} m_{(\theta_c,R)}\,n_{(\theta_c,R)}\big)/16 = x_{(1,I)} + \sum_{(\theta_c,R)\neq(1,I)} m_{(\theta_c,R)}\big(x_{(\theta_c,R)}-\lfloor x_{(\theta_c,R)}\rfloor\big)/16$. The latter is an integer because $16$ divides $2^{8+\mu}$ and every $m_{(\theta_c,R)}$, it is at least $x_{(1,I)}\geq 0$, and it exceeds $x_{(1,I)}$ by less than $(256-16)/16 = 15$ cells; every other pair is within one cell of its exact value. (All six $\lambda_R^{(\theta_c)}$ are positive, as step~3 of \cref{thm:prep_Hint_r_neq_zero} requires.) Hence,
    \begin{equation}
        |c_1-c_1^\mu|\leq \frac{16}{256\cdot2^\mu} = \frac{2^{-\mu}}{16}\,, \qquad |c_2 - c_2^\mu| \leq \frac{1}{L^3\cdot 2^\mu}\,.
    \end{equation}
    Note that zero-valued coefficients, such as the $\bm{r}=\bm{0}$ entry of $c_2^\mu$ and the patterns whose imaginary part vanishes, can always be loaded exactly and do not contribute to the error.

    Next, we write $c_1 = c_1^\mu + \delta_1$ and similarly for $c_2$. The $c_1^\mu$ and $\delta_1$ are independent of $\bm{r}$, and the $c_2^\mu(\bm{r})$ satisfy $\sum_{\bm{r}} c_2^\mu(\bm{r})=1$ because they are normalized coefficients. This, combined with $0 \leq c_1^\mu,c_2^\mu \leq 1$, implies the error in the product summed over separations, at fixed spin and Majorana labels [hence fixed $(\theta_c,R$)], is
    \begin{align}
        \sum_{\bm{r}\neq\bm{0}} \big|c_1 c_2 - c_1^\mu c_2^\mu\big|
        &\leq c_1^\mu \sum_{\bm{r}}|\delta_2(\bm{r})| + |\delta_1|\sum_{\bm{r}} c_2^\mu(\bm{r}) + |\delta_1|\sum_{\bm{r}}|\delta_2(\bm{r})|
        \\
        &\leq \frac{L^3-1}{2^\mu L^3} + \frac{1}{16 \cdot 2^\mu} + \frac{L^3-1}{16 L^3\cdot 2^{2\mu}}
        \\
        &\leq 2^{-\mu}\Big(1 + \frac{1}{8}\Big)\,,
    \end{align}
    where going to the third line, we used $(L^3-1)/L^3 \leq 1$ and $2^{-2\mu} \leq 2^{-\mu}$ for $\mu \geq 0$. Therefore,
    \begin{equation}
    \label{eq:delta_G_summed_bound}
        \sum_{\bm{r}\neq\bm{0}}\left|\Delta G^{(\theta_c)}_{\sigma_1'\sigma_2'\sigma_1\sigma_2}(\bm{r})\right|
        \leq \lambda_{\mathcal{S}}^{(\beta\oplus\delta)}|\mathcal{I}_{\beta'\delta'\beta\delta}|
        \, 2^{-\mu}\Big(1 + \frac{1}{8}\Big)\,.
    \end{equation}    

    Next, because at fixed $(\sigma_1',\sigma_2',\sigma_1,\sigma_2, \bm{x},\bm{y})$, the loaded magnitude $|G^{(\theta_c)}_{\sigma_1'\sigma_2'\sigma_1\sigma_2}(\bm{r})|_\mu$ depends on $(a',b',a,b)$ only through $\theta_c$ (which holds exactly by the rounding procedure for $c_1^\mu$ above), one can collect all Majorana operators into the raising and lowering operators [recall \cref{eq:H-int-I,eq:H-int-II}] and write $H_{\rm int,\mu}^{r>0}$ as
    \begin{align}
        &H_{\rm int, \mu}^{r>0} = \frac{\widetilde \lambda_{\rm int}^{r>0}}{16}\sum_{\sigma_1',\sigma_2',\sigma_1,\sigma_2} \sum_{\bm{x} \neq \bm{y}} \sum_{a',b',a,b=0}^1 (-1)^{1+\theta_\pm} (i)^{\theta_i}(-1)^{\phi^{(\theta_c)}_\pm} \frac{\big|G^{(\theta_c)}_{\sigma_1'\sigma_2'\sigma_1 \sigma_2}(\bm{x}-\bm{y})\big|_\mu}{\widetilde \lambda_{\rm int}^{r>0}} \,\Gamma^{(a')}_{\sigma_1'}(\bm{x})\Gamma^{(a)}_{\sigma_1}(\bm{y}) \Gamma^{(b')}_{\sigma_2'}(\bm{x})  \Gamma^{(b)}_{\sigma_2}(\bm{y}) \nonumber
        \\
        &\hspace{0.4 cm }= -\sum_{\sigma_1',\sigma_2',\sigma_1,\sigma_2} \sum_{\bm{x} \neq \bm{y}} \left[(G^{(0)}_{\sigma_1'\sigma_2'\sigma_1 \sigma_2}(\bm{x}-\bm{y}))_\mu  + i (G^{(1)}_{\sigma_1'\sigma_2'\sigma_1 \sigma_2}(\bm{x}-\bm{y}))_\mu\right]a^\dagger_{\sigma_1'}(\bm{x}) a^\dagger_{\sigma_1}(\bm{y}) a_{\sigma_2'}(\bm{x}) a_{\sigma_2}(\bm{y})
        \,.
    \end{align}
    Note that combining the Majorana operators with common coefficients was made possible because of our modified rounding procedure described previously, which guarantees each combination $\{a',b',a,b\}$ has the same rounded coefficient. This allows us to use the fermionic seminorm bound to show the error is bounded by
    \begin{align}
        \epsilon_\mu^{r>0} &= \|H_{\rm int}^{r>0}-H_{\rm int, \mu}^{r>0}\|_\eta   \nonumber
        \\
        &=\left\|\sum_{\sigma_1',\sigma_2',\sigma_1,\sigma_2} \sum_{\bm{x} \neq \bm{y}} \left[\Delta G^{(0)}_{\sigma_1'\sigma_2'\sigma_1 \sigma_2}(\bm{x}-\bm{y}) + i \Delta G^{(1)}_{\sigma_1'\sigma_2'\sigma_1 \sigma_2}(\bm{x}-\bm{y})\right]a^\dagger_{\sigma_1'}(\bm{x}) a^\dagger_{\sigma_1}(\bm{y}) a_{\sigma_2'}(\bm{x}) a_{\sigma_2}(\bm{y})\right\|_\eta \nonumber
        \\
        &\leq \eta \sum_{\bm{r}\neq\bm{0}}  \sum_{\sigma_1',\sigma_2',\sigma_1,\sigma_2} \left[\left |\Delta G^{(0)}_{\sigma_1'\sigma_2'\sigma_1 \sigma_2}(\bm{r})\right| + \left |\Delta G^{(1)}_{\sigma_1'\sigma_2'\sigma_1 \sigma_2}(\bm{r})\right|\right]\,,
    \end{align}
    where we have used the same fermionic seminorm bounds used in Ref.~\cite{Watson:2023oov}, which fix $\bm{x}$ to an arbitrary site and sum over all $L^3-1$ separations $\bm{r} = \bm{x}-\bm{y}\neq\bm{0}$. Exchanging the order of the sums and applying \cref{eq:delta_G_summed_bound} with $\theta_c = 0$ and $\theta_c = 1$ to the real and imaginary parts, respectively, one gets
    \begin{equation}
        \epsilon_\mu^{r>0} \leq \eta 2^{-\mu}\Big(1+\frac{1}{8}\Big) \times 2 \sum_{\sigma_1',\sigma_2',\sigma_1,\sigma_2} \lambda_{\mathcal{S}}^{(\beta \oplus \delta)}|\mathcal{I}_{\beta'\delta'\beta\delta}| \,.
    \end{equation}
    where the extra factor of $2$ comes from adding the error from both the real and imaginary pieces.
    Using \cref{eq:scale_factor_lam_r_geq_zero_G}, one can simplify the sum over isospin indices to $\sum_{\beta',\delta',\beta,'\delta} \lambda_{\mathcal{S}}^{(\beta \oplus \delta)}|\mathcal{I}_{\beta'\delta'\beta\delta}| = \lambda_G^{r>0}$.
    This, combined with the factor of $16$ from summing over the spin indices, gives
    \begin{equation}
        \epsilon_\mu^{r>0} \leq \eta 2^{-\mu} \frac{9}{8} \times 2 \times 16 \times \lambda_G^{r>0} = 36 \eta \lambda_G^{r>0} 2^{-\mu} \,.
    \end{equation}
    The error scales asymptotically as $\mathcal{O}(\eta 2^{-\mu})$ because $\lambda_G^{r>0} = \mathcal{O}(1)$.
    
    For $r=0$, the coefficient $\widetilde G_{\sigma_1'\sigma_2'\sigma_1\sigma_2}(\bm{0})$ is real. When $\theta_c=0$, the coefficient is $\text{Re}[\widetilde G(\bm{0})]=|\widetilde G(\bm{0})|$. For $\theta_c=1$, the coefficient is $\text{Im}[\widetilde G(\bm{0})]=0$ (which occurs for some combinations of Majorana indices in the first column of \cref{tab:majorana_specifics}). Recall that the contributions in the latter cancel between $(\sigma_1',\sigma_2',\sigma_1,\sigma_2)$ and $(\sigma_2',\sigma_1',\sigma_2,\sigma_1)$ if the two entries are rounded to the same cell count, and to avoid this requirement, we load the average of such partner pairs so that the cancellation is exact. All Majorana combinations are then loaded uniformly and no additional error needs to be incorporated in the analysis. Each coefficient results from a single $\mu$-bit $\SUBPREPARE$ load and is given by
    \begin{equation}
        \frac{|\widetilde G_{\sigma_1'\sigma_2'\sigma_1\sigma_2}(\bm{0})|_\mu}{\widetilde \lambda^{r=0}_{\rm int}} = c_3^\mu \times \frac{1}{16} \times \frac{1}{L^3}\,,
    \end{equation}
    where $c_3^\mu = \big(|\widetilde G_{\sigma_1'\sigma_2'\sigma_1\sigma_2}(\bm{0})|/\lambda_{\widetilde G}^{r=0}\big)_\mu$ is the approximately loaded coefficient. Recall from \cref{thm:prep_Hint_r_zero} that, while only $32$ of the $2^8=256$ entries of $\widetilde{G}^{(0)}_{\sigma_1'\sigma_2'\sigma_1 \sigma_2}(\bm{0})$ are nonzero, we load each using $\SUBPREPARE$. Following similar arguments for the $r>0$ case, because this $\SUBPREPARE$ circuit loads $256$ entries, the error in a single loaded coefficient is
    \begin{equation}
        \left|\Delta \widetilde G_{\sigma_1'\sigma_2'\sigma_1\sigma_2}(\bm{0})\right| \coloneq \left| |\widetilde G_{\sigma_1'\sigma_2'\sigma_1\sigma_2}(\bm{0})|-|\widetilde G_{\sigma_1'\sigma_2'\sigma_1\sigma_2}(\bm{0})|_\mu \right| = \lambda_{\widetilde G}^{r=0}|c_3 - c_3^\mu| \leq \frac{1}{256\cdot 2^{\mu}}\lambda_{\widetilde G}^{r=0}\,.
    \label{eq:err_tilde_g_r_zero}
    \end{equation}
    Using this expression and proceeding analogously to the $r>0$ case, the error $\epsilon_{\mu}^{r=0}$ is bounded by
    \begin{equation}
        \epsilon_{\mu}^{r=0} = \| H_{\rm int}^{r=0}-H_{\rm int,\mu}^{r=0}\|_\eta \leq \eta \sum_{\sigma_1',\sigma_2',\sigma_1,\sigma_2} \left |\Delta\widetilde{G}_{\sigma_1'\sigma_2'\sigma_1 \sigma_2}(\bm{0})\right| \leq 32 \times \eta \times \frac{1}{256 \cdot 2^{\mu}}\times \lambda_{\widetilde G}^{r=0}\,,
    \end{equation}
    where we have used the fact that only $32$ of the $256$ values of $\widetilde{G}^{(0)}_{\sigma_1'\sigma_2'\sigma_1 \sigma_2}(\bm{0})$ are nonzero and that zero coefficients are loaded exactly. Summing $\epsilon_{\mu}^{r>0}$ and $\epsilon_{\mu}^{r=0}$ gives
    \begin{equation}
        \epsilon_\mu \leq \eta \left(36 \lambda_{G}^{r>0} + \frac{1}{8}\lambda_{\widetilde G}^{r=0}\right)2^{-\mu}\,,
    \end{equation}
    and inverting gives the stated result for $\mu$.
\end{proof}

\subsection{Bosonic truncation bounds}
\label{app:boson_truncation_bounds}

In this section, we prove the boson-truncation bounds used in \cref{cor:be_error_dpi}. The original bounds used in Ref.~\cite{Watson:2023oov} employed the energy-based bounds first developed in Ref.~\cite{Jordan:2012xnu}. In this work, we first provide tighter bounds on various Hamiltonian-term expectation values compared to Ref.~\cite{Watson:2023oov}. Second, we use the improved energy-based bounds developed in Ref.~\cite{Yang:2026zpa} to produce tighter boson-truncation bounds, leading to reduced simulation costs.

The original energy-based results in Ref.~\cite{Jordan:2012xnu} bound the probability for a field at a given site to exceed a certain value, assuming all energy is concentrated at that site. Then, the probability that any of the $\mathcal{O}(L^3)$ fields exceed the maximum value is simply taken to be $\mathcal{O}(L^3)$ times the probability for the single site. This bound is inherently loose because it allows the possibility that all of the energy of the system is concentrated simultaneously at every site. The bounds in Ref.~\cite{Yang:2026zpa} improve upon this by taking into account that, if all the energy is at one site, there is no energy left to be distributed at other sites.

First, instead of considering each individual $\pi_I(\bm{x})$, consider the global operator
\begin{equation}
   \pi^{(2)} = \sqrt{\sum_{I,\bm{x}}  \pi_I(\bm{x})^2} \,,
\end{equation}
whose eigenvalues are the two-norm of the eigenvalues of all pion fields. 
The two-norm over all sites bounds the value at any individual site, i.e., bounding $\pi^{(2)}$ bounds all local $\pi_I(\bm{x})$. 
Let $P_\pi$ and $P_\Pi$ be projectors onto configurations in which every $\pi_I(\bm{x})$ and $\Pi_I(\bm{x})$ is between the cutoff $(-\pi_{\rm max},\pi_{\rm max}]$, respectively, and $(-\Pi_{\rm max},\Pi_{\rm max}]$, and let $\overline{P} = 1-P$.
Since $\pi^{(2)} \leq \pi_{\rm max}$ implies that every local field is within the cutoff, the weight of a state outside the cutoff $\epsilon_{{\rm cut},\pi} = \langle \psi|\overline{P}_\pi |\psi\rangle$ is at most the probability that $\pi^{(2)}$ exceeds $\pi_{\rm max}$, and similarly for $\epsilon_{{\rm cut}, \Pi} = \bra{\psi} \overline{P}_\Pi \ket{\psi}$. 
By bounding $\langle \pi^{(2)} \rangle$ and $\langle \Pi^{(2)} \rangle$, it can be shown~\cite{Yang:2026zpa} that the weights $\epsilon_{{\rm cut},\pi}$ and $\epsilon_{{\rm cut}, \Pi}$ can be guaranteed
by choosing
\begin{equation}
    \pi_{\rm max} = \left(\frac{1}{\sqrt{\epsilon_{\rm cut}}} + 1\right) \sqrt{\langle (\pi^{(2)})^2\rangle}\,, \qquad \Pi_{\rm max} = \left(\frac{1}{\sqrt{\epsilon_{\rm cut}}} + 1\right) \sqrt{\langle (\Pi^{(2)})^2 \rangle}\,.
\end{equation}
The next step is to relate these weights to the infidelity of the truncated state $\ket{\psi_{\rm cut}} = P_\Pi P_\pi \ket{\psi}$. Note that since $\ket{\psi_{\rm cut}}$ is obtained from the normalized $\ket{\psi}$ by applying the cutoff projectors, $\norm{\psi_{\rm cut}} \leq 1$. Expanding the projectors gives
\begin{equation}
    \langle \psi | \psi_{\rm cut}\rangle = 1 - \epsilon_{{\rm cut},\pi} - \epsilon_{{\rm cut}, \Pi} + \langle \psi| \overline{P}_\Pi \overline{P}_\pi |\psi \rangle\,,
\end{equation}
and the last term is bounded by the Cauchy-Schwarz inequality, $\langle \psi| \overline{P}_\Pi \overline{P}_\pi |\psi\rangle \leq \| \overline P_\Pi \ket{\psi}\| \|\overline P_\pi \ket{\psi}\| = \sqrt{\epsilon_{{\rm cut},\Pi} \epsilon_{{\rm cut},\pi}}$.
Therefore, 
\begin{equation}
    1-|\langle \psi | \psi_{\rm cut}\rangle| \leq \epsilon_{{\rm cut},\pi} + \epsilon_{{\rm cut}, \Pi} + \sqrt{\epsilon_{{\rm cut},\Pi} \epsilon_{{\rm cut},\pi}}\,,
\end{equation}
and choosing $\epsilon_{{\rm cut},\pi} = \epsilon_{{\rm cut},\Pi} = \epsilon_{\rm cut}/3$ guarantees $1-|\langle \psi | \psi_{\rm cut}\rangle| \leq \epsilon_{\rm cut}$.
This choice corresponds to
\begin{equation}
\label{eq:pi_Pi_max_tight_bound}
    \pi_{\rm max} = \left(\sqrt{\frac{3}{\epsilon_{\rm cut}}} + 1\right) \sqrt{\langle (\pi^{(2)})^2\rangle}\,, \qquad \Pi_{\rm max} = \left(\sqrt{\frac{3}{\epsilon_{\rm cut}}} + 1\right) \sqrt{\langle (\Pi^{(2)})^2 \rangle}\,.
\end{equation}
We now bound $\langle (\pi^{(2)})^2\rangle$ and $\langle ( \Pi^{(2)})^2\rangle$.

\bosonTruncationError* 
\begin{proof}

First, note that $\langle H_{\rm free} \rangle \geq 0$ and $\langle \nabla \pi_I(\bm{x})^2\rangle \geq 0$. To bound the fermionic contact terms, one can use the following bound from Ref.~\cite{Watson:2023oov}
\begin{equation}
\label{eq:boson_bound_fermion_contact}
    \langle H_C \rangle_\eta + \langle H_{C_{I^2}} \rangle_\eta \geq -4\eta\left(2|C| + |C_{I^2}|\right)\,.
\end{equation}
To bound $\langle H_{\rm WT}\rangle_\eta$, we use the result of Ref.~\cite{Watson:2023oov} with a small optimization. In an intermediate step, Ref.~\cite{Watson:2023oov} used the following relation:
\begin{equation}
    -2|\langle \pi_{I_2}(\bm{x})\rangle_\eta|\times|\langle \Pi_{I_3}(\bm{x})\rangle_\eta| \geq -\left(a_L^{-1} \langle \pi_{I_2}(\bm{x})\rangle_\eta^2 + a_L \langle \Pi_{I_3}(\bm{x})\rangle_\eta^2\right)\,.
\end{equation}
This bound, however, is more general, and holds when rescaling of $a_L$ by an arbitrary dimensionless constant $c$, which can be optimized over. Making this replacement in the bound for $\langle H_{\rm WT}\rangle_\eta$ in Ref.~\cite{Watson:2023oov}, combined with using $\langle H_{\rm free} \rangle \geq 0$, $\langle \nabla \pi_I(\bm{x})^2\rangle \geq 0$, and the bounds in \cref{eq:boson_bound_fermion_contact} gives
\begin{align}
\label{eq:H-Dpi-bound-intermediate}
    E +8\eta|C| + 4\eta|C_{I^2}|  \geq  & \left(\frac{a_L^3}{2}- \frac{c a_L}{2f^2_{\pi}}\right)\sum_{\bm{x}, I} \langle \Pi^2_I(\bm{x})\rangle_\eta + \left(\frac{a_L^3m_{\pi}^2}{2} - \frac{1}{2f^2_{\pi} c a_L}\right)\sum_{\bm{x}, I}\langle\pi_I^2 (\bm{x})\rangle_\eta \nonumber\\
    &
    + \frac{g_A}{2f_\pi}\sum_{\bm{x}} \sum_{I,S} \langle F_{I,S}(\bm{x}) \frac{\pi_I(\bm{x})-\pi_I(\bm{x}-\hat{e}_S)}{a_L} \rangle_{\eta}\,,
\end{align}
where 
\begin{align}
&F_{I,S}(\bm{x}) = \sum_{\alpha,\beta,\gamma,\delta} a^\dagger_{\alpha\beta}(\bm{x}) [\tau_I]_{\beta\delta}[\sigma_S]_{\alpha\gamma} a_{\gamma\delta}(\bm{x})\,.
\end{align}

The final step is to bound the axial-vector piece, i.e., the second line in \cref{eq:H-Dpi-bound-intermediate}, in terms of $\sum_{I,\bm{x}} \pi_I(\bm{x})^2$. First, note that, because only $\eta$ entries in a single fermionic occupational basis state in $\ket{\psi_\eta}$ are nonzero, $F_{I,S}(\bm{x})$ is nonzero on $\mathcal{O}(\eta)$ sites. To see this, let $\vec{a}(\bm{x}) = (a_{p\uparrow}, a_{p \downarrow}, a_{n \uparrow}, a_{n \downarrow})^T$, then
\begin{equation}
\begin{split}
    F_{I,S}(\bm{x}) = \vec{a}^\dagger(\bm{x}) (\tau_I \otimes \sigma_S) \vec{a}(\bm{x})\,.
\end{split}
\end{equation}
Here, $\tau_I \otimes \sigma_S$ has eigenvalues $\lambda_k \in \{1,1,-1,-1\}$. Letting $U$ denote the unitary matrix that diagonalizes $\tau_I \otimes \sigma_S$, we define rotated fermionic operators $\vec{c} = U \vec{a}$, and $F_{I,S}(\bm{x})$ becomes
\begin{equation}
    F_{I,S}(\bm{x}) = \vec{a}^\dagger(\bm{x}) U^\dagger \Lambda U \vec{a}(\bm{x}) = \sum_k \lambda_k c_k^\dagger c_k\,.
\end{equation}
Similarly, the onsite number operator becomes
\begin{equation}
    N(\bm{x}) = \vec{a}^\dagger(\bm{x}) \vec{a}(\bm{x}) = \vec{c}^\dagger(\bm{x}) \vec{c}(\bm{x})\,.
\end{equation}

To bound the axial-vector term, it will be useful to bound $\sum_{\bm{x}}\langle F_{I,S}(\bm{x})^2\rangle_\eta$. Let $\ket{\nu_0 \nu_1 \nu_2\nu_3}$ be an occupational basis state associated with the rotated $\vec{c}(\bm{x})$ operators at a single site, i.e., $c_k^\dagger c_k \ket{\nu_0 \nu_1 \nu_2\nu_3} = \nu_k \ket{\nu_0 \nu_1 \nu_2\nu_3}$. Dropping the position indices for brevity, we have
\begin{equation}
    \bra{\nu_0 \nu_1\nu_2 \nu_3} (F^2_{I,S}-2N)\ket{\nu_0 \nu_1 \nu_2\nu_3} = (\nu_0+\nu_1-\nu_2-\nu_3)^2 - 2(\nu_0+\nu_1+\nu_2+\nu_3) \leq 0 \,.
\end{equation}
Because this relation is true for any basis state $\ket{\nu_0 \nu_1\nu_2 \nu_3}$, it is true for superpositions, and we have $F_{I,S}^2(\bm{x}) \preceq 2 N(\bm{x})$, which implies $\sum_{\bm{x}} \langle F_{I,S}^2(\bm{x}) \rangle_{\eta} \leq 2 \eta$.

Now considering the axial-vector term, we have
\begin{align}
  \sum_{\bm{x}} \sum_{I,S} \langle F_{I,S}(\bm{x}) &\frac{\pi_I(\bm{x})-\pi_I(\bm{x}-\hat{e}_S)}{a_L}\rangle_\eta \geq -a_L^{-1} \sum_{I,S} \bigg[\sum_{\bm{x}}|\langle F_{I,S}(\bm{x})\pi_I(\bm{x})\rangle_{\eta}| +\sum_{\bm{x}}|\langle F_{I,S}(\bm{x}+\hat{e}_S)\pi_I(\bm{x})\rangle_{\eta}|\bigg] \nonumber
  \\
  & \geq -a_L^{-1} \sum_{I,S} \bigg[\sum_{\bm{x}}\sqrt{\langle F_{I,S}^2(\bm{x})\rangle_\eta \langle \pi_I(\bm{x})^2\rangle_{\eta}}+\sum_{\bm{x}}\sqrt{\langle F_{I,S}^2(\bm{x}+\hat{e}_S)\rangle_\eta \langle \pi^2_I(\bm{x})\rangle_{\eta} }\bigg] \nonumber
  \\
  &\geq -a_L^{-1} \sum_{I,S} \bigg[\sqrt{\sum_{\bm{x}}\langle F_{I,S}^2(\bm{x})\rangle_\eta} \sqrt{\sum_{\bm{x}}\langle \pi_I(\bm{x})^2\rangle_{\eta}}+\sqrt{\sum_{\bm{x}}\langle F_{I,S}^2(\bm{x}+\hat{e}_S)\rangle_\eta} \sqrt{\sum_{\bm{x}}\langle \pi^2_I(\bm{x})\rangle_{\eta} }\bigg] \nonumber
  \\
  & \geq -6 \sqrt{2\eta} a_L^{-1} \sum_{I} \sqrt{\sum_{\bm{x}}\langle \pi_I(\bm{x})^2\rangle_{\eta}}\,,
\end{align}
where going to the third line we used $\sum_x u_x v_x \leq \sqrt{\sum_x u_x^2} \sqrt{\sum_x v^2_x}$ and going to the last line we used $\sqrt{\sum_{\bm{x}} \langle F_{I,S}^2(\bm{x}) \rangle_{\eta}} \leq \sqrt{2 \eta}$. To remove the square root, we use
\begin{equation}
    \sum_{I} \sqrt{ \sum_{\bm{x}} \langle \pi_I(\bm{x})^2\rangle_{\eta}} = \sum_{I} \sqrt{ \xi\sum_{\bm{x}}\langle \pi_I(\bm{x})^2\rangle_{\eta}/\xi} \leq \sum_{I} \frac{1}{2}\left(\xi + \sum_{\bm{x}}\frac{\langle \pi_I^2(\bm{x})\rangle_\eta }{\xi}\right)\,,
\end{equation}
where $\xi$ is a dimensionless constant to be optimized over. This implies 
\begin{align}
  \sum_{\bm{x}} \sum_{I,S} \langle F_{I,S}(\bm{x}) &\frac{\pi_I(\bm{x}+\hat{e}_S)-\pi_I(\bm{x})}{a_L}\rangle_\eta \geq -3 \sqrt{2\eta} a_L^{-1} \left(3\xi + \frac{1}{\xi}\sum_{I,\bm{x}}\langle\pi^2_I(\bm{x})\rangle_\eta\right)\,.
\end{align}

Putting everything together gives
\begin{align}
     E +8\eta |C| + 4\eta |C_{I^2}| &\geq  B\sum_{\bm{x}} \sum_{I} \langle \Pi^2_I(\bm{x})\rangle_\eta + A\sum_{\bm{x}} \sum_{I} \langle\pi_I^2 (\bm{x})\rangle_\eta - \frac{9g_A}{\sqrt{2}f_\pi a_L} \xi \sqrt{\eta}\,,
\end{align}
where $A$ and $B$ are defined in \cref{eq:A-def,eq:B-def}, respectively. Note that $c$ and $\xi$ must be chosen such that $A,B>0$. Noting that $\langle \Pi_I^2(\bm{x})\rangle \geq 0$, it can be dropped from the right-hand side and  $\langle \sum_{I,\bm{x}}\pi^2_I(\bm{x})\rangle$ can be bounded. One can proceeding similarly for $\langle \sum_{I,\bm{x}}\Pi^2_I(\bm{x})\rangle$. Then,
\begin{align}
    \sum_{\bm{x}} \sum_{I} \langle \pi_I^2 (\bm{x})\rangle_\eta \leq \frac{1}{A}\left[E +8\eta |C| + 4\eta |C_{I^2}| + \frac{9 g_A}{\sqrt{2}f_\pi a_L}\xi \sqrt{\eta}\right]\,,
\end{align}
and
\begin{align}
    \sum_{\bm{x}} \sum_{I} \langle \Pi_I^2 (\bm{x})\rangle_\eta \leq \frac{1}{B}\left[E +8\eta |C| + 4\eta |C_{I^2}| + \frac{9 g_A}{\sqrt{2}f_\pi a_L} \xi \sqrt{\eta}\right]\,.
\end{align}
Plugging these bounds into \cref{eq:pi_Pi_max_tight_bound} gives the stated result. 
\end{proof}

The cutoffs $\pi_{\rm max}$ and $\Pi_{\rm max}$ affect the algorithmic cost in two ways.
The number of qubits per boson register, $n_b$, depends on them, but only logarithmically.
The scale factor of the block encoding, however, depends on them polynomially, and so directly sets the number of walk-operator queries and hence the total simulation cost.
It is therefore beneficial to further tighten these bounds.

A dominant contribution to the bounds in \cref{eq:pi_Pi_max_tight_bound}, in particular, comes from the energy $E$, which must upper bound $\langle H_{D\pi}\rangle_\eta$ and therefore includes the pion vacuum energy, and grows linearly with the lattice volume. This is largely an artifact of the bounding procedure, in which all non-negative terms of the Hamiltonian are bounded from below by zero. Ref.~\cite{Yang:2026zpa} showed how to remove most of this contribution in purely bosonic theories. Writing $E = E_0 + \Delta E$, where $E_0$ is the ground-state energy and $\Delta E$ the energy above the vacuum, one introduces a modified Hamiltonian $H' = H - \vartheta K$, where $K$ is the term being bounded and $0<\vartheta\le1$. Bounding $\langle H'\rangle$ from below by its ground-state energy $E_0'$, rather than by zero, gives $\langle K\rangle \le \big[\Delta E + (E_0 - E_0')\big]/\eta$. The difference $E_0 - E_0'$ can be bounded by a ground-state expectation value of $H'$ computed with Euclidean Monte Carlo. For $\phi^4$ theory in $1+1$ dimensions and U(1) gauge theory in $2+1$ dimensions, $E_0 - E_0'$ was found to be much smaller than $E_0$ and only weakly volume dependent, so that the bounds are controlled by the physical energy $\Delta E$ rather than by the vacuum energy. This approach has not yet been applied to relativistic bosons coupled to nonrelativistic fermions, as in the present theory. Nonetheless, the results of Ref.~\cite{Yang:2026zpa} suggest that the extensive vacuum contribution to $E$ is an artifact of the bounding procedure rather than a genuine requirement. For the purposes of our cost analysis, we therefore take $E$ to be the nonrelativistic energy of the nucleus, measured relative to the pion vacuum. Making this argument rigorous for the coupled pion–nucleon system, which would require Monte-Carlo calculations of the modified Hamiltonian with nucleons present, is left to future work.

\subsection{Error propagation for time evolution, phase estimation, and eigenstate filtering}
\label{app:error_prop}
In this section, we give proofs for the error propagation lemmas for time evolution, eigenstate filtering, and phase estimation stated in \cref{sec:error_analysis}.

\simError* 
\begin{proof}
Using the triangle inequality,
\begin{equation}
\begin{split}
    \epsilon_{\rm sim} &= \|e^{-i tH}\ket{\psi} - \widetilde p_d(H_\epsilon / \lambda)\ket{\psi_{\rm cut}}\|
    \\
    &\leq \|e^{-i tH}(\ket{\psi}-\ket{\psi_{\rm cut}})\| + \|(e^{-i tH} - e^{-i tH_\epsilon})\ket{\psi_{\rm cut}}\| + \|(e^{-i tH_\epsilon} - \widetilde p_d(H_\epsilon / \lambda))\ket{\psi_{\rm cut}}\|
    \\
    &\leq  \|\ket{\psi}-\ket{\psi_{\rm cut}}\| + \|e^{-i tH} - e^{-i tH_\epsilon}\|_\eta + \|e^{-i tH_\epsilon} - \widetilde p_d(H_\epsilon/\lambda)\|_\eta\,.
\end{split}
\end{equation}
The state truncation error satisfies $\|\ket{\psi}-\ket{\psi_{\rm cut}}\| \leq \sqrt{2\big(1-|\langle \psi|\psi_{\rm cut}\rangle|\big)} \leq \sqrt{2\epsilon_{\rm cut}}$. 
The block-encoding error is bounded by
\begin{align}
    \|e^{-i tH} - e^{-i tH_\epsilon}\|_\eta \leq t\|H- 
    H_\epsilon\|_\eta = t \epsilon_{\rm BE}\,.
\end{align}
For the polynomial error, the definition of $\epsilon_d$ implies $|p_d(x)| \leq 1+\epsilon_d$ for $x\in[-1,1]$, so the rescaled polynomial $\widetilde p_d = p_d/(1+\epsilon_d)$ is bounded by one in magnitude and can be implemented with GQSP. The rescaling at most doubles the approximation error since
\begin{equation}
    \big|e^{-i\lambda t x} - \widetilde p_d(x)\big| = \frac{1}{1+\epsilon_d}\big| e^{-i \lambda t x} - p_d(x) + \epsilon_d e^{-i \lambda t x} \big| \leq \frac{2\epsilon_d}{1+\epsilon_d}
    \leq 2\epsilon_d\,.
\end{equation}
for $x \in [-1,1]$. Since $\|H_\epsilon\|_\eta\leq\lambda$, the spectrum of $H_\epsilon/\lambda$ in the $\eta$-nucleon sector lies in $[-1,1]$, and therefore $\|e^{-i tH_\epsilon} - \widetilde p_d(H_\epsilon/\lambda)\|_\eta \leq 2\epsilon_d$. Summing the three terms gives the stated bound. Note that this bound does not include the error from evolving with the truncated rather than the untruncated Hamiltonian.
\end{proof}

\filtError*
\begin{proof}
First, consider that the block-encoding error $\epsilon_{\rm BE}$ shifts the eigenvalues of the encoded Hamiltonian $H_\epsilon$ relative to $H$. In the $\eta$ particle sector, because energy shifts are bounded by $|E_k - E_{\epsilon,k} | \leq \|H - H_\epsilon\|_\eta$, we know that $E_{\epsilon,0} \leq E_0 + \|H - H_\epsilon\|_\eta$ and $E_{\epsilon,1} \geq E_1 - \|H - H_\epsilon\|_\eta$. Therefore, using the reduced gap
\begin{equation}
\label{eq:modified_gap}
     \widetilde{\Delta} = \Delta - 2\,\epsilon_{\rm BE}\,,
\end{equation}
which is positive since $\epsilon_{\rm BE} < \Delta/2$, all eigenvalues of $H_\epsilon$ in the $\eta$-nucleon sector lie outside the interval $(\mufilt - \widetilde\Delta/2,\, \mufilt + \widetilde\Delta/2)$, with only $E_{\epsilon,0}$ below $\mufilt$. In particular, within the $\eta$-nucleon sector of the truncated Hilbert space, $P_{<\mufilt}(H/\lambda) = \ket{E_0}\!\bra{E_0}$ and $P_{<\mufilt}(H_\epsilon/\lambda) = \ket{E_{\epsilon,0}}\!\bra{E_{\epsilon,0}}$.

The error $\epsilon_{\rm fil}$ can be bounded using the triangle inequality
\begin{equation}
\label{eq:filt-error-derivation}
\begin{split}
    \epsilon_{\rm fil} &= \|P_{<\mufilt}(H/\lambda)\sket{\psi} - \widetilde P_{<\mufilt}(H_\epsilon/\lambda)\ket{\psi_{\rm cut}}\|
    \\
    &\leq \|P_{<\mufilt}(H/\lambda)(\ket{\psi}-\ket{\psi_{\rm cut}})\| + \|(P_{<\mufilt}(H/\lambda) - \widetilde P_{<\mufilt
    }(H_\epsilon/\lambda))\ket{\psi_{\rm cut}}\|
    \\
    &\leq  \|\ket{\psi}-\ket{\psi_{\rm cut}}\| + \|P_{<\mufilt}(H_\epsilon/\lambda)- \widetilde{P}_{< \mufilt
    }(H_\epsilon/\lambda)\|_\eta + \|P_{< \mufilt}(H/\lambda) - P_{<\mufilt}(H_\epsilon/\lambda)\|_\eta \,,
\end{split}
\end{equation}
where, going to the last line, the inequalities $\|P_{<\mufilt}\| \leq 1$ and $\|\ket{\psi_{\rm cut}}\| \leq 1$ are invoked. The first term in the last line of \cref{eq:filt-error-derivation} is the state truncation error which satisfies $\|\ket{\psi}-\ket{\psi_{\rm cut}}\| \leq \sqrt{2\epsilon_{\rm cut}}$. 
The second term is $\epsilon_{\rm poly}$ by definition, and since $\widetilde P_{<\mufilt} = (1+p)/2$, where $p$ approximates $-\mathrm{sgn}$ to error $\epsilon_{\rm sgn}$ outside the excluded window, and every $\eta$-sector eigenvalue of $H_\epsilon$ lies outside that window, the difference $P_{<\mufilt}(H_\epsilon/\lambda) - \widetilde P_{<\mufilt}(H_\epsilon/\lambda)$ is diagonal in the eigenbasis of $H_\epsilon$ and its norm is the largest magnitude of the diagonal entries, which are bounded by $\epsilon_{\rm sgn}/2$, giving 
$\epsilon_{\rm poly} \leq \epsilon_{\rm sgn}/2$.
Finally, the third term is the error between the projector onto the ground state of $H$ and the perturbed $H_{\epsilon}$. As shown in \cref{lemma:dk_bound} in App.~\ref{app:dk_bound}, using the Davis-Kahan sine theorem~\cite{davis_kahan}, this latter error can be bounded by $\epsilon_{\rm BE} / (\Delta-\epsilon_{\rm BE})$. Putting everything together completes the proof.
\end{proof}

\qpeErrorWalkOp*
\begin{proof}
    Let $\hat \phi$ be the measured phase and $\hat E = \lambda \cos \hat \phi$ the energy estimate, which is obtained from $\hat \phi$ by exact classical post-processing.
    The error in the measured energy from the untruncated energy $E_n^{(\infty)}$ is decomposed as
    \begin{equation}
        \hat E - E_n^{(\infty)} = (\hat E - E_{\epsilon,n}) + (E_{\epsilon,n}-E_{n}) + (E_{n}-E_n^{(\infty)})\,.  
    \end{equation}
    The first term is the error in estimating the eigenphase $\phi_{\epsilon,n} = \arccos(E_{\epsilon,n}/\lambda)$ of the approximate walk operator.
    Since $|\cos(a) -\cos(b)| \leq |a-b|$, it satisfies $|\hat E - E_{\epsilon,n}| \leq \lambda |\hat \phi - \phi_{\epsilon,n}|$.
    Following Ref.~\cite{Babbush:2018ywg}, the phase error $\hat \phi - \phi_{\epsilon,n}$ consists of an unbiased spread with root-mean-square value $\epsilon_{\rm PEA}$ and a systematic shift of at most $\pi \epsilon_{\rm PEA}^{\rm QFT}$ from the approximate QFT.
    The second term in the error is a systematic shift from the block-encoding error.
    By Weyl's inequality in the $\eta$-nucleon sector, $|E_{\epsilon,n}-E_{n}| \leq \epsilon_{\rm BE}$.
    Unlike in Ref.~\cite{Babbush:2018ywg}, we bound this shift directly in the energy and do not convert it to a shift in the phase, which avoids a factor from the derivative of the arccosine. 
    The third term is a systematic shift from the truncation and digitization of the boson fields, and, as discussed in \cref{ssec:phase_estimation_error_main_text}, is assumed to be bounded as $|E_{n}-E_n^{(\infty)}|\leq \delta_{\rm cut}$. 
    To first order in the phase error, all systematic shifts add linearly and combine with the unbiased spread in quadrature, giving the stated result.
\end{proof}

\begin{lemma}
\label{lemma:overlap_truncation}
    Let $\ket{\psi}$ be a normalized state of the untruncated theory and $\ket{\psi_{\rm cut}}$ the associated state with truncated bosonic fields, satisfying $1-|\langle\psi|\psi_{\rm cut}\rangle|\leq \epsilon_{\rm cut}$, and let $\ket{\bar \psi_{\rm cut}} = \ket{\psi_{\rm cut}}/\|\ket{\psi_{\rm cut}}\|$. Then the trace distance between $\ket{\bar \psi_{\rm cut}}$ and $\ket{\psi}$ satisfies
    \begin{equation}
        \sqrt{1-|\langle \psi | \bar \psi_{\rm cut}\rangle|^2} \leq \sqrt{2\epsilon_{\rm cut}}\,.
    \end{equation}
    Consequently, for any normalized state $\ket{\varphi}$, 
    \begin{equation}
        \left| |\langle \varphi | \bar \psi_{\rm cut}\rangle|^2 - |\langle \varphi | \psi \rangle|^2  \right| \leq \sqrt{2\epsilon_{\rm cut}}\,.
    \end{equation}
    In particular, if $|\langle \varphi | \psi\rangle| \geq \gamma > 0$, then $|\langle \varphi | \bar \psi_{\rm cut}\rangle|^2 \geq \gamma^2 - \sqrt{2\epsilon_{\rm cut}}$.
\end{lemma}
\begin{proof}
    The quantities $|\langle \varphi | \bar \psi_{\rm cut}\rangle|^2$ and $|\langle \varphi | \psi\rangle|^2$ are the probabilities of finding the normalized states $\ket{\bar \psi_{\rm cut}}$ and $\ket{\psi}$ in the same state $\ket{\varphi}$, and therefore differ by at most the trace distance between $
    \ket{\bar \psi_{\rm cut}}$ and $\ket{\psi}$,
    \begin{align}
    \sqrt{1-|\langle \psi|\bar \psi_{\rm cut}\rangle|^2} \leq \sqrt{1-|\langle \psi|\psi_{\rm cut}\rangle|^2}
    \leq \sqrt{1-(1-\epsilon_{\rm cut})^2} \leq \sqrt{2\epsilon_{\rm cut}}\,,
    \end{align}
    where we have used $\norm{\ket{\psi_{\rm cut}}} \leq 1$ and $1-|\langle\psi|\psi_{\rm cut}\rangle|\leq \epsilon_{\rm cut}$.
\end{proof}

\begin{corollary}
\label{corollary:success_prob_truncation}
    Let $\ket{\psi}$, $\ket{\bar \psi_{\rm cut}}$, and $\epsilon_{\rm cut}$ be as in \cref{lemma:overlap_truncation}, and let $\sket{E_{n}}$ be an eigenstate of $H$ in the $\eta$-nucleon sector whose eigenvalue is nondegenerate and separated from the rest of the spectrum in that sector by a gap $\Delta > \epsilon_{\rm BE}$, where $\epsilon_{\rm BE} = \|H - H_\epsilon\|_\eta$, and $H_\epsilon$ is the approximately block-encoded Hamiltonian of \cref{lemma:sim_error}, with $\sket{E_{\epsilon,n}}$ its corresponding eigenstate in the $\eta$-nucleon sector. If $|\langle E_{n} | \psi \rangle| \geq \gamma > \frac{\epsilon_{\rm BE}}{\Delta - \epsilon_{\rm BE}}$, then phase estimation of the walk operator $W_{H_\epsilon}$ on an input state $\ket{\bar \psi_{\rm cut}}$ returns an outcome associated with $E_{\epsilon,n}$ with probability at least
    \begin{equation}
        \left(\gamma - \frac{\epsilon_{\rm BE}}{\Delta - \epsilon_{\rm BE}}\right)^2 - \sqrt{2\epsilon_{\rm cut}}\,,
    \end{equation}
    up to the finite resolution of phase estimation.
\end{corollary}

\begin{proof}
    An outcome associated with $E_{\epsilon,n}$ is obtained with probability $|\langle E_{\epsilon,n}|\bar \psi_{\rm cut}\rangle|^2$.
    By \cref{lemma:dk_bound} below, $|\langle E_{\epsilon,n}|\psi\rangle| \geq \gamma - \epsilon_{\rm BE}/(\Delta-\epsilon_{\rm BE})$, and the result follows from \cref{lemma:overlap_truncation} with $\ket{\varphi}=\sket{E_{\epsilon,n}}$.
\end{proof}

\begin{remark}
\label{remark:overlap_untruncated}
    In practice, it is possible that only the overlap of $\ket{\psi}$ with an eigenstate $\ket{E_n^{(\infty)}}$ of the untruncated Hamiltonian $H^{(\infty)}$ is known, and not with the corresponding eigenstate $\ket{E_{n}}$ of the truncated, digitized Hamiltonian $H$.
    Relating the two overlaps requires the distance between the eigenstates, which the analysis of this work does not bound.
    As discussed in \cref{ssec:boson_error_alloc}, we assume the infidelity between these two states to be $\mathcal{O}(\epsilon_{\rm cut})$, in which case the success probability is reduced by a further $\mathcal{O}(\sqrt{\epsilon_{\rm cut}})$. 
\end{remark}

\subsection{Bounding the difference between ground-state projectors}
\label{app:dk_bound}

In this section, we use the Davis-Kahan sine theorem to bound the norm difference of the projector onto the ground state of the exact Hamiltonian $H$ and the approximate block-encoded Hamiltonian $H_\epsilon$, which is used in \cref{lemma:error_filtering}.

\begin{lemma}
\label{lemma:dk_bound}
    Let $\ket{E_k}$ and $\sket{E_{\epsilon,k}}$ denote the $k$th eigenstates within the $\eta$-particle sector of particle number conserving Hamiltonians $H$ and $H_\epsilon$, respectively, and let $0 < \Delta \leq E_1 - E_0$ be a lower bound on the $H$ gap. Let $\ket{E_0}\!\bra{E_0}$ and $\ket{E_{\epsilon,0}}\!\bra{E_{\epsilon,0}}$ be projectors onto the ground states of $H$ and $H_\epsilon$, respectively. Then, to guarantee $\|\ket{E_0}\!\bra{E_0} - \ket{E_{\epsilon,0}}\!\bra{E_{\epsilon,0}}\|_\eta \leq \epsilon_{\rm DK}$ or $0<\epsilon_{\rm DK}<1$, it is sufficient to choose
    \begin{equation}
        \|H - H_{\epsilon}\|_\eta \leq \frac{\epsilon_{\rm DK} \Delta}{1+\epsilon_{\rm DK}}\,.
    \end{equation}
\end{lemma}
\begin{proof}

Assume $\|H - H_{\epsilon}\|_\eta  \leq \epsilon_{\rm DK} \Delta/(1+\epsilon_{\rm DK})$. Because $\epsilon_{\rm DK} /(1+\epsilon_{\rm DK})<1$ for $\epsilon_{\rm DK}>0$, this gives $\|H - H_{\epsilon}\|_\eta < \Delta$, and so all denominators below are positive.

By writing $\sket{E_{\epsilon,0}} = \cos \theta \ket{E_0} + \sin \theta \ket{E_0^{\perp}}$, the difference between the projectors is
\begin{equation}
    \ket{E_0}\!\bra{E_0} - \ket{E_{\epsilon,0}}\!\bra{E_{\epsilon,0}} = \begin{pmatrix}
        \sin^2\theta & -\cos\theta \sin\theta
        \\
        -\cos\theta \sin\theta & -\sin^2\theta
    \end{pmatrix}\,.
\end{equation}
This matrix has eigenvalues $\pm \sin \theta$, and so its spectral norm is $|\sin \theta|$. Without loss of generality, we assume $\theta \in [0, \pi/2]$ and so $\sin \theta \geq 0$.

Next, because $\sket{E_0}$ and $\sket{E_{\epsilon,0}}$ have definite particle number, the fermionic seminorm is also equal to $\sin \theta$. This can be seen by noting that, if $\Pi_\eta$ is a projector onto the $\eta$-particle subspace, then
\begin{equation}
    \left\| \ket{E_0}\!\bra{E_0} - \ket{E_{\epsilon,0}}\!\bra{E_{\epsilon,0}} \right \|_\eta = \left\| \Pi_\eta (\ket{E_0}\!\bra{E_0} - \ket{E_{\epsilon,0}}\!\bra{E_{\epsilon,0}}) \Pi_\eta \right \| = \left\| \ket{E_0}\!\bra{E_0} - \ket{E_{\epsilon,0}}\!\bra{E_{\epsilon,0}} \right \| = \sin \theta\,.
\end{equation}

To bound $\sin \theta$, we use the Davis-Kahan sine theorem (applied to the restrictions of $H$ and $H_\epsilon$ to the $\eta$-particle sector), which states that the sine of the angle between the two ground states $\sket{E_0}$ and $\sket{E_{\epsilon,0}}$ (in the $\eta$-particle sector) is bounded by~\cite{davis_kahan, Bhatia:1997}
\begin{equation}
    \left\|\ket{E_0}\!\bra{E_0} - \ket{E_{\epsilon,0}}\!\bra{E_{\epsilon,0}}\right \|_\eta = \sin\theta \leq \frac{\|H - H_{\epsilon}\|_\eta}{E_{\epsilon,1} - E_0}\,.
\end{equation}
To bound the denominator in terms of known quantities, we note that eigenvalues of $H_\epsilon$ differ from $H$ by at most $|E_{\epsilon,k} - E_k| \leq \|H-H_{\epsilon}\|_\eta$. This gives the bound $E_{\epsilon,1} \geq E_1 - \|H-H_{\epsilon}\|_\eta$, and, writing $\Delta \leq E_1 - E_0$ as a bound on the gap, gives $E_{\epsilon,1} - E_0 \geq \Delta - \|H-H_{\epsilon}\|_\eta$, so that
\begin{equation}
    \sin\theta \leq \frac{\|H - H_{\epsilon}\|_\eta}{E_1 - E_0 - \|H - H_{\epsilon}\|_\eta} \leq \frac{\|H - H_{\epsilon}\|_\eta}{\Delta - \|H - H_{\epsilon}\|_\eta}\,.
\end{equation}
In order for $\|\ket{E_0}\!\bra{E_0} - \ket{E_{\epsilon,0}}\!\bra{E_{\epsilon,0}}\|_\eta =\sin \theta \leq \epsilon_{\rm DK}$, one needs to guarantee $\|H - H_{\epsilon}\|_\eta /(\Delta - \|H - H_{\epsilon}\|_\eta) \leq \epsilon_{\rm DK}$; inverting this for $\|H - H_{\epsilon}\|_\eta$ gives the stated result.

\end{proof}

\subsection{Bounding error in polynomial approximations to filter functions}
\label{app:filtering_error_bound}
In this section, we prove the error bound in \cref{thm:cost_filt_qsvt} in the main text for the finite-degree polynomial approximation to the projection operator. The proof proceeds in two steps. First, we bound the polynomial approximation error. Second, we apply this bound to the function constructed using the QSVT. As in \cref{thm:cost_filt_qsvt}, $H$ denotes the Hermitian operator exactly block encoded by $U_H$; the relation to the target Hamiltonian, including block-encoding errors, is treated in \cref{lemma:error_filtering}.

Recall that to implement the filter, we approximate the sign function by a polynomial. Since $\text{sgn}(x)$ is discontinuous at $x=0$, a polynomial can approximate it accurately only outside an interval $(-\kappa/2,\kappa/2)$ around the discontinuity. In eigenstate filtering, $x$ is an eigenvalue of the shifted and rescaled Hamiltonian $(H-\mufilt\unit)/(\lambda+|\mufilt|)$ (see \cref{thm:cost_filt_qsvt}), and the interval $(-\kappa/2,\kappa/2)$
contains no eigenvalues. Following Ref.~\cite{Low:2017oyf}, we first replace $\text{sgn}(x)$ by the smooth function $\text{erf}(kx)$, whose steepness $k$ is chosen such that $|\text{erf}(kx)-\text{sgn}(x)|\leq\epsilon_{\rm targ}/2$ for $\kappa/2\leq|x|\leq1$; we then approximate $\text{erf}(kx)$ by a polynomial.

\begin{lemma}[Polynomial approximation to the sign function]
\label{lemma:poly_approx_sign}
    Let $\kappa\in(0,2]$ and $\epsilon_{\rm targ}\in(0,0.1]$, and define $k=\frac{\sqrt{2}}{\kappa}\log^{1/2}\big(\frac{8}{\pi\epsilon_{\rm targ}^2}\big)$. For odd $n$, let $p_{{\rm sgn},\kappa,n}\coloneqq p_{{\rm erf},k,n}$, where $p_{{\rm erf},k,n}(x)$ is the odd polynomial of degree $n$ approximating $\text{erf}(kx)$ given in Corollary~4 of Ref.~\cite{Low:2017oyf}. Then to guarantee 
    \begin{equation}
        \epsilon_{{\rm sgn},\kappa, n} = \max_{x \in[-1,-\kappa/2]\cup [\kappa/2, 1] }|p_{{\rm sgn}, \kappa, n}(x)-\text{sgn}(x)| \leq \epsilon_{\rm targ}\,,
    \end{equation}
    it is sufficient to choose $n$ as the smallest odd integer satisfying
    \begin{equation}
        n \geq 1+2 \left \lceil \left( 2 \left\lceil \frac{e^2}{\kappa^2} \log \left(\frac{8}{\pi \epsilon_{\rm targ}^2}\right) \right \rceil \cdot \log\left(\frac{32k}{\sqrt{\pi}n\epsilon_{\rm targ}}\right) \right)^{1/2} \right \rceil \,.
    \end{equation}
    Moreover, $|p_{{\rm sgn},\kappa,n}(x)| \leq 1 + \epsilon_{\rm targ}/2$ for all $x \in [-1,1]$.
\end{lemma}
\begin{proof}
    By Lemma~10 of Ref.~\cite{Low:2017oyf}, $|\text{erf}(kx)-\text{sgn}(x)|\leq\epsilon_1$ for $|x|\geq\kappa/2$, where $\epsilon_1$ is defined implicitly through $k = \frac{\sqrt{2}}{\kappa} \log^{1/2}(\frac{2}{\pi \epsilon_{1}^2})$. By the triangle inequality, the polynomial $p_{{\rm sgn},\kappa,n}(x)=p_{{\rm erf},k,n}(x)$ therefore satisfies
    \begin{equation}
    \label{eq:err_shifted_sign}
        \epsilon_{{\rm sgn},\kappa, n} = \max_{x \in[-1,-\kappa/2]\cup [\kappa/2, 1] }|p_{{\rm sgn}, \kappa, n}(x)-\text{sgn}(x)| \leq \epsilon_{{\rm erf},k,n} + \epsilon_1\,,
    \end{equation}
    and, using Corollary 4 of Ref.~\cite{Low:2017oyf}, the error $\epsilon_{{\rm erf},k, n}$ is the error in approximating the centered error function with a degree-$n$ polynomial on the whole interval $[-1,1]$, which is bounded in terms of the error for approximating the Gaussian function $e^{-(k x)^2}$ as
    \begin{equation}
    \label{eq:err_unshifted_erf}
        \epsilon_{{\rm erf},k, n} \leq \frac{4k}{\sqrt{\pi}n} \epsilon_{{\rm gauss}, k, n-1}\,.
    \end{equation}
    The error in approximating the Gaussian function can be written in terms of error in approximating the exponential function $e^{-\beta(x+1)}$ as
    \begin{equation}
    \label{eq:err_gauss}
        \epsilon_{{\rm gauss}, k, n-1} = \epsilon_{{\rm exp}, k^2/2, (n-1)/2}\,.
    \end{equation}
    with Corollary 3 of Ref.~\cite{Low:2017oyf}.
    This implies
    \begin{equation}
        \epsilon_{{\rm sgn},\kappa, n} \leq \frac{4k}{\sqrt{\pi}n}\epsilon_{{\rm exp}, k^2/2, (n-1)/2} + \epsilon_1\,.
    \end{equation}
    Using Lemma 14 of the same reference, the error $\epsilon_{{\rm exp}, k^2/2, (n-1)/2}$ is bounded by $\epsilon$ for $\epsilon\in(0,1/2]$ if one chooses 
    \begin{equation}
    \label{eq:n_exp_beta}
        n= 1+2\left \lceil \sqrt{\left( 2 \left \lceil \max\left\{\frac{e^2k^2}{2}, \log(2\epsilon^{-1}) \right\} \right \rceil \cdot \log\left( 4 \epsilon^{-1} \right) \right)} \,\right \rceil \,,
    \end{equation}
    and the error is bounded by 
    \begin{equation}
        \epsilon_{{\rm sgn}, \kappa, n} \leq \frac{4k}{\sqrt{\pi}n}\epsilon + \epsilon_1\,.
    \end{equation}
    
    To bound this expression by $\epsilon_{\rm targ}$, one can assign half the error to each term, and choose
    \begin{equation}
    	\frac{4k}{\sqrt{\pi}n} \epsilon = \frac{\epsilon_{\rm targ}}{2}\,, \qquad \epsilon_1 = \frac{\epsilon_{\rm targ}}{2}\,.
    \end{equation}
    This implies $k = \frac{\sqrt{2}}{\kappa} \log^{1/2} \left(\frac{8}{\pi \epsilon_{\rm targ}^2}\right)$ and $\epsilon = \frac{\sqrt{\pi}n}{8k} \epsilon_{\rm targ}$.
    Moreover, since $\epsilon_{{\rm erf},k,n} \leq \epsilon_{\rm targ}/2$ holds on all of $[-1,1]$ and $|\text{erf}(kx)| \leq 1$, it follows that $|p_{{\rm sgn},\kappa,n}(x)| \leq 1 + \epsilon_{\rm targ}/2$ for all $x \in [-1,1]$.
    
    We now focus on the max function in the expression for $n$ in \cref{eq:n_exp_beta}. Because the second argument $\log (16 k / (\sqrt{\pi} \, n \epsilon_{\rm targ}))$ decreases with $n$, it can be set to $n=1$. In fact, we will show that with $n=1$, the max evaluates to the first argument for all parameter regimes considered in this Lemma. In particular, setting $n=1$, the max evaluates to the first term when
    \begin{equation}
    \begin{split}
        \frac{e^2}{\kappa^2} \log \left(\frac{8}{\pi \epsilon_{\rm targ}^2}\right) &\geq \log\left(\frac{16\sqrt{2} }{\sqrt{\pi}\,\kappa\,\epsilon_{\rm targ}}\right) + \frac{1}{2} \log \log \left(\frac{8}{\pi \epsilon_{\rm targ}^2}\right)\,.
    \end{split}
    \end{equation}
    Recall that $\kappa$ is the gap $\Delta$ divided by the scale factor $\lambda + |\mufilt|$ of the shifted block encoding (see \cref{thm:cost_filt_qsvt}), and is typically $\kappa \ll 1$. Note also that the left-hand side grows more quickly as $\epsilon_{\rm targ}$ approaches zero. For $\epsilon_{\rm targ} \leq 0.1$, the above inequality is satisfied for all $\kappa\leq2$.
    
    The bound for $n$ is therefore that $n$ is the smallest odd integer satisfying
    \begin{equation}
        n\geq  1+ 2 \left \lceil \sqrt{ 2 \left\lceil \frac{e^2}{\kappa^2} \log \left(\frac{8}{\pi \epsilon_{\rm targ}^2}\right) \right \rceil \cdot \log\left(\frac{32k}{\sqrt{\pi}n\epsilon_{\rm targ}}\right) } \right \rceil \,,
    \end{equation}
    where, again, $k=\frac{\sqrt{2}}{\kappa} \log^{1/2} \left(\frac{8}{\pi \epsilon_{\rm targ}^2}\right)$, giving the stated bound. This relation can be solved for $n$ iteratively. This $n$ satisfies $n\leq 4k/(\sqrt{\pi}\epsilon_{\rm targ})$, i.e., $\epsilon\leq1/2$, as required by Lemma 14 of \cite{Low:2017oyf}.    
\end{proof}

\costFilterQSVT* 
\begin{proof}
    We construct the filter using methods from Ref.~\cite{Lin:2020zni} (Lemma 6), which proceeds in several steps. First, one constructs the block encoding $U_H$ with scale factor $\lambda$. Then one uses LCU to construct a block encoding of $H-\mufilt \unit$ with scale factor $\lambda + |\mufilt|$, which uses one additional ancilla and a single controlled call to $U_H$. This shifted block encoding is then fed into a QSVT circuit to construct a degree-$d$ polynomial approximation to the centered sign function $-\text{sgn}(x)$ with an effective gap $\Delta / (\lambda+|\mufilt|)$. This step uses one more ancilla, $d$ calls to $U_{H-\mufilt}$, and $d+1$ projector-controlled phase rotations, each consisting of a single-qubit rotation between two multi-controlled NOT gates controlled on the block-encoding ancillas acting on the signal qubit. The final step is to use LCU to shift the sign function which has values on $[-1,1]$ to the projector on $[0, 1]$, which uses a single additional ancilla and a controlled implementation of the QSVT circuit. The controlled QSVT circuit for odd polynomials only requires controlling one of the block-encoding circuits for $U_{H-\mufilt}$~\cite{Gilyen:2018khw}. The controlled phase rotations contribute a negligible cost relative to $U_H$.

    Let $p\equiv p_{{\rm sgn},\kappa,d}$ be the polynomial of \cref{lemma:poly_approx_sign} with $\kappa=\Delta/(\lambda+|\mufilt|)$ and $\epsilon_{\rm targ}=\gamma\epsilon$, which gives the stated $d$ and $k$. Since QSVT requires a polynomial bounded by 1 on $[-1,1]$~\cite[Corollary~18]{Gilyen:2018khw}, whereas \cref{lemma:poly_approx_sign} only guarantees $|p(x)|\leq1+\gamma\epsilon/2$, we implement $q(x)=-p(x)/(1+\gamma\epsilon/2)$, and the circuit block encodes $\widetilde P_{<\mufilt}=\big(\unit+q(A)\big)/2$ with $A=(H-\mufilt\unit)/(\lambda+|\mufilt|)$. The ground-state eigenvalue of $A$ lies in $[-1,-\kappa/2]$ and all others lie in $[\kappa/2,1]$. By \cref{lemma:poly_approx_sign}, $\widetilde P_{<\mufilt}$ therefore multiplies the ground-state component of $\ket{\psi_{\rm ini}}$ by a factor of at least $1-3\gamma\epsilon/4$, and every other eigencomponent by a factor of at most $3\gamma\epsilon/4$. Hence, the success probability is at least $\gamma^2(1-3\gamma\epsilon/4)^2$. The infidelity of the post-selected state is at most half the squared ratio $r^2$ of the norms of its unwanted and wanted components, where $r\leq\frac{3\gamma\epsilon\sqrt{1-\gamma^2}}{4\gamma(1-3\gamma\epsilon/4)}\leq0.82\,\epsilon$ for $\gamma\epsilon\leq0.1$. The fidelity is therefore at least $1-0.34\,\epsilon^2\geq1-\epsilon$.
    
\end{proof}

\bibliography{references,library}
\end{document}